\pdfoutput=1
\documentclass[12pt,a4paper]{article}
\usepackage[utf8]{inputenc}
\usepackage[T1]{fontenc}
\usepackage{lmodern}
\usepackage[margin=0.82in]{geometry}
\usepackage{amsmath,amssymb,bm,mathtools}
\usepackage{graphicx,xcolor,tikz}
\usetikzlibrary{arrows.meta}
\usepackage{booktabs,cite,flafter,needspace}
\usepackage[section]{placeins}
\usepackage{hyperref}

\numberwithin{equation}{section}
\allowdisplaybreaks[2]

\newcommand{\displayspacing}{%
 \setlength{\abovedisplayskip}{6pt plus 2pt minus 2pt}%
 \setlength{\belowdisplayskip}{6pt plus 2pt minus 2pt}%
 \setlength{\abovedisplayshortskip}{2pt plus 2pt}%
 \setlength{\belowdisplayshortskip}{4pt plus 2pt minus 1pt}%
 \setlength{\jot}{2pt}}

\newcommand{\dd}{\mathrm d}
\newcommand{\ii}{\mathrm i}
\newcommand{\ee}{\mathrm e}
\newcommand{\Tr}{\operatorname{Tr}}
\newcommand{\tr}{\operatorname{tr}}
\newcommand{\diag}{\operatorname{diag}}
\newcommand{\sgn}{\operatorname{sgn}}
\newcommand{\Var}{\operatorname{Var}}
\newcommand{\Cov}{\operatorname{Cov}}
\newcommand{\Vol}{\operatorname{Vol}}
\newcommand{\Ei}{\operatorname{Ei}}
\newcommand{\qb}{\bm q}
\newcommand{\nb}{\bm n}
\newcommand{\vb}{\bm v}
\newcommand{\wb}{\bm w}
\newcommand{\phib}{\bm\phi}
\newcommand{\Jb}{\bm J}
\newcommand{\Nb}{\bm N}
\newcommand{\inb}{\mathrm{in}}
\newcommand{\outb}{\mathrm{out}}

\newcommand{\loc}{\mathrm{loc}}
\newcommand{\av}[1]{\left\langle #1\right\rangle}
\newcommand{\norm}[1]{\left\|#1\right\|}

\renewenvironment{abstract}{\begin{center}\small\bfseries\abstractname\end{center}\begin{quotation}\normalsize\noindent}{\end{quotation}}

\title{\vspace{-12mm} \fontsize{20pt}{17pt}\selectfont \bf 
The Fermion Record of a Disappearing Dyon
}
\author{\sc Soo-Jong Rey \\[0.2cm]
{\fontsize{12pt}{18pt} \sl 
Kwangwoon University, Seoul 01897 Korea}\\[0.2cm]
{\fontsize{12pt}{18pt} \sl 
Fields Institute for Research in Mathematical Sciences, Toronto ON M5T3J1 Canada}\\[0.2cm]\normalsize\texttt{sjrey@kw.ac.kr}}
\date{ }

\begin{document}
\maketitle

\begin{abstract}
Can one identify dyon discharge in single-fermion
scattering off a monopole?
In the pointlike fermion-rotor model with $N$ massless
unit-charge channels and no Coulomb propagation,
subtracting the incoming flavor number from the integrated mean outgoing flavor currents leaves the flavor transfer of a unit discharge. 
In contrast, the corresponding subtraction for energy gives zero.
Raising the rotor charge by one unit as the fermion enters makes Mahan interference cancel the Anderson term at every frequency.
With a common multiplicative regulator the normalized energy spectrum equals that of a bare fermion insertion.
Their flavor-summed density-wave counting statistics agree at fixed positive energy below a common sharp cutoff.
Yet for $N=4$ simultaneous insertion yields one outgoing fermion, while ordinary scattering has a logarithmically divergent soft fermion-antifermion pair count.
At a common resolved energy subtotal in the other $(N-1)$ flavors, scattering and sudden unit discharge agree on their flavor-preserving fermion algebra.
In collisions well above the discharge rate and below the inverse core size, these energies become independent.
The $N$-fold convolution of their common limiting law gives the discharge spectrum.
Spherical Coulomb propagation breaks this correspondence.
At nonzero coupling a sudden $2\pi$ topological-angle shift inside a finite sphere yields a discrete line at the zero-temperature work threshold of a gapless continuum.
The excited dyon still decays.
For $N=4$, Coulomb and inertia phases give minima in the flavor asymmetry at cuts of $1/2$ and $3/4$ of the incident energy.
Their minimum energies approach the ratio $13/12$ at weak coupling.
At fixed flight distance in wavelengths, fourth-order charge running can erase both minima if both doublet components are detected.
Fixed-point symmetry protects the ratio for the outgoing component alone in the ordered weak-coupling limit.
\end{abstract}

\displayspacing
\vspace{0.3em}
\begin{center}\large\textbf{Contents}\end{center}
\begingroup\small
\setlength{\parskip}{1pt}
\newcommand{\entry}[2]{\noindent\hyperref[#1]{\makebox[1.7em][l]{\ref*{#1}}#2}\nobreak\dotfill\hyperref[#1]{\pageref*{#1}}\par}
\entry{sec-1}{Introduction}
\entry{sec-2}{The core gives its charge to the fermions}
\entry{sec-3}{The spectrum of a discharging dyon}
\entry{sec-4}{Reconstructing the discharge from a collision}
\entry{sec-5}{The fermions in the outgoing state}
\entry{sec-6}{The discharge and current fluctuations}
\entry{sec-7}{Where is the compensating charge?}
\entry{sec-8}{Discussion}
\noindent\hyperref[app:guide]{Appendices A--Z}\dotfill\hyperref[app:guide]{\pageref*{app:guide}}\par
\noindent\hyperref[sec:bibliography]{References}\dotfill\hyperref[sec:bibliography]{\pageref*{sec:bibliography}}\par
\endgroup
\clearpage
\linespread{1.045}\selectfont
\displayspacing

\section{Introduction}
\label{sec-1}

A fermion scatters off a magnetic monopole, briefly charging it before it discharges.
Which of the outgoing fermions came from the decay of the dyon?
Normally one identifies a decay through the characteristic spectrum of an intermediate state, but here even the existence of that state is in question.
As Callan showed, massless fermions in infinite volume dissolve the discrete dyon levels into a continuum~\cite{CallanDyons,CallanDynamics}, because an arbitrarily long pulse of chiral current can carry a fixed charge at arbitrarily small energy.
The same massless fermions charge the monopole in Callan--Rubakov scattering~\cite{Rubakov,CallanCatalysis}.

Take Polchinski's fermion-rotor model~\cite{Polchinski} with $N\geq 2$ massless channels of unit charge, starting from the coupled ground state on the infinite line.
Compare sending in a fermion of flavor 1 against suddenly lowering the electric charge of the monopole by one unit.
Integrating the excess outgoing flavor currents over the full pulse gives~\cite{Polchinski,LoladzeOkuiTong}
\begin{equation}
 \langle\Nb^{\outb}\rangle_{\rm scattering}-\bm e_1
 =\langle\Nb^{\outb}\rangle_{\rm discharge}
 =-\frac{2}{N}(1,\ldots,1),
 \label{eqn1-1}
\end{equation}
so subtracting the incoming flavor number leaves the same mean flavor transfer in both experiments, channel by channel.

The analogous subtraction fails for energy.
A sudden unit discharge releases $1/(2I)$ on average, where $I$ is the moment of inertia of the monopole, whereas neglecting recoil in a collision gives
\begin{equation}
 \mathcal E_1+\cdots+\mathcal E_N-E=0,
 \label{eqn1-2}
\end{equation}
even when the incident energy $E$ lies below the charging energy.
Because the incoming fermion and the rotation it induces excite the same density waves, their amplitudes interfere.
In two flavors the infrared amplitudes in flavor 1 are $1$ and $-1$, sending all the energy into flavor 2.
For general $N$, the interference in flavor 1 cancels, frequency by frequency, the energy an independent discharge would have deposited across all $N$ flavors.

Only the induced amplitude reaches a calorimeter in flavor 2, isolating the monopole's rotation.
Since the energy of a current pulse goes as the integral of its square, doubling the duration of a pulse of fixed area halves its energy.
Rather than timing the pulse directly, I vary the incident energy and find
\begin{equation}
 \frac{\dd\langle\mathcal E_2\rangle_E}{\dd E}
 =\frac{4}{N^2}\frac{\Gamma^2}{E^2+\Gamma^2},
 \qquad \Gamma=\frac{N}{4\pi I},
 \label{eqn1-3}
\end{equation}
whose slope falls to half its initial value at $E=\Gamma$.

Restrict now to events in which flavors $2,\ldots,N$ carry a combined energy $U$.
At any common resolved $U$ in the interior of their spectra, scattering and sudden discharge produce the same state on the full flavor-preserving fermion algebra of these channels.
Nothing in the partition of $U$ among the flavors, nor in the numbers and energies of individual fermions and antifermions, distinguishes the two preparations.

Where the two preparations differ is in the probability of obtaining a given $U$.
Removing a density quantum of energy $\omega$ from the scattered state leaves the same scattering problem at energy $E-\omega$, and iterating this step yields the joint distribution of flavor energies at fixed $E$ directly from the rotor correlator that determines the discharge spectrum.
Conversely, well above the discharge rate and below the inverse core size, the energies in flavors $2,\ldots,N$ become statistically independent, and summing $N$ independent draws from their common distribution reproduces the full discharge spectrum.
In four flavors, one takes the readings of calorimeters 2, 3 and 4 from one collision together with a fourth reading from calorimeter 2 in a separate collision (taking the fourth reading from calorimeter 1 in the first collision would simply return $E$ on every trial).

What the energy spectrum leaves undetermined becomes visible when one raises the rotor charge by one unit as the fermion enters.
The added rotation undoes that induced by the fermion, and Mahan interference cancels the Anderson orthogonality term at every frequency~\cite{Anderson,Mahan,NozieresDeDominicis,AffleckLudwigEdge}.
The same competition between vacuum rearrangement and source-induced excitation governs the infraparticle edge in quantum electrodynamics~\cite{ReySoft,ReyEdge}.\footnote{
An open-quantum-system formulation of soft QED separates two cancellations.
For a pure rotor insertion, summing over unresolved soft density waves cancels the infrared divergence of the vacuum persistence factor, as in Bloch--Nordsieck theory, while leaving the Anderson exponent that determines the spectral edge.
Simultaneous insertion of a fermion supplies another amplitude for the same modes, so Mahan interference cancels the Anderson term in the exponent before any sum over soft excitations.
}

Under a common ultraviolet regulator, the sources with and without the extra charge have identical normalized energy spectra, and below a common sharp cutoff their flavor-summed joint distributions of density-wave frequencies (including multiplicities) also agree.
In four channels, however, simultaneous insertion yields a single outgoing fermion, whereas ordinary scattering produces infinitely many soft fermion-antifermion pairs.
Because a single fermion already excites infinitely many soft density waves, the difference lies entirely in how those wave amplitudes combine in the fermion state.

Geng and Wang derived the rotor spectrum~\cite{GengWang}, Khoze found the infrared distribution of flavor energies~\cite{KhozeMassive}, and Tong extracted the individual fermion and antifermion spectra~\cite{TongOut} by resolving the wave packets of Tachikawa, Tsuji and Watanabe~\cite{TachikawaTsujiWatanabe} in energy.
Comparing the flavor-energy and single-particle measurements on the same events shows that as the fraction of the incident energy carried by one flavor approaches unity, the conditional probability that a single excitation clears the same cut tends to zero.
Among events in which one flavor takes over $99.9\%$ of the incident energy, a single fermion or antifermion takes over half in $99.38\%$ of cases, and over $99.9\%$ in only $18.86\%$.

In the four-channel infrared limit the calorimeters cannot tell which flavor entered, since the density-wave amplitudes $(1/2,-1/2,-1/2,-1/2)$ have equal squares.
At $E=\Gamma$, the probability of collecting more than half the energy in flavor 1 exceeds that in flavor 2 by $0.268$, or by $0.237$ if a single excitation must carry it.
Summing over flavors cancels the leading inertia correction, pulling both sums within $0.003$ of their infrared values and removing nearly all sensitivity to the finite dyon lifetime.

One can also probe the discharge spectrum directly at the core through the interference between two histories differing by a temporary shift of the topological angle.
That amplitude is the same rotor correlator reconstructed from the calorimeters.
Its phase settles exponentially to a constant while its modulus decays as a power law, because the longest waves have scarcely begun to evolve by the time the electric field relaxes.
For two successive pulses separated by a wait $T$, the retarded response to the first falls as $e^{-\Gamma T}$, whereas sorting the phase measurements of the second pulse by the outcome of the first gives a ground-state correlation falling as $T^{-2}$.
Vacuum fluctuations of the chiral currents keep the two measurements correlated long after the first discharge is over.

Nonzero temperature cuts off this algebraic tail.
Because the same currents that drive equilibrium fluctuations of the monopole charge also carry heat between flavors held at different temperatures, the thermal excess of the charge variance evaluated at the reservoir temperatures determines the heat current directly.
Dividing this excess by $2I$ gives the thermal energy tied to the scattering phase of the charged mode and hence its contribution to the heat capacity.

Once the electric field is retained beyond the pointlike limit, lowering the monopole's charge by one unit is no longer well defined without specifying where the compensating charge sits.
In infinite space, a sudden $2\pi$ shift of the topological angle everywhere and one restricted to a finite sphere agree at the monopole, but waves with wavelengths much larger than the sphere also sample the compensating charge on its surface.
The arbitrarily low-energy modes behind Callan's continuum remain present, and confining the shift to the sphere alters their excitation amplitudes rather than their energies.
A uniform shift keeps its logarithmic infrared divergence, whereas for a shift confined to a finite sphere even arbitrarily weak Coulomb coupling (in the spherically symmetric approximation) leaves a finite probability of exciting no waves, restoring a discrete line at the zero-temperature work threshold without preventing the excited dyon from decaying.

Returning to the fixed-$U$ comparison, Coulomb propagation enables the outgoing fermions to distinguish the two preparations.
Just above threshold in the finite-sphere experiment at fixed positive coupling, one flavor takes nearly all the available energy, whereas in a collision the energy remains shared.
Approaching zero coupling and threshold together produces a continuous family of Dirichlet distributions, showing that the two limits do not commute.

A charged spectrometer on the compensating-charge sphere measures a different threshold spectrum, because transferring a fermion alters the electric field and excites the neutral flavor waves.
Rewriting the outgoing fermion as a freely propagating composite~\cite{GengWangInstantons} leaves the core twist in the detector coupling, so the transfer amplitude depends on both the electric field of the apparatus and the rotation of the core.\footnote{
Gauss's law imposes the same distinction between observable and inaccessible radiative degrees of freedom in Ref.~\cite{ReyHorizon}, which appears here already in flat spacetime.
A calorimeter can register energy without transferring electric charge, whereas a charged spectrometer must specify the current completing the transfer.
}
At fixed detector radius and positive coupling, the charged mode contributes no infrared logarithm, leaving the neutral flavor modes alone to set the long-time power law.

In four flavors, the interference in flavor 1 separates the phase acquired at the core from that acquired in its Coulomb field.
Those two phases can cancel at one frequency, but a fermion of definite energy excites density waves across many frequencies.
Comparing the probabilities for flavors 1 and 2 to receive more than a prescribed fraction of the incident energy, I find a difference that remains positive and reaches a minimum whose position shifts with the energy cut.
For cuts at one half and three quarters of the incident energy, the ratio of the two minimum energies tends to $13/12$ at weak coupling.

In four dimensions the incoming fermion need not charge the monopole at all, since a transverse photon can carry away angular momentum and let the incoming doublet component return in a higher partial wave without exciting the rotor.
The flavor asymmetry near the spherical interference minimum is fourth order in the gauge coupling, whereas the return probability begins at second order.
At fixed flight distance in wavelengths the leading return contribution is independent of the incident energy, so charge running can remove both minima if the calorimeter accepts both doublet components.
Selecting only the outgoing component preserves the ratio by a symmetry of the infrared fixed point, and even when neither minimum survives in the combined signal, the zeros of a second difference in $\log E$ give the same ratio.
The limits are taken with weak coupling first, large flight distance in wavelengths next and sharp energy cuts last.
At fixed coupling the infinite-flight limit of a bare massless incoming $s$-wave remains collinearly singular even after summing over final photons.

A bulk mass gap prevents charge from escaping in an arbitrarily long pulse, but confining the fractional twist produced in massless scattering need not confine its charge.
In a sixteen-channel example, the outgoing twist of the massless theory would leave a string, whereas a different twist carries precisely the same electric and flavor charges at finite energy.
Below the first inelastic threshold its light kink reflects with unit probability, leaving the localized core charge unchanged even as its pole residue in the fermion propagator vanishes with the gap.

Sections~\ref{sec-2} and~\ref{sec-3} derive the discharge and its spectrum, Section~\ref{sec-4} reconstructs that spectrum from scattering, and Section~\ref{sec-5} resolves the outgoing fermions.
Section~\ref{sec-6} connects measurements at the core to the energy deposited far away, Section~\ref{sec-7} restores the Coulomb field and tests which predictions survive in four dimensions, and Section~\ref{sec-8} discusses the results and the fate of the charge when the bulk acquires a gap.
Technical derivations are collected in the appendices.

\section{The core gives its charge to the fermions}
\label{sec-2}

In the lowest partial wave of a unit $SU(2)$ monopole the incoming component of a fundamental Weyl doublet has fermion charge $-1/2$, the outgoing component $+1/2$, in rotor units.
Converting one incoming fermion into one outgoing fermion would leave charge $-1$ on the core.
The resulting electric field polarizes the Dirac sea.
To find what reaches a distant sphere, I keep the charge on the core at both ends of the measurement. 
The electric flux through a small sphere can fluctuate even in a sector of fixed total charge. 
Appendix~\ref{app-A} derives this distinction from the monopole gauge rotation and explains why the four-dimensional $SU(2)$ realization requires an even number of fundamental Weyl doublets.

I unfold the incoming and outgoing half-lines into right movers on $x<0$ and $x>0$, respectively. 
For a fundamental Weyl doublet the lowest monopole harmonic has total angular momentum $j=0$, traditionally called the $s$-wave. 
In the $s$-wave approximation I neglect higher fermion partial waves. 
The fermion-rotor model couples these $j=0$ fermions to the gauge rotation $\alpha\sim\alpha+2\pi$ of the core about the unbroken $U(1)$. 
The topological angle $\theta$ is an independent external parameter. 
I neglect Coulomb propagation through Section~\ref{sec-6}, then restore the spherically symmetric electric field in Section~\ref{sec-7} before admitting higher partial waves and transverse photons.

I measure the signed one-particle energy $\epsilon$ at infinity from the zero of the asymptotic Dirac Hamiltonian. 
At zero chemical potential the asymptotic vacuum fills $\epsilon<0$. 
Let $c_j(\epsilon)$ annihilate an orbital of flavor $j$ of the unfolded field on a specified ray. 
For $k>0$,
\begin{equation}
 a_{j,+}^\dagger(k)=c_j^\dagger(k),\qquad
 a_{j,-}^\dagger(k)=c_j(-k),\qquad
 :\!H_j\!:\,=\int_0^\infty\!\dd k\,k\,[n_{j,+}(k)+n_{j,-}(k)] .
 \nonumber
\end{equation}
With delta-function normalization in energy, $n_{j,s}=a_{j,s}^\dagger a_{j,s}$ for either sign $s=\pm$.
A vacancy in the Dirac sea is an antifermion. 
Both excitations carry energy $k$, but their contributions to fermion number have opposite signs. 
Their electric charges on the outgoing ray are $+q_j/2$ and $-q_j/2$ for channel charge $q_j$, respectively, and reverse on the incoming ray. 
This fixes asymptotic normal ordering even in the coupled ground state. 
In the counting formulas $\mu$ denotes an energy resolution.

The fermion-rotor model also admits a primitive vector $\qb$ of integer charges exchanged with the core. 
For magnetic pairing $n\ne0$ the lowest partial wave has $j=(|n|-1)/2$. 
I include all $|n|$ components in $\qb$~\cite{Kazama,vanBeest}. 
Each fundamental doublet in the unit monopole background gives one entry equal to unity. 
Thus a unit of exchanged charge corresponds to reversing the sign of a charge of magnitude $1/2$. 
The four-dimensional $SU(2)$ theory requires even $N$~\cite{WittenAnomaly}. 
The following current algebra holds for general $N$. 
I define
\begin{equation}
 Q^2=\qb^T\qb,\qquad
 \eta=\frac{Q^2}{4\pi},\qquad
 \Gamma=\frac{\eta}{I},\qquad
 \kappa=\frac{1}{\pi\eta}=\frac{4}{Q^2}.
\label{eqn 2-1}
\end{equation}

The anomaly fixes $\eta$, while the monopole core fixes the inertia $I$. 
For a BPS monopole with $N$ fundamental doublets, $I=4\pi/(g^2m_W)$ and $\Gamma/m_W=Ng^2/(16\pi^2)$. 
Thus at weak coupling the wavelength that resolves the discharge time is much longer than the core radius. 
I take $E,\Gamma\ll\Lambda$, where $\Lambda$ is the inverse core size. 
The pointlike limit at fixed $I$ sends $g\to0$ and $m_W\to\infty$ at fixed apparatus and frequency resolution. 
This limit is nonuniform at zero frequency.

For clarity I smear the origin with an even profile $h_a=f_a'$ of width $a\sim\Lambda^{-1}$, with $f_a(\pm\infty)=\pm1/2$. 
The action is
\begin{equation}
 S_a=\int dt\,dx\sum_j i\psi_j^\dagger
 (\partial_t+\partial_x+iq_j\alpha h_a)\psi_j
 +\int dt\left(\frac I2\dot\alpha^2+\frac\theta{2\pi}\dot\alpha\right)
 +S_{\rm ct}.
 \label{eqn 2-2}
\end{equation}
Covariant point--splitting fixes the subtraction in $S_{\rm ct}$ so a constant holonomy has no restoring force. 
I take $a\to0$ at fixed matched inertia $I$ (Appendix~\ref{app-A}).

I use $\psi_j^\dagger=F_j:\! e^{i\phi_j}\!:/\sqrt{2\pi a}$, $J_j=\dot\phi_j/(2\pi)$, and $\langle\phi_j(t)\phi_l(0)\rangle=-\delta_{jl}\log(a+it)$. 
The Klein factors $F_j$ retain the fermionic sectors. 
The core gluing condition is $\phi_j^{\outb}=\phi_j^{\inb}+q_j\alpha$. 
Thus a rotation through $\Delta\alpha$ advances the phase of the creation field by $q_j\Delta\alpha$. 
The annihilation field acquires the conjugate phase.

As a chiral phase advances by $2\pi$, every level on a long circle moves by one spacing. 
The spectrum returns to itself, yet one occupied level has crossed zero energy. 
For a partial turn the anomalous number current follows the phase continuously. 
In the electric current the two number currents 'add'. 
The incoming particle carries $- q_j/2$, the outgoing particle $ + q_j/2$, and the radial velocity reverses with the charge.

I write $p=I\dot\alpha+\theta/(2\pi)$ and $Q_e=I\dot\alpha$. 
The electric flux through a sphere just outside the core measures $Q_e$ in the weak-coupling limit of Appendices~\ref{app-R} and~\ref{app-U}. 
Charge can cross this sphere even when the total charge is definite. 
The anomaly and electric charge conservation give, respectively, the first two equations below. 
Eliminating the outgoing current gives the third.
\begin{equation}
 J_j^{\outb} - J_j^{\inb}=\frac{q_j}{2\pi}\dot\alpha,
 \qquad
 \dot p= - \frac12\qb\cdot(\Jb^{\outb}+\Jb^{\inb}),
 \qquad
 I\ddot\alpha+\eta\dot\alpha
 = - \qb\cdot\Jb^{\inb}-\frac{\dot\theta}{2\pi}.
 \label{eqn 2-3}
\end{equation}
One factor of $q_j$ comes from spectral flow, the other from converting number to charge. 
Thus $\eta=\sum_j q_j^2/(4\pi)$~\cite{Polchinski,LoladzeOkuiTong}. 
Equivalently, by the Friedel sum rule, a phase shift $\delta_j =q_j \Delta\alpha/2$ transfers $\delta_j /\pi$ fermions in the mean~\cite{GoldstoneWilczek,Friedel}.

I use $f(\omega)=\int\dd t\,e^{i\omega t} f(t)$. 
Consider a pulse at fixed $\theta$. 
Equation~\eqref{eqn 2-3} integrates to
\begin{equation}
 Q_e(t)=e^{-\Gamma(t-t_0)}Q_e(t_0)
 -\int_{t_0}^{t}ds\,e^{-\Gamma(t-s)}\qb\cdot\Jb^{\inb}(s).
 \label{eqn 2-4}
\end{equation}
For an incoming pulse with mean numbers $\langle\Nb^{\inb}\rangle$ and neutral equilibrated endpoints, $\int dt\,\langle Q_e\rangle= -\qb\cdot\langle\Nb^{\inb}\rangle/\Gamma$. 
Thus $\Gamma^{-1}=I/\eta$ determines the discharge time. 
The retarded response of the angle to an external torque and the current relation $\Jb^{\outb}(\omega)=S(\omega)\Jb^{\inb}(\omega)$ at nonzero frequency follow by Fourier transformation,
\begin{equation}
 \chi^R_{\alpha\alpha}(\omega) =\frac1{ - I\omega^2-i\eta\omega},
 \qquad
 S(\omega)=1 - \frac{2\qb\qb^T/Q^2}{1-i\omega/\Gamma},
 \qquad
 R=S(0)=1 - \frac{2\qb\qb^T}{Q^2}.
 \label{eqn 2-5}
\end{equation}
The $(N-1)$ combinations orthogonal to $\qb$ propagate unchanged. 
The charged combination has eigenvalue $S_c=-(1+i\omega/\Gamma)/(1-i\omega/\Gamma)$. 
At low frequency the rotor has time to discharge, and the charged current reverses. 
At high frequency the incident current changes sign before the rotor can turn appreciably, and $S_c$ approaches $+1$. 
At fixed $\omega$ the limit $I\to0$ sends $\Gamma\to\infty$ and recovers $\Jb^{\outb}=R\Jb^{\inb}$~\cite{AffleckSagi,Yegulalp1994,LoladzeOkuiTong}.

\begin{figure}[htbp]
\centering
\begin{tikzpicture}[>=Stealth,font=\small,
 axis/.style={->,line width=.62pt}, ray/.style={->,line width=.9pt,draw=orange!75!black}]
\definecolor{pulseblue}{HTML}{175D8D}
\definecolor{pulseorange}{HTML}{B84D1D}
\begin{scope}
 \draw[axis] (.25,.95)--(6.98,.95) node[right] {$x$};
 \draw[axis] (.25,.85)--(.25,5.52) node[above] {$t$};
 \draw[very thick] (2.35,.95)--(2.35,5.49);
 \node[below] at (2.35,.91) {$0$};
 \draw[dashed,black!65] (5.17,.95)--(5.17,5.49);
 \node[below] at (5.17,.91) {$x_D$};
 \foreach \y in {1.50,3.40}{
   \fill[pulseorange!45] (2.26,\y) rectangle (2.44,\y+.58);
   \node[left] at (2.25,\y+.29) {$\tau$};}
 \draw[<->,thin] (2,2.08)--(2,3.4) node[midway,left] {$T$};
 \draw[->,thick,pulseblue] (1.62,1.10)--(2.31,1.79);
 \node[pulseblue] at (1.26,1.52) {$J^{\rm in}$};
 \fill[pulseorange!10] (2.35,1.50)--(5.17,4.32)--(5.17,4.90)--(2.35,2.08)--cycle;
 \draw[ray] (2.35,1.50)--(5.17,4.32);
 \draw[ray] (2.35,2.08)--(5.17,4.90);
 \draw[ray,densely dashed] (2.35,3.40)--(4.41,5.46);
 \draw[ray,densely dashed] (2.35,3.98)--(3.83,5.46);
 \node[rotate=45,pulseorange] at (3.82,3.26) {$u=t-x$};
 \fill[pulseblue!24,draw=pulseblue,thin] (5.08,4.32) rectangle (5.26,4.90);
 \node[right,pulseblue] at (5.33,4.61) {$u_1<u<u_2$};
 \node[font=\normalsize] at (3.61,-.14) {(a)};
\end{scope}
\begin{scope}[shift={(8.56,.95)}]
 \draw[axis] (0,0)--(6.43,0) node[right] {$u/w$};
 \draw[axis] (0,0)--(0,4.63);
 \foreach \y in {0,0.5,1}{
   \draw[thin] (0,4.1*\y)--(-.09,4.1*\y) node[left] {$\y$};}
 \draw[gray!60,thin,densely dotted] (0,4.1)--(6.2,4.1);
 \foreach \x in {1.55,4.65}{\draw[black!60,densely dotted] (\x,0)--(\x,4.1);}
 \foreach \x in {-4,-2,0,2,4}{
   \draw[thin] ({3.1+.775*\x},0)--++(0,-.09) node[below] {$\x$};}
 \draw[pulseorange,line width=1.28pt,smooth]
  plot[domain=-4:4,samples=141] ({3.1+.775*\x},{4.1/(1+\x*\x)});
 \draw[pulseblue,line width=1.22pt,dashed,smooth]
  plot[domain=-4:4,samples=141] ({3.1+.775*\x},{4.1*(.5+atan(\x)/180)});
 \node[font=\normalsize] at (3.1,-1.09) {(b)};
\end{scope}
\end{tikzpicture}
\caption{Propagation and measurement of the outgoing current.
(a) Two neutral operations of duration $\tau$ at the core $x=0$ are separated by $T$. The rays reach $x_D$ at fixed $u=t-x$. The shaded gate selects $T_{\rm obs}=u_2-u_1$. 
The integral $\int_{u_1}^{u_2}\dd u\,J_j^{\outb}$ measures the mean net fermion number of flavor~$j$ in this interval. 
Its fluctuations require finite temporal smoothing and differ from an ideal integer orbital counter (Appendix~\ref{app-I}). 
One can also measure the energy, veto density quanta, count fermions or measure a phase shift. Integer counts alone cannot resolve coherence between charge sectors.
(b) In a separate experiment I wind $\theta$ by $2\pi k$, compensating for the inertia of the rotor to produce a Lorentzian current (Appendix~\ref{app-K}). For $y=u/w$ the normalized current is $g(y)=1/(1+y^2)$ (solid orange) and the fraction of the pulse received by $u$ is $f(y)=1/2+\arctan(y)/\pi$ (dashed blue). The excess current is $\nu_j g(y)/(\pi w)$ and the field change is $2\pi\nu_j f(y)$, with $\nu_j =-2kq_j/Q^2$. The dotted lines delimit $|u|<2w$.}
\label{fig-1}
\end{figure}
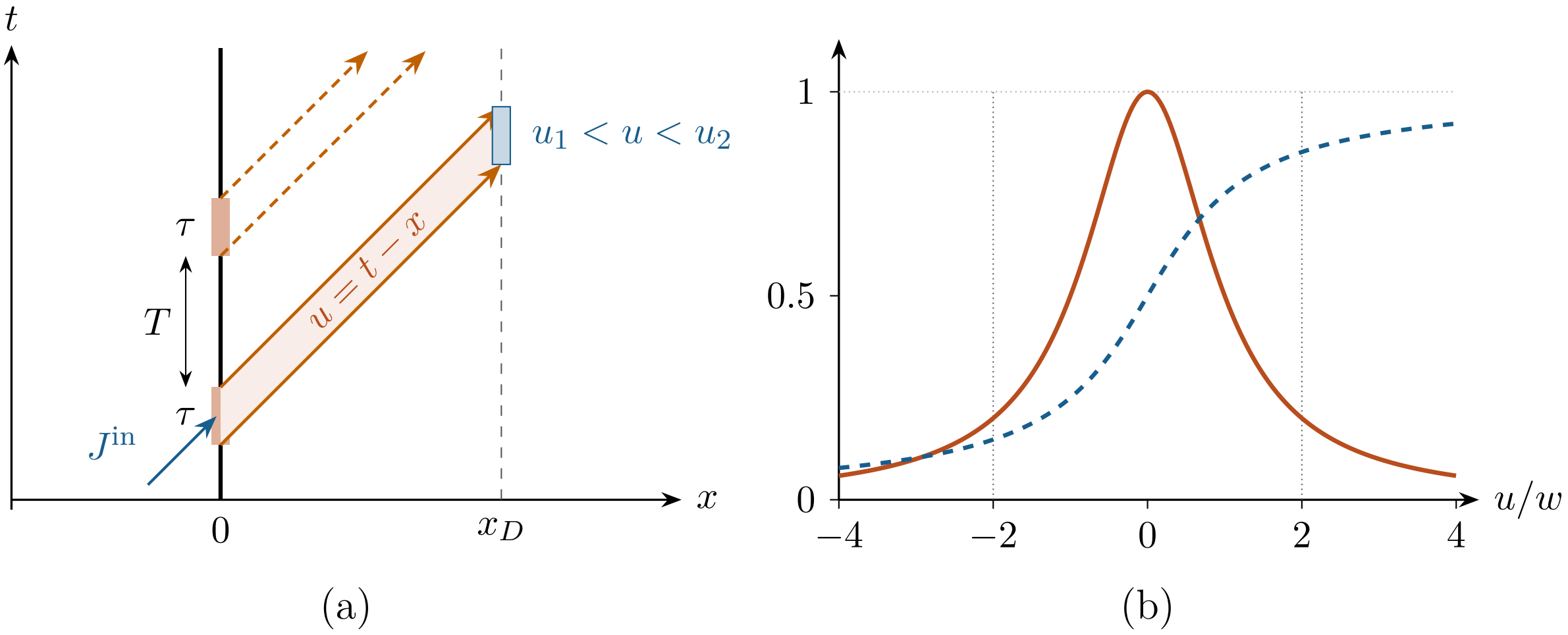

The pole at $-i\Gamma$ gives the exponential decay. 
Its accompanying zero at $+i\Gamma$ makes $|S_c|=1$ on the real axis. 
A reflecting wall at distance $L$ makes the energy lost by the core return after $2L$. 
At frequencies below $1/L$ the field turns with the core and adds $\eta L$ to its inertia (Appendix~\ref{app-B}).

I now integrate the currents over any interval. 
The charge left on the core at its end is the initial charge for the next interval. 
Keeping both endpoints gives
\begin{equation}
 \Delta p+\eta\Delta\alpha=-\qb\cdot\Nb^{\inb},\qquad
 \Nb^{\outb}=R\Nb^{\inb}-\frac{2\qb}{Q^2}\Delta p,\qquad
 \Delta p=\Delta Q_e+\frac{\Delta\theta}{2\pi}.
 \label{eqn 2-6}
\end{equation}
For a complete collision at fixed $\theta$, $\langle\Delta p\rangle=0$ and the mean outgoing numbers are $R\bm e_1$. 
For a sudden increase of $\theta$ by $2\pi k$ with no incoming particle, $p$ is continuous across the step and $Q_e$ falls by $k$. 
After relaxation $\langle\Delta p\rangle=k$. 
In fact any winding by $2\pi k$ between neutral mean endpoints gives
\begin{equation}
 \langle\Nb^{\outb}\rangle=-\frac{2k\qb}{Q^2}.
\label{eqn 2-7}
\end{equation}
For $q_1=k=1$ this equals $R\bm e_1-\bm e_1$, proving Eq.~\eqref{eqn1-1}. 
A detector open for time $t_g$ from the arrival of a sudden discharge collects a fraction $1-e^{-\Gamma t_g}$ of the eventual transfer (Fig.~\ref{fig-1}). 
The complete integral loses all dependence on $I$.

The energy flux accounts for the friction in Eq.~\eqref{eqn 2-3}. 
For free chiral currents it is $\pi\sum_j :\!J_j^2\!:\,$. 
Substituting the current jump, I get
\begin{equation}
 P^{\outb}-P^{\inb}
 =\tfrac12\{\dot\alpha,\qb\cdot\Jb^{\inb}\}+\eta\dot\alpha^2 .
\label{eqn 2-8}
\end{equation}
For prescribed motion in the incoming vacuum, $\eta\dot\alpha^2$ accounts for the entire frictional loss. In a collision the incoming current itself drives the rotor. 
The mixed term then survives even when the mean current vanishes. It is here that the energy balance of the two experiments differs.

\section{The spectrum of a discharging dyon}
\label{sec-3}

Adding one unit of charge to an isolated neutral rotor at $\theta=0$ gives a line at $1/(2I)$. 
Once the rotor can discharge into massless fermion channels, does this line simply broaden?

Let's try to carry a fixed charge away at the least possible cost. 
I spread the current over a length $L$. Its magnitude falls as $1/L$ and the integral of its square also falls as $1/L$. 
On an infinite line the outgoing current can carry the charge at arbitrarily little cost. 
In a reflecting cavity the lowest energy for $k$ units of charge is in fact $k^2/[2(I+\eta L)]$ at $\theta=0$ (Appendix~\ref{app-B}).
The free Dirac vacuum has the same soft states, yet a kick to an isolated rotor excites none of them. 
What matters is the matrix element for exciting each wave~\cite{CallanDyons,GengWang}. 
The outgoing current determines it.

Let $T=e^{i\alpha}$ raise the rotor charge by one unit. 
A positive $2\pi k$ step of $\theta$ prepares $|\Psi_k\rangle=T^{-k} |\Omega\rangle$ in the original Hamiltonian, as $H_{\theta+2\pi k}=T^k H_\theta T^{-k}$. 
The source supplies the compensating charge. 
In four dimensions $T$ is the collective projection of $e^{2\pi i N_{\rm CS}}$, with $N_{\rm CS}$ the Chern--Simons number (Appendix~\ref{app-R}).

I write $\boldsymbol\nu=-2k\qb/Q^2$ for the integrated mean current. 
In retarded time $u$ Eq.~\eqref{eqn 2-3} gives
\begin{equation}
 j_{k,j}(u)=\nu_j\Gamma e^{-\Gamma u}\Theta(u),\qquad
 \widetilde j_{k,j}(\omega)=\nu_j\frac{\Gamma}{\Gamma-i\omega}.
 \label{eqn 3-1}
\end{equation}
The insertion displaces the Gaussian ground state. 
Its connected current fluctuations are unchanged, so that subtracting the ground-state stress tensor leaves $\pi\sum_j j_{k,j}^2$.
By Parseval's identity the mean energy per unit positive frequency is $\sum_j |\widetilde j_{k,j}(\omega)|^2$. 
I divide this by $\omega$ and find the mean number of density quanta in a frequency interval.

With an infrared cutoff in place, the kick displaces each normal mode coherently. 
The occupations in disjoint frequency bands are independent Poisson variables. 
A quantum in a band at $\omega$ contributes the phase $e^{-i\omega t}$ to the return amplitude. 
Multiplying the Poisson averages and then removing the cutoff gives
\begin{equation}
 C_k(t)=\langle e^{ik\alpha(t)}e^{-ik\alpha(0)}\rangle
 =\exp\!\left[\int_0^\infty d\nu_k(\omega)(e^{-i\omega t}-1)\right],
 \qquad
 d\nu_k=\frac{A_k\,d\omega}{\omega(1+\omega^2/\Gamma^2)} .
 \label{eqn 3-2}
\end{equation}
Here $A_k=|\boldsymbol\nu|^2=4k^2/Q^2=k^2/(\pi\eta)$, the Ohmic exponent~\cite{Feynman38,Schmid,CallanThorlacius}. 
The boson fields change by $2\pi\boldsymbol\nu$. 
Equivalently $d\nu_k=(k^2/\pi)\Im\chi^R_{\alpha\alpha}\,d\omega$ at positive frequency. 
The compact zero mode costs vanishing energy on the infinite line (Appendix~\ref{app-D}). 
I use $K(t)=\log C_1(t)$ continuous from $K(0)=0$, so $\log C_k=k^2 K$.

The number of waves diverges logarithmically. 
Their total energy has a finite mean. 
Resolving the state into exact energy eigenstates gives
\begin{align}
 P_k(E)&=\sum_j |\langle j |\Psi_k\rangle|^2\delta(E-E_j +E_\Omega),
 &C_k(t)&=\int_0^\infty dE\,P_k(E)e^{-iEt},
 \label{eqn 3-3}\\
 &\quad  \int_0^\infty P_k(E)\,dE =1,
 &\langle E\rangle&=\int_0^\infty\omega\,d\nu_k=\frac{k^2}{2I}.
 \label{eqn 3-4}
\end{align}
The isolated charging energy survives as the mean work. 
Each of $N$ unit-charge channels receives $1/(2NI)$ on average for $k=1$. 
In a collision that much energy may exceed the entire energy available. 
The variance of the work of a sudden insertion, unlike its mean, diverges logarithmically with the ultraviolet cutoff (Appendix~\ref{app-D}).

The duration of the drive matters even at fixed winding. 
For a change $\Delta\theta=2\pi k$ in time $\mathcal T$, the least mean work is
\begin{equation}
 W_{\min}=\frac{(\Delta\theta)^2}
 {4\pi^2\eta(\mathcal T+2/\Gamma)}.
 \label{eqn 3-5}
 \end{equation}
A constant $\dot\theta$ between two impulses achieves the minimum if the core may finish discharging after the drive. 
Requiring the core to discharge completely by $\mathcal T$ replaces $\mathcal T+2/\Gamma$ by $\mathcal T$ (Appendix~\ref{app-F}). 
In the first case the sudden limit gives back $k^2/(2I)$.

\begin{figure}[htbp]
\centering
\includegraphics[width=\textwidth]{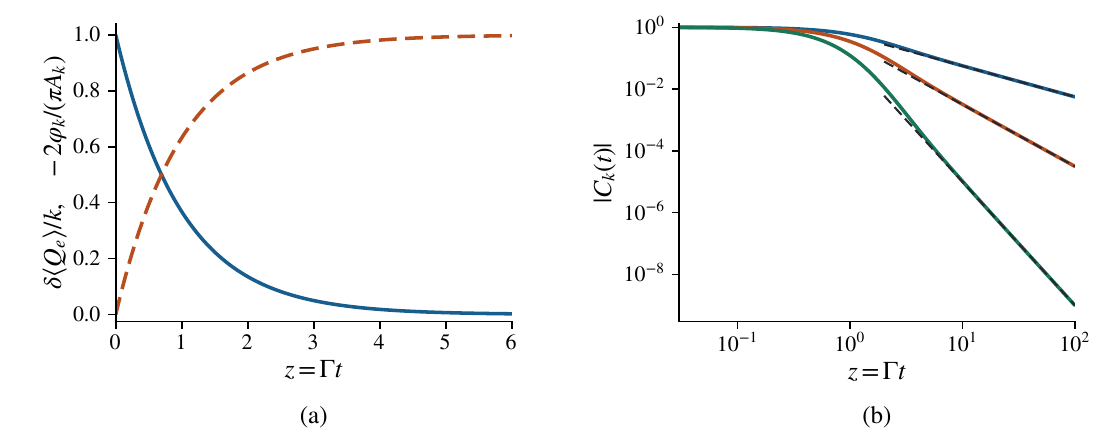}
\caption{Charge relaxation and overlap after a sudden insertion in the ground state on the infinite line.
(a) The kick $T^k$ adds charge $k$. The normalized excess charge decays as $e^{-z}$ (solid blue), while the continuous phase $\varphi_k=\Im\log C_k$ gives $-2\varphi_k/(\pi A_k)=1-e^{-z}$ (dashed orange). The kick $T^{-k}$ in Eq.~\eqref{eqn 3-2} reverses the charge and preserves the phase.
(b) From top to bottom the solid curves give $|C_k|$ for $A_k=1,2,4$. The dashed asymptotes $e^{-\gamma_E A_k}z^{-A_k}$ follow from Eq.~\eqref{eqn 3-6}. The overlap continues to decay long after the charge has relaxed.}
\label{fig-2}
\end{figure}

Long after the core has discharged, modes with $\omega t\ll1$ have scarcely changed phase. 
Between $1/t$ and $\Gamma$ the oscillatory term in $\log C_k$ averages away. 
Each logarithmic interval contributes equally to $-\log|C_k|$, and the interval widens with time. For $k\ne0$ I obtain~\cite{GengWang}
\begin{equation}
 P_k(E)\underset{E\ll\Gamma}{\sim}
 \frac{e^{-\gamma_E A_k}E^{A_k-1}}{\Gamma_{\!E}(A_k)\Gamma^{A_k}},
 \qquad
 |C_k(t)|\underset{\Gamma t\gg1}{\sim}
 e^{-\gamma_E A_k}(\Gamma t)^{-A_k}.
 \label{eqn 3-6}
\end{equation}
Here $\gamma_E$ is Euler's constant, $\Gamma_{\!E}$ is Euler's gamma function and $\rho_k=2\pi P_k$ is the Wightman density. 
The continuous phase, $\operatorname{Im}\log C_k(t)=-\pi A_k(1-e^{-\Gamma t})/2$ for $t>0$, approaches its limit exponentially. 
The pole of the response governs the phase. 
The soft modes govern the modulus (Fig.~\ref{fig-2}).

The vacuum overlap vanishes in the infrared limit. 
At finite resolution $\mu$ the probability of seeing no wave above $\mu$ is $Z_k(\mu)=\exp[-\int_\mu^\infty d\nu_k]$. 
A calorimeter can still register more than $\mu$. 
Two quanta of energy $0.6\mu$ suffice. 
The two probabilities for seeing less than the respective thresholds have the same power $\mu^{A_k}$ and different coefficients (Appendix~\ref{app-E}).

Return to the energy subtraction in the Introduction. 
For unit charges put $f=(1-i\omega/\Gamma)^{-1}$ and $\bm 1=(1,\ldots,1)$. 
The amplitude for the outgoing density wave is
\begin{equation}
 S(\omega)\bm e_1=\bm e_1-\frac{2f}{N}\bm 1 .
 \label{eqn 3-7}
\end{equation}
The induced term has precisely the shape of the discharge pulse. 
Its intensity would add $4|f|^2/N$ to the sum over flavors. 
In flavor~1 alone, interference contributes $-4\Re f/N$. 
Since $|f|^2=\Re f$, the cancellation is exact at every frequency. 
This is unitarity of the charged wave, $|1-2f|=1$.

For a fermion of energy $E$ only $\omega\le E$ is available. 
The energy one would assign to the induced amplitude alone is
\begin{equation}
 U_{\rm ind}(E)
 =\int_0^E\frac{4|f(\omega)|^2}{N}\,\dd\omega
 =\frac{1}{2I}\,\frac{2}{\pi}\arctan\frac{E}{\Gamma}.
\nonumber
\end{equation}
The interference contributes exactly $-U_{\rm ind}(E)$. 
Only for $E\gg\Gamma$ does either term approach the magnitude of the mean work of a sudden insertion. 
Neither term separately is an energy deposited in an outgoing channel.

I now create the fermion at the core and 'raise' the rotor charge by one unit. 
This supplies the opposite pulse, $+(2f/N) \bm 1$. 
Only $\bm e_1$ remains. 
The boundary condition gives the operator identity $T\psi_1^{\inb\dagger}=\psi_1^{\outb\dagger}$ with the same point splitting~\cite{LoladzeOkui,LoladzeOkuiTong}. 
One can thus change the outgoing state while keeping the entire normalized source spectrum fixed.

More generally take $\mathcal O_{k,\nb}=T^k:\!e^{i\nb\cdot\phib^{\inb}}\!:$ with $\nb$ the vector of inserted fermion numbers. 
I suppress the Klein factors. 
The external source compensates the charges of $\mathcal O_{k,\nb}$. In the incoming basis the coefficient of a density mode in the vertex phase is $\vb(\omega)/\sqrt\omega$. 
Substitution of the angle response in Eq.~\eqref{eqn 2-5} yields
\begin{equation}
 \vb(\omega)=\nb-\frac{2k\qb}{Q^2(1-i\omega/\Gamma)},\qquad
 |\vb(\omega)|^2=|\nb|^2+
 \frac{1}{1+\omega^2/\Gamma^2}
 \left(\underbrace{\frac{4k^2}{Q^2}}_{\text{Anderson}}
       -\underbrace{\frac{4k\,\qb\cdot\nb}{Q^2}}_{\text{Mahan}}\right).
 \label{eqn 3-8}
\end{equation}
The creation part of the exponential displaces the outgoing oscillators by $iS\vb^*/\sqrt\omega$. 
Unitarity removes $S$ from the sum of their intensities. 
Thus $\langle\mathcal O^\dagger(t)\mathcal O(0)\rangle/\langle\mathcal O^\dagger\mathcal O\rangle$ has the form of Eq.~\eqref{eqn 3-2} with $d\nu_k$ replaced by $|\vb|^2d\omega/\omega$ and a common ultraviolet regulator. 
For $k=\qb\cdot\nb$ the Mahan interference term cancels the Anderson orthogonality term. Both the phase and the modulus of the correlator agree with those for the fermion vertex alone. 
The two amplitudes interfere before we sum over unresolved waves. 
The cancellation between real and virtual contributions has a different origin. 
Summing over arbitrarily soft waves replaces $e^{-i\omega t}$ by $e^{-i\omega t}-1$ in the exponent. 
This removes the logarithmic divergence even for a pure rotor insertion, where there is no Mahan interference term.

For $\beta=|\vb(0)|^2>0$ the inclusive rate of a weak source varies as $\epsilon^{\beta-1}$ at small released energy $\epsilon$. 
This requires a rate much smaller than $\epsilon$, even for $N>4$ where the unit insertion rate grows towards threshold. 
A neutral pair in two channels has $\beta=0$. 
Its spectrum contains a line and a continuum starting linearly in $\epsilon$ at finite $I$ (Appendix~\ref{app-E}). 
Take $k=1$ and insert $p=0,1,2$ fermions of distinct flavors. 
Here and below $p$ in a source label counts fermions. 
In four channels each insertion turns one incoming amplitude from $-1/2$ to $+1/2$. 
The four squares still add to one. 
All three rates approach constants, though their normalizations can differ (Table~\ref{tab:threshold_powers}). 
At a finite frequency,
\begin{equation}
 \mathcal I_p(\omega)=1+(p-1)\frac{\omega^2}{\Gamma^2+\omega^2}.
 \label{eqn 3-9}
\end{equation}
With increasing frequency the first intensity falls, the second stays constant and the third rises. 
For a common sharp cutoff and constant source matrix elements these signs persist in the rates throughout $0<\epsilon<\Lambda$ (Appendix~\ref{app-E}).

\begin{table}[htbp]
\centering
\begin{tabular}{@{}ccccc@{}}
\toprule
 & Rotor index & \multicolumn{3}{c}{Inclusive rate near threshold}\\
\cmidrule(l){3-5}
$N$ & $4/N$ & Rotor alone & One fermion & Two fermions\\
\midrule
2 & $2$ & $\epsilon$ & constant & line and linear continuum\\
4 & $1$ & constant & constant & constant\\
6 & $2/3$ & $\epsilon^{-1/3}$ & constant & $\epsilon^{1/3}$\\
8 & $1/2$ & $\epsilon^{-1/2}$ & constant & $\epsilon^{1/2}$\\
\midrule
\multicolumn{2}{@{}l}{At $N=4$} & & &\\[-2pt]
\multicolumn{2}{@{}l}{$|\nb|^2-1$} & $-1$ & $0$ & $+1$\\
\multicolumn{2}{@{}l}{Mahan term} & $0$ & $-1$ & $-2$\\
\multicolumn{2}{@{}l}{Anderson term} & $+1$ & $+1$ & $+1$\\
\multicolumn{2}{@{}l}{Sum} & $0$ & $0$ & $0$\\
\addlinespace[2pt]
\multicolumn{2}{@{}l}{As $\epsilon$ increases} & falls & stays flat & rises\\
\bottomrule
\end{tabular}
\caption{
A weak source raises the rotor charge by one unit and creates zero, one or two incoming fermions of distinct flavors in $N$ unit-charge channels. 
The source supplies the compensating charges. 
The upper rows give the leading energy dependence at zero temperature. 
For $N=2$ the neutral pair gives a line at $\epsilon=0$. 
The lower rows resolve the power $\beta-1$ at $N=4$. 
For the rotor alone the $-1$ comes from the Fourier transform and the entire index $\beta$ from the rotor. 
The last row applies for $0<\epsilon<\Lambda$ and assumes the common sharp cutoff of Appendix~\ref{app-E} and energy-independent source matrix elements. 
Each rate has its own normalization.
}
\label{tab:threshold_powers}
\end{table}

Let $P^{[p]}$ denote the three normalized spectra and $P_{\rm f}$ that of the fermion alone. 
As $\mathcal I_1=1$ and $\mathcal I_0+\mathcal I_2=2\mathcal I_1$, the logarithms of the Laplace transforms give
\begin{equation}
 P^{[1]}=P_{\rm f},\qquad
 P^{[0]}*P^{[2]}=P^{[1]}*P^{[1]}=P_{\rm f}*P_{\rm f}.
 \label{eqn 3-10}
\end{equation}
Here the convolution $*$ means adding the energies from independent trials. 
These equalities hold for any common multiplicative regulator. 
The equality of spectra leaves open which fermions carry the energy.

For the ordinary collision there is a simpler way to isolate the discharge. 
Observe a flavor other than flavor 1. 
There the direct amplitude vanishes.

\section{Reconstructing the discharge from a collision}
\label{sec-4}

I send a fermion of flavor 1 into the coupled ground state at fixed $\theta$. 
For a normalized packet, Eq.~\eqref{eqn 2-4} gives $\int\dd t\,\langle Q_e(t)\rangle=-1/\Gamma$. 
I select a definite energy $E$, or take the narrow-packet limit. 
Each calorimeter integrates the vacuum-subtracted energy flux of one flavor over the full sphere and all retarded times. 
I neglect recoil. 
The compact zero-mode energy vanishes in infinite volume. 
In the free outgoing region bosonization gives
\begin{equation}
 \mathcal E_j =\int_0^\infty \dd\omega\,\omega\,
 b_j^{\outb\dagger}(\omega)b_j^{\outb}(\omega),
 \qquad \sum_j \mathcal E_j =E.
\label{eqn 4-1}
\end{equation}
Here $b_j $ annihilates a normalized density wave. 
The same $\mathcal E_j $ is the sum of the energies of all fermions and antifermions of flavor $f$~\cite{TongOut}. 
The source in a discharge can supply arbitrarily large energy in the pointlike model. 
In a collision all the waves must share the energy $E$.

Consider one outcome of a measurement of the density modes. 
I lay out intervals of lengths $\omega$ side by side, one for each quantum of energy $\omega$. 
Together they fill the interval from zero to $E$. 
Mark a point uniformly at random. 
A quantum is selected with probability $\omega/E$, a prescription that makes sense even when there are infinitely many soft quanta. 
The marked point is uniform by construction. 
What is the distribution of the 'length' of the interval containing it?

The answer follows from the current algebra. 
In a box with level spacing $\Delta$ fill all levels $m\le0$ and put the incoming fermion in level $M+1$. 
For $n>0$ the current $\sum_m:c^\dagger_{m,j}c_{m+n,j}:$ annihilates the asymptotic vacuum. 
Commuting it through $c^\dagger_{M+1,1}$ gives $\delta_{j1}c^\dagger_{M+1-n,1}$. 
For $n>M$ the destination is occupied. 
The normalized oscillator carries a factor $1/\sqrt n$. 
Passing from Kronecker to Dirac normalization supplies a further factor $1/\sqrt\Delta$. 
Rotate by $S(n\Delta)$ and let $\Delta\to0$ at fixed $M\Delta=E$ and $n\Delta=\omega$. 
With the phase convention of Appendix~\ref{app-G}, for $0<\omega<E$,
\begin{equation}
 b^{\outb}_j(\omega)|E,1\rangle_{\rm in}
 =\frac{\ii S_{j1}(\omega)}{\sqrt\omega}
 |E-\omega,1\rangle_{\rm in}.
 \label{eqn 4-2}
\end{equation}
For occupation $n_\omega$ the annihilation operator supplies $\sqrt{n_\omega}$, so its squared matrix element counts all ways of removing the quantum. 
Multiply by $\omega/E$ to select it by length. 
This yields
\begin{equation}
 \Pr(j,\dd\omega\mid E)=p_j(\omega)\frac{\dd\omega}{E},
 \qquad p_j(\omega)=|S_{j1}(\omega)|^2 .
 \label{eqn 4-3}
\end{equation}
Summing over $f$ gives $\dd\omega/E$. 
The length itself is uniform. 
The $1/\omega$ in the occupation has canceled the factor $\omega$ in the selection probability, and unitarity gives $\sum_j p_j (\omega)=1$. 
The rotor determines only the probabilities for the different flavors at that energy.

Now ask how often the marked point lies in an interval of flavor $f$. 
For a given set of occupations this probability is $\mathcal E_j /E$. Averaging over events and using Eq.~\eqref{eqn 4-3} gives
\begin{equation}
 \frac{\langle\mathcal E_j \rangle_E}{E}
 =\frac1E\int_0^E p_j (\omega)\,\dd\omega .
\label{eqn 4-4}
\end{equation}
Thus the mean energy fraction samples the full interval, whereas the slope of the mean energy samples only the upper endpoint.

Undo the weighting by energy. 
The mean occupation in $d\omega$ is $p_j(\omega)d\omega/\omega$ up to the kinematic endpoint $E$. 
For unit charges
\begin{equation}
 \frac{\dd\langle\mathcal E_j \rangle_E}{\dd E}=p_j (E),\qquad
 p_j (\omega)\frac{\dd\omega}{\omega}
 =\frac{4}{N^2}\frac{\dd\omega}{\omega[1+(\omega/\Gamma)^2]}
 =\frac{\dd\nu_1(\omega)}{N},\qquad j =2,\ldots,N .
 \label{eqn 4-5}
\end{equation}
The subscript on $\dd\nu_1$ denotes one unit of inserted charge in Eq.~\eqref{eqn 3-2}. 
Up to the endpoint $E$, each of flavors $2,\ldots,N$ has exactly the mean density-mode occupation that it would have after inserting one unit of negative charge at the core. 
Each frequency interval contributes $p_j (\omega)\dd\omega$ to the mean energy.

Integrating the slope and using energy conservation gives, for $j \ne1$,
\begin{equation}
 m(E)\equiv\langle\mathcal E_j \rangle_E
 =\frac{4\Gamma}{N^2}\arctan\frac E\Gamma,\qquad
 \langle\mathcal E_1\rangle_E=E-(N-1)m(E).
\label{eqn 4-6}
\end{equation}
For $N\ge3$ the means in flavors $2,\ldots,N$ agree. 
Their readings fluctuate from collision to collision. 
To find the fluctuations I remove a second quantum. 
After the first removal the state in Eq.~\eqref{eqn 4-2} depends only on the remaining energy $E-\omega$. 
The order of removal refers to a sampling of one set of final occupations. It carries no information about the order of emission.

I take the Laplace transform in the individual energies,
\begin{equation}
 \Phi_E(\bm t)=\left\langle\exp\!\left(-\sum_j t_j \mathcal E_j \right)\right\rangle_E,
 \qquad t_j \ge0 .
\label{eqn 4-7}
\end{equation}
The selected quantum contributes $\ee^{-t_i\omega}$ and the rest contributes $\Phi_{E-\omega}$. 
Averaging with the probabilities in Eq.~\eqref{eqn 4-3} gives
\begin{equation}
 E\Phi_E(\bm t)=\int_0^E\dd\omega\,\sum_j 
 p_j (\omega)\ee^{-t_j \omega}\Phi_{E-\omega}(\bm t),
 \qquad \Phi_0=1 .
 \label{eqn 4-8}
\end{equation}

One calorimeter, used at a succession of energies, suffices. 
Measure $m(E')$ for $0<E'\le E$. 
Then $p_j =m'$ for every $j \ne1$ and $p_1=1-(N-1)m'$.
 These weights fix every step of Eq.~\eqref{eqn 4-8}. 
 After $n$ steps the mean unassigned energy is $E/2^n$, since the length selected at each step is uniform. 
 Distributing the remainder in any other way changes the transform by at most $E\,2^{-n}\max_j t_j$. 
 This proves uniqueness. 
 A second calorimeter provides an independent test for $N\ge3$ through $\dd\Var_E(\mathcal E_2-\mathcal E_3)/\dd E=2Em'(E)$.

Let $G(z,\bm t)$ be the Laplace transform of $\Phi_E(\bm t)$ in $E$. 
The factor $E$ becomes $-\partial_z$ and the convolution becomes a product. 
Dividing by $G$ gives
\begin{equation}
 -\partial_z\log G
 =\int_0^\infty\dd\omega \sum_j p_j(\omega)\ee^{-(z+t_j)\omega}
 =\frac1{z+t_1}+\sum_{j=2}^N\int_0^\infty\dd\omega\,p_j(\omega)
 \left[\ee^{-(z+t_j)\omega}-\ee^{-(z+t_1)\omega}\right].
 \label{eqn 4-9}
\end{equation}
I used $\sum_j p_j=1$ to eliminate $p_1$. 
Integrating in $z$ supplies the missing $1/\omega$ in Eq.~\eqref{eqn 4-5}. 
Each of the other flavors therefore contributes $1/N$ of the logarithm of the discharge correlator. 
Fixing the constant by $zG\to1$ as $z\to\infty$ yields
\begin{equation}
 \int_0^\infty\dd E\,\ee^{-zE}\Phi_E(\bm t)
 =\frac{1}{z+t_1}\prod_{j=2}^N
 \left[\frac{C_1(-\ii(z+t_j))}{C_1(-\ii(z+t_1))}\right]^{1/N}.
 \label{eqn 4-10}
\end{equation}
Setting all $t_j =t$ cancels the correlator and leaves $1/(z+t)$, as required. 
For unequal charges the exponent of the $j$-th ratio becomes $q_1^2q_j^2/Q^2$, with $C_1$ for the same $\qb$. 
Appendix~\ref{app-G} gives an independent derivation by projecting a coherent state of the currents onto fixed energy.

One can test this result without extrapolating the collision energy to infinity. 
Put $B=\{2,\ldots,N\}$ and $U=\sum_{j \in B}\mathcal E_j $. Compare a collision to a discharge produced by $T^{-1}$. 
For any allowed subtotal $U$, the conditional distribution of the energies in $B$ is identical in the two experiments. 
For $N\ge3$ changing $E$ at fixed $U$ thus gives a direct test of the predicted sharing.

In fact the equality holds for the state of the nonzero current modes in $B$ projected onto $U$. 
Keep a level spacing $\Delta$ and a common cutoff. 
Combining Eqs.~\eqref{eqn 2-5} and~\eqref{eqn 3-8}, I find that $(S\vb^*)_j =-2/[N(1-i\omega/\Gamma)]$ for every $j \in B$, both for $(k,\nb)=(0,\bm e_1)$ and for $(-1,\bm0)$. 
Write the corresponding product of oscillator displacements acting on the vacuum as $|d_B\rangle$. 
Denote the two states of flavor~1 by $|a_1\rangle$ and $|d_1\rangle$. With $\Pi_x^A$ projecting the oscillator energy in $A$ onto $x$, the two projected vectors are proportional to
\begin{equation}
 \text{collision at } E \qquad \Pi^{\{1\}}_{E-U}|a_1\rangle\otimes\Pi^B_U|d_B\rangle,\qquad
 \text{discharge} \qquad |d_1\rangle\otimes\Pi^B_U|d_B\rangle .
\nonumber
\end{equation}
Projection of the local fermion onto $E$ gives the incoming energy eigenstate. 
The packet $f_w(E)=\sqrt{2w}\,e^{-wE}$ gives the same state since its weight is constant on the energy surface. 
After normalization the second factors coincide, including their relative phases. 
The sign of the insertion matters for this last statement. 
The compact charges of the two preparations differ. 
In the continuum the comparison holds for conditional distributions at common values of $U$ with nonzero density (away from the $N=2$ endpoint atom at $U=E$ noted below). Over a finite energy bin $B_U$, tracing flavor~1 in a fixed-$E$ collision dephases distinct subtotals $U\ne U^\prime$, whereas a coherent discharge projected onto $B_U$ retains off-diagonal coherences probed by flavor-preserving bilinears $c_j^\dagger(k)c_j(k^\prime)$ with $k\ne k^\prime$. Extending the state equality to finite bins therefore requires matching the distribution of $U$ within each bin and either dephasing $U$ in the discharge or restricting to observables that commute with $U$.

The equality extends to products of outgoing fermion fields that preserve the number of each flavor in $B$. 
At zero frequency the two outgoing charge vectors are $\bm e_1-2\qb/N$ and $-2\qb/N$, respectively, with $q_j=1$. 
Thus $\nu_j = - 2/N$ in both sectors for every $j \in B$. 
In a product neutral in each such flavor the Klein factors cancel up to the same exchange sign, and the zero-mode phases depend only on these common charges. 
The remaining current modes have just been shown to agree. 
This argument concerns the algebra generated by the outgoing fields in $B$ alone. 
A charged transfer to an external reference also probes the reference and its gauge field (Appendix~\ref{app-T}).

The product in Eq.~\eqref{eqn 4-10} appears only after integration over $E$. 
At fixed $E$ the product of the mean energies of two different flavors integrates over the square $0<\omega,\omega'<E$. 
For the joint moment remove one quantum of each flavor by applying Eq.~\eqref{eqn 4-2} twice. 
Once the first has taken $\omega$, the second has only $E-\omega$ available. 
The entire difference is one missing triangle,
\begin{equation}
 \Cov_E(\mathcal E_i,\mathcal E_j)=
 -\int_0^E\dd\omega\,p_i(\omega)
 \int_{E-\omega}^E\dd\omega'\,p_j(\omega').
 \label{eqn 4-11}
\end{equation}
With unit charges and finite inertia every pair of distinct flavor energies has negative covariance at finite $E>0$. 
Energy conservation alone would allow two readings to increase at the expense of a third.

For $i,j\ne1$ at least one frequency in the triangle exceeds $E/2$. The part with $\omega>E/2$ has weight bounded by
\begin{equation}
 \int_{E/2}^\infty p_i(\omega)\dd\omega
 \int_0^\infty p_j(\omega')\dd\omega' .
 \label{eqn 4-12}
\end{equation}
The first integral tends to zero, the second stays finite. 
Interchanging $i$ and $j$ proves that the covariance vanishes at high energy. 
The argument fails for flavor 1, where large transfers are unsuppressed.

Vanishing covariances alone do not establish independence. 
At every order the same triangle becomes the restriction $\sum_a\omega_a\le E$. 
To see this, let's set $t_1=0$ in Eq.~\eqref{eqn 4-10} and expand the exponential of the sum of logarithms. 
Inverting $e^{-z\sum_a\omega_a}/z$ gives precisely this restriction. 
The absolute series is bounded by
\begin{equation}
 \exp\!\left[\sum_{i=2}^N\int_0^\infty
 \frac{d\omega}{\omega}\,p_i(\omega)(1-e^{-t_i\omega})\right].
 \label{eqn 4-13}
\end{equation}
The subtraction ensures convergence at zero and $p_i$ falls as $\omega^{-2}$ at infinity. 
I first take the pointlike limit at fixed $\Gamma,E$ without Coulomb propagation. 
I can then let $E/\Gamma$ grow at fixed $\Gamma$ under every integral. 
Removing the constraint gives
\begin{equation}
 \lim_{E/\Gamma\to\infty}\Phi_E(\bm t)\big|_{t_1=0}
 =\prod_{i=2}^N[C_1(-\ii t_i)]^{1/N}.
 \label{eqn 4-14}
\end{equation}
The limit describes the hierarchy $\Gamma\ll E\ll\Lambda$. 
The $N-1$ energies become independent in distribution. 
Their common limiting law has Laplace transform $[C_1(-\ii t)]^{1/N}$ and mean $1/(2NI)$. Its $N$-fold convolution gives $P_1$. 
A sudden insertion actually produces all $N$ independent displacements. 
A collision supplies only $N-1$ independent readings in this limit.

At the other extreme, $E\ll\Gamma$, every wave sees $S(0)$. Equation~\eqref{eqn 4-10} reduces to $\prod_i(z+t_i)^{-p_i(0)}$. 
Inverting each factor gives a power $\mathcal E_i^{p_i(0)-1}$ on the fixed-energy simplex. 
Therefore the energy fractions have a Dirichlet distribution with parameters
\begin{equation}
 p_1(0)=\frac{(N-2)^2}{N^2},\qquad p_i(0)=\frac4{N^2}\quad(i\ne1).
 \label{eqn 4-15}
\end{equation}
For $N=2$ the factor with zero exponent is unity, so its inverse transform is $\delta(\mathcal E_1)$ and flavor~2 receives all the energy in the infrared. In fact, complete energy transfer persists with strictly positive probability $A(E)=\Pr_E(\mathcal E_1=0,\,\mathcal E_2=E)$ at every finite incident energy, because the mean number of density quanta in flavor~1 is infrared finite, $\int_0^E p_1(\omega)\,\dd\omega/\omega=\tfrac12\log(1+E^2/\Gamma^2)$. Setting $t_2=0$ and sending $t_1\to\infty$ in Eq.~\eqref{eqn 4-10} gives $A(E)=\Gamma\ee^{\gamma_E}P_1^{(N=4)}(E)$, where $P_1^{(N=4)}$ is the four-channel unit-discharge spectrum at the same $\Gamma$ (Appendix~\ref{app-G}). At the crossover $E=\Gamma$ roughly two-thirds of collisions still put all the energy into flavor~2, $A(\Gamma)\simeq0.668$, and at high energy $A(E)\sim\ee^{\gamma_E}(\Gamma/E)^3$. For $N>2$ flavor~1 has nonzero infrared weight $p_1(0)>0$ and this discrete atom disappears. 
For $N=4$ the amplitudes $(1,-1,-1,-1)/2$ differ only in sign. 
Only then are all the energy fractions statistically equivalent.

I note that this gives Khoze's infrared distribution~\cite{KhozeMassive}. 
Its density on $\sum_j x_j =1$ is proportional to $\prod_j x_j^{-3/4}$, where $x_j =\mathcal E_j /E$. 
The equality of the mean energies conceals a strong preference for unequal partitions.
The missing triangle has weight $1/16$ per unit area in this limit, giving $-E^2/32$ for each covariance. 
At finite energy, take the difference of two readings among flavors 2, 3 and 4. 
A quantum contributes $\pm\omega$ with equal probability if it enters either calorimeter. 
The remaining state depends on $\omega$ alone, so cross terms vanish and the variance is $2\int_0^E\omega p_2(\omega)d\omega$. 
For distinct $j, l \in\{2,3,4\}$ I obtain
\begin{align}
 \langle\mathcal E_j\rangle_E
 =\frac{\Gamma}{4}\arctan\rho,\qquad
 \langle\mathcal E_1\rangle_E=E-3\langle\mathcal E_j \rangle_E,
\qquad \Var_E(\mathcal E_j -\mathcal E_{l})
 =\frac{\Gamma^2}{4}\log(1+\rho^2).
 \label{eqn 4-16}
\end{align}
where $\rho= E/ \Gamma $. The mean energy in flavor 1 exceeds $E/4$ for every $E>0$. 
At $E=\Gamma$ the fraction in flavor~2 is $\pi/16$ on average, while its share of the next increment is only $1/8$. 
Rare large transfers make the variance grow logarithmically even as the mean saturates.

\begin{figure}[htbp]
\centering
\includegraphics[width=\textwidth]{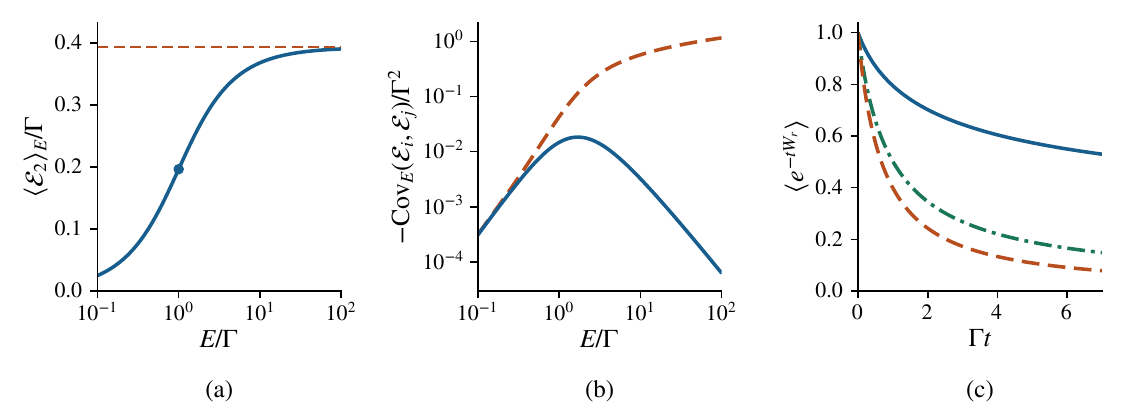}
\caption{
Reconstructing a unit discharge from collisions with four flavors.
(a) The mean energy in flavor~2 reaches $\pi\Gamma/16$ at $E=\Gamma$ (dot) and tends to $\pi\Gamma/8$ (dashed line).
(b) Both covariances are negative. As $E/\Gamma$ grows, the covariance of flavors 2 and 3 (solid blue) vanishes while that of flavors 1 and 2 (dashed orange) grows in magnitude.
(c) The sum $W_r$ of $r$ independent readings has limiting Laplace transform $[C_1(-\ii t)]^{r/4}$. 
From top to bottom $r=1,3,4$. 
The fourth reading comes from a second collision and completes the insertion spectrum.}
\label{fig-3}
\end{figure}

With $C_{jl}^E=\Cov_E(\mathcal E_j,\mathcal E_{l})$, conservation of energy now gives
\begin{equation}
 C_{12}^E=-\Var_E(\mathcal E_2)-2C_{23}^E
 =-\frac{\Gamma^2}{8}\log(1+\rho^2)-3C_{23}^E .
 \label{eqn 4-17}
\end{equation}
The covariance with flavor 1 grows in magnitude as that between flavors 2 and 3 vanishes (Fig.~\ref{fig-3}).

At high energy the means in flavors 2, 3 and 4 tend to $\pi\Gamma/8$. Four such means add to $\pi\Gamma/2=1/(2I)$.

Flavor 1 carries the remainder, $\mathcal E_1=E-\mathcal E_2-\mathcal E_3-\mathcal E_4$.
Perform two independent collisions at the same large $E$. 
In the first, add the readings of calorimeters 2, 3 and 4. In the second, keep only the reading of calorimeter 2. 
Then,
\begin{equation}
 \mathcal E_2^{(1)}+\mathcal E_3^{(1)}+\mathcal E_4^{(1)}+\mathcal E_2^{(2)}
 \quad\text{has limiting distribution }P_1 .
 \label{eqn 4-18}
\end{equation}
The superscripts label collisions. 
At finite $E$ the sum cannot exceed $2E$, whereas $P_1$ has unbounded support. 
Using calorimeter 1 from the first collision would give exactly $E$ every time.

There is a second way to infer the spectrum. A scan of the mean up to $E_{\max}$ gives the part of $\log C_1(-\ii t)$ due to modes below $E_{\max}$. In the pointlike model, for $t\ge0$,
\[
 0\le N\int_0^{E_{\max}}\!\frac{\dd\omega}{\omega}
 (\ee^{-t\omega}-1)m'(\omega)-\log C_1(-\ii t)
 \le \frac{2}{N}\log\!\left(1+\frac{\Gamma^2}{E_{\max}^2}\right).
\]
Indeed $0\le1-\ee^{-t\omega}\le1$ in the omitted integral. The bound controls the Laplace transform. It gives no such bound on its derivatives at the origin or on unknown physics above the core scale.

What has this reconstruction left undetermined? 
A density quantum of energy $\omega$ creates a superposition of a fermion and an antifermion sharing $\omega$ in all possible proportions. 
Every term contributes the same energy to one calorimeter. 
A spectrometer distinguishes the terms.

\section{The fermions in the outgoing state}
\label{sec-5}
I now take four unit-charge channels. In the infrared the calorimeters cannot tell which flavor came in. 
Count a 'fermion' carrying more than half the energy. 
For an incoming fermion of flavor 1 the probability is $0.188$ in flavor 1 and $0.00340$ in each other flavor. 
Count an 'antifermion' instead and the two numbers interchange. Summing over the two signs removes the distinction altogether.

\subsection{How much energy can one fermion carry?}
\label{sec-5.1}

An empty detector level accepts an outgoing fermion. 
An occupied level can supply a fermion to fill a vacancy at energy $-k$ in the Dirac sea, thereby registering an antifermion of energy $k>0$. 
I assume complete transfer in the accepted band and count both signs separately. 
The transfer conserves electric charge locally (Appendix~\ref{app-T.2}).

Take $E/\Gamma\to0$ first. Write $x=k/E$, $\nu_j =\delta_{j1}-1/2$ and let $n_{j+},n_{j-}$ be the mean numbers of fermions and antifermions per unit energy. 
Tong's spectra~\cite{TongOut} give
\begin{equation}
 E(n_{j+}+n_{j-})=\frac{2}{\pi^2 x}\,\mathbb E(1-x^2),\qquad
 E(n_{j+}-n_{j-})=\frac{4\nu_j}{\pi^2}\,\mathbb K(1-x^2).
 \label{eqn 5-1}
\end{equation}
Here $\mathbb K,\mathbb E$ are complete elliptic integrals with the indicated parameter. 
Only the difference remembers the sign of $\nu_j $. 
At most one excitation can have $x>1/2$, so its mean number is the probability of seeing it. 
Integration from $1/2$ to 1 gives the numbers above (Appendix~\ref{app-H.1}).

Apply the same cut to a calorimeter and a spectrometer in the same event. 
For $1/2\le h<1$, let $ \mathsf F_j $ consist of $\mathcal E_j >hE$ and $ \mathsf T_j $ consist of one fermion or antifermion of flavor $j$ carries more than $hE$. 
The total and largest energies of a given flavor commute in the occupation basis. 
Clearly $\mathsf T_j \subseteq\mathsf F_j$. 
Write $\mathsf F$ and $\mathsf T$ for the respective unions over flavors. The calorimeter integrates the marginal of the Dirichlet distribution~\cite{KhozeMassive}. 
The spectrometer integrates $n_{j+}+n_{j-}$ above $hE$. 
In the infrared
\begin{equation}
 \Pr_0(\mathsf F)=4 I_{1-h}(3/4,1/4),\qquad
 \Pr_0(\mathsf T)=\frac{8}{\pi^2}
 \big[\mathbb K(1-h^2)-\mathbb E(1-h^2)\big].
 \label{eqn 5-2}
\end{equation}
Here $I_x$ is the regularized incomplete beta function. 
The cut uses the actual energy of the event. 
Two excitations could exceed half the 'mean' energy of a broad packet.

Take $h=1/2$. The probability that at least one of the four flavors passes the cut is $0.878$. 
The probability that a single fermion or antifermion passes it is $0.766$. 
Their difference gives the probability $0.111$ 
that one flavor carries more than half the energy while no individual excitation does.
Among events in which a flavor exceeds the cut, this fraction is $12.7\%$.

How often does a single excitation pass the same cut as the calorimeter?
Put $\varepsilon=1-h$. 
If one flavor carries the fraction $x>h$, the other three must share less than $\varepsilon$. 
Their Dirichlet parameters add to $3/4$, so the density of their combined fraction $1-x$ behaves as $(1-x)^{-1/4}$ near zero. 
The inclusive single-particle density stays finite at the upper endpoint. Integrating these densities over the same narrow interval in Eq.~\eqref{eqn 5-2} gives
\begin{equation}
 \Pr_0(\mathsf F)\sim\frac{8\sqrt2}{3\pi}\varepsilon^{3/4},
 \qquad
 \Pr_0(\mathsf T)\sim\frac4\pi\varepsilon .
 \label{eqn 5-3}
\end{equation}
As $\mathsf T\subseteq\mathsf F$, the conditional probability obeys
\begin{equation}
 \Pr_0(\mathsf T\mid\mathsf F)
 \sim\frac{3\sqrt 2}{4}(1-h)^{1/4},
 \qquad h\to1^- .
 \label{eqn 5-4}
\end{equation}
The two cuts approach $E$ together. 
What happens if the spectrometer keeps its cut at $E/2$? 
Let $K$ be the largest energy of any fermion or antifermion. 
At the four-flavor infrared fixed point I find
\begin{equation}
 \begin{aligned}
 \Pr_0(K>0.999E\mid\max_i\mathcal E_i>0.999E)&\simeq0.189\,,\\
 \Pr_0(K>E/2\mid\max_i\mathcal E_i>0.999E)&\simeq0.994\,.
 \end{aligned}
 \nonumber
\end{equation}
A hard excitation is almost always present in this sample. 
The energy carried by other excitations of the 'same' flavor matters when both instruments resolve the endpoint. 
The conditional calculation in Appendix~\ref{app-H.1} uses the factorization at fixed flavor energy. 
Two marginal distributions alone would not determine the second probability.

At finite inertia the two probabilities summed over flavors change remarkably little. 
The first correction to $S_{f1}$ is a phase linear in frequency. 
It translates the pulse in time. 
Collecting the entire pulse makes this translation immaterial. 
Put $s_1=1$, $s_2=s_3=s_4=-1$ and $x=\omega/\Gamma$. 
After a translation and, where needed, particle-hole conjugation $c_j (\epsilon)\leftrightarrow c_j^\dagger(-\epsilon)$, which exchanges fermions and antifermions,
\begin{equation}
 s_j e^{\ii s_j x}S_{j1}(\omega)
 =\tfrac12+c_j x^2+O(x^3),\qquad
 c_1=\tfrac34,\qquad c_2=c_3=c_4=-\tfrac14 .
 \label{eqn 5-5}
\end{equation}
To see why a different time shift in each flavor is allowed, form a packet with amplitude $f_w(E)=\sqrt{2w}\,e^{-wE}$ for $E>0$. 
By Eq.~\eqref{eqn 4-2} the packet is an eigenstate of each current annihilation operator, since $f_w(E+\omega)=e^{-w\omega}f_w(E)$. 
Projecting back onto energy $E$ cancels the common factor $e^{-wE}$ for every partition. 
Translating flavor $j $ multiplies an occupation state by a phase depending only on $\mathcal E_j $. 
Both measurements are diagonal in these occupations and count the two signs alike.

After the translation and charge conjugation each flavor starts at the same amplitude $1/2$. 
The first change of either probability is therefore a common coefficient times $c_j $. 
Since $c_1+3c_2=0$, the sum loses its quadratic correction. 
A difference retains it. For $h=1/2$ and $\rho=E/\Gamma\ll1$ I obtain
\begin{align}
 D_{\rm F}&\equiv\Pr(\mathsf F_1)-\Pr(\mathsf F_2)
   =\frac{64}{35\pi\sqrt{2}}\,\rho^2+O(\rho^4),\nonumber\\
 D_{\rm T}&\equiv\Pr(\mathsf T_1)-\Pr(\mathsf T_2)
   =B_{\rm f}(1/2)\,\rho^2+O(\rho^4),
 \qquad B_{\rm f}(1/2)\simeq 0.363 .  
 \label{eqn 5-6}
\end{align}
The ratio $D_{\rm T}/D_{\rm F}$ approaches $0.882$ 
independently of the value of $I$.
The difference $D_{\rm F}-D_{\rm T}\simeq 0.048 
\,\rho^2$ measures the excess probability for flavor 1 over flavor 2 to exceed the cut through several excitations when none does so alone.

At $E=\Gamma$ I find $D_{\rm F}=0.268$ and $D_{\rm T}=0.237$. 
The flavor sums have increased by only $0.00195$ and $0.00295$, respectively, in absolute probability. 
Cancellation of the quadratic terms explains the initial insensitivity. 
The size of the residuals at $E=\Gamma$ requires the full calculation.
Table~\ref{table-3} in Appendix~\ref{app-H.2} follows both measurements through the crossover.

\begin{figure}[htbp]
\centering
\includegraphics[width=\textwidth]{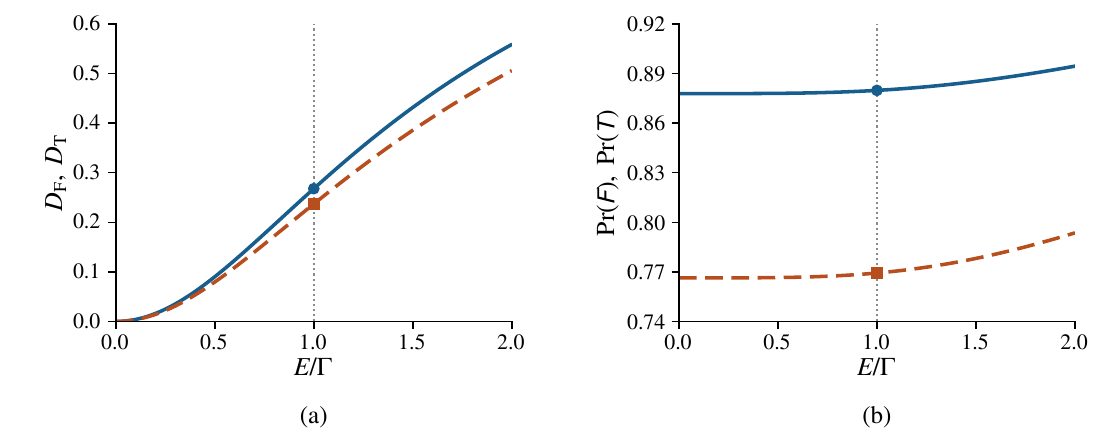}
\caption{
Who carries more than half the incident energy? 
The solid blue curves require one flavor to carry more than $E/2$, the dashed orange curves a single fermion or antifermion.
(a) Subtracting the probability for flavor 2 from that for flavor 1 gives $D_{\rm F}$ and $D_{\rm T}$. 
At $E=\Gamma$ the circle and square mark $0.268$ and $0.237$, respectively.
(b) At the same energy both sums over flavors stay within $0.003$ of their infrared values. 
The calculation uses Eq.~\eqref{eqn 2-5} and the projection onto fixed energy in Appendices~\ref{app-G} and~\ref{app-H.2}.}
\label{fig-4}
\end{figure}

One can see why the calorimeter sum in Fig.~\ref{fig-4} changes so little even at $E=\Gamma$. 
Resolve the outgoing density waves. 
The mean number carrying more than $E/2$ is
\begin{equation}
 \sum_j \int_{E/2}^E p_j (\omega)\frac{\dd\omega}{\omega}
 =\int_{E/2}^E\frac{\dd\omega}{\omega}=\log 2 .
\label{eqn 5-7}
\end{equation}
There cannot be two. 
The mean is therefore the probability. 
In this entire fraction of the events one flavor necessarily crosses the threshold. 
The rotor can change which calorimeter receives that much energy. 
The contribution $\log 2$ to $\Pr(\mathsf F)$ is fixed by unitarity for any $N$ in the fermion-rotor model.

These same events contribute
\begin{equation}
 \int_{E/2}^E [p_1(\omega)-p_2(\omega)]\frac{\dd\omega}{\omega}
 =\frac12\log\frac{1+\rho^2}{1+\rho^2/4}
 \label{eqn 5-8}
\end{equation}
to $D_{\rm F}$. 
At $E=\Gamma$ this is $\tfrac12\log(8/5)$, nearly $88\%$ of the difference. 
In the remaining events every $u=\omega/E$ is at most $1/2$. 
The changes in the probabilities $p_j $ are $c_j u^2/(1+u^2)$ at $E=\Gamma$. 
Their linear contribution still cancels in the sum. 
Each further variation involves the small integral $\int_0^{1/2}u\,du/(1+u^2)=\tfrac12\log(5/4)$. 
At $E=\Gamma$ the first two variations give $D_{\rm F}=0.26776$ 
and $\Pr(\mathsf F)=0.87980$ with errors below $0.00023$ (Appendix~\ref{app-G}). 
At small $\rho$ the first correction to the sum is $512\rho^4/(45045\pi\sqrt2)$. 
This argument applies to calorimetry. 
One hard density quantum can divide its energy between a fermion and an antifermion, neither of which passes the cut.

\subsection{One fermion or infinitely many pairs?}

A much sharper distinction arises if I compare the two sources with identical spectra in Eq.~\eqref{eqn 3-10}. 
Fix a positive energy $\epsilon<\Lambda$ with a common sharp cutoff. 
Creating the incoming fermion together with $T$ produces a single outgoing fermion, by the operator identity in Section~\ref{sec-3}. 
The same incoming fermion scattered from the monopole produces arbitrarily many soft pairs. 
Yet the two states have the same mean number of density quanta in every frequency interval, summed over flavors.

Indeed, return to the levels used in deriving Eq.~\eqref{eqn 4-2}. 
Lower the 'same' outgoing fermion of flavor $l$ by $n$ levels. 
Just one term in the current acts for $1\le n\le M$. 
Its mean oscillator occupation in flavor $j$ is $\delta_{jl }/n$. 
In ordinary scattering this becomes $|S_{jl }(n\Delta)|^2/n$. 
Summing over $j$ gives $1/n$ in either case. Hence for a resolution $\mu$
\begin{equation}
 \sum_{\mu/\Delta<n\leq M}\frac1n
 \ \longrightarrow\ \log\frac{\epsilon}{\mu},
 \qquad \Delta\to0,\quad M\Delta\to\epsilon .
 \label{eqn 5-9}
 \end{equation}
All these matrix elements come from lowering the same fermion. 
Weight each occupation by $n\Delta$ and the sum over all $M$ modes gives exactly $M\Delta$, the energy above the lowest one-fermion level.

The equality extends to every joint count of frequencies. 
Let $m_{j n}$ count the quanta of flavor $j$ at frequency $n\Delta$ and put $m_n=\sum_j m_{j n}$. 
Each application of the discrete form of Eq.~\eqref{eqn 4-2} contributes $\ii S_{j 1}(n\Delta)/\sqrt n$. 
Including the oscillator factorials gives
\begin{equation}
 \Pr_M(\{m_{in}\})=\prod_{j,n}\frac{[p_j (n\Delta)/n]^{m_{j n}}}{m_{j n}!},
 \qquad
 \Pr_M(\{m_n\})=\prod_n\frac{1}{n^{m_n}m_n!},
 \qquad \sum_n n m_n=M .
 \nonumber
\end{equation}
The second equality uses only $\sum_j p_j =1$. 
Its normalization is the coefficient of $z^M$ in $\exp(\sum_{n>0}z^n/n)=1/(1-z)$. 
It holds for a single outgoing fermion as well as for ordinary scattering, for every $N$. 
The rotor redistributes the flavor labels at each frequency. 
Summing over them erases all dependence on $I$ in this measurement. The state itself remains a coherent sum over occupations.

The cancellation in the total leaves a redistribution among flavors. Subtracting ordinary scattering from the simultaneous insertion gives
\begin{equation}
 \dd\langle n_j \rangle_\epsilon^{\rm exc}
 =\left(\delta_{jl }-|S_{jl }(\omega)|^2\right)\frac{\dd\omega}{\omega}
 =\frac{4\delta_{jl}-1}{4[1+(\omega/\Gamma)^2]}\frac{\dd\omega}{\omega},
 \qquad 0<\omega<\epsilon<\Lambda .
 \label{eqn 5-10}
\end{equation}
To count actual pairs, lower the spectrometer threshold $\mu$ and record $N_j^\pm(\mu)$, the numbers of both signs above it. 
The maximum number of disjoint opposite-sign pairs within the same flavor, summed over flavors, is
\begin{equation}
 N_{\rm pair}(\mu)=\sum_j \min\{N_j^+(\mu),N_j^-(\mu)\}.
 \label{eqn 5-11}
\end{equation}
Both members must pass the cut. 
The definition assigns no particular partner to any fermion. 
A single fermion contributes zero.

A coherent pulse shifts the phase of a creation field by $\vartheta(u)$ and multiplies occupied orbitals by $g(u)=e^{-i\vartheta(u)}$. 
With $P_\mp$ the projectors onto negative and positive energies, respectively, the total mean number of fermions and antifermions for a phase change $2\pi\nu$ over time $w$ is
\begin{equation}
 N_{\rm fermion}[g]=\Tr(P_+gP_-g^\dagger)+\Tr(P_-gP_+g^\dagger),\qquad
 N_{\rm fermion}=\frac{2}{\pi^2}\sin^2(\pi\nu)\log\frac{T_{\rm obs}}w+O(1).
 \label{eqn 5-12}
\end{equation}
The first trace counts fermions at positive energy, the second antifermions through vacancies at negative energy. 
The observation time $T_{\rm obs}$ sets the infrared resolution. 
The logarithm comes from the phase difference between the distant past and future. 
The relevant square is $|e^{-2\pi i\nu}-1|^2=4\sin^2(\pi\nu)$. 
A half turn reverses the orbital's sign and gives the largest possible coefficient. 
A full turn restores the sign. 
In contrast the soft density occupation measures $\nu^2$ (Appendix~\ref{app-H}).

For $T$ accompanied by $p=0,1,2$ fermions of distinct flavors, Eq.~\eqref{eqn 3-8} gives the following outgoing displacements before energy projection,
\begin{equation}
 \widetilde J_j^{\outb}(\omega)
 =n_j+\frac{1-p}{2(1-\ii\omega/\Gamma)},\qquad
 \nu_j =\widetilde J_j^{\outb}(0)=n_j+\frac{1-p}{2}.
 \label{eqn 5-13}
\end{equation}
Here $n_j$ is one if the source creates a fermion of flavor $j$ and zero otherwise. 
Choose the first $p$ flavors. 
The three vectors are
\begin{equation}
 \boldsymbol\nu^{[0]}=\tfrac12(1,1,1,1),\qquad
 \boldsymbol\nu^{[1]}=(1,0,0,0),\qquad
 \boldsymbol\nu^{[2]}=\tfrac12(1,1,-1,-1).
 \label{eqn 5-14}
\end{equation}
All three have unit length. 
Without a fermion, all four phases advance by half a turn. 
Adding one fermion gives a full turn in its flavor and no change in the other three. 
Adding a second restores four half turns, two of them now reversed.

The absence of a logarithm still permits finitely many extra pairs. 
For $p=1$ the identity $T\psi_1^{\inb\dagger}=\psi_1^{\outb\dagger}$ excludes even those. This zero-pair statement has narrower regulator independence than the Mahan-Anderson spectral equality in Eq.~\eqref{eqn 3-10}. While any common multiplicative frequency cutoff $r(\omega)$ preserves the cancellation of $|\vb(\omega)|^2$, removing the additional pair component after energy projection requires $r(n\Delta)=\prod_a r(n_a\Delta)$ across partitions $\sum_a n_a=n$ (for example $r(2\Delta)=r(\Delta)^2$ at level two). A sharp cutoff above $\epsilon$ and exponential point splitting $\ee^{-a\omega}$ satisfy this identity. A generic smooth filter such as a Gaussian does not. 
More generally a suitable drive can produce a Lorentzian phase with integral windings. 
For four channels the smallest positive winding of $\theta$ that does this is $k=2$. 
It can emit one antifermion per flavor without extra pairs. 
In contrast a broad incoming Lorentzian fermion packet in two channels has probability $1/[4(\Gamma w)^2]$ to leading order of producing a pair in the flavor with zero net transfer (Appendix~\ref{app-K}).

Two points require care. 
A divergent mean could be due to rare events. 
Fixing the energy could also suppress the divergence. 
For a half turn the small-$k$ spectrum of 'each' sign is $1/(\pi^2 k)$ to leading order. 
Before energy projection the variance of either count is at most its mean, by the exclusion principle. 
Thus for $L=\log(\epsilon/\mu)$ each count differs from $L/\pi^2$ by order $\sqrt L$ in root mean square.

Fixing $\epsilon$ weights a reading of energy $x$ in one flavor by the density for the other three to carry $\epsilon-x$. 
Near zero the two densities behave as $x^{-3/4}$ and $(\epsilon-x)^{-1/4}$, respectively. 
Even the 'square' of the weight is integrable against the first density. 
Cauchy-Schwarz therefore bounds the mean absolute deviation after projection by a constant times $\sqrt L$ (Appendix~\ref{app-H}). 
The fermion and antifermion counts grow at the same rate in each flavor. 
Taking their minimum and summing gives
\begin{equation}
 \frac{N_{\rm pair}(\mu)}{\log(\epsilon/\mu)}
 \ \longrightarrow\
 \begin{cases}
 4/\pi^2,&p=0,2,\\
 0,&p=1
 \end{cases}
 \qquad (\mu\to0)
 \label{eqn 5-15}
\end{equation}
in $L^1$ and almost surely for nested energy cuts on one and the same fermion record. 
For $p=1$ the count is identically zero. 
At finite resolution the pair count cannot exceed $\epsilon/(2\mu)$.

The same proof applies to an ordinary collision using the exponential packet of Section~\ref{sec-5.1}. 
Its four half turns give the same coefficient $4/\pi^2$ as for $p=0,2$. Table~\ref{table-2} compares the four preparations.

Four flavors are special because the infrared energies are shared symmetrically. 
The proliferation of pairs is more general. 
In an ordinary collision with $N\ge3$ unit charges the coefficient of $\log(\epsilon/\mu)$ is $N\sin^2(2\pi/N)/\pi^2$ almost surely (Appendix~\ref{app-H}).

\begin{table}[htbp]
\centering
\begin{tabular}{@{}lccc@{}}
\toprule
Local insertion & $2\boldsymbol\nu$ & Density waves & Pairs\\
\midrule
$T$ & $(1,1,1,1)$ & $1$ & $4/\pi^2$\\
$\psi_1^{\inb\dagger}$ & $(1,-1,-1,-1)$ & $1$ & $4/\pi^2$\\
$T\psi_1^{\inb\dagger}$ & $(2,0,0,0)$ & $1$ & $0$\\
$T\psi_1^{\inb\dagger}\psi_2^{\inb\dagger}$ & $(1,1,-1,-1)$ & $1$ & $4/\pi^2$\\
\bottomrule
\end{tabular}
\caption{Four unit channels at fixed positive energy $\epsilon<\Lambda$. The last two columns give the coefficients of $\log(\epsilon/\mu)$ in the mean counts. All four spectral densities approach constants at threshold. The middle two have the same normalized energy spectrum at all energies with a common regulator. In the third row the pair count vanishes identically for the sharp cutoff.}
\label{table-2}
\end{table}
\subsection{Half a unit of current}

What, then, carries the half unit of flavor number? 
At the infrared fixed point the sum in Eq.~\eqref{eqn 5-1} behaves as $2/(\pi^2 x)$, but the difference has only an integrable logarithm. 
Using $\int_0^1\mathbb K(1-x^2)\,dx=\int_0^\infty u\,du/\sinh u=\pi^2/4$ gives
\begin{equation}
 \lim_{\mu/E\to0}\langle N_j^+(\mu)-N_j^-(\mu)\rangle_E
 =\nu_j =\delta_{j1}-\tfrac12 .
 \label{eqn 5-16}
\end{equation}
The two divergent populations have a finite asymmetry. 
An antifermion and a fermion together change the signed count by zero. 
In lowering the threshold we can miss arbitrarily many excitations and very little energy, only $2\mu/\pi^2+o(\mu)$ per flavor below $\mu$.

The signed count $n$ of fermions transferred into detector orbitals is integral, so $\langle e^{i\lambda n}\rangle$ is $2\pi$ periodic in $\lambda$. 
Appendix~\ref{app-I} derives the joint law of the transferred number and energy. 
Appendix~\ref{app-E} distinguishes a cut on total energy from a veto on individual density quanta. 
A different measurement asks for the charge sector of the entire outgoing field. 
A phase advance $2\pi\nu_j $ shifts the allowed momenta on a long circle by $\nu_j $ level spacings. 
In the presence of this twist the allowed charges are shifted by $\nu_j $ modulo integers. 
A $2\pi$ rotation of the counting field for this charge multiplies the characteristic function by $e^{2\pi i\nu_j }$. 
In particular the four half turns impose a change of sign on each asymptotic fermion. 
This change of boundary condition defines the semiton sector~\cite{AffleckSagi,vanBeest,LoladzeOkuiTong,GengWang,HamadaSemiton}. 
Knowledge of a half-integral 'mean' alone would never establish that boundary condition.

For a general charge vector one winding contributes $\wb= - 2\qb/Q^2$. 
Adding ordinary fermions changes the displacement by integers. 
With four unit charges two windings restore the original lattice. 
For primitive $\qb$ it takes $Q^2/\gcd(Q^2,2)$ windings (Appendix~\ref{app-J}). 
The local electric field can have relaxed completely while the outgoing state still carries this twist. 
A measurement of relative phase between sectors requires a coherent reference.

\section{The discharge and current fluctuations}
\label{sec-6}

On the infinite line none of the radiation returns. 
One can nevertheless measure the discharge spectrum without leaving the core. 
The reason is the same as in calorimetry. 
The same modes that carry the charge away drive the rotor through their vacuum fluctuations.

\subsection{How long do two discharges remain correlated?}

Let a first pulse pass and wait many discharge times. On the infinite line the emitted wave recedes at the speed of light, so asking whether a later operation at the core can still detect it has two distinct meanings: one can alter the first operation and test for a change in the mean response to the second, or one can repeat both measurements and sort the second outcomes according to the first. Even in the ground state these two tests give different answers. A weak electric perturbation of the core decays exponentially, whereas the charge fluctuations in the ground state have a far longer range in time. 
The charge response and the symmetrized noise at equilibrium temperature $T_b=1/\beta_b$ are
\begin{equation}
 \chi^R_{Q_eQ_e}=I+I^2\omega^2\chi^R_{\alpha\alpha}
 =\frac{I\Gamma}{\Gamma-i\omega},\qquad
 S_{Q_e}(\omega)=\frac{\eta\omega\coth(\beta_b\omega/2)}{\Gamma^2+\omega^2}.
 \label{eqn 5-17}
\end{equation}
The term $I$ comes from the equal-time commutator when differentiating the retarded angle correlator. 
The fluctuation--dissipation theorem gives the second expression (Appendix~\ref{app-C}). 
The pole at $-i\Gamma$ determines the response. 
At $T_b=0$ the noise also has a cusp at zero frequency. 
Fourier transformation gives
\begin{equation}
 S_{Q_e}(\omega)=\frac{\eta|\omega|}{\Gamma^2+\omega^2},\qquad
 \frac12\langle\{Q_e(t),Q_e(0)\}\rangle
 \sim-\frac{\eta}{\pi\Gamma^2t^2}.
 \label{eqn 5-18}
\end{equation}

To separate the two effects, start with a neutral two-state reference independent of the coupled ground state. 
On one branch increase $\theta$ by $2\pi k$ for time $t$ and then restore it. 
On the other keep $\theta$ fixed. 
Although the two Hamiltonians have identical spectra, the sudden switch leaves the old ground state evolving under the new Hamiltonian. 
The interference amplitude is
\begin{equation}
 \mathcal L_k(t)=\langle e^{iH_\theta t}e^{-iH_{\theta+2\pi k}t}\rangle
 =\langle T^k(t)T^{-k}(0)\rangle=C_k(t).
 \label{eqn 5-19}
\end{equation}
Thus a neutral cycle measures the complex amplitude for a charged insertion~\cite{AleinerWingreenMeir,Knap}. 
In the coupled ground state the correlation of the core charge with the incoming current balances the damping of its fluctuations (Appendix~\ref{app-C}). 
In four dimensions the source changes the electric field as well (Appendix~\ref{app-R}).

Apply two such pulses of duration $\tau$, with windings $k$ and $\ell$, separated by a wait $T$ (Fig.~\ref{fig-5}). 
I write the charge translation as $\widehat T$. 
Keep the same reference coherent through both pulses and divide by the individual coherences. 
Gaussian contraction gives
\begin{align}
 \mathcal M_{k\ell}&=
 \frac{\langle \widehat T^\ell(T+2\tau)\widehat T^{-\ell}(T+\tau)\widehat T^k(\tau)\widehat T^{-k}(0)\rangle}
 {C_k(\tau)C_\ell(\tau)},
 \label{eq:two_pulse_L}\\
 a+ib\equiv\log\mathcal M_{k\ell}
 &=k\ell[K(T+2\tau)+K(T)-2K(T+\tau)].
 \label{eqn 5-20}
\end{align}
Take the logarithm that vanishes at infinite separation. 
The constant in the large-$T$ expansion drops out. 
On $-\log T$ it gives $\log[(T+\tau)^2/\{T(T+2\tau)\}]$, on $e^{-\Gamma T}$ it gives $e^{-\Gamma T}(1-e^{-\Gamma\tau})^2$. 
Hence
\begin{equation}
 b=\frac{\pi\kappa k\ell}{2}e^{-\Gamma T}(1-e^{-\Gamma\tau})^2,
 \qquad
 a=\kappa k\ell\frac{\tau^2}{T^2}+O(T^{-3}),\quad T\gg\tau,\Gamma^{-1}.
 \label{eqn 5-21}
\end{equation}
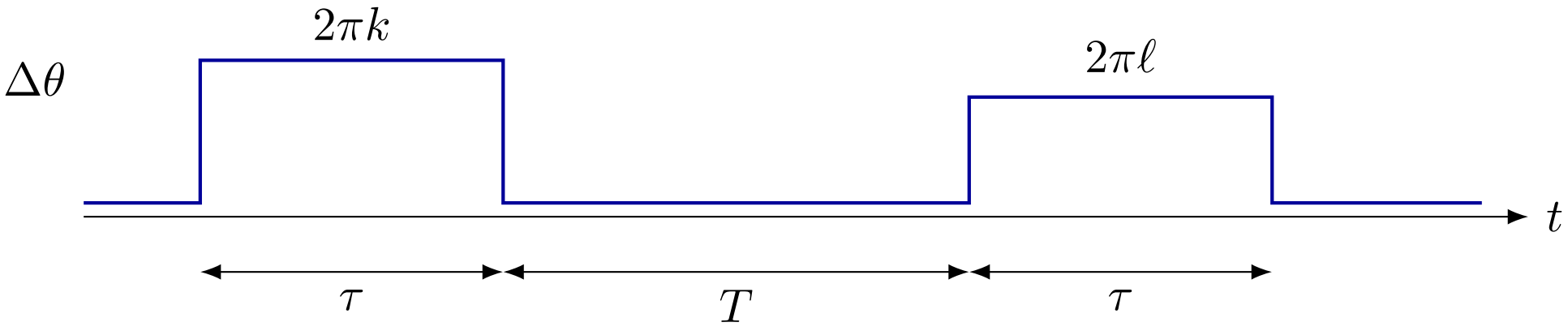
\begin{figure}[t]
\centering
\begin{tikzpicture}[x=0.95cm,y=0.75cm,>=Latex,font=\small]
 \draw[->] (0,0)--(12.4,0) node[right] {$t$};
 \draw[thick,blue!60!black] (0,0.15)--(1,0.15)--(1,1.7)--(3.6,1.7)--(3.6,0.15)--(7.6,0.15)--(7.6,1.3)--(10.2,1.3)--(10.2,0.15)--(12,0.15);
 \node[left] at (0,1.5) {$\Delta\theta$};
 \node at (2.3,2.1) {$2\pi k$};
 \node at (8.9,1.75) {$2\pi\ell$};
 \draw[<->] (1,-0.6)--(3.6,-0.6) node[midway,below] {$\tau$};
 \draw[<->] (3.6,-0.6)--(7.6,-0.6) node[midway,below] {$T$};
 \draw[<->] (7.6,-0.6)--(10.2,-0.6) node[midway,below] {$\tau$};
\end{tikzpicture}
\caption{
Discharge and interference in two successive pulses. 
The first pulse shifts the angle by $2\pi k$ for time $\tau$. 
After a wait $T$ the second shifts it by $2\pi\ell$ for the same duration. 
A common reference compares this history with an unchanged branch of the ground state. 
Dividing by the single-pulse coherences gives $\mathcal M_{k\ell}$ in Eq.~\eqref{eq:two_pulse_L}. 
With separate references I read the first before preparing the second. 
Averaging over the first outcome retains the retarded phase. 
Sorting by that outcome reveals the ground-state correlation in the difference of the two conditional phases.}
\label{fig-5}
\end{figure}

The real part samples the covariance of two integrals of $Q_e/I$ with a minus sign. 
The negative tail in Eq.~\eqref{eqn 5-18} therefore gives $a>0$ for $k\ell>0$ at late times. 
The ratio $|\mathcal M_{k\ell}|$ can exceed one although each visibility is bounded by one. 
Taking $I\to0$ at fixed $T,\tau>0$ removes the retarded phase $b$ and leaves a finite $a$.

The reference itself could carry the correlation across the interval. 
Read it out after the first pulse and prepare a fresh reference for the second, independently of the outcome. 
Let $W_1=\widehat T^k(\tau)\widehat T^{-k}(0)$ and $W_2=\widehat T^\ell(T+2\tau)\widehat T^{-\ell}(T+\tau)$, with $C^{(j)}=\langle W_j\rangle$. 
The commutator of the two phase differences is a number, so $W_1^\dagger W_2 W_1=e^{2ib}W_2$. 
Applying the first pulse with certainty takes the initial state $\rho$ to $W_1\rho W_1^\dagger$. 
Discarding the outcome of a balanced first reference leaves the mixture $(\rho+W_1\rho W_1^\dagger)/2$. 
Taking the expectation of $W_2$ in these two states gives
\begin{equation}
 \frac{\mathcal L_{2,\rm det}}{C^{(2)}}=e^{2ib},\qquad
 \frac{\mathcal L_{2,\rm av}}{C^{(2)}}=e^{ib}\cos b.
 \label{eqn 5-22}
\end{equation}
Only the retarded phase remains. In the second case the visibility vanishes whenever $\cos b=0$.

\begin{figure}[htbp]
\centering
\includegraphics[width=\textwidth]{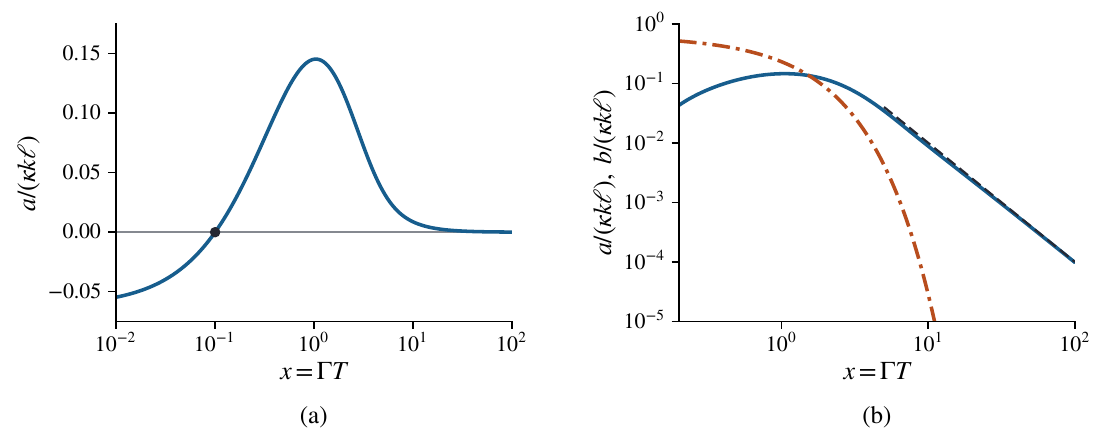}
\caption{
Visibility and retarded response of two pulses at $T_b=0$ and $\Gamma\tau=1$. 
Write $\log\mathcal M_{k\ell}=a+ib$.
(a) The second difference of $\Re K$ in Eq.~\eqref{eqn 5-20} changes sign at $x\simeq0.1008$ (dot). 
The ratio $|\mathcal M_{k\ell}|$ can exceed one although each visibility is bounded by one.
(b) The logarithm $a$ of the visibility ratio (solid blue) approaches $\kappa k\ell/x^2$ (dashed black after normalization). 
The phase $b$ (dash-dotted orange) falls exponentially. 
A common reference measures both. 
With fresh references the correlation enters the conditional phases in Eq.~\eqref{eqn 5-23}. 
Averaging gives Eq.~\eqref{eqn 5-22}.}
\label{fig-6}
\end{figure}

Keep the first result $r=\pm1$ and sort the second measurements into two groups. 
No change of the second pulse is required. 
To convert a real correlation into a phase shift I measure the first reference in quadrature, in the basis $(|0\rangle+r e^{i\vartheta}|1\rangle)/\sqrt2$ with $\vartheta=\arg C^{(1)}-\pi/2$. 
Both outcomes have probability $1/2$. 
The two groups give
\begin{equation}
 \frac{\mathcal L_{2|r}}{C^{(2)}}=e^{ib}[\cos b+ir|C^{(1)}|\sinh a],\qquad
 \arg\mathcal L_{2|+}-\arg\mathcal L_{2|-}
 \sim2|C^{(1)}|\kappa k\ell\frac{\tau^2}{T^2}.
 \label{eqn 5-23}
\end{equation}
The first measurement in quadrature converts $a$ into opposite phase shifts. 
Averaging cancels the $\sinh a$ term. 
Subtracting the phases cancels the common $b$. 
The remaining inverse-square tail measures ground-state correlations between the outcomes (Fig.~\ref{fig-6}). 
Its coefficient depends on the first visibility. 
It gives no evidence by itself that the rotor stores quantum information.

Preparing an initial Gibbs state rounds the cusp in the noise and leaves the commutator unchanged. 
At $T_b\ll\Gamma$ and $T\gg\Gamma^{-1}$ I obtain
\begin{equation}
 a\simeq\kappa k\ell\log
 \frac{\sinh^2[\pi T_b(T+\tau)]}
 {\sinh(\pi T_bT)\sinh[\pi T_b(T+2\tau)]}.
 \label{eqn 5-24}
\end{equation}
For $0<2\pi T_b<\Gamma$ the late correlation decays as $e^{-2\pi T_b T}$ while $b$ still decays as $e^{-\Gamma T}$. 
The two limits of $T^2a$ differ. 
Cooling first gives $\kappa k\ell\tau^2$ at long times. 
Waiting first gives zero (Appendix~\ref{app-L}).

The inverse square measures a symmetric correlation. 
It is accessible also with one coherent reference spanning both pulses. 
The decay law alone does not diagnose entanglement. 
In the two-reference experiment, discarding the first outcome removes this correlation from the second coherence, while the commutator still contributes.

Timing a broad outgoing pulse requires knowing when it was launched. 
A reference at the core needs only the cycle duration. 
For four channels and unit winding, omit every third cycle in a sequence of adjacent pulses. 
The phases of the next two readings in the stationary sequence have ratio $e^{-\Gamma t}$ for cycle duration $t$ (Appendix~\ref{app-M}). 
This ratio assumes a calibrated phase origin. 
With an unknown offset omit every fourth cycle and take the ratio of consecutive phase differences. 
Unlike a broad pulse observed far away, the missing cycle supplies its own clock.

\subsection{Heat flow from an equilibrium measurement}
\label{sec-6.2}

Heat the reservoir feeding flavor 1. 
I can predict the energy per unit time received in flavor 2 from a measurement in which no heat flows. 
Measure the variance of the core charge in thermal equilibrium. 
The motion that transmits a wave between the two flavors also makes this charge fluctuate.

Write $n_T(\omega)=(e^{\omega/T}-1)^{-1}$. 
Here $T$ denotes temperature. 
Subtract the vacuum part of Eq.~\eqref{eqn 5-17} and compare the result with the transmitted flux per unit channel factor,
\begin{align*}
 \Var_T(Q_e)-\Var_0(Q_e)
 &=\frac{2\eta}{\pi\Gamma^2}\int_0^\infty d\omega\,
 \omega n_T(\omega)\frac{\Gamma^2}{\Gamma^2+\omega^2},\\
 \mathcal H_\Gamma(T)
 &=\frac{1}{2\pi}\int_0^\infty d\omega\,
 \omega n_T(\omega)\frac{\Gamma^2}{\Gamma^2+\omega^2}.
\end{align*}
The same squared response occurs in both. Thus
\begin{equation}
 \mathcal H_\Gamma(T)=\frac{\Gamma^2}{4\eta}
 [\Var_T(Q_e)-\Var_0(Q_e)] .
 \label{eqn 5-26}
\end{equation}

Now feed the channels independently at temperatures $T_g\ll\Lambda$ and zero chemical potential. 
Each sends out energy flux $\pi T_l^2/12$. 
Reservoir $f$ receives flux from all incoming channels. 
Subtract its own emitted flux using $\sum_j |S_{jl }|^2=1$. 
Its net gain is~\cite{SaitoDharHeat,AgarwallaHeat}
\begin{align}
 J_j^E&=\int_0^\infty\frac{d\omega}{2\pi}\,\omega
 \sum_l |S_{jl }|^2(n_l -n_j)
 =\sum_{l \ne j}\frac{4q_j^2 q_l^2}{Q^4}
 [\mathcal H_\Gamma(T_l)-\mathcal H_\Gamma(T_j)],
 \label{eqn 5-27}\\
 & \mathcal H_\Gamma(T) =\frac{\Gamma^2}{4\pi}
 \left[\log x-\frac1{2x}-\psi(x)\right],\qquad x=\frac\Gamma{2\pi T}.
 \label{eqn 5-28}
\end{align}
Here $n_j =n_{T_j}$. The digamma function $\psi$ interpolates between thermal charge fluctuations proportional to $T^2$ and equipartition (Appendix~\ref{app-N}).

One can predict the same heat current from collisions with a single fermion. 
For $N$ unit charges, Eq.~\eqref{eqn 4-5} gives 
$s(\omega)\equiv\left.\dd\langle\mathcal E_2\rangle_E/\dd E\right|_{E=\omega}=4/[N^2(1+\omega^2/\Gamma^2)]$. 
Weight this slope with the thermal energy per mode. 
In the four-channel case the transmission integral of Eq.~\eqref{eqn 5-27} reads
\begin{equation}
 \mathcal H_\Gamma(T)=4\int_0^\infty\frac{d\omega}{2\pi}
 \frac{\omega\,s(\omega)}{e^{\omega/T}-1}.
 \label{eqn 5-29}
\end{equation}
For example, hold reservoirs 2, 3 and 4 at $T$ and heat reservoir 1 to $T+\Delta T$. 
Inserting the measured slope into this integral predicts the energy per unit time received by reservoir 2,
\begin{equation}
 J_2^E=\tfrac14[\mathcal H_\Gamma(T+\Delta T)-\mathcal H_\Gamma(T)] .
 \label{eqn 5-30}
\end{equation}
Equivalently, measure the excess charge variance twice in equilibrium, once at each temperature, and use Eq.~\eqref{eqn 5-26}. 
Both predictions assume the same $I$ and $\qb$ throughout.
There is a third way to determine the current. 
The charged wave spends extra time near the core. 
Its scattering phase therefore changes the density of states by $\Gamma/[\pi(\Gamma^2+\omega^2)]$ (Appendix~\ref{app-J}). 
Let $U_\delta(T)$ be the thermal energy of these extra states above the ground state and $C_\delta=\partial_T U_\delta$. 
Multiplying the change in density by $\omega n_T$ and integrating gives
\begin{equation}
 U_\delta(T)=\frac{2}{\Gamma}\mathcal H_\Gamma(T)
 =\frac{\Var_T(Q_e)-\Var_0(Q_e)}{2I},\qquad
 g_\Gamma(T)\equiv\partial_T\mathcal H_\Gamma(T)
 =\frac{\Gamma}{2}C_\delta(T).
 \nonumber 
\end{equation}
Thus the change in thermal energy due to the scattering phase equals the increase in mean rotational kinetic energy at zero mean charge. 
The equality holds at fixed $I$ and $\qb$ in the pointlike model. 
The constant boundary entropy drops out.

\begin{figure}[htbp]
\centering
\includegraphics[width=\textwidth]{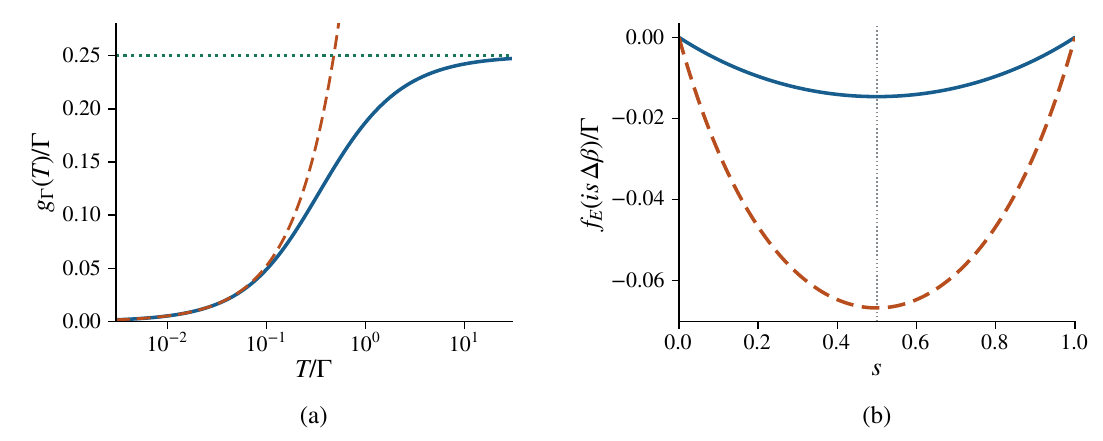}
\caption{
Heat transport for $\qb=(1,1)$.
(a) The conductance $g_\Gamma(T)$ (solid blue) rises from $\pi T/6$ at low temperature (dashed orange) to $\Gamma/4$ (dotted green). 
In equilibrium $g_\Gamma=\Gamma^2\partial_T\Var_T(Q_e)/(4\eta)$.
(b) For independent reservoirs at $T_c=\Gamma/4$ and $T_h=\Gamma/2$ (solid blue) or $\Gamma$ (dashed orange), the cumulant generating function for energy transfer at $\lambda=is\Delta\beta$, $\Delta\beta=\beta_c-\beta_h$, is symmetric about $s=1/2$ (dotted line). Appendix~\ref{app-O.2} derives the symmetry.}
\label{fig-7}
\end{figure}

For general charges Eq.~\eqref{eqn 5-26} gives $g_\Gamma(T)=\Gamma^2\partial_T\Var_T(Q_e)/(4\eta)=\dd\mathcal H_\Gamma/\dd T$. 
The conductance between distinct channels is $G_{jl }=4q_j^2 q_l^2 g_\Gamma/Q^4$, hence $g_\Gamma/4$ in the example above. 
The function $g_\Gamma$ behaves as $\pi T/6$ for $T\ll\Gamma$ and approaches $\Gamma/4$ for $\Gamma\ll T\ll\Lambda$. 
Figure~\ref{fig-7} shows the two-channel case, where the prefactor for unit charges is one.

A measurement of the stationary force noise alone cannot identify the hot reservoir. 
Interchange the hot and cold beams in two equal-charge channels. 
Their entire force spectrum stays invariant, yet the heat currents interchange. 
Equation~\eqref{eqn 5-26} uses the equilibrium variance at each 'known' reservoir temperature. 
Appendix~\ref{app-O} treats nonthermal beams and derives the fluctuations of the transmitted energy.

The response of the core and the statistics of its charge can be varied separately. 
A partially filled band of incoming fermions produces a third charge cumulant whose leading term reverses sign at half filling, with no change in $\Gamma$ (Appendix~\ref{app-O}). 
Restoring the electric field outside the core changes the response itself.

\section{Where is the compensating charge?}
\label{sec-7}

In reconstructing the discharge I used two properties of the collision. 
A density quantum of energy $\omega$ can be removed at the price of replacing $E$ by $E-\omega$. 
In every flavor other than the first its mean occupation is $1/N$ of the displacement measure for a sudden unit insertion, up to the kinematic endpoint. 
Restoring the Coulomb field in spherical symmetry preserves the first property and destroys the second. 
A collision specifies an incoming fermion. 
To specify a charge insertion one must also say where the compensating charge goes.

\subsection{A discrete line at the threshold}

Retain the spherically symmetric electric field and the $s$-wave fermions. 
Gauss's law gives a field energy $g^2\int_{r_0}^\infty Y^2\,dr/(8\pi r^2)$ outside a sphere of radius $r_0$, with $Y(r)$ the enclosed charge~\cite{SchellekensCoulomb,vanBeest}. 
The $1/r^2$ survives angular integration. In the quadratic approximation the charge obeys
\begin{equation}
 \left[\partial_t^2-\partial_r^2+\frac{\lambda}{r^2}\right]Y=0,
 \qquad \lambda=\frac{\eta g^2}{4\pi},\qquad
 \nu=\sqrt{\frac14+\lambda},\qquad
 Y_\omega(r)\propto\sqrt r\,H_\nu^{(1)}(\omega r).
 \label{eqn 7-1}
\end{equation}

The inertia of the isolated monopole already includes the energy of its exterior electric field. 
Subtract it once, setting $I_0^{-1}=I^{-1}-g^2/(4\pi r_0)$ up to the classical core tail. I take $I_0>0$. 
In this local approximation $Y'(r_0)=\Gamma_0Y(r_0)$ with $\Gamma_0=\eta/I_0$. 
Fermions inside the sphere also contribute to the matching, as discussed in Appendices~\ref{app-P} and~\ref{app-R}. 
The outgoing solution gives the response of the charge $Q_c=Y(r_0)$,
\begin{equation}
 \chi^R_{Q_cQ_c}(\omega)=
 \frac{\eta}{\displaystyle\Gamma_0-\frac1{2r_0}
 -\omega\frac{H_\nu^{(1)\prime}(\omega r_0)}{H_\nu^{(1)}(\omega r_0)}}.
 \label{eqn 7-2}
\end{equation}
At zero coupling this is $\eta/(\Gamma_0-i\omega)$. 
At positive coupling $\Im\chi^R_{Q_cQ_c}$ vanishes as $\omega^{2\nu}$ and the ground-state correlation falls as $t^{-(2\nu+1)}$. 
The low-frequency fluctuations at any fixed radius are suppressed.

At generic $\nu$ the retarded response itself has a branch cut (Appendix~\ref{app-P}). 
For two cycles confined to a common sphere the commutator and the ground-state covariance then have the 'same' leading power at weak positive coupling. 
Averaging over the first outcome still separates them (Appendix~\ref{app-S}).

Does this suppression avert Anderson orthogonality? 
First shift $\theta$ by $2\pi k$ suddenly throughout space. 
The source samples the electric potential out to a wavelength, however long. 
The amplitude at the core alone cannot determine the emission. Integration over the radial modes gives
\begin{equation}
 d\mathcal N_{k,\alpha}(\omega)\sim A_k^{(C)}\frac{d\omega}{\omega},
 \quad
 A_k^{(C)}=\frac{k^2}{\eta}
 \left[\frac{\Gamma_{\!E}(\nu/2+3/4)}
 {\Gamma_{\!E}(\nu/2+1/4)}\right]^2
 =\frac{k^2}{\pi\eta}\left[1+2\lambda\log2+O(\lambda^2)\right].
 \label{eqn 7-3}
\end{equation}
Each logarithmic frequency interval contributes equally in the infrared. 
The mean number diverges and the vacuum overlap vanishes.

Now confine the same sudden shift to $r<R$, with $R>r_0$. 
Gauss's law places $-k$ on the core and $+k$ on the shell. 
A wave much longer than $R$ samples both. 
Let $u_\omega$ be real modes normalized to $\delta(\omega-\omega')$. 
The source couples to the core voltage and to the electric potential drop up to $R$. 
In the normalization of Appendix~\ref{app-S} its mode amplitude is
\begin{equation}
 B_R(\omega)=\Gamma_0 u_\omega(r_0)+\lambda\int_{r_0}^{R}
 \frac{u_\omega(r)}{r^2}\,dr
 =u_\omega'(R)+\omega^2\int_{r_0}^{R}u_\omega(r)\,dr,\ \
 dN_R=\frac{k^2|B_R(\omega)|^2}{2\eta\omega^3}\,d\omega .
 \label{eqn 7-4}
\end{equation}
In the second line I used Eq.~\eqref{eqn 7-1}. 
The inner derivative cancels the core term. 
The derivative at the shell remains. 
At fixed radius the normalized regular solution behaves as $\sqrt{\omega r}\,J_\nu(\omega r)$ up to the admixture required at $r_0$. 
Both the solution and its radial derivative scale as $\omega^{\nu+1/2}$. Hence $dN_R\propto\omega^{2\nu-2}d\omega$. 
The integral is logarithmic at $g=0$ and converges for every $g>0$.

\begin{figure}[!htb]
\centering
\includegraphics[width=0.82\textwidth]{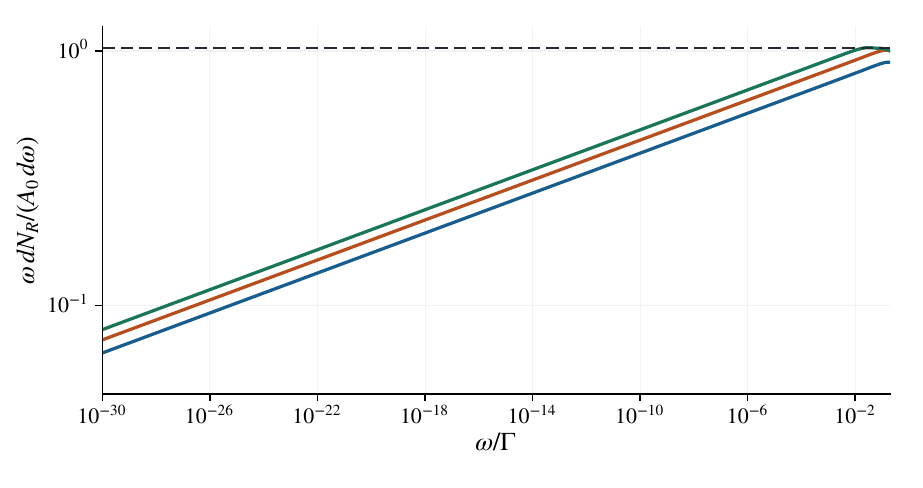}
\caption{
Source radius and the infrared spectrum in the spherical Gaussian model. 
The solid curves give $\omega\,dN_R/(A_0\,d\omega)$ for $\Gamma R=1,10,100$ (blue, orange, green, from bottom to top at low frequency), with $A_0=k^2/(\pi\eta)$. 
The dashed line gives the uniform-source limit $A_k^{(C)}/A_0$. 
At fixed $R$ each curve vanishes as $\omega^{2\nu-1}$, leaving a finite mean number of soft quanta and the zero-temperature line at $E=\Delta E_R$ in Eq.~\eqref{eqn 7-5}. 
The radius and infrared limits do not commute. 
I use $I_0=I_{\rm el}$, $\lambda=0.02$, $\Gamma r_0=0.2$ and $\Gamma_0=\Gamma-\lambda/r_0=0.9\Gamma$. 
The choice $m_Wr_0=10$ suppresses the classical core tail. 
I omit the response of the fermions inside $r_0$ (Appendix~\ref{app-R}).}
\label{fig-8}
\end{figure}

Divide the frequencies below $\Omega\ll\min(\Gamma,1/R)$ into successive octaves. 
Write $\delta_\nu=2\nu-1$ and $dN_R\simeq A_R\omega^{\delta_\nu-1}d\omega$. 
Each octave contains $2^{-\delta_\nu}$ times as many quanta on average as the preceding one. 
It takes $1/\delta_\nu$ octaves to halve the contribution. 
The sum $A_R\Omega^{\delta_\nu}/\delta_\nu$ is finite but can be enormous at weak coupling (Fig.~\ref{fig-8}).

At zero temperature the work distribution therefore contains a line of weight $Z_R=\exp(-\int dN_R)$ at the very edge of the continuum. 
The system can reach the new ground state without exciting a single quantum. 
The excited dyon still has no stable level. 
At fixed $\Gamma,r_0,R$ and weak coupling the position and weight behave quite differently,
\begin{equation}
 \Delta E_R=\frac{k^2g^2}{8\pi R}+O(g^4),\qquad
 -\log Z_R\sim\frac{k^2}{2\pi\eta\lambda}.
 \label{eqn 7-5}
\end{equation}
The position measures the leading electrostatic energy beyond $R$. 
The exponentially small weight comes from the many octaves below $1/R$. 
Taking $R\to\infty$ first restores the uniform-source result. 
Even for a confined profile $w(r)$, a literal instantaneous switch excites high-frequency transverse photons of wavelengths much shorter than $R$, leaving a regulator-dependent ultraviolet overlap loss proportional to $g^4\Lambda_{\rm UV}^3\int\dd^3x\,w^2$ (Appendix~\ref{app-U}). A finite switching duration or ultraviolet completion is therefore required alongside the open question of infrared transverse radiation.

In thermal equilibrium each bosonic current mode has mean occupation $T_b/\omega$ to leading order at $\omega\ll T_b$. 
Absorption and stimulated emission cancel in the thermal correction to the mean work and add in the loss of visibility. 
The infrared test for a line now involves $T_b\int_0\omega^{2\nu-3}d\omega$. 
For $1/2<\nu<1$ every $T_b>0$ erases the line on the infinite half-line. 
On cooling at fixed coupling its weight returns in a peak of width of order $(A_RT_b)^{1/(2-2\nu)}$, much narrower than $T_b$. 
At weak coupling this limit is slow. 
The dimensionless ratio $A_RT_b^{2\nu-1}$ falls by half only when the temperature falls by a factor of $2^{1/(2\nu-1)}$. 
Taking weak coupling and low temperature together gives a continuously varying threshold exponent in an energy interval of order $T_b$ (Appendix~\ref{app-S}).

In this range of $\nu$ the narrow peak has a symmetric stable shape after rescaling in the low-temperature limit. 
At nonzero temperature the full distribution allows absorption and obeys detailed balance. 
At $\nu=1$ the thermal integral diverges logarithmically, while for $\nu>1$ a thermal line remains in the quadratic theory.

Keep the spatial volume infinite and put a charged spectrometer on the very sphere on which the compensating charge was placed. 
Does it see the line?
A transfer at fixed $\theta$ leaves a charge $g/2$ in the detector.
Let $W_D(t',t)$ denote the temporal Wilson line along the detector trajectory.
Writing the outgoing field as $\mathcal T^q\Psi_{\rm comp}$ leaves
$d^\dagger\mathcal T^q\Psi_{\rm comp}$ in the transfer interaction.
The transfer probability therefore probes $\langle\psi_{\outb}^\dagger(t')W_D(t',t)\psi_{\outb}(t)\rangle$ even when the composite field propagates freely (Appendix~\ref{app-T}).
For a thin spherical shell selecting the $j=0$ orbital,
the charged mode contributes with weight $W_{D,c}(\omega)=[u_\omega(R)^2+u_\omega'(R)^2/\omega^2]/(8\eta\omega)$ in the exponent of the transfer correlator.
Comparing with a unit switch at the same radius in the local quadratic theory, I find
\begin{equation*}
 \Delta_D=\tfrac14\Delta E_R,\qquad
 \lim_{\omega\downarrow0}\frac{W_{D,c}(\omega)}{dN_R/d\omega}
 =\tfrac14,\qquad R_D=R,\quad k=1.
\end{equation*}
If $P_s$ minimizes the static energy of the switch, set $P_D=(P_s-1)/2$. 
The detector adds $\Theta(r-R)/2$ to the enclosed charge. 
Thus $P_D+\Theta(r-R)/2=[P_s-\Theta(R-r)]/2$ and $P_D'=P_s'/2$. 
Every term in the static energy is divided by four.
At low frequency $u_\omega'(R)$ dominates both $B_R$ in Eq.~\eqref{eqn 7-4}
and the detector weight, giving the same factor of four. The fermion also excites the neutral
flavor modes. Their weight $(1-1/N)/\omega$ removes the line for $N\ge2$.
At zero temperature $G_D(t)\propto e^{-i\Delta_Dt}t^{-(1-1/N)}$.
The continuum starts at $\Delta_D$ with exponent $-1/N$.
The electric field is the same up to its normalization. The neutral modes distinguish the two spectra.

\subsection{Interference in a collision}

For four unit charges send in a fermion of flavor 1 at fixed $\theta$. 
Measure the matter flux at infinity at positive frequency before taking the low-energy limit. 
Let the three neutral combinations pass through the origin. 
The charged wave alone acquires a Coulomb phase. 
Relative to the others its reflection amplitude is $-\exp[2i\phi(\omega)-i\delta]$, with $\delta=\pi(\nu-1/2)$ and $\phi(0^+)=0$. 
The same current algebra and unitarity still give Eq.~\eqref{eqn 4-8}. With $p_j =|S_{j 1}|^2$ and $p_2=p_3=p_4$ I find
\begin{equation}
 \Delta p(\omega)=p_1(\omega)-p_2(\omega)
 =\sin^2\!\left[\phi(\omega)-\frac{\delta}{2}\right],\qquad
 \frac{\dd}{\dd E}\langle\mathcal E_1-\mathcal E_2\rangle_E=\Delta p(E).
 \label{eqn 7-6}
\end{equation}
In particular $p_2(0^+)=\tfrac14\cos^2(\delta/2)$ and $p_1=1-3p_2$. 
The infrared fractions still have a Dirichlet law with these parameters. 
If Eq.~\eqref{eqn 4-5} held, the coefficient of $d\omega/\omega$ for a unit insertion would be $4p_2(0^+)=1+O(\lambda^2)$. 
A uniform insertion instead gives $1+2\lambda\log2+O(\lambda^2)$ by Eq.~\eqref{eqn 7-3}. 
A finite sphere gives an integrable measure. 
Thus the scattering data still determine the calorimeter distribution, while neither insertion correlator can replace $C_1$ in Eq.~\eqref{eqn 4-10}.

This mismatch persists beyond the expansion. 
For $N=4$ the uniform coefficient increases strictly from one, since the logarithmic derivative of the gamma function increases on the positive real axis. 
The scattering coefficient never exceeds one. 
At fixed $R$ the coefficient of the infrared logarithm vanishes altogether. Appendix~\ref{app-P} derives the factor $\log2$ directly by comparing the spatial profiles sampled in the two experiments.

How does the energy of a finite-sphere discharge divide among the flavors? 
No flavor is singled out. 
Take $N$ massless channels of unit charge and a sudden change of $2\pi k$ inside the sphere, $k\ne0$, at zero temperature. 
Write $W_{\rm em}=\sum_j \mathcal E_j $ for the energy radiated above the static threshold $\Delta E_R$. 
Put $\delta_\nu=2\nu-1$ and choose a fixed low frequency $\Omega$. 
As $\delta_\nu\to0^+$ and $W/\Omega\to0$ with $\delta_\nu\log(\Omega/W)\to\sigma<\infty$, I find
\begin{equation}
 \left.\frac{(\mathcal E_1,\ldots,\mathcal E_N)}{W_{\rm em}}
 \right|_{W_{\rm em}=W}
 \ \Longrightarrow\ \operatorname{Dirichlet}
 \left(\frac{a_*}{N},\ldots,\frac{a_*}{N}\right),
 \qquad a_*=\frac{k^2}{\pi\eta}e^{-\sigma}.
\end{equation}
The logarithmic slope of $\Pr(0<W_{\rm em}\le W)$ tends to $a_*$. 
A long wave samples both the charge at the core and its compensation on the sphere. 
The mean number of quanta per logarithmic interval at frequency $W$ falls to $a_*$. 
Replacing $W$ by the bath temperature gives precisely the exponent of the thermal threshold law in Appendix~\ref{app-S}.

One can test the failure by measuring the division of energy. 
Keep $N=4$ and, as in Section~\ref{sec-4}, fix the energy $U$ in flavors 2, 3 and 4. 
Take $U$ small and positive, measuring the outgoing waves at infinity. 
Put $x_j =\mathcal E_j /U$ for these three flavors. At zero temperature,
\begin{equation}
 \lim_{U\downarrow0}\left\langle\sum_{j=2}^4 x_j^2\right\rangle_U
 =\begin{cases}
 (1+p)/(1+3p), &\text{collision},\quad p=\tfrac14\cos^2(\delta/2),\\
 (1+a)/(1+3a), &\text{uniform switch},\quad a=A_1^{(C)}/4,\\
 1, &\text{switch inside a finite sphere}.
 \end{cases}
\end{equation}
For the collision keep $E>U$ fixed where the flavor-1 energy density is positive. 
Assume weak positive coupling and the local spherical model. 
At fixed $U$ the factor from flavor 1 cancels. 
A source excites the charged mode alone, whose displacement splits equally in intensity among the four asymptotic flavors. 
For the first two preparations each remaining flavor has soft intensity $b\,\dd\omega/\omega$ with $b=p$ or $a$. 
Its low-energy density is proportional to $\mathcal E_j^{b-1}$, yielding the three-variable Dirichlet law and the first two entries. 
In the last experiment each flavor has a nonzero probability to emit nothing. 
For $U>0$ the density from $n$ quanta in the three flavors scales as $U^{n(2\nu-1)-1}$ by convolution. 
One quantum therefore dominates as $U\downarrow0$. 
It goes to any of the three flavors with equal probability. 
Taking $g\to0$ first gives $5/7$ in all three experiments. 
Taking $U\to0^+$ first leaves the third answer equal to one even as $g\to0$.

How small must $U$ be? 
For the unit switch define $U_B=\sum_{i=2}^4\mathcal E_i$, $Y(U)=\Pr(0<U_B\le U)$ and $\ell(U)=U Y'(U)/Y(U)$. 
Take the same joint limit with $U$ in place of $W$. 
Each of the three Dirichlet parameters tends to $b/3$, where $b=3e^{-\sigma}/4$. 
Hence
\begin{equation}
 \ell(U)\to b,\qquad
 \left\langle\sum_{j=2}^4 x_j^2\right\rangle_U
 -\frac{1+\ell(U)/3}{1+\ell(U)}\to0,\qquad
 \log Y(U)=-\frac{3}{4\delta_\nu}
 \left[1-(U/\Omega)^{\delta_\nu}\right]+O(1).
\end{equation}
One can therefore predict the sharing from the slope of the event probability without knowing the ground-state overlap. 
Appreciable concentration in one flavor sets in while many soft quanta are still present. 
At fixed positive $\sigma$ both the energy window and its probability shrink exponentially in $1/g^2$ (Appendix~\ref{sec-S.2}). In four-dimensional QED, however, one-loop charge running enters at the same logarithmic scale: for $N$ massless unit-charge Weyl doublets, $b_{\rm em}=N/(24\pi^2)$ while $\delta_\nu\simeq Ng^2/(8\pi^2)$, so $b_{\rm em}g^2\log(\Omega/W)\simeq\sigma/3$ independently of $N$. Fixed-coupling spherical asymptotics therefore cannot be extrapolated uniformly into the four-dimensional $\sigma=O(1)$ regime without incorporating running (Appendix~\ref{sec-S.2}).

The distinction also separates two measurements in Section~\ref{sec-6.2}.
Heat reservoir~1 to $T$ and leave the other three at zero temperature.
In the elastic spherical theory the asymptotic transmission probability
$p_2$ still gives both the calorimeter slope and the heat current.
Write $C_\nu=\lim_{\omega\downarrow0}\omega^{-2\nu}
\operatorname{Im}\chi^R_{Q_cQ_c}(\omega)$ for the coefficient of the low-frequency power in Eq.~\eqref{eqn 7-2}.
At weak positive coupling and low temperature,
\begin{align*}
 J_2^E&=\int_0^\infty\frac{d\omega}{2\pi}\,
 \omega n_T(\omega)p_2(\omega)
 \sim\frac{\pi T^2}{48}\cos^2(\delta/2),\\
 \Var_T(Q_c)-\Var_0(Q_c)
 &=\frac2\pi\int_0^\infty d\omega\,n_T(\omega)
 \operatorname{Im}\chi^R_{Q_cQ_c}(\omega)
 \sim\frac{2C_\nu}{\pi}\Gamma_{\!E}(2\nu+1)\zeta(2\nu+1)T^{2\nu+1}.
\end{align*}
The second experiment heats all four reservoirs equally.
A long wave can transfer energy between flavors while barely moving
the charge at the core. 
The powers of $T$ agree only at $g=0$. 
Thus the equilibrium measurement of Appendix~\ref{app-N} no longer determines the current of Appendix~\ref{app-O.2} by Eq.~\eqref{eqn 5-26}. 
This comparison uses the thermal occupation of asymptotic current modes and the response of a local charge. 
The two need no longer have the same frequency dependence.

What becomes of the thermal energy deduced from the phase shift? 
Compare the core with a Dirichlet boundary at the same $r_0$, keeping the exterior field in both problems. 
In this comparison the excess energy and the thermal increase in $Q_c^2/(2I_0)$ both scale as $T^{2\nu+1}$. 
The core accounts for only the fraction $\Gamma_0r_0/[2\nu(\Gamma_0r_0+\nu-1/2)]$ at low temperature (Appendix~\ref{app-P}). At $g=0$ this fraction is unity (Appendix~\ref{app-B}).

At weak coupling $\phi$ initially increases with frequency for small $\Gamma r_0$. 
Let $E_0$ be the first energy at which $2\phi(E_0)=\delta$. 
All four slopes coincide at $1/4$. 
Yet the mean difference $\int_0^{E_0}\Delta p(\omega)d\omega$ is positive. 
Equal slopes have left unequal readings.

The preference for flavor 1 also persists in the probability of receiving more than half the energy. 
In fact
\begin{equation}
 D_{\rm F}(E)\ \ge\ \int_{E/2}^{E}\Delta p(\omega)\,\frac{d\omega}{\omega}>0.
 \label{eqn 7-7}
\end{equation}
In a fraction $\log 2$ of the events one quantum alone decides which flavor passes the cut. 
This gives the integral. 
For any fixed partition into softer quanta each assignment favors flavor 1 at least as much as flavor 2. 
Increasing the assignment probability of a flavor can only increase its chance of passing the cut (Appendix~\ref{app-Q}).

\begin{figure}[htbp]
\centering
\includegraphics[width=\textwidth]{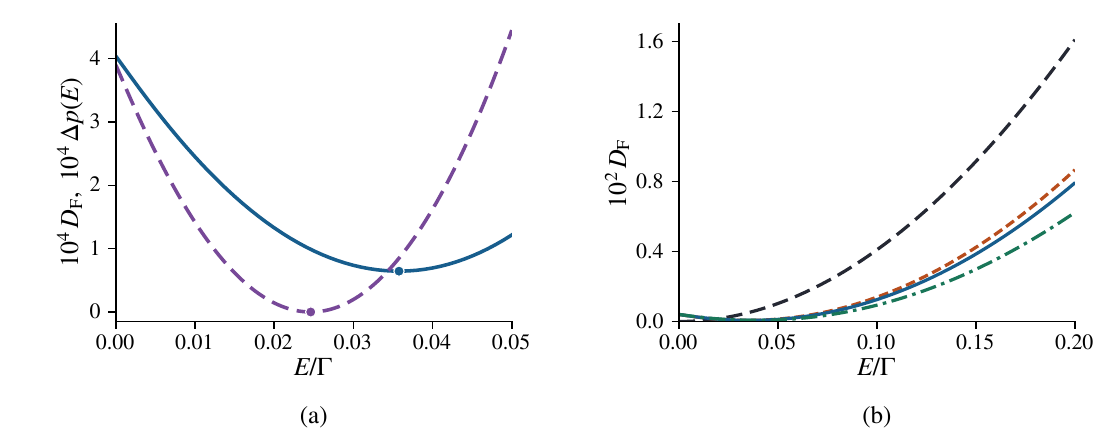}
\caption{
Coulomb interference for four unit-charge channels at $g^2/(4\pi)=1/25$.
(a) At $\Gamma r_0=0.10$ the four mean energies have equal slopes where $\Delta p$ (dashed violet) vanishes at $E_0/\Gamma=0.0246$. 
Flavor 1 still has the largest probability of carrying more than $E/2$. 
The difference $D_{\rm F}$ (solid blue) reaches its minimum at $E/\Gamma=0.0358$.
(b) Imposing the local boundary condition anew at $\Gamma r_0=0.05,0.10,0.20$ (orange, blue, green) shifts the minimum to higher energy. 
I match the incoming and outgoing solutions of Eq.~\eqref{eqn 7-1} at $r_0$ with $Y^\prime=\Gamma_0 Y$ and $\Gamma_0=\Gamma-\lambda/r_0$ (Appendix~\ref{app-P}). 
The neutral waves pass through the origin. 
The dashed black curve gives the pointlike result at $g=0$.}
\label{fig-9}
\end{figure}

Why does the minimum in Fig.~\ref{fig-9} occur \emph{above} $E_0$? The fermion fixes the sum of the wave energies. 
At $E=E_0$ cancellation occurs only at the upper endpoint. 
Every softer wave is still approaching cancellation.

Consider a quantum carrying a fraction $u$ of the energy. 
At equal weights a given flavor receives a fraction $X$ of the remaining energy with the beta distribution of parameters $1/4,3/4$. 
Reassigning this quantum changes the outcome at threshold $hE$ precisely when $(1-u)X\le h<(1-u)X+u$. 
Denote that probability divided by $u$ by $W_h(u)$. 
To first order in the differences of assignment probabilities, $D_h=\Pr(\mathcal E_1>hE)-\Pr(\mathcal E_2>hE)$ is the integral of $W_h(u)\Delta p(uE)$. 
The phase grows as $\omega^{2\nu}$ at low frequency. 
At weak coupling $2\nu\to1$, so for $r=E/E_0$ fixed
\begin{equation}
 D_h(r E_0)=\frac{\delta^2}{4}\int_0^1 W_h(u)(1-ru)^2du+o(\delta^2).
 \label{eqn 7-8}
\end{equation}
No choice of $r$ cancels a spread of frequencies. 
The curvature and position follow from two moments of the same positive weight. 
For fixed $1/2\le h<1$, Appendix~\ref{app-Q.4} gives
\begin{equation}
 \frac{E_{\min}(h)}{E_0}\ \longrightarrow\
 \frac{\int_0^1 uW_h(u)\,du}{\int_0^1 u^2W_h(u)\,du}
 =\frac{35}{20+8h}.
 \label{eqn 7-9}
\end{equation}
At half energy the ratio is $35/24$. 
Experimentally the slopes touch without crossing. 
Comparing two minima avoids having to resolve the point of contact. 
An energy-independent background can remove the touching point without moving either minimum.

Changing $r_0$ in Fig.~\ref{fig-9}(b) changes the answer because I impose the local boundary condition anew at each radius. 
Moving a matching sphere around the 'same' monopole instead requires propagating its regular solution to the new radius. 
This leaves the amplitude at infinity invariant. 
A common time delay cancels. 
A relative delay between charged and neutral waves matters.

\subsection{Which component reaches the calorimeter?}

For a smooth BPS monopole at rest and $\theta=0$, $\Gamma=\lambda m_W$. 
Near the minimum $E/\Gamma=O(\lambda)$ and $E/m_W=O(\lambda^2)$. 
The time to cross the core could therefore matter at the very order of the probability difference. 
To first order the neutral wave undergoes a translation in time, invisible in an integrated occupation. 
For the charged wave one must include the polarization of the filled negative-energy levels. 
A static electric potential can be removed from the radial Dirac equation by a phase, but in a point-split current its infinitesimal phase difference multiplies a pole. 
The two number shifts have opposite signs and their electric charges add.

Matching through the core gives a relative half-phase $\omega/\Gamma-\pi\lambda/2+o(\lambda)$ for $\omega=O(\lambda\Gamma)$ (Appendix~\ref{app-V}). 
The first term comes from charging the core, the second from distances of order a wavelength. 
The arbitrary matching radius has disappeared. 
Thus $E_0/E_c\to1$ in the spherical calculation, with $E_c=\pi\lambda\Gamma/2$.

The dip is of order $g^4$. 
A single photon has emission probability of order $g^2$. 
It can carry one unit of angular momentum, allowing the fermion to return in a higher partial wave without exciting the rotor. 
In a Weyl doublet the incoming $j=0$ field has charge $-g/2$, the outgoing field $+g/2$. 
The higher wave can bring the incoming component back. 
A detector selecting only the outgoing component misses this process even when it counts antifermions as well as fermions.

For example, in an initially empty band of transverse dipole modes with $\omega_-<\omega<\omega_+\ll E$, the probability of return with more than $E/2$ contains the term
\begin{equation}
 \frac{3g^2}{32\pi^2}\log\frac{\omega_+}{\omega_-}.
 \label{eqn 7-10}
\end{equation}
The amplitude for this return without the photon vanishes. 
No virtual correction to that amplitude can cancel the term at this order (Appendix~\ref{app-U.2}).

A background moves a minimum only insofar as it varies across the energy interval. 
I keep the preparation and collection distances fixed in wavelengths, writing $X=ER$ for a flight distance $R$. 
I turn off the coupling to electromagnetic fluctuations smoothly beyond $R$ so the prepared and measured states are free. 
I take weak coupling first at fixed large $X$ and fixed $E/E_c$, then let $X$ increase without bound. 
This order matters for a charged massless particle. 
A photon omitted by the calorimeter changes its reading even at arbitrarily small opening angle.

At fixed coupling the perturbative sum over photon multipoles diverges collinearly as the flight distance goes to infinity in homogeneous vacuum. 
Summing over final photons leaves the incident angular coherence sensitive to the preparation of the radiation field (Appendix~\ref{app-X}).

Select the outgoing $j=0$ field or collect its doublet component over all angles. 
The incoming radiative loss multiplies a probability difference which already vanishes quadratically at the fixed point. 
On the way out, particle--hole conjugation equates the two energy distributions there. 
The linear correction in $E/\Gamma$ translates each flavor in time and does not change the integrated emission probabilities. 
Thus the radiative term of order $g^2$ and its first derivative at the fixed point vanish. This cancellation holds for every smooth choice of the outer coupling. In the massless theory at fixed $X$ it also removes the running of that term which could produce a logarithm at order $g^4$. Appendix~\ref{app-W} checks the allowed core operators and the soft and collinear limits.

I average over a narrow interval of thresholds through both limits and then shrink the interval to zero, as specified in Appendix~\ref{app-W}. 
In either measurement the leading weak-coupling prediction is
\begin{equation}
 \frac{E_{\min}(1/2)}{E_c}\longrightarrow\frac{35}{24},
 \qquad
 \frac{E_{\min}(3/4)}{E_c}\longrightarrow\frac{35}{26}.
 \label{eqn 7-11}
\end{equation}
Their ratio is $13/12$. 
This prediction concerns the location.
 The value of the probability difference there can depend on finite terms of order $g^4$, which I do not calculate.

Now collect both components. 
The order-$g^2$ return probability is positive. 
Its running adds a positive slope of order $g^4\log^2 X$ to the difference as a function of $\log E$. 
At sufficiently large $X$ this removes both minima from the limiting energy dependence of the probability difference. 
Even accepting just the returning dipole multiplet eventually suffices. Keeping the launch distance fixed while varying $E$ can give a larger effect still. Appendix~\ref{app-X} calculates both cases.

For $z=E/E_c$ the energy-dependent terms in the combined difference, in units of $(\pi\lambda/2)^2$, are $ K_2(h)z^2-2M_h(X)z+H_h(X)\log z$ . 
Here $K_2(h)=\int_0^1 u^2W_h(u)\,\dd u$ and $M_h(X)$ tends to $\int_0^1 uW_h(u)\,\dd u$ at large $X$. 
For either selection of the outgoing field $H_h$ vanishes. 
Collecting both components gives $H_h=\log^2X/(3\pi^2)+O(\log X)$. 
When $2K_2 H_h>M_h^2$ the limiting curve increases throughout the scan. 
A second difference in $\log E$ removes the last term at fixed $X$. 
Holding $R$ fixed instead makes $X$ vary with energy and invalidates this subtraction.

Record whether the returning component of flavor 1 alone carried more than $hE$. 
If it did, the outcome of both flavor cuts is already known. 
Removing these events restores the two minima to leading order at fixed $X$ in the weak-coupling limit. 
This test requires neither a count of the photons nor a decision about which fermion radiated each photon. 
Even without that record of the returning component one can still look for the interference. 
For each threshold $h$ keep $X$ fixed and form the second difference
\begin{equation}
 D_{\rm all}(h,c^2E)-2D_{\rm all}(h,cE)+D_{\rm all}(h,E),\qquad c>1 ,
 \label{eqn 7-12}
\end{equation}
where $D_{\rm all}$ uses both components. 
This cancels a constant and a term proportional to $\log E$. 
The positive zero for $h=1/2$ divided by that for $h=3/4$ tends to $13/12$ in the same ordered limit, even when neither original curve has a minimum (Appendix~\ref{app-X}).

The source itself can radiate even without an incoming fermion. 
For a smooth uniform switch of duration $\epsilon$ in volume $V$, the mean work in transverse photons is of order $g^4V/\epsilon^4$ (Appendix~\ref{app-U}). 
This is a separate limitation on the use of a uniform switch to infer the response of the core.

The two limits used in this section answer different questions. 
At fixed times, radii and resolved frequencies the pointlike weak-coupling limit of Appendix~\ref{app-U} recovers the fermion--rotor response. 
Terms of order $\lambda|\log(\omega r_0)|$ prevent extrapolating that agreement to arbitrarily long times. 
At fixed positive coupling even the spherical theory distinguishes a collision, a change of $\theta$ and a charged transfer. 
In the scan near $E_c$ the apparatus grows as the coupling decreases. 
Transverse radiation then tests which particles the calorimeters collect. 
Neither limit prepares a bare asymptotic charged partial wave in an infinite interacting vacuum.

For a prescribed sudden switch the mean number of quanta in each mode determines both the loss of coherence between switched and unswitched histories and the distribution of their radiated energy. 
In the first experiment one takes the overlap of the two displacements. 
In the second one weights each emitted quantum by its energy in the characteristic function. 
The same distinction arises in soft quantum electrodynamics~\cite{ReySoft,ReyHorizon, ReyEdge}. 
A charged spectrometer changes the displacement itself, and a collision further imposes a sharp total energy.

\section{Discussion}
\label{sec-8}

Massless fermions in infinite volume dissolve the discrete electric levels of a dyon into a continuum~\cite{CallanDyons,CallanDynamics}, yet the outgoing fermions in monopole scattering still suffice to reconstruct the full spectrum of a sudden discharge.
The reappearance of a discrete line does not imply a stable excited dyon.
Placing the compensating charge at a finite radius suppresses arbitrarily long waves without lifting their energies, leaving a finite zero-temperature ground-state overlap at the work threshold even though the excited dyon still decays.

The energy spectrum does not fix the fermion content of the final state.
Raising the core charge by one unit as the incoming fermion arrives makes Mahan interference cancel Anderson orthogonality at every frequency, giving the same normalized energy spectrum as an unshifted collision even though in four channels the outgoing state no longer contains infinitely many soft fermion-antifermion pairs.
At a common resolved energy in the remaining flavors, no flavor-preserving measurement distinguishes a collision from a pure discharge.
Only the probability of finding that energy differs.
Restoring the long-range electric field breaks this equivalence.
Interference between the Coulomb phase and the core-charging phase produces two minima whose positions determine $\Gamma$ at known coupling, in a ratio $13/12$ independent of both the coupling and the moment of inertia.
In the ordered weak-coupling limit, both minima survive transverse radiation if the detector selects the outgoing doublet component.

Because the same gauge coupling $g$ sets both the BPS dyon width and transverse photon emission, soft-photon dephasing and angular-momentum loss out of the incoming massless $j=0$ wave cannot be neglected at fixed coupling~\cite{ReyAngular}.
Standard dressed Fock spaces fail for massless charges, and tracing inclusively over final photons destroys the angular coherence needed to reach the monopole core.
Without an outer radius, a fixed-coupling scattering theory requires radiation-dressed wave packets or coarse-grained asymptotic detector algebras.
Whether the Coulomb interference minima and their $13/12$ ratio survive in physical massless scattering depends on how strongly the incoming photon density matrix dephases the $j=0$ amplitude.

A spherical shift of the core cannot cancel the directional radiation cloud by the pointlike Mahan-Anderson mechanism.
Four-dimensional scattering instead requires frequency-shell coarse graining and a continuous infraparticle edge~\cite{ReySoft,ReyEdge}. 
Standard infraparticle constructions assume a hard interaction much shorter than the infrared time scale, which fails for a discharging dyon.
Its decaying charge leaves the leading transverse $1/\omega$ soft factor intact, but radial Coulomb backreaction turns the rotor pole into an $\omega^{2\nu}$ branch cut with no finite relaxation time, keeping arbitrarily soft modes coupled to the power-law response.
Gauss's law also ties the infrared exponent to the compensating field and the detector algebra, as outside a charged horizon~\cite{ReyHorizon}.
Extending the infraparticle algebra to sources with power-law relaxation requires isolating the monopole's retarded electric response from the preparation of its long-range field in a gauge-invariant way, and determining which exterior observables suffice to reconstruct a decaying charge.

I have treated a unit-charge monopole with the core frozen except for its abelian electric rotation.
In a non-abelian gauge theory with unbroken color, the electric degrees of freedom no longer commute and colored incoming states violate Bloch-Nordsieck cancellation even in perturbation theory, while higher-charge monopoles carry internal moduli that couple to core excitations.
As the incident energy approaches the inverse core size, catalysis crosses over into direct charge deposition and dynamical backreaction on the gauge and Higgs fields.
No real-time calculation of this crossover exists for a non-abelian monopole, and whether a discharge can still be reconstructed in the presence of non-abelian soft radiation is unknown.
With massive fermions or a non-abelian core, multiparticle evolution becomes a real-time fermion many-body problem for which complexity theory indicates a fault-tolerant quantum speedup~\cite{ReyQC}.

A bulk mass gap removes the massless continuum, but neither the anomaly nor the gap forces electric charge to stay trapped on the dyon or to emerge in ordinary particles created by local fields.
In the sixteen-channel model of Appendices~\ref{app-Y} and~\ref{app-Z}, confining the global twist leaves a carrier of the same charge with zero string tension.
Below threshold its light kink reflects with unit probability, even as its local fermion pole residue vanishes in the scaling limit.
The four-dimensional gauge Lagrangian does not generate the radial quartic pinning operators used in that example.
For a grand-unified monopole the difficulty arises at the QCD confinement radius.
The vacuum screens chromomagnetic flux at the same scale $r\sim\Lambda_{\rm QCD}^{-1}$ that sets the size of an incoming proton, so both scale separation and the $s$-wave reduction fail at order unity where the inner $j=0$ quark modes meet localized three-dimensional color-singlet states.
\section*{Acknowledgment}
This paper is the culmination of work developed intermittently over four decades. I thank Ian Affleck, Curt Callan, John Cardy, Kevin Fossez, Akira Furusaki, Valery Khoze, Hyunwoo Lee, Joe Polchinski, Bunji Sakita and He-Shan Song for discussions and feedbacks at various stages during this period. I acknowledge that this research was in part undertaken at and financially supported by the Mainz Institute for Theoretical Physics (MITP, Germany), the CERN (CERN, Switzerland), the Munich Institute for Astro, Particle and Bio Physics (MIAPBP, Germany), and the Fields Institute
for Research in Mathematical Sciences (FIRMS, Canada).
This work was also supported by the National Research
Foundation of Korea (NRF), Grant No. RS-2021-NR060112.

\section*{AI Statement}
I used ChatGPT 5.5 for generating Python codes, numerical checks, illustrations and plots.

\appendix
\section*{Appendices}\label{app:guide}
\pdfbookmark[1]{Guide to the appendices}{appguide}
\noindent Each section number leads back to the physical question. The page number leads to the derivation.
\par\smallskip
\begingroup\small
\setlength{\parskip}{0pt}
\newcommand{\entry}[3]{\noindent\hyperref[#1]{\makebox[1.7em][l]{\ref*{#1}}#2}\nobreak\dotfill\makebox[3.6em][r]{\hyperref[#3]{\S\ref*{#3}}}\makebox[3em][r]{\hyperref[#1]{\pageref*{#1}}}\par}
\entry{app-A}{Monopole charge and the Ward identities}{sec-2}
\entry{app-B}{A reflecting spherical cavity}{sec-2}
\entry{app-C}{The coupled state and the response of the core}{sec-6}
\entry{app-D}{The charge-insertion spectrum}{sec-3}
\entry{app-E}{Inclusive spectra and threshold exponents}{sec-3}
\entry{app-F}{The energy cost of a topological winding}{sec-3}
\entry{app-G}{Fixed-energy flavor calorimetry}{sec-4}
\entry{app-H}{Outgoing fermion spectra and pair multiplicity}{sec-5}
\entry{app-I}{Fermion counting and charge sectors}{sec-5}
\entry{app-J}{The charge lattice, boundary entropy and scattering phase}{sec-5}
\entry{app-K}{Lorentzian pulses}{sec-5}
\entry{app-L}{Correlations between successive pulses}{sec-6}
\entry{app-M}{Reading the lifetime of the dyon}{sec-6}
\entry{app-N}{Dyon discharge at finite temperature}{sec-6.2}
\entry{app-O}{Charge fluctuations and heat transport}{sec-6.2}
\entry{app-P}{Coulomb propagation in spherical symmetry}{sec-7}
\entry{app-Q}{The Coulomb interference minimum}{sec-7}
\entry{app-R}{Electric matching and topological sources in four dimensions}{sec-7}
\entry{app-S}{Finite-sphere work line, flavor sharing and thermal melting}{sec-7}
\entry{app-T}{Charged detectors and the finite-Coulomb correlator}{sec-7}
\entry{app-U}{Weak-coupling observables and unobserved radiation}{sec-7}
\entry{app-V}{The electric response of a smooth BPS core}{sec-7}
\entry{app-W}{Matching the energy dependence of the two cuts}{sec-7}
\entry{app-X}{Collecting the returning fermion}{sec-7}
\entry{app-Y}{Gapped charge sectors and bulk relevance}{sec-8}
\entry{app-Z}{One light kink and its reflection at the core}{sec-8}
\endgroup

\clearpage
\medskip
\noindent\textbf{Which measurements agree?}\par
\smallskip
{\small
\noindent\begin{tabular}{@{}p{.23\linewidth}@{\hspace{.02\linewidth}}p{.59\linewidth}@{\hspace{.02\linewidth}}p{.14\linewidth}@{}}
\toprule
Measurement & Physical distinction & Derivation\\
\midrule
Integrated charge & The anomaly fixes the mean. Each transfer into an orbital changes its occupation by an integer. & \ref{app-A}, \ref{app-I}, \ref{app-J}\\[2pt]
\raggedright Collision and discharge & The other flavors agree at fixed subtotal. Coulomb propagation changes the weight of a source relative to a collision. & \ref{app-E}, \ref{app-G}, \ref{app-P}\\[2pt]
A pulse and a clock & Residual charge lowers the energy cost. A missing cycle isolates the decay rate if the response has one pole. & \ref{app-F}, \ref{app-L}, \ref{app-M}, \ref{app-P}\\[2pt]
Heat and charge noise & The scattering phase fixes both in the thermal rotor model. A prepared beam changes the noise. The Coulomb field changes the response. & \ref{app-J}, \ref{app-N}, \ref{app-O.2}, \ref{app-P}\\[2pt]
Escape of charge & A wall returns the pulse. A bulk gap tests whether the outgoing twist joins distinct vacua. & \ref{app-B}, \ref{app-Y}, \ref{app-Z}\\[2pt]
\raggedright Switch and charged transfer & The shell can retain a ground-state line. Neutral flavor modes remove it from the fermion spectrum. & \ref{app-S}, \ref{app-T}\\[2pt]
Two energy cuts & The Coulomb phase displaces the minima. A photon opens a return channel whose running can erase them. & \ref{app-Q.4}, \ref{app-U}--\ref{app-X}\\
\bottomrule
\end{tabular}}

\section{Monopole charge and the Ward identities}
\label{app-A}

 Here I show the inertia and the torque in Eq.~\eqref{eqn 2-3} have different origins. 
The gauge zero mode fixes the former, the chiral anomaly the latter. 
In the conventions of Section~\ref{sec-2}, $[\psi_j,J_j,\alpha,I,\eta]=(1/2,1,0,-1,0)$. 
A Weyl fermion of magnetic pairing $n\ne0$ has
\begin{equation}
 j_{\min}=\frac{|n|-1}{2},\qquad 2j_{\min}+1=|n|.
 \label{eqn A-1}
\end{equation}
Chirality and $\sgn n$ fix the radial direction~\cite{Kazama,vanBeest}. 
The gauge embedding determines the representations and anomalies. 
The regulated Ward identity fixes the normalization of the charges $q_j$ in $\qb$. 
Only the unbroken $U(1)$ rotates here.~\footnote{Noncommuting rotors require another algebra~\cite{KoundourosTong}.}

On $L^2(S^1)$ the isolated rotor has $\Pi_\alpha=-i\partial_\alpha$, $[\Pi_\alpha,T]=T$ for $T=e^{i\alpha}$. 
Removing the matching phase induces $-\dot\alpha\mathcal A_F$~\cite{GengWang}, fixing the sign in
\begin{equation}
 Q_e=I\dot\alpha=\Pi_\alpha+\mathcal A_F-\frac\theta{2\pi},
 \qquad H_R=\frac{(\Pi_\alpha+\mathcal A_F-\theta/2\pi)^2}{2I}.
 \label{eqn A-3}
\end{equation}
The choice of frame fixes $\mathcal A_F$ and its vacuum subtraction. 
Joint boundary conditions determine the compact momentum lattice. 
Even at fixed total momentum $P$ in the cavity, current through a small sphere changes $p=Q_e+\theta/(2\pi)$. 
Hence $Q_e$ fluctuates~\cite{Yoneya,KazamaSen} and a local probe must retain the density in Eq.~\eqref{eqn A-3}.

To derive this coupling in four dimensions, consider a smooth unit monopole in $SU(2)$ Yang-Mills-Higgs theory broken to $U(1)$, with $N$ massless left-handed doublets, $N$ even~\cite{TomboulisWoo,WittenAnomaly}. 
Absorb $g$ in the gauge and adjoint Higgs fields, with $D_\mu=\partial_\mu-iA_\mu$, $\tr(T^aT^b)=\delta^{ab}/2$, $|\Phi_\infty|=m_W$. 
For the orientation $\oint_{S^2_\infty}\Omega^a B_i^a\dd S_i=-4\pi$ of Section~\ref{sec-2}, the Lagrangian reads
\begin{equation}
 {\cal L}_4={}\frac{1}{g^2} \left[-\frac14 F_{\mu\nu}^aF^{a\mu\nu}
 +\frac12(D_\mu\Phi)^a(D^\mu\Phi)^a-V(\Phi)\right]
 +\sum_j i\Psi_j^\dagger\bar\sigma^\mu D_\mu\Psi_j
 +\frac{\theta}{8\pi^2} \tr(F\wedge F).
 \label{eqn A-10}
\end{equation}
Fix the center and retain only the rotation $U_\alpha=e^{-i\alpha\Omega(\bm x)}$ of $(A_i^M,\Phi^M)$ through order $\dot\alpha^2$. 
The regular zero mode satisfies
\begin{equation}
 \mathcal G\Omega=0,\qquad \mathcal G=-D_i^2+[\Phi^M,[\Phi^M,\cdot]],\qquad
 \Omega(\infty)=\hat\Phi^M,
 \label{eqn A-11}
\end{equation}
with $D_i$ evaluated on $A_i^M$. 
In the static frame $\Psi_j=U_\alpha\chi_j$, $U_\alpha^\dagger i\partial_tU_\alpha=\dot\alpha\Omega$ and $A_0=\dot\alpha\Omega+a_0$, $a_0(\infty)=0$. 
Gauss's law gives
\begin{equation}
 F_{0i}=-\dot\alpha D_i\Omega-D_i a_0,\qquad
 \mathcal G a_0=-g^2\rho_F,\qquad
 \rho_F^a=\sum_j\chi_j^\dagger T^a\chi_j .
 \label{eqn A-12}
\end{equation}
With $D_0\Phi^M=-i[A_0,\Phi^M]$, integration by parts and Eq.~\eqref{eqn A-11} cancel the mixed $\dot\alpha a_0$ term, leaving inertia
\begin{equation}
 I=\frac{1}{g^2}\int\dd^3x\left[(D_i\Omega)^a(D_i\Omega)^a
 +(-i[\Omega,\Phi^M])^a(-i[\Omega,\Phi^M])^a\right]
 =\frac{1}{g^2}\oint_{S^2_\infty}\dd S_i\,\Omega^a(D_i\Omega)^a .
 \label{eqn A-13}
\end{equation}
The rotating phase therefore generates the dyon electric field~\cite{JuliaZee}. 
In the BPS limit, $D_i\Phi^M=-B_i^M$ and $\Omega=\Phi^M/m_W$. 
Then $[\Omega,\Phi^M]=0$, $F_{0i}=\dot\alpha B_i^M/m_W-D_i a_0$, and $I=4\pi/(g^2m_W)$~\cite{PrasadSommerfield}.

For $B_i^a=\epsilon_{ijk}F_{jk}^a/2$, the Bianchi identity and magnetic flux give
\begin{equation}
 \frac{1}{8\pi^2}\int\dd^3x\,F_{0i}^aB_i^a=\frac{\dot\alpha}{2\pi}.
 \label{eqn A-14}
\end{equation}
Since $\oint a_0^a B_i^a\dd S_i=0$, Eq.~\eqref{eqn A-14} fixes $\theta\dot\alpha/(2\pi)$ even away from the BPS limit~\cite{Witten1979}. 
Eliminating $a_0$ by Eq.~\eqref{eqn A-12} and subtracting the static mass then gives
\begin{align}
 L_{\rm eff}&=\frac I2\dot\alpha^2+\frac{\theta}{2\pi}\dot\alpha
 +\dot\alpha\mathcal C_F+L_F^{(M)}-H_C,\label{eqn A-15}\\
 \mathcal C_F&=\int\dd^3x\,\Omega^a\rho_F^a=-\mathcal A_F,\qquad
 H_C=\frac{g^2}{2}\int\dd^3x\,\dd^3y\,
 \rho_F^a(\bm x)(\mathcal G^{-1})^{ab}_{\bm x,\bm y}\rho_F^b(\bm y).
 \label{eqn A-16}
\end{align}
Here $L_F^{(M)}$ is the fermion Lagrangian in the static spatial background. 
Use the regular inverse $\mathcal G^{-1}$ with zero boundary value at infinity and gauge-covariant point splitting for densities. 
The fermion kinetic term supplies $\dot\alpha\mathcal C_F$, $F\wedge F$ the $\theta$ term. 
As $e^{-2\pi i\Omega}=-1$ on asymptotic doublets, compact gluing acts by fermion parity modulo a gauge transformation trivial at infinity.

The conserved $\Pi_\alpha=I\dot\alpha+\theta/(2\pi)+\mathcal C_F$ absorbs both linear terms. 
In mechanical variables,
\begin{equation}
 H_{\rm eff}
 =\frac{(\Pi_\alpha-\theta/2\pi-\mathcal C_F)^2}{2I} +H_F^{(M)}+H_C
 =\frac I2\dot\alpha^2+H_F^{(M)}+H_C .
 \label{eqn A-17}
\end{equation}
Thus $\mathcal A_F=-\mathcal C_F$ in Eq.~\eqref{eqn A-3}. The connection transfers energy without storing it, and total energy is conserved at fixed $\theta$. 
By Green's identity for $\mathcal G\Omega=0$ and $\mathcal G a_0=-g^2\rho_F$, $g^{-2}\oint\Omega^a(D_i a_0)^a\dd S_i=\mathcal C_F$. The flux therefore differs from the conserved momentum by the topological shift (Section~\ref{sec-2}),
\begin{equation}
 Q_\infty=-\frac{1}{g^2}\oint_{S^2_\infty}\dd S_i\,\Omega^aF_{0i}^a
 =I\dot\alpha+\mathcal C_F=\Pi_\alpha-\frac\theta{2\pi} .
 \label{eqn A-18}
\end{equation}
At BPS limit, a thin shell of charge $-Q_s$ at radius $R$ gives $\mathcal C_F=-Q_s[\coth(m_WR)-(m_WR)^{-1}]$. 
In the neutral sector at $\theta=0$, $Q_e=-\mathcal C_F\to Q_s$ for $m_WR\gg1$. 
The flux $Q_{\rm enc}(r)$ includes both shell and zero mode~\cite{KazamaSen,Yoneya}. 
So $g^2\int\dd r\,Q_{\rm enc}^2/(8\pi r^2)$ already counts the rotor field.

Below the inverse core size, Section~\ref{sec-2} keeps the matched inertia and drops exterior Coulomb propagation and other gauge and Higgs modes;. Ground-state and thermal experiments differ only in preparation. 
In this reduced radial description, the charged boson has action density $\eta(\dot X^2-X^{\prime 2})/2$ on the half-line. 
Write $X(r,t)=X_{\inb}(t+r)+X_{\outb}(t-r)$ with $X(0,t)=\alpha(t)$. 
The boundary force is
\begin{equation}
 I\ddot\alpha+\frac{\dot\theta}{2\pi}=\eta\partial_r X(0,t)
 =-\eta\dot\alpha+2\eta\dot X_{\inb},\qquad
 2\eta\dot X_{\inb}=-\qb\cdot\Jb^{\inb} .
 \label{eqn A-19}
\end{equation}
With no incident wave $X(r,t)=\alpha(t-r)$ radiates $\eta\dot\alpha^2$. 
Quantum mechanically the coupled state also fixes the mixed incoming-current contribution.

For a monopole of flux $-4\pi M$ with a single collective angle the topological term becomes $L_\theta=M\theta\dot\alpha/(2\pi)$~\cite{Witten1979}. 
Reversing $M$ reverses radial chirality~\cite{BrennanHigher}. 
By Eq.~\eqref{eqn A-1} each weight contributes $|Mn_a|$ harmonics of unchanged charge $q_a$ to $\qb_M$. 
For one common phase,
\begin{align}
 Q_M^2&=\qb_M^T\qb_M,\qquad
 \eta_M=\frac{Q_M^2}{4\pi},\qquad
 \Gamma_M=\frac{\eta_M}{I_M},\qquad
 p_M=I_M\dot\alpha+\frac{M\theta}{2\pi},\nonumber\\
 & I_M\ddot\alpha +\eta_M\dot\alpha
 =-\qb_M\cdot\Jb^{\inb}-\frac{M\dot\theta}{2\pi},\qquad
 T^{Mk}H_\theta T^{-Mk}=H_{\theta+2\pi k}.
 \label{eqn A-20}
\end{align}
For a single rotor at the origin and fixed $p_M$ a sudden $2\pi k$ winding changes $p_M-M\theta/(2\pi)$ by $-Mk$, preparing $T^{-Mk}|\Omega\rangle$ in the original Hamiltonian, $T=e^{i\alpha}$. 
A direct $T^\ell$ adds $\ell$ for any $M$. 
The indices are $4M^2k^2/Q_M^2$ and $4\ell^2/Q_M^2$, respectively. 
In particular, for $M>0$ each fundamental doublet contributes $M$ identical channels, so $Q_M^2=MN$, $\eta_M=MN/(4\pi)$. 
In the BPS case Eq.~\eqref{eqn A-13} gives $I_M=4\pi M/(g^2m_W)$ and $\Gamma_M=Ng^2m_W/(16\pi^2)$. 
With free propagation the same pointlike formulas apply, giving $\langle\Nb^{\outb}\rangle=-2Mk\qb_M/Q_M^2$ for a winding in vacuum. 
Relative moduli and core mixing~\cite{BrennanHigher} require fresh lattice, scattering, Coulomb and pinning analyses.

Returning to the radial fermion--rotor model, to relate the fermion current to the torque on the rotor first take $a_x=\alpha(t)\delta(x)$, so that $f_{tx}=\dot\alpha\delta(x)$. 
Fold the outgoing right mover and incoming left mover onto $r>0$. Then $j_{A,j}^0=j_{V,j}^r=J_j^{\outb}-J_j^{\inb}$ and $j_{A,j}^r=j_{V,j}^0=J_j^{\outb}+J_j^{\inb}$. 
At the core $2\pi j_{A,j}^0=\partial_t(\phi_j^{\outb} - \phi_j^{\inb})=q_j\dot\alpha$, whereas $\dot p=-\qb\cdot\bm j_A^r/2$. 
The bosons carry all axial polarization. 
The phase $2\delta_j=q_j\alpha$ of the creation field accounts for the mean transfer $\Delta\delta_j/\pi$.

In Eq.~\eqref{eqn 2-2} take $h_a$ even, $\int h_a\dd x=1$, $f_a(x)=\int_{-\infty}^xh_a(y)\dd y-1/2$. 
Denote the bare inertia by $I_a$, its low-frequency value by $I$. 
Covariant point splitting gives
\begin{equation}
 (\partial_t+\partial_x)J_j(t,x)
 =\frac{q_j}{2\pi}\dot\alpha(t)h_a(x).
 \label{eqn B-3}
\end{equation}
Electric shift symmetry requires $\Sigma_R(0)=0$ so constant holonomy feels no force. 
See Ref.~\cite{LoladzeOkuiTong} for the current prescription and Appendix A of Ref.~\cite{GengWang} for rotor quantization. 
Integration along an incoming characteristic yields
\begin{align}
 J_j(t,x)&=J_j^{\inb}(t-x)+\frac{q_j}{2\pi}
 \int_{-\infty}^x\dd y\,h_a(y)\dot\alpha(t-x+y),
 \label{eqn B-5}\\
 I_a\ddot\alpha(t)&=-\sum_jq_j\int\dd x\,h_a(x)J_j(t,x)
                         -\frac{\dot\theta(t)}{2\pi}.
 \label{eqn B-6}
\end{align}
These equations conserve
\begin{equation}
 G=p+\sum_jq_j\int\dd x\,f_aJ_j,\qquad p=I_a\dot\alpha+\frac\theta{2\pi}.
 \label{eqn B-7}
\end{equation}
Integration by parts gives $\sum_jq_j\int h_aJ_j$. 
The anomalous term vanishes as $\int f_ah_a= [f_a^2]_{-\infty}^{\infty}/2$ $=0$.
A finite slice retains its endpoint flux. 
For $a\to0$, $f_a\to \sgn x/2$, so $G=p+\sum_jq_j/2\cdot$ $(\int_0^\infty-\int_{-\infty}^0)J_j\dd x$. 
Bulk continuity gives Eq.~\eqref{eqn 2-3} and the endpoint term of Eq.~\eqref{eqn 2-6}. 
Expanding the two chiral stress tensors with the same point splitting gives the anticommutator in Eq.~\eqref{eqn 2-8}. 
At fixed $\theta$ this flux cancels $\dot H_R=\{\dot\alpha,\dot p\}/2$. 
Varying $\theta$ supplies power $-\dot\theta Q_e/(2\pi I)$.

Under $\alpha\mapsto\alpha-\epsilon$, $\psi_j\mapsto e^{iq_j\epsilon f_a}\psi_j$, incoming and outgoing charges are $\mp q_j/2$. 
The frame coupling $-\dot\alpha\mathcal A_F$ gives
\begin{equation}
 \Pi_\alpha=I_a\dot\alpha+\frac\theta{2\pi}-\mathcal A_F,
 \qquad [\Pi_\alpha,e^{ik\alpha}]=ke^{ik\alpha}.
 \label{eqn B-8}
\end{equation}
The large frame transformation fixes the momentum lattice with the fermion spin sector~\cite{GengWang}.
Substitution into the rotor equation gives
\begin{align}
 C_a(s)&=\int\dd x\,h_a(x+s)h_a(x),\qquad
 \xi_a(t)=-\sum_jq_j\int\dd x\,h_a(x)J_j^{\inb}(t-x),
 \label{eqn B-9}\\
 I_a\ddot\alpha(t)&+2\eta\int_0^\infty\dd s\,C_a(s)\dot\alpha(t-s)
 =\xi_a(t)-\frac{\dot\theta(t)}{2\pi}.
 \label{eqn B-10}
\end{align}
I define the 'causal kernel' by
\begin{equation}
 \gamma_a^R(\omega)=2\eta\int_0^\infty\dd s\,C_a(s)e^{i\omega s},
 \qquad D_R=-I_a\omega^2-i\omega\gamma_a^R.
 \label{eqn B-11}
\end{equation}
Evenness of $C_a$ with $\int C_a\dd s=1$ gives
\begin{equation}
 \gamma_a^R(0)=\eta,\qquad
 \Re\gamma_a^R(\omega)=\eta|\widetilde h_a(\omega)|^2\geq0,
 \qquad \widetilde h_a(\omega)=\int\dd x\,e^{i\omega x}h_a(x).
 \label{eqn B-12}
\end{equation}
For $h_a=e^{-x^2/(2a^2)}/(\sqrt{2\pi}a)$, $\widetilde h_a=e^{-a^2\omega^2/2}$ and
\begin{equation}
 C_a(s)=\frac{e^{-s^2/(4a^2)}}{2\sqrt\pi a},\qquad
 \gamma_a^R(\omega)=\eta e^{-a^2\omega^2}[1+i\operatorname{erfi}(a\omega)],
 \label{eqn B -13}
\end{equation}
where $\operatorname{erfi}(z)=2\pi^{-1/2}\int_0^ze^{u^2}\dd u$. 
Its absorptive weight has support at every finite $\omega>0$.
Expanding at $a|\omega|\ll1$ gives
\begin{equation}
 D_R=-i\eta\omega-\left(I_a-\frac{2\eta a}{\sqrt\pi}\right)\omega^2
        +O(\eta a^2\omega^3).
        \label{eqn B-14}
\end{equation}
Hence $I=I_a-2\eta a/\sqrt\pi$ for either preparation.

The current algebra fixes the force commutator, and Kubo-Martin-Schwinger (KMS) fixes its thermal symmetric part:
\begin{equation}
 \rho_{\xi_a}(\omega):=\int\dd t\,e^{i\omega t}\av{[\xi_a(t),\xi_a(0)]}
 =2\omega\Re\gamma_a^R(\omega),
\qquad
 N_a(\omega)=\tfrac12\coth(\beta_b\omega/2)\rho_{\xi_a}(\omega).
 \label{eqn B-16}
\end{equation}
The same profile regulates both spectra, while causality fixes the dispersive part. 
The asymptotic current is
\begin{equation}
 \Jb^{\outb}=\Jb^{\inb}
 -\frac{i\omega}{2\pi}\qb\widetilde h_a(\omega)\alpha(\omega).
 \label{eqn B-17}
\end{equation}
Zero applied torque gives $\alpha=-D_R^{-1}\widetilde h_a\qb\cdot\Jb^{\inb}$. 
Since $D_A-D_R=2i\omega\Re\gamma_a^R$,
\begin{equation}
 S(\omega)=P_\perp+\frac{D_A}{D_R}P_c,
 \qquad P_c=\frac{\qb\qb^T}{Q^2},\quad P_\perp=1-P_c, 
 \qquad
 2\Im\chi^R_{\alpha\alpha}
 =|\chi^R_{\alpha\alpha}|^2\rho_{\xi_a}.
 \label{eqn B-18}
\end{equation}
At real $\omega$, $D_A=D_R^*$ implies unitarity. 
The radial modes exhaust the absorption, with $\chi^R=D_R^{-1}$. 
At fixed $I,\omega$ the point limit gives Eq.~\eqref{eqn 2-5}, and only $\omega/\Gamma\to0$ gives $R$. 
In particular, 
\begin{equation}
 \alpha(\omega)=-\frac{2\qb\cdot\phib^{\inb}(\omega)}{Q^2(1-i\omega/\Gamma)},\qquad
 |S_{ij}|^2=\frac{4q_i^2q_j^2}{Q^4[1+(\omega/\Gamma)^2]},\quad i\ne j .
 \label{eq:point-channels}
\end{equation}
A common displacement from $\theta$ preserves coherent-state overlaps, as does the unitary scattering. 
A detector traces over the channels it misses.

\section{A reflecting spherical cavity}
\label{app-B}

The equilibrium charge variance depends on the cavity modes from the outset. 
The mean response to a kick first registers the wall at $t=2L$. 
With $X(0,t)=\alpha(t)$ and constant $\theta$, take
\begin{equation}
 S=\frac I2\int\dd t\,\dot\alpha^2
 +\frac\eta2\int\dd t\int_0^L\dd r\,
 [\dot X^2-(\partial_rX)^2]
 +\frac\theta{2\pi}\int\dd t\,\dot\alpha.
 \label{eqn T-1}
\end{equation}
Variation gives $(\partial_t^2-\partial_r^2)X=0$, $I\ddot\alpha=\eta\partial_rX(0,t)$ and $\partial_r X(L,t)=0$. 
The wall forbids current but permits charge. 
A joint shift of $X,\alpha$ conserves
\begin{equation}
 P=I\dot\alpha+\eta\int_0^Ldr\,\dot X+\frac\theta{2\pi},\qquad
 \dot P=\eta\partial_rX(L,t)=0.
 \label{eqn T-7}
\end{equation}
The total charge is $P-\theta/(2\pi)$. 
The joint boundary phase $e^{2\pi i\sigma}$ selects $P\in\mathbb Z+\sigma$ at fixed neutral labels~\cite{GengWang}, periodic at $\sigma=0$ and tied to spin structure for unit charges. 
Substituting $X(r,\omega)=\alpha(\omega)\cosh[|\omega|(L-r)]/\cosh(|\omega|L)$ gives
\begin{equation}
 K_E^{(L)}=I\omega^2+\eta|\omega|\tanh(|\omega|L)
 =I_L\omega^2-\tfrac13\eta L^3\omega^4+O(\eta\omega^6L^5),\qquad I_L=I+\eta L.
 \label{eqn T-3}
\end{equation}
Uniform rotation at speed $\Omega$ has energy $I_L\Omega^2/2$ and charge $I_L\Omega$. 
Remaining modes obey~\cite{GengWang}
\begin{equation}
 u_n(r)=\frac{\cos[\omega_n(L-r)]}{\cos(\omega_nL)},\qquad
 \omega_nL+\arctan(\omega_n/\Gamma)=n\pi,\quad n\geq1.
 \label{eqn T-10}
\end{equation}
Integration by parts gives orthogonality in
\begin{equation}
 (u,v)_L=Iu(0)v(0)+\eta\int_0^Ldr\,uv,
 \qquad M_0=I_L,\qquad
 M_n=\frac12\left[I+\eta L\left(1+\frac{\omega_n^2}{\Gamma^2}\right)\right].
 \label{eqn T-11}
\end{equation}
Here $u_0=1$. 
The integral uses $\int_0^L u_n^2dr=(L/2)\sec^2(\omega_nL)+\tan(\omega_nL)/(2\omega_n)$. 
Expand $X=a_0+\sum_{n\geq1}a_nu_n$. 
With $p_n$ conjugate to $a_n$ and $\pi_n=p_n-\theta/(2\pi)$, the Hamiltonian is
\begin{equation}
 H_L=\frac{(P-\theta/2\pi)^2}{2I_L}
 +\sum_{n\geq1}\left[\frac{\pi_n^2}{2M_n}
 +\frac{M_n\omega_n^2a_n^2}{2}\right].
 \label{eqn T-12}
\end{equation}
The oscillator shifts are unitary for constant $\theta$. The compact mode retains its angle dependence. Even at fixed $P$, $Q_e=I[(P-\theta/2\pi)/I_L+\sum_{n\ge1}\pi_n/M_n]$ fluctuates.

At fixed $P$, $\Delta_T\langle\pi_n^2\rangle=M_n\omega_n n_T(\omega_n)$ assigns fraction $I/(2M_n)$ of each thermal excitation to the rotor. 
Differentiating Eq.~\eqref{eqn T-10} gives
\begin{equation}
 \frac{dn}{d\omega}=\frac1\pi\left[L+\frac\Gamma{\Gamma^2+\omega^2}\right],
 \qquad \frac{dn}{d\omega}\frac{k^2}{2M(\omega)\omega}
 =\frac{\kappa k^2}{\omega[1+\omega^2/\Gamma^2]}.
 \label{eqn T-17}
\end{equation}
Thus $(\dd n/\dd\omega)I/(2M)=\Gamma/[\pi(\Gamma^2+\omega^2)]$ and $(\dd n/\dd\omega)(1-I/(2M))=L/\pi$. 
At finite $L$ the shifted frequencies enter discrete sums. 
Only in the continuum does the bulk recover its $I=0$ energy, leaving the phase-shift excess of Appendix~\ref{app-J} entirely in rotation (Section~\ref{sec-6.2}).

For a zero-temperature kick at $\theta=0$, apply $T^k$ to the neutral ground state with external compensation. 
Charge conjugation equates the spectra for $\pm k$ (Section~\ref{sec-3}). 
Each momentum shifts by $k$, giving coherent occupations of mean $\lambda_n=k^2/(2M_n\omega_n)$ and
\begin{equation}
 C_{k,L}(t)=\langle0|T^{-k}(t)T^k(0)|0\rangle
 =\exp\left[-\frac{ik^2t}{2I_L}
 +\sum_{n\geq1}\lambda_n(e^{-i\omega_nt}-1)\right].
 \label{eqn T-14}
\end{equation}
Expanding the exponential gives
\begin{equation}
 P_{k,L}(E)=Z_k(L)\sum_{\{m_n\geq0\}}
 \prod_n\frac{\lambda_n^{m_n}}{m_n!}
 \delta\left(E-\frac{k^2}{2I_L}-\sum_nm_n\omega_n\right),
 \qquad Z_k(L)=e^{-\sum_n\lambda_n}.
 \label{eqn T-15}
\end{equation}
The term with all $m_n=0$ gives the lowest spectral line. 
Since $M_n\omega_n\sim\omega_n^3$, its weight is positive at finite $L$. 
Endpoint completeness gives
\begin{equation}
 \frac1{I_L}+\sum_{n\geq1}\frac1{M_n}=\frac1I,
 \qquad \int dE\,P_{k,L}=1,
 \qquad \langle E\rangle=\frac{k^2}{2I_L}+
 \sum_n\lambda_n\omega_n=\frac{k^2}{2I}.
 \label{eqn T-16}
\end{equation}
Equation~\eqref{eqn T-17} recovers the continuum intensity. 
To extract the line weight, separate the low-frequency harmonic sum. 
With $a=\Gamma L/\pi$,
$\sum_n(2M_n\omega_n)^{-1}=\kappa\sum_{n\ge1}[n(1+n^2/a^2)]^{-1}+o(1)=\kappa[\Re\psi(1+ia)+\gamma_E]+o(1)$.
Indeed the relative shift of $\omega_n$ from $n\pi/L$ is bounded by $1/(\Gamma L)$, as is the relative normalization correction from $I$. 
Hence
\begin{equation}
 Z_k(L)=\left(\frac{\pi e^{-\gamma_E}}{\Gamma L}\right)^{\kappa k^2}
 [1+o(1)],\qquad\Gamma L\to\infty.
 \label{eqn T-19}
\end{equation}
\begin{figure}[htbp]
\centering
\includegraphics[width=0.65\textwidth]{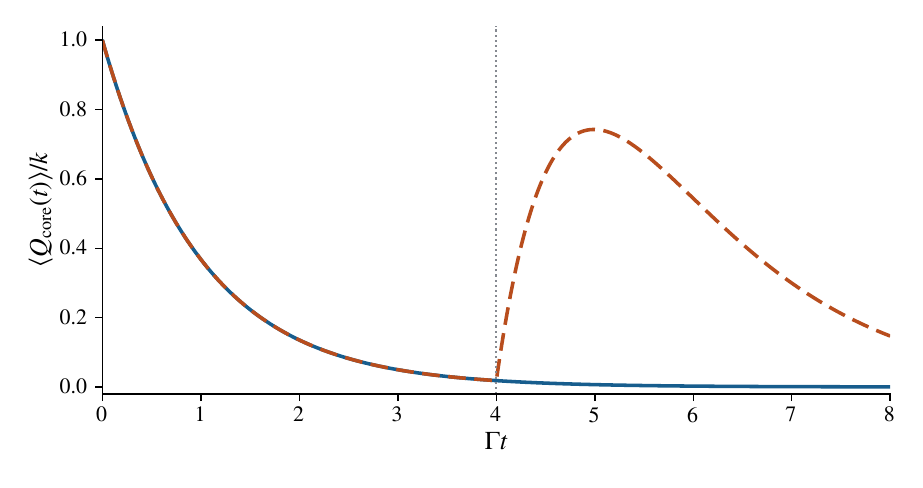}
\caption{
Discharge and first return after a kick $T^k$ to the neutral cavity ground state, $\Gamma L=2$. 
The infinite line (solid blue) and reflecting interval (dashed orange) give identical responses up to $t=2L$ (vertical dotted line). 
The returning pulse then recharges the core. 
Equation~\eqref{eqn T-23} gives both curves through the first return.}
\label{fig-10}
\end{figure}

The kick leaves the initial bulk velocity unchanged. 
The mean charge therefore obeys
\begin{equation}
 R_L(t)\equiv\frac{\langle Q_{\rm core}(t)\rangle}{k}
 =I\left[\frac1{I_L}+\sum_{n\geq1}\frac{\cos\omega_nt}{M_n}\right].
 \label{eqn T-21}
\end{equation}
Completeness gives $R_L(0)=1$. 
Time averaging leaves $kI/I_L$ on the core and $k\eta L/I_L$ in the field. 
In the Laplace transform of the displacement replace $|\omega|$ by $s$ in the Euclidean solution. 
Then $K_E^{(L)}(s)\alpha(s)=k$ and $\widetilde R_L=Is\alpha/k$ give
\begin{equation}
 \widetilde R_L(s)=\frac1{s+\Gamma\tanh(sL)}=\frac1{s+\Gamma}
 +\sum_{m\geq1}\frac{2\Gamma(-1)^{m-1}(s-\Gamma)^{m-1}}
 {(s+\Gamma)^{m+1}}e^{-2mLs}.
 \label{eqn T-22}
\end{equation}
Its inverse transform is
\begin{equation}
 R_L(t)=e^{-\Gamma t}
 +\sum_{m\geq1}\frac{2\Gamma(-1)^{m-1}}m
 u_me^{-\Gamma u_m}L_{m-1}^{(1)}(2\Gamma u_m)\Theta(u_m),
 \quad u_m=t-2mL.
 \label{eqn T-23}
\end{equation}
Only finitely many echoes arrive at finite $t$. 
Over $0<t<4L$ the correction to $e^{-\Gamma t}$ is $2\Gamma u_1 e^{-\Gamma u_1}\Theta(u_1)$, from convolution of the returning exponential with the core response (Fig.~\ref{fig-10}). 
Energy stays in the cavity. 
Retained charge fraction, threshold and line weight all vanish as $L\to\infty$.

\section{The coupled state and the response of the core}
\label{app-C}

The response and noise in Eq.~\eqref{eqn 5-17} measure the commutator and symmetric fluctuations of the same charge. 
For nonzero modes write
\begin{equation}
 \phi_j(t)=\int_0^\infty\frac{\dd\omega}{\sqrt\omega}
 [a_j(\omega)e^{-i\omega t}+a_j^\dagger(\omega)e^{i\omega t}],\qquad
 [a_j(\omega),a_l^\dagger(\omega')]=\delta_{jl}\delta(\omega-\omega').
 \label{eqn C-1}
\end{equation}
With an exponential cutoff $\Lambda$, contraction gives the logarithm of Section~\ref{sec-2} up to a zero-mode constant and $\av{J_j(t)J_l(0)}=\delta_{jl}/[4\pi^2(\Lambda^{-1}+it)^2]$. 
For $\xi=-\qb\cdot\Jb^{\inb}$, removing the cutoff gives the vacuum spectrum $G_\xi^>(\omega)=2\eta\omega\Theta(\omega)$ and the state-independent commutator $\rho_\xi=2\eta\omega$.

At fixed volume and compact weights use $\rho_{\beta_b}=Z_\beta^{-1}e^{-\beta H_{\theta_0}}$, $\beta=\beta_b=T_b^{-1}$, for the variance and $\beta\to\infty$ for insertions and neutral references,
\begin{equation}
 \mathcal Z[\mathcal J_+,\mathcal J_-]
 =Z_\beta^{-1}\Tr[U_{\mathcal J_+}e^{-\beta H_{\theta_0}}U_{\mathcal J_-}^\dagger], \quad
=Z_\beta^{-1}
\!\!\!\! \sum_{\substack{\text{allowed} \\ \text{sectors}}} \int_{\mathcal C_\beta}
 D\alpha\,D\psi^\dagger D\psi\,e^{iS_a[+]-iS_a[-]-S_{a,E}}.
 \label{eqn D-1}
\end{equation}
I include $\theta$ sources and neutral vertex products on both histories. 
I then glue their final angles modulo $2\pi$ and join the initial ones through the Euclidean segment. 
Fermions retain spin structure, frame gluing and winding modes~\cite{GengWang}. 
Euclidean winding $w$ contributes $e^{i\theta_0w}$. 
Integrating the radial fields gives the nonzero-mode preparation kernel
\begin{equation}
 S_{E,\rm osc}^{(2)}=\frac1{2\beta}\sum_{\omega_n\ne0}
 (I\omega_n^2+\eta|\omega_n|)|\alpha_n|^2,
 \quad \omega_n=\frac{2\pi n}{\beta},\quad
 \alpha_n=\int_0^\beta\dd\tau\,e^{i\omega_n\tau}\alpha(\tau).
 \label{eqn D-3}
\end{equation}
Here the pointlike kernel is given on the infinite line. 
For a finite core it becomes $I_a\omega_n^2+|\omega_n|\gamma_a^R(i|\omega_n|)$ (Appendix~\ref{app-A}). 
In a reflecting interval with pointlike core replace $\eta|\omega_n|$ by $\eta|\omega_n|\tanh(|\omega_n|L)$. 
Form observables with compact modes before $L\to\infty$. 
As $\beta\to\infty$, $\beta^{-1}\sum_n\to\int_\omega=\int\dd\omega/(2\pi)$. 
The Ohmic action~\cite{Schmid,CallanThorlacius} gives $\langle[\alpha(\tau)-\alpha(0)]^2\rangle=2\log(\Gamma|\tau|)/(\pi\eta)+O(1)$ at large $|\tau|$, hence $A_k=k^2/(\pi\eta)$ for any positive Ohmic coefficient in the Gaussian theory. 
Here the Ward identity fixes $\eta$.

I write $\alpha_c=(\alpha_++\alpha_-)/2$, $\alpha_\Delta=\alpha_+-\alpha_-$, and likewise for $f=-\dot\theta/(2\pi)$. 
On a lift, integration by parts gives $f\alpha$ and $[\theta\alpha/(2\pi)]$. 
Compact paths retain $\theta\dot\alpha$ and endpoint operators. 
The Euclidean leg supplies the mixed correlations. 
With the initial time in the stationary past, the kinetic difference $I_a\int\dot\alpha_c\dot\alpha_\Delta\dd t$ fixes the sign in the oscillator action~\cite{FeynmanVernon,CaldeiraLeggett,Schwinger,Keldysh},
\begin{equation}
 \begin{aligned}
 S_{\rm SK}^{(2)}&=\int_\omega\alpha_\Delta(-\omega)
  [-D_R\alpha_c(\omega)+\tfrac i2 N_a\alpha_\Delta(\omega)]
 +\int\dd t\,(\alpha_\Delta f_c+\alpha_c f_\Delta),\\
 D_R&=-I_a\omega^2-i\omega\gamma_a^R,\qquad
 N_a=\omega\coth(\beta\omega/2)\Re\gamma_a^R .
 \end{aligned}
 \label{eqn C-6}
\end{equation}
At $a=0$ use $I,\eta$ for $I_a,\gamma_a^R$. 
A finite-time product preparation replaces the Euclidean leg by its own density matrix. 
For thermal Gaussian currents its conditional trace~\cite{FeynmanVernon,CaldeiraLeggett} $\mathcal F=\Tr_F(U_{\alpha_+}\rho_FU_{\alpha_-}^\dagger)$ has $\log\mathcal F=-i\eta\int\alpha_\Delta\dot\alpha_c\dd t-\alpha_\Delta N\alpha_\Delta/2$, with contacts fixed by Eq.~\eqref{eqn 2-8}. 
The phase follows from the commutator, the visibility from $N=S_\xi=\tfrac12\int\dd t\,e^{i\omega t}\langle\{\xi(t),\xi(0)\}\rangle$. 
Unitarity gives $\mathcal F[\alpha,\alpha]=1$~\cite{ReySoft} and, on the real branches~\cite{FeynmanVernon,Schwinger,Keldysh},
\begin{equation}
 S_{\rm SK}[\alpha_c,0]=0,\hskip1.8mm
 S_{\rm SK}[\alpha_c,\alpha_\Delta]^*=-S_{\rm SK}[\alpha_c,-\alpha_\Delta], \hskip1.8mm
 \Im S_{\rm SK}=\frac12\int_\omega N_a(\omega)|\alpha_\Delta(\omega)|^2\geq0,
\hskip1.8mm 
 \mathcal Z[\mathcal J,\mathcal J]=1.
 \label{eqn D-6}
\end{equation}
Represent $e^{-\alpha_\Delta N_a\alpha_\Delta/2}$ by average of $e^{i\int\alpha_\Delta\xi_a\dd t}$ with Gaussian weight proportional to $e^{-\xi_aN_a^{-1}\xi_a/2}$. 
Integration over $\alpha_\Delta$ imposes $D_R\alpha=f+\xi_a$. 
This reproduces the symmetric correlations. $D_R$ retains the commutator. 
In equilibrium KMS gives $G_{\xi_a}^>=2\omega\Re\gamma_a^R/(1-e^{-\beta\omega})$, $G_{\xi_a}^<=e^{-\beta\omega}G_{\xi_a}^>$. 
Other preparations can change occupations and higher cumulants at fixed spectral difference.

For $H_{\rm source}=-f_B B$, $\delta\av A=\chi^R_{AB}*f_B$ with $\chi^R_{AB}=i\Theta(t)\av{[A(t),B(0)]}=-G^R_{AB}$ and $\rho_A=2\Im\chi^R_{AA}$. 
Continuing the pointlike kernel gives Eq.~\eqref{eqn 2-5}, hence
\begin{equation}
 \rho_\alpha(\omega)=\frac{2\eta}{\omega(I^2\omega^2+\eta^2)},\qquad
 \chi^R_{\alpha\alpha}(t)=\frac{\Theta(t)}\eta(1-e^{-\Gamma t}).
 \label{eqn D-9}
\end{equation}
Angle zero modes drop out after differentiation or in neutral vertex products. 
Stationarity gives $\langle[Q_e(t),Q_e(0)]\rangle=-I^2\partial_t^2\langle[\alpha(t),\alpha(0)]\rangle$. 
The contact term follows from $[\dot\alpha,\alpha]=-i/I$. So,
\begin{equation}
 \chi^R_{Q_eQ_e}(\omega)
 =I+I^2\omega^2\chi^R_{\alpha\alpha}(\omega)
 =\frac{I\Gamma}{\Gamma-i\omega},
\qquad
 \rho_{Q_e}(\omega)=I^2\omega^2\rho_\alpha(\omega)
 =\frac{2\eta\omega}{\Gamma^2+\omega^2}.
\label{eqn D-11}
\end{equation}
The contact term gives the static value $I$ and cancels the high-frequency constant. 
The canonical sum $\int_0^\infty\dd\omega\,\omega\rho_\alpha/\pi=1/I$ holds also after conditioning and at finite temperature. 
A finite profile gives $1/I_a$, including possible isolated modes at zeros of $\widetilde h_a$. 
Weight above $\Lambda$ needs four-dimensional matching. 
KMS condition gives $S_{Q_e}=\tfrac12\coth(\beta\omega/2)\rho_{Q_e}$. 
In vacuum,
\begin{equation}
 \av{Q_e^2}_c=\int_{-\Lambda}^{\Lambda}\frac{\dd\omega}{2\pi}S_{Q_e}(\omega)
 =\frac\eta{2\pi}\log(1+\Lambda^2/\Gamma^2).
 \label{eqn C-10}
\end{equation}
The cusp $S_{Q_e}\sim\eta|\omega|/\Gamma^2$ gives the inverse-square vacuum tail, with extra endpoint oscillations for a sharp cutoff. 
For $T_b\gg\Gamma$, $|\omega|\ll T_b$, white noise $2\eta T_b$ gives Ornstein--Uhlenbeck dynamics for the unwrapped charge. 
Compact sectors remain.

The choice of initial state matters even for the second moment of the charge. 
With $\xi=-\sum_j q_j J_j^{\inb}$ in the pointlike limit, the charge equation gives
\begin{equation}
 \frac{d}{dt}\langle Q_e^2\rangle=-2\Gamma\langle Q_e^2\rangle
 +\langle\{Q_e,\xi\}\rangle-\frac{\dot\theta}{\pi}\langle Q_e\rangle.
 \label{eqn L-1}
\end{equation}
At fixed $\theta$, stationarity requires $\langle\{Q_e,\xi\}\rangle=2\Gamma\langle Q_e^2\rangle$. 
Factoring the rotor and fermion marginals need not make this mixed moment vanish, since $Q_e$ itself contains the fermion density in Eq.~\eqref{eqn A-3}. 
I prepare only the reference independently, $\rho_A\otimes\rho_{\rm prep}$, with $\rho_{\rm prep}=|\Omega\rangle\langle\Omega|$ or $\rho_{\beta_b}$. 
The controlled evolution $V=\sum_a|a\rangle\langle a|\otimes U_a$ multiplies $(\rho_A)_{ab}$ by $C_{ab}=\Tr(U_a\rho_{\rm prep}U_b^\dagger)$. 
This map preserves the trace and is completely positive since $C_{aa}=1$ and $z^\dagger C z=\Tr(Z\rho_{\rm prep} Z^\dagger)\ge0$ for $Z=\sum_a z_a^*U_a$. 
I then insert the first operation $\mathcal A_r$ on the contour. 
For a second effect $M_s$, $p(s,r)=\Tr[M_sU\mathcal A_r(\rho_{\rm prep})U^\dagger]$. 
I find that conditioning on $r$ reveals the vacuum $T^{-2}$ contrast. 
Summing over $r$ leaves the exponential phase of Section~\ref{sec-6}.

\section{The charge-insertion spectrum}
\label{app-D}

Only the charged mode $a_c=\qb\cdot\bm a/Q$ responds to the kick in Section~\ref{sec-3}. 
In the stationary state,
\begin{equation}
 \alpha(t)=\alpha_0+\int_0^\infty\dd\omega
 [f(\omega)a_c(\omega)e^{-i\omega t}+f(\omega)^*a_c^\dagger(\omega)e^{i\omega t}],
 \quad f(\omega)=-\frac{Q}{2\pi\sqrt\omega(\eta-iI\omega)}.
 \label{eqn E-1}
\end{equation}
Thus $T^{-k}$ displaces each oscillator by $-ikf^*$, with intensity
\begin{equation}
 d\nu_k=k^2|f|^2\dd\omega,
 \qquad |f(\omega)|^2=\frac{\kappa}{\omega[1+(\omega/\Gamma)^2]}.
 \label{eqn E-2}
\end{equation}
The compact threshold vanishes at infinite volume. 
At infrared cutoff $\mu>0$ the displaced vacuum is a Fock vector. 
The neutral product has a finite $\mu\to0$ limit,
\begin{equation}
 \log C_k(t)=k^2[\av{\alpha(t)\alpha(0)}-\av{\alpha^2}].
 \label{eqn E-3}
\end{equation}
For $z=\Gamma t>0$, I evaluate
\begin{align}
 F(z)&=\int_0^\infty\frac{\dd x}{x(1+x^2)}(1-e^{-izx}),
 \qquad K(t)=-\kappa F(\Gamma t),
 \label{eqn E-4}\\
 F(z)&=\gamma_E+\log z-\tfrac12[e^{-z}\Ei(z)+e^z\Ei(-z)]+\tfrac{i\pi}{2}(1-e^{-z}),
 \label{eqn E-5}\\
 \Im F(z)&=\int_0^\infty\frac{\dd x\,\sin zx}{x(1+x^2)}
 =\tfrac\pi2(1-e^{-z}).
 \label{eqn E-6}
\end{align}
I use $[x(1+x^2)]^{-1}=x^{-1}-x/(1+x^2)$ with one upper cutoff, then cancel its logarithms. 
The limits are
\begin{align}
 F(z)&=\tfrac{z^2}{2}(\tfrac32-\gamma_E-\log z)
 +\tfrac{i\pi}{2}(z-\tfrac{z^2}{2})+O(z^3,z^4\log z),
 \label{eqn E-7}\\
 F(z)&=\gamma_E+\log z+\tfrac{i\pi}{2}-z^{-2}-6z^{-4}
 +O(z^{-6},e^{-z}).
 \label{eqn E-8}
\end{align}
The initial phase slope gives $k^2/(2I)$, the $t^2\log t$ term a UV-sensitive variance. 
The pole at $-i\Gamma$ yields the exponential, the zero-energy endpoint the logarithm.

The oscillator occupations give
\begin{equation}
 P_{k,\mu}(\dd E)=e^{-N_\mu}\sum_{r=0}^\infty\frac1{r!}
 \prod_{a=1}^r\left[\int_\mu^\infty d\nu_k(\omega_a)\right]
 \delta\left(E-\sum_a\omega_a\right)\dd E,
 \quad N_\mu=\int_\mu^\infty d\nu_k.
 \label{eqn E-9}
\end{equation}
The normalized Poisson sum gives Eq.~\eqref{eqn 3-3} by Fourier transformation. 
For $k\ne0$ the vacuum weight $e^{-N_\mu}$ vanishes as $\mu\to0$ despite finite mean energy. 
For $s\Gamma\gg1$,
\begin{equation}
 \log\widetilde P_k(s) =-A_k[\log(s\Gamma)+\gamma_E]+O((s\Gamma)^{-2}), \qquad
 \int_0^\infty\frac{\dd x}{x}
 \left[\frac1{1+x^2}-\Theta(1-x)\right]=0.
 \label{eqn E-11}
\end{equation}
The second line fixes the constant by subtraction. 
Laplace inversion gives Eq.~\eqref{eqn 3-6}, hence
\begin{equation}
 \Pr(E<\Delta E)\sim\frac{e^{-\gamma_EA_k}}{\Gamma_{\!E}(1+A_k)}
 \left(\frac{\Delta E}{\Gamma}\right)^{A_k}.
 \label{eqn E-12}
\end{equation}
Matching changes the prefactor from Eq.~\eqref{eqn E-2}. 
Cutting off at $\Lambda\gg\Gamma$ omits $O((\Gamma/\Lambda)^2)$ intensity but $O(\Gamma/\Lambda)$ of the mean.

The cumulants follow from the same measure. On $|\Psi_k\rangle=T^{-k}|\Omega\rangle$ in a neutral vacuum,
\begin{equation}
 \av{\!\av{E^r}\!}=\int_0^\infty\omega^r d\nu_k,
\qquad
 \langle\Psi_k|(H-E_\Omega)|\Psi_k\rangle
 =i\dot C_k(0)=A_k\Gamma\int_0^\infty\frac{\dd x}{1+x^2}
 =\frac{k^2}{2I}.
 \label{eqn E-14}
\end{equation}
The mean in Eq.~\eqref{eqn 3-4} is finite. High-frequency tail puts the variance sensitive to sharp cutoffs,
\begin{equation}
 \Var(E)=\int_0^\Lambda\omega^2\,\dd\nu_k
 =\frac{A_k\Gamma^2}{2}\log\!\left(1+\frac{\Lambda^2}{\Gamma^2}\right).
 \label{eqn E-19}
\end{equation}
A smooth core changes the high-frequency contribution while preserving the power of the threshold law. 
At finite $L$ and $\theta=0$ the sector threshold is $k^2/[2(I+\eta L)]$, with oscillator sidebands above it (Appendix~\ref{app-B}), while smooth winding filters the intensity by $|\widetilde{\dot\theta}(\omega)/\Delta\theta|^2$.

A weak transition $X$ selects energy by releasing $\epsilon>0$ while gaining charge $k$. 
Absorb its matrix element into $g$.
\begin{equation}
 H_{\rm probe}=g u_{\mathcal T}(t)XT^{-k}
 +g^*u_{\mathcal T}^*(t)T^kX^\dagger,
 \qquad \widetilde u_{\mathcal T}(\omega)=\int\dd t\,u_{\mathcal T}(t)e^{i\omega t}.
 \label{eqn E-15}
\end{equation}
This interaction conserves total charge. 
First-order perturbation theory gives
\begin{equation}
 a_j =-ig\langle j |T^{-k}|\Omega\rangle
 \widetilde u_{\mathcal T}(E_j -E_\Omega-\epsilon),
 \qquad
 \frac{\dd\mathcal P_{k,\epsilon}^{(\mathcal T)}}{\dd E}
 =|g|^2|\widetilde u_{\mathcal T}(E-\epsilon)|^2P_k(E).
 \label{eqn E-16}
\end{equation}
For a constant source on $0<t<\mathcal T$,
\begin{equation}
 \frac{|\widetilde u_{\mathcal T}(E-\epsilon)|^2}{\mathcal T}
 \longrightarrow2\pi\delta(E-\epsilon),\qquad
 \gamma_k(\epsilon)=2\pi|g|^2P_k(\epsilon).
 \label{eqn E-17}
\end{equation}
At fixed $0<\epsilon\ll\Gamma$, $\epsilon\mathcal T\gg1$ and $\gamma_k(\epsilon)\mathcal T\ll1$ select a window of width $O(\mathcal T^{-1})$. 
Taking $\epsilon\to0$ simultaneously risks overwhelming it with switching tails. 
For example, for four channels and $k=2$, take $x=\epsilon/\Gamma\to0$, $\Gamma\mathcal T=x^{-2}$. 
Then $\epsilon\mathcal T=x^{-1}$ but $A_2=4$ gives $P_2(\epsilon)=O(x^3/\Gamma)$ and resonant probability $O((|g|/\Gamma)^2x)$. 
The rectangular pulse gives
\begin{equation}
 |\widetilde u_{\mathcal T}(E-\epsilon)|^2
 =\frac{4\sin^2[(E-\epsilon)\mathcal T/2]}{(E-\epsilon)^2}.
 \label{eqn E-18}
\end{equation}
In any band of fixed nonzero weight at $E\sim\Gamma$ the sine squared averages to $1/2$, giving $O((|g|/\Gamma)^2)$ even for $|g|\mathcal T\ll1$. 
Thus the long-pulse limit must precede the threshold limit. A kick samples the full spectrum.

Coupling supplies the relevant matrix elements. 
An initially neutral rotor at $\theta=0$ with a decoupled gapless bath gives
\begin{equation}
 H=\frac{p^2}{2I}+H_E,\qquad
 P_k^{\rm dec}(E)=\delta\left(E-\frac{k^2}{2I}\right).
 \label{eqn E-20}
\end{equation}
For an isolated atom, a Hermitian dipole component has spectral measure
\begin{equation}
 P_D^{\rm atom}(E)=\sum_{n\ne0}|\langle n|D|0\rangle|^2\delta(E-\Delta_n),
 \qquad \Delta_n=E_n-E_0>0.
 \label{eqn E-21}
\end{equation}
Virtual states give dispersion below threshold. 
Real photons add an off-resonant electric-dipole contribution $\propto\omega^3$ to the free-space imaginary polarizability~\cite{Heitler, Sakurai, JentschuraPachucki}. 
Likewise $T^{-k}$ selects a new compact sector and the compensating source fixes its transition weights.

Integrating the soft displacement over photon directions in QED~\cite{ReySoft} gives the radiated energy law~\cite{ReyEdge}. 
Both intensities scale as $\dd\omega/\omega$. External charges and velocities set the QED coefficient. 
Here $-ikf^*$ gives $A_k=k^2/(\pi\eta)$ with $\eta=Q^2/(4\pi)$ fixed by anomaly and torque. 
Inertia suppresses $\omega>\Gamma$ while compact sectors retain charge. 
Here too, the measured algebra matters~\cite{ReyHorizon}. 
The displacement in Eq.~\eqref{eqn 3-2} fixes both reference visibility and work. 
A charged detector also changes the field (Section~\ref{sec-7}), so the work edge alone cannot fix a charged propagator's poles.


\section{Inclusive spectra and threshold exponents}
\label{app-E}

For an integer vector $\nb$, let $\mathcal O_{k,\nb}=T^k:\!e^{i\nb\cdot\phib^{\inb}}\!:$, with the corresponding Klein factors understood. 
Probe it with
\begin{equation}
 H_{\rm probe}=gX\mathcal O_{k,\nb}+g^*\mathcal O_{k,\nb}^\dagger X^\dagger,
 \qquad
 \gamma_{k,\nb}(\epsilon)=2\pi|g|^2P_{k,\nb}(\epsilon).
 \label{eqn F-1}
\end{equation}
Take $X=|f_s\rangle\langle i_s|$ with energy release $\epsilon=E_{i_s}-E_{f_s}$ measured from the final-sector threshold. 
Since $[G,\mathcal O]=(k-\qb\cdot\nb/2)\mathcal O$ and $(-1)^F\mathcal O(-1)^F=(-1)^{\sum_j n_j}\mathcal O$, the source supplies the opposite electric and flavor charges and the same parity. 
The adjoint reverses the charges. 
Neutral even vertices also admit classical driving. 
Take the probe coupling (independent of the gauge coupling) small enough that $\gamma\ll\epsilon$ at fixed $\epsilon>0$.

With common cutoff $\Lambda$, Eqs.~\eqref{eqn C-1} and \eqref{eqn E-1} give the annihilation coefficient $\vb_{k,\nb}(\omega)/\sqrt\omega$ in $k\alpha(0)+\nb\cdot\phib^{\inb}(0)$,
\begin{equation}
 \vb_{k,\nb}(\omega)=\nb-\frac{2k\qb}{Q^2(1-i\omega/\Gamma)}.
 \label{eqn F-2}
\end{equation}
With a common infrared regulator the normalized vertex state has incoming and outgoing coherent amplitudes $i\vb^*/\sqrt\omega$ and $iS\vb^*/\sqrt\omega$. 
Thus,
\begin{equation}
 \widetilde{\Jb}^{\outb}_{\rm ex}(\omega)
 =S(\omega)\vb(\omega)^*
 =\nb+\frac{2(k-\qb\cdot\nb)\qb}{Q^2(1-i\omega/\Gamma)} .
 \label{eqn F-3}
\end{equation}
Integrating this current gives the electric charge $\qb^T\widetilde{\Jb}^{\outb}_{\rm ex}(0)/2=k-\qb\cdot\nb/2$. 
For $k=q_j$, $\nb=\bm e_j$, the outgoing current is $\bm e_j$ at every frequency.

Unlike a positive winding, which prepares $T^{-k}|\Omega\rangle$, this vertex contains $T^k$. 
For $\wb=-2\qb/Q^2$ the soft amplitudes $\nb+k\wb$ and $R\nb-k\wb$ have equal norm, fixing
\begin{equation}
 \beta_{k,\nb}=\left|\nb-\frac{2k\qb}{Q^2}\right|^2
 =\underbrace{|\nb|^2}_{\rm insertion}
 -\underbrace{\frac{4k\qb\cdot\nb}{Q^2}}_{\rm interference}
 +\underbrace{\frac{4k^2}{Q^2}}_{\rm rotor},
 \qquad h_{k,\nb}=\frac{\beta_{k,\nb}}2 .
 \label{eqn F-4}
\end{equation}
Neutrality $k=\qb\cdot\nb/2$ leaves $|P_\perp\nb|^2$, $P_\perp=1-\qb\qb^T/Q^2$. 
Interference then doubles the Anderson term in magnitude. 
Cancellation at $k\ne0$ requires $k=\qb\cdot\nb$. For one fermion $\beta_{q_j,\bm e_j}=1$.

The compact intermediate threshold vanishes on the infinite line. 
The ordering phase of $e^{ik\alpha}e^{i\nb\cdot\phib}$ and the normal-ordering factor cancel in
\begin{equation}
 C_{k,\nb}(t)=
 \frac{\langle\mathcal O_{k,\nb}^\dagger(t)\mathcal O_{k,\nb}(0)\rangle}
 {\langle\mathcal O_{k,\nb}^\dagger(0)\mathcal O_{k,\nb}(0)\rangle}.
 \label{eqn F-6}
\end{equation}
Klein factors retain the fermion sectors. Define
\begin{align}
 a=|\nb|^2,&\qquad b=\frac{4k^2-4k\qb\cdot\nb}{Q^2},\qquad
 \beta=a+b=\left|\nb-\frac{2k\qb}{Q^2}\right|^2,
 \label{eqn F-7}\\
& |\vb(\omega)|^2=a+\frac{b}{1+\omega^2/\Gamma^2}
 =\frac{\beta+a\omega^2/\Gamma^2}{1+\omega^2/\Gamma^2}\geq0.
 \label{eqn F-8}
\end{align}
Even for $b<0$ the intensity stays positive since $a,\beta\ge0$. Gaussian contraction gives
\begin{equation}
 C_{k,\nb}(t)=e^{aK_0^\Lambda(t)+bK_R^\Lambda(t)},\hskip2mm
 K_0^\Lambda(t)=\int_0^\Lambda\frac{d\omega}{\omega}(e^{-i\omega t}-1),\hskip2mm
 K_R^\Lambda(t)=\int_0^\Lambda\frac{d\omega}{\omega(1+\omega^2/\Gamma^2)}
 (e^{-i\omega t}-1).
 \label{eqn F-9}
\end{equation}
With a common nonnegative regulator, $C_{k,\nb}(0)=1$ and the spectral measure remains positive. 
In particular, for $k=\qb\cdot\nb$ one has $C_{k,\nb}/C_{0,\nb}=\exp[bK_R^\Lambda]=1$ including the phase. 
For $\nb=\bm e_j$ this follows frequency by frequency from $\vb^*=S^\dagger\bm e_j$, before real-virtual cancellation~\cite{ReySoft,ReyEdge}.

In Eq.~\eqref{eqn E-9} replace $d\nu_k$ by $d\nu=\mathbf1_{(0,\Lambda)}|\vb|^2\dd\omega/\omega$. 
For real $s\ge0$, $\log\widetilde P_\lambda(s)=\int_\lambda^\Lambda(e^{-s\omega}-1)d\nu$ converges as $\lambda\to0$ since the integrand is $[-s\beta+O(\omega)]\dd\omega$. 
Tracing modes below $\mu$ multiplies $e^{-\int_\lambda^\Lambda d\nu}$ by $e^{\int_\lambda^\mu d\nu}$. 
Thus the probability of no quantum above $\mu$ is
\begin{equation}
 \mathcal S_{k,\nb}(\mu;\Lambda)=
 \exp\left[-a\log\frac\Lambda\mu
 -b\left\{\log\frac\Lambda\mu-\frac12\log
 \frac{1+\Lambda^2/\Gamma^2}{1+\mu^2/\Gamma^2}\right\}\right].
 \label{eqn F-12}
\end{equation}
Thus the veto probability scales as $\mu^\beta$ and the overlap amplitude as $\mu^{\beta/2}$. 
Two endpoint insertions give a return amplitude of modulus $\sim t^{-\beta}$ and probability $\sim t^{-2\beta}$.

Specializing to the rotor alone, let $\Lambda\to\infty$. 
Equation~\eqref{eqn E-9} assigns $r$ quanta above $\lambda$ the measure $e^{-N_\lambda}\prod_{a=1}^r d\nu_k(\omega_a)/r!$. 
Summing unobserved emissions~\cite{BlochNordsieck,Heitler,YennieFrautschiSuura} gives
\begin{equation}
 Z_k(\mu)=e^{-N_\lambda}\sum_{r=0}^\infty
 \frac{(\int_\lambda^\mu d\nu_k)^r}{r!}
 =e^{-\int_\mu^\infty d\nu_k}
 =(1+\Gamma^2/\mu^2)^{-A_k/2}.
 \label{eqn F-14}
\end{equation}
Several such quanta can carry total energy above $\mu$. 
The total-energy cut in Eq.~\eqref{eqn E-12} therefore has the same power but a different coefficient~\cite{IngoldNazarov,ReySoft,ReyEdge}. 
The distinction also occurs in soft QED~\cite{ReySoft,ReyEdge}.

For a sharp common cutoff, the free Laplace kernel approaches $-\log(s\Lambda)-\gamma_E$. 
The response kernel approaches $-\log(s\Gamma)-\gamma_E+\tfrac12\log(1+\Gamma^2/\Lambda^2)$.
Thus, for $\beta>0$, 
\begin{equation}
 \widetilde P_{k,\nb}(s)\sim\mathcal B_{k,\nb}^{(\Lambda)}s^{-\beta},
 \quad\mathcal B_{k,\nb}^{(\Lambda)}
 =e^{-\gamma_E\beta}\Lambda^{-a}\Gamma^{-b}
 (1+\Gamma^2/\Lambda^2)^{b/2},
\quad
 P_{k,\nb}(E)\sim\frac{\mathcal B_{k,\nb}^{(\Lambda)}}
 {\Gamma_{\!E}(\beta)}E^{\beta-1} .
  \label{eqn F-16}
\end{equation}
The soft displacement $\nb-2k\qb/Q^2$ fixes $\beta$, the full intensity fixes $\mathcal B_{k,\nb}^{(\Lambda)}$ even at unit normalization. 
For $a=0$, $b=A_k$, the latter tends to $e^{-\gamma_EA_k}\Gamma^{-A_k}$. 
By contrast, at $\beta=0$ the intensity $d\nu=a\omega\,d\omega/(\Gamma^2+\omega^2)$ is integrable and gives
\begin{align}
 Z_{k,\nb}&=e^{-\int_0^\Lambda d\nu}
 =(1+\Lambda^2/\Gamma^2)^{-a/2},
 \label{eqn F-18}\\
 P_{k,\nb}(E)&=Z_{k,\nb}\delta(E)+P_{k,\nb}^{\rm cont}(E),\qquad
 P_{k,\nb}^{\rm cont}(E)=\frac{Z_{k,\nb}aE}{\Gamma^2}+O(E^3).
 \label{eqn F-19}
\end{align}
One oscillator puts displayed continuum at $E\ll\Gamma$. Two-oscillator convolution starts at $E^3$.

To relate these spectra to the probe rate, insert a complete set of final states in the ground-state correlator. For unnormalized vertex,
\begin{equation}
 \rho_{k,\nb}(E)=\int\dd t\,e^{iEt}\av{\mathcal O^\dagger(t)\mathcal O(0)}
 =2\pi\sum_j |\langle j |\mathcal O|0\rangle|^2\delta(E-E_j +E_0).
 \label{eqn F-20}
\end{equation}
The rate $|g_{\rm bare}|^2\rho_{k,\nb}(\epsilon)$ becomes Eq.~\eqref{eqn F-1} on absorbing $\av{\mathcal O^\dagger\mathcal O}$ into $|g|^2$, so that $P_{k,\nb}$ has unit integral. 
Equation~\eqref{eqn E-16} gives the finite-time filter. 
With this same normalization as Eq.~\eqref{eqn F-1}, the zero-temperature rate at $\beta_{k,\nb}>0$ is
\begin{equation}
 \gamma_{k,\nb}(\epsilon)\sim
 \frac{2\pi|g|^2\mathcal B_{k,\nb}}{\Gamma_{\!E}(\beta_{k,\nb})}
 \epsilon^{\beta_{k,\nb}-1},\qquad 0<\epsilon\ll\Gamma .
 \label{eqn F-21}
\end{equation}
At $k=1$ zero, one and two distinct unit-charge fermions give indices $4/N,1,2-4/N$. 
For $N>4$ the first density diverges integrably. 
At $N=2$ the neutral pair has a line and linear continuum by Eq.~\eqref{eqn F-19}.

For a coupled Gibbs preparation, $\beta>0$ and $|\epsilon|,T_b\ll\Gamma$, Fourier transform the scaling correlator
$\mathcal B_{k,\nb}[\pi T_b/(i\sinh\{\pi T_b(t-i0)\})]^\beta$ to obtain
\begin{equation}
 \gamma_{k,\nb}^{(T_b)}(\epsilon)\simeq
 \frac{|g|^2\mathcal B_{k,\nb}}{\Gamma_{\!E}(\beta)}
 (2\pi T_b)^{\beta-1}e^{\epsilon/(2T_b)}
 \left|\Gamma_{\!E}\left(\frac\beta2+\frac{i\epsilon}{2\pi T_b}\right)\right|^2.
 \label{eqn F-22}
\end{equation}
As $T_b\to0$ this gives Eq.~\eqref{eqn F-21}. 
At zero chemical potentials detailed balance relates the two directions of the transition,
$\gamma_{k,\nb}^{(T_b)}(-\epsilon)=e^{-\epsilon/T_b}\gamma_{-k,-\nb}^{(T_b)}(\epsilon)$.
Here the spectral weight is unchanged when both $k$ and $\nb$ reverse sign.

Returning to zero temperature, consider four unit charges and $p=0,1,2$ distinct fermion flavors accompanying the insertion. 
Let $P^{[p]}$ be the normalized density with intensity factor $\mathcal I_p$ of Eq.~\eqref{eqn 3-9}. 
The joint transform $G(s,z)=\langle e^{-sE}z^{n_{\omega>\mu}}\rangle$ obeys
\begin{equation}
 \log G(s,z)=\log\widetilde P_{k,\nb}(s)
 +(z-1)\int_\mu^\Lambda\frac{d\omega}{\omega}\,|\vb(\omega)|^2e^{-s\omega}.
 \label{eq:wave-generating}
\end{equation}
Only real quanta carry $z$. For $p=1$ the unconditional mean is $\log(\Lambda/\mu)$. 
Invert $\partial_zG(s,1)$ and divide by $P^{[p]}(\epsilon)$ to obtain
\begin{equation}
 \dd\langle n\rangle_{p,\epsilon}=
 \frac{\mathcal I_p(\omega)}{\omega}\,
 \frac{P^{[p]}(\epsilon-\omega)}{P^{[p]}(\epsilon)}\,\dd\omega,
 \qquad 0<\omega<\epsilon<\Lambda .
 \label{eqn F-23}
\end{equation}
Choosing one of $r$ quanta replaces $1/r!$ by $1/(r-1)!$. 
At fixed $0<\epsilon<\Lambda$ all three means are $\log(\epsilon/\mu)+O(1)$ with different finite parts.

Weight Eq.~\eqref{eqn F-23} by $\omega$ and integrate to recover $\epsilon$. 
Multiply by $P^{[p]}(\epsilon)$ and differentiate at fixed remaining energy,
\begin{equation}
 \epsilon P^{[p]}(\epsilon)
 =\int_0^\epsilon \mathcal I_p(\omega)P^{[p]}(\epsilon-\omega)\,\dd\omega,\qquad
 \epsilon\,\frac{\dd P^{[p]}}{\dd\epsilon}
 =\int_0^\epsilon \mathcal I_p'(\omega)P^{[p]}(\epsilon-\omega)\,\dd\omega .
 \label{eqn F-24}
\end{equation}
Since $\mathcal I_p(0)=1$ the endpoint cancels. 
Positivity near threshold and $\sgn\mathcal I_p'=\sgn(p-1)$ fix the slope throughout. 
Expanding $\mathcal I_p'=2(p-1)\omega/\Gamma^2+O(\omega^3/\Gamma^4)$ yields
\begin{equation}
 \frac{P^{[p]}(\epsilon)}{P^{[p]}(0^+)}
 =1+\frac{p-1}{2}\left(\frac{\epsilon}{\Gamma}\right)^2
   +O\!\left((\epsilon/\Gamma)^4\right).
   \label{eqn F-25}
\end{equation}
Constant matrix elements give the same rate ratio and opposite normalized curvatures at $p=0,2$. 
As in Eq.~\eqref{eqn F-1}, this rate expansion requires taking the weak-probe limit $g\to0$ before sending $\epsilon\to0^+$, so that $\gamma\ll\epsilon$ remains valid near threshold.

At $p=1$ the zero slope and Eq.~\eqref{eqn F-16} give $P^{[1]}=\ee^{-\gamma_E}/\Lambda$ throughout $0<\epsilon<\Lambda$ and rate $2\pi|g|^2P^{[1]}$ by Eq.~\eqref{eqn F-1}. 
The densities in Eq.~\eqref{eqn F-23} cancel, leaving $\dd\omega/\omega$. 
Hence
\begin{equation}
 \langle n_{\omega>\mu}\rangle_{1,\epsilon}=\log(\epsilon/\mu),
 \qquad 0<\mu<\epsilon<\Lambda .
 \label{eqn F-26}
\end{equation}
This logarithm counts density quanta. In the fermion description a single outgoing fermion carries all the energy. 
By unitarity and Eq.~\eqref{eqn 3-10}, omitting the rotor charge in the comparison with $P_{\rm f}$ changes neither factor in Eq.~\eqref{eqn F-23}, so
\begin{equation}
 \dd\langle n\rangle_{{\rm f},\epsilon}
 =\frac{\dd\omega}{\omega}
 \frac{P_{\rm f}(\epsilon-\omega)}{P_{\rm f}(\epsilon)}
 =\dd\langle n\rangle_{1,\epsilon},
 \qquad 0<\omega<\epsilon<\Lambda .
 \label{eqn F-27}
\end{equation}
Subtracting the two counts before removing the resolution gives
\begin{equation}
 \langle n_{\omega>\mu}\rangle_\epsilon^{\rm exc}
 \equiv\langle n_{\omega>\mu}\rangle_{1,\epsilon}
       -\langle n_{\omega>\mu}\rangle_{{\rm f},\epsilon}
 =0,\qquad 0<\mu<\epsilon .
 \label{eqn F-28}
\end{equation}
A common smooth cutoff changes both densities and intensities alike. Equality survives even when the individual logarithms change.


\section{The energy cost of a topological winding}
\label{app-F}

A winding $\Delta\theta=2\pi k$ charges the monopole by the Witten effect. 
The anomaly fixes the eventual transfer in Eq.~\eqref{eqn 2-7}, while the least work depends on when the core must be neutral. 
Let $v=\dot\theta$ vanish outside $[0,\mathcal T]$. 
For the coupled ground state in infinite volume, the difference between the final and initial energy measurements equals the radiated energy after discharge. 
The source supplies the charge and displaces each mode according to
\begin{equation}
 d\nu_v(\omega)=\kappa\left|\frac{\widetilde v(\omega)}{2\pi}\right|^2
 \frac{d\omega}{\omega[1+(\omega/\Gamma)^2]},\qquad
 \widetilde v(\omega)=\int dt\,e^{i\omega t}v(t).
 \label{eqn F-01}
\end{equation}
Thus $G_v(\zeta)=\langle e^{i\zeta W}\rangle=\exp[\int_0^\infty (e^{i\zeta\omega}-1)\dd\nu_v]$ and the cumulants $\int\omega^n\dd\nu_v$ depend on the cutoff and the smoothness of the drive. 
A sudden shift gives the insertion spectrum. 
Smoothing preserves the infrared index $A_v=\kappa[\widetilde v(0)/(2\pi)]^2=\kappa k^2$. 
A regular cycle has $k=0$, integrable intensity and return probability $Z_v=\exp(-\int\dd\nu_v)$. 
For two opposite jumps of size $2\pi l$ separated by $\tau$, $\widetilde v=2\pi l(1-e^{i\omega\tau})$ gives $Z_v=|C_l(\tau)|^2$ and resolves the edge at large $\tau$.

A Gibbs preparation replaces $e^{i\zeta\omega}-1$ by $(1+n_{\beta_b})(e^{i\zeta\omega}-1)+n_{\beta_b}(e^{-i\zeta\omega}-1)$, leaving the mean unchanged. 
Equivalently, start at $\overline Q_e=0$ and use $\dot{\overline Q}_e+\Gamma\overline Q_e=-v/(2\pi)$ with $\partial_\theta H=-Q_e/(2\pi I)$. 
Then
\begin{align}
 \overline W[v]&=\frac{\kappa}{4\pi^2}\int_0^\infty
 \frac{|\widetilde v|^2\dd\omega}{1+(\omega/\Gamma)^2}
 =\frac{1}{8\pi^2 I}\int\dd t\,\dd s\,v(t)e^{-\Gamma|t-s|}v(s)
 \label{eqn H-2}\\
 &=-\frac1{2\pi I}\int v\overline Q_e\,\dd t
 =\frac\Gamma I\int\overline Q_e^2\,\dd t=\eta\int u^2\dd t,\qquad u=\overline Q_e/I .
 \label{eqn H-11}
\end{align}
The velocity $u$ has area $A=-\Delta\theta/(2\pi\eta)$. 
Leave area $B$ for free decay $u=\Gamma B e^{-\Gamma(t-\mathcal T)}$ after the drive. 
Its cost $\eta\Gamma B^2/2$ equals that of spreading $B$ uniformly over an extra $2/\Gamma$. 
Cauchy-Schwarz gives
\begin{equation}
 \overline W\ge\eta[(A-B)^2/\mathcal T+B^2/(2/\Gamma)],
 \label{eqn H-3}
\end{equation}
with equality for constant interior current. 
Divide the areas in proportion to the durations and solve for the source, allowing signed impulses of full weight at the endpoints,
\begin{equation}
 v_*(t)=c\mathbf1_{(0,\mathcal T)}(t)
 +\frac c\Gamma[\delta(t)+\delta(t-\mathcal T)],\qquad
 c=\frac{\Delta\theta}{\mathcal T+2/\Gamma},\qquad
 W_{\min}=\frac{(\Delta\theta)^2}{4\pi^2\eta(\mathcal T+2/\Gamma)}.
 \label{eqn H-4}
\end{equation}
The first impulse starts the current, the second doubles it. 
To end neutral instead, impose $B=0$, i.e.\ $\int_0^{\mathcal T}v(t)e^{-\Gamma(\mathcal T-t)}\dd t=0$. 
Reverse the last impulse to cancel the interior charge $-\Delta\theta/(2\pi\Gamma\mathcal T)$,
\begin{equation}
 v_{*,\rm settled}=\frac{\Delta\theta}{\mathcal T}
 \left[\mathbf1_{(0,\mathcal T)}+\frac{\delta(t)-\delta(t-\mathcal T)}{\Gamma}\right],
 \qquad W_{\min,\mathrm{settled}}=\frac{(\Delta\theta)^2}{4\pi^2\eta\mathcal T}.
 \label{eqn H-5}
\end{equation}
This saturates $\int\dd t\,|\partial_t\bar\phib^{\outb}|^2/(4\pi)\ge|\Delta\bar\phib^{\outb}|^2/(4\pi\mathcal T)$ for $\Delta\bar\phib^{\outb}=-2\qb\Delta\theta/Q^2$.

The kernel $K(t)=e^{-\Gamma|t|}$ in Eq.~\eqref{eqn H-2} gives $K*v_*=2c/\Gamma$ throughout the interval and $K*v_{*,\rm settled}=2\Delta\theta[1-e^{-\Gamma(\mathcal T-t)}]/(\Gamma\mathcal T)$. 
Applying $-\partial_t^2+\Gamma^2$ fixes each interior rate and endpoint matching fixes the impulses~\cite{SchmiedlSeifert,GomezMarin}. 
For either optimum the cross term vanishes under the imposed constraints, so $\overline W[v_*+\delta v]-\overline W[v_*]=\overline W[\delta v]\ge0$ since $\widetilde K=2\Gamma/(\Gamma^2+\omega^2)>0$. 
The $\Gamma$-Lipschitz kernel allows smoothing over $\Lambda^{-1}\ll\epsilon\ll\min(\Gamma^{-1},\mathcal T)$ with the last amplitude fixed by neutrality when required.

\begin{figure}[htbp]
\centering
\includegraphics[width=0.92\textwidth]{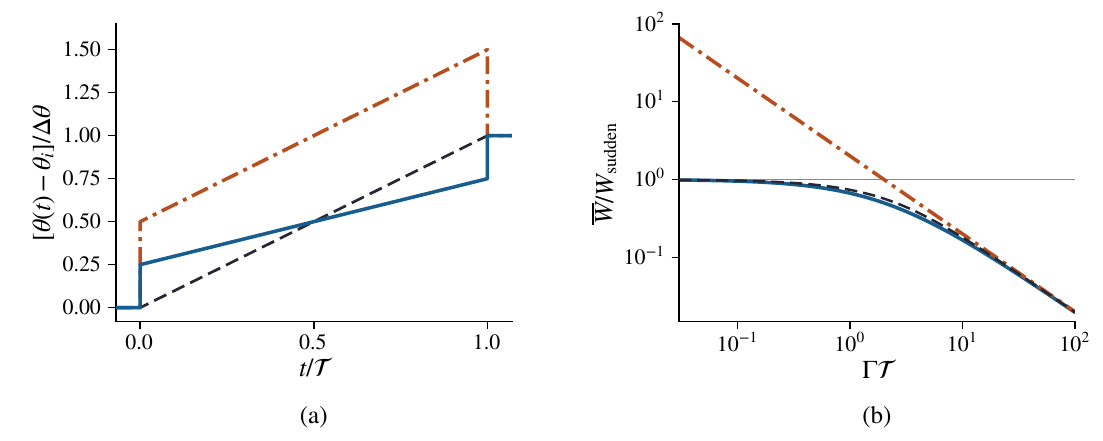}
\caption{Source profiles and work at fixed angle change.
(a) At $\Gamma\mathcal T=2$ the minimum-work drive (solid blue) has equal endpoint jumps and allows the core to relax after the drive. Opposite jumps (dash-dotted orange) give $\langle Q_e(\mathcal T)\rangle=0$. The dashed black line gives a linear ramp. Smooth endpoints resolve the jumps within the core bandwidth.
(b) The same three drives cost different amounts of work, measured in units of $W_{\rm sudden}=(\Delta\theta)^2/(8\pi^2 I)$.}
\label{fig:work}
\end{figure}

For comparison, a linear ramp in Eq.~\eqref{eqn H-2} gives (Fig.~\ref{fig:work})
\begin{equation}
 W_{\min}\le\overline W_{\rm ramp}=W_{\min,\mathrm{settled}}
 \left[1-\frac{1-e^{-\Gamma\mathcal T}}{\Gamma\mathcal T}\right]\le W_{\min,\mathrm{settled}}.
 \label{eqn H-15}
\end{equation}
All three agree to leading adiabatic order. 
Free decay keeps the sudden minimum at $k^2/(2I)$ while the settling cost diverges. 
With Coulomb propagation the source also works against the potential drop to infinity or to the compensating shell (Section~\ref{sec-7}).

\section{Fixed-energy flavor calorimetry}
\label{app-G}

For Eq.~\eqref{eqn 4-3} take four unit charges, spacing $\Delta$ and $|M,1\rangle=c^\dagger_{M+1,1}|\Omega\rangle$ with $m\le0$ filled. 
For $n>0$, $\sum_m:c^\dagger_{m,i}c_{m+n,i}:$ kills the vacuum. 
Commuting through $c^\dagger_{M+1,1}$ and rotating to outgoing currents gives
\begin{equation}
 b_{i,n}^{\outb}|M,1\rangle
 =\frac{\ii S_{i1}(n\Delta)}{\sqrt n}\,
 \mathbf 1_{n\le M}|M-n,1\rangle .
 \label{eqn N-13}
\end{equation}
The phase follows the convention for $\beta_j(\omega)=i\widetilde J_j(\omega)/\sqrt\omega$ at $\omega>0$. 
Of $(M+1/2)\Delta$ on the half-integer lattice, the oscillators carry $M\Delta$ and the zero-mode energy $\Delta/2$ vanishes in the continuum.
For $M>0$ weight the mean occupation by $n/M$ to get probability $p_i(n\Delta)/M$. 
Inserting $\sum_{i,n}n b_{i,n}^{\outb\dagger} b_{i,n}^{\outb}=M$ in the oscillator transform $\Phi_{M\Delta}$ gives
\begin{equation}
 M\Phi_{M\Delta}(\bm t)=
 \sum_{n=1}^M\sum_i p_i(n\Delta)e^{-t_in\Delta}
 \Phi_{(M-n)\Delta}(\bm t).
 \label{eqn N-14}
\end{equation}
Unitarity gives $M$ at $\bm t=0$. 
Taking $\Delta\to0$ at $M\Delta=E$ proves Eq.~\eqref{eqn 4-8} without assuming independence.

In the same discrete box, for $i\ne j$ the annihilators commute even at equal frequency. 
With $N_{i,n}=b_{i,n}^{\outb\dagger}b_{i,n}^{\outb}$ the squared norm after two lowerings gives
\begin{equation}
 nm\,\langle N_{i,n}N_{j,m}\rangle_M
 =p_i(n\Delta)p_j(m\Delta)\,\mathbf 1_{n+m\le M}.
 \label{eqn N-15}
\end{equation}
In the product of the means the restrictions are $n\le M$ and $m\le M$ separately. 
Thus
\begin{equation}
 \Cov_M(\mathcal E_i,\mathcal E_j)
 =-\Delta^2\sum_{n=1}^M\sum_{m=M-n+1}^M
 p_i(n\Delta)p_j(m\Delta).
 \label{eqn N-16}
\end{equation}
Taking $\Delta\to0$ at fixed $M\Delta=E$ gives Eq.~\eqref{eqn 4-11}. 
A term in which the same quantum is counted twice occurs only in a same-flavor moment.

To obtain the same distribution by coherent-state projection, note that the normalized packet $f_w(E)=\sqrt{2w}\exp(-wE)$, $z=2w>0$, turns energy averaging into a Laplace transform. 
Lowering by $\omega$ in the same phase convention gives
\begin{equation}
 b^{\inb}_i(\omega)|f_w,1\rangle
 =\ii\delta_{i1}\frac{\ee^{-z\omega/2}}{\sqrt\omega}|f_w,1\rangle .
 \label{eqn N-17}
\end{equation}
Indeed $f_w(E+\omega)=\ee^{-w\omega}f_w(E)$. 
Equation~\eqref{eqn 2-5} rotates these eigenvalues by $S(\omega)$, giving independent Poisson occupations above any positive cutoff with intensities $\ee^{-z\omega}p_i(\omega)\dd\omega/\omega$, where
\begin{equation}
 p_i(\omega)=|S_{i1}(\omega)|^2
 =\delta_{i1}+\frac{1-4\delta_{i1}}{4[1+(\omega/\Gamma)^2]} .
 \label{eqn N-18}
\end{equation}
At fixed compact charge the current and vacuum-subtracted fermion Hamiltonians coincide in each free flavor. 
A quantum adds $\omega$ to $\mathcal E_i$. 
Even with infinitely many soft quanta omitted mean energy below $\varepsilon$ is at most $\varepsilon$ as $\sum_i p_i=1$. 
Energy projection correlates the occupations.

Put $\Phi_E(\bm t)=\langle\exp(-\sum_it_i\mathcal E_i)\rangle_E$, $t_i\ge0$. 
Since $[\mathcal E_i,H]=0$ asymptotically, distinct total energies contribute incoherently with weight $z\ee^{-zE}\dd E$. 
The Poisson average thus gives
\begin{align}
 \int_0^\infty \ee^{-zE}\Phi_E(\bm t)\dd E
 =\frac1z\exp\!\left[\int_0^\infty
 \frac{\dd\omega}{\omega}\ee^{-z\omega}
 \sum_ip_i(\omega)(\ee^{-t_i\omega}-1)\right]
 =\frac{1}{z+t_1}\prod_{i=2}^4
 \left[\frac{C_1(-\ii(z+t_i))}{C_1(-\ii(z+t_1))}\right]^{1/4}.
 \label{eqn N-19}
\end{align}
The last equality uses $\kappa=1$ and the Euclidean continuation of Eq.~\eqref{eqn 3-2}~\cite{GengWang}. 
At $t_i=t$ energy conservation gives $1/(z+t)$. 
More generally, for primitive $\qb$ one has $p_i=4q_1^2q_i^2/[Q^4(1+(\omega/\Gamma)^2)]$ for $i\ne1$. 
Since $\kappa=4/Q^2$, each ratio in Eq.~\eqref{eqn N-19} acquires exponent $q_1^2q_i^2/Q^2$ with $C_1$ for this $\qb$. 
For unit charges Eq.~\eqref{eqn 4-15} gives identical infrared weights only at $N=4$.

For $N$ unit channels and $t_1=0$, define the finite signed measure $\dd\mu_{\bm t}=\sum_{i=2}^N p_i(\omega)(e^{-t_i\omega}-1)\dd\omega/\omega$. 
Expand the exponential and invert in $z$,
\begin{equation}
 \left.\Phi_E(\bm t)\right|_{t_1=0}
 =\sum_{n=0}^\infty\frac1{n!}
 \int_{\omega_1+\cdots+\omega_n\le E}\prod_{\ell=1}^n\dd\mu_{\bm t}(\omega_\ell).
 \label{eqn N-22}
\end{equation}
The $n=0$ term is unity. 
The bound $\exp(\int|\dd\mu_{\bm t}|)$ in Eq.~\eqref{eqn 4-13} justifies dominated convergence at fixed $\Gamma,\bm t$. 
Removing the constraint gives $\exp(\int\dd\mu_{\bm t})$ in Eq.~\eqref{eqn 4-14}, with mean $1/(2NI)$ per flavor by Eq.~\eqref{eqn 3-4}.

At $N=2$ unit charges, $p_1(\omega)=\omega^2/(\Gamma^2+\omega^2)$ and $p_2(\omega)=\Gamma^2/(\Gamma^2+\omega^2)$, so setting $t_2=0$ and $t_1\to\infty$ in Eq.~\eqref{eqn 4-8} gives the Volterra equation for the complete-transfer atom $A(E)=\Pr_E(\mathcal E_1=0,\,\mathcal E_2=E)$,
\begin{equation}
 E A(E)=\int_0^E \frac{\Gamma^2}{\Gamma^2+\omega^2}\,A(E-\omega)\,\dd\omega,
 \qquad A(0)=1 .
 \label{eqn N-22a}
\end{equation}
Equivalently, since $A_1=2$ at $N=2$, Eq.~\eqref{eqn E-11} gives $[C_1(-\ii(z+t_1))]^{1/2}\sim\ee^{-\gamma_E}/[\Gamma(z+t_1)]$ as $t_1\to\infty$, canceling the prefactor in Eq.~\eqref{eqn 4-10} and leaving
\begin{equation}
 \int_0^\infty\dd E\,\ee^{-zE}A(E)=\Gamma\ee^{\gamma_E}[C_1(-\ii z)]^{1/2}
 =\Gamma\ee^{\gamma_E}\widetilde P_1^{(N=4)}(z).
 \label{eqn N-22b}
\end{equation}
Hence $A(E)=\Gamma\ee^{\gamma_E}P_1^{(N=4)}(E)$ for all $E\ge0$, with total integral $\int_0^\infty A(E)\,\dd E=\Gamma\ee^{\gamma_E}$ and $A(\Gamma)\simeq0.6681$. 
For $E\gg\Gamma$, the integral in Eq.~\eqref{eqn N-22a} is dominated by $E-\omega=O(\Gamma)$, yielding $A(E)\sim\ee^{\gamma_E}(\Gamma/E)^3$.

Differentiating Eq.~\eqref{eqn N-19} in $z$ and inverting also yields Eq.~\eqref{eqn 4-8}. 
Only $\omega\le E$ contributes even for a pointlike core. 
General incoming packets give mixtures with weight $|f(E)|^2\dd E$. For distinct $i,j\in\{2,3,4\}$ at fixed $E$, the mean is $\int_0^E p_i(\omega)\dd\omega$. 
Acting on $\Phi_E$ at zero with $\partial_{t_i}-\partial_{t_j}$ gives zero by symmetry. 
Acting twice gives $2\int_0^E\omega p_i(\omega)\dd\omega$, proving Eq.~\eqref{eqn 4-16}. 
In particular,
\begin{equation}
 \frac{\dd}{\dd E}\Var_E(\mathcal E_i-\mathcal E_j)
 =2E\frac{\dd}{\dd E}\langle\mathcal E_i\rangle_E .
 \label{eqn N-25}
\end{equation}
This check holds for any passive linear current response that preserves frequency and has equal weights for $i$ and $j$ in this preparation.

At $p_i=1/4$ inverting $\prod_i(z+t_i)^{-1/4}$ gives the Dirichlet law~\cite{KhozeMassive}. 
For $E\ll\Gamma$ put $p_i=1/4+c_i(\omega/\Gamma)^2+O((\omega/\Gamma)^4)$, $c_1=3/4$, $c_{2,3,4}=-1/4$.
By $\sum_i c_i=0$ the relative correction in Eq.~\eqref{eqn N-19} is $\Gamma^{-2}\sum_i c_i/(z+t_i)^2$. 
For $x=\mathcal E_i/E$ keep only $t_i$, giving $(z+t_i)^{-1/4}z^{-3/4}$ at leading order. 
Increasing a denominator power $\alpha$ by two multiplies its inverse transform by the corresponding energy squared divided by $\alpha(\alpha+1)$. 
Thus
\begin{equation}
 f_{i,E}(x)=
 \frac{x^{-3/4}(1-x)^{-1/4}}{\pi\sqrt{2}}
 \left[1+c_i\rho^2\left(\frac{16x^2}{5}
 -\frac{16(1-x)^2}{21}\right)+O(\rho^4)\right].
 \label{eqn N-27}
\end{equation}
The correction integrates to zero. 
Its integral over $x>1/2$ gives
$\Pr(\mathsf F_i)=\Pr_0(\mathsf F)/4+c_i\rho^2\,64/(35\pi\sqrt2)+O(\rho^4)$.
Energy projectors require only current occupations. Fermion counts require relative phases.


To follow the half-energy cut through the inertia crossover, retain the complex amplitudes $S_{i1}(\omega)$ and use a level spacing $\Delta$ for the asymptotic states, independent of the cavity. 
At $E=(M+1/2)\Delta$, the incoming charge has conformal weight $1/2$, each outgoing charge $1/8$. 
Exceeding $E/2$ requires $k\ge k_0=\lfloor M/2\rfloor+1$ for either an excitation above the reference filling or a flavor oscillator level. 
For fixed flavor $i$ with $\nu_i=\delta_{i1}-1/2$, set $\widehat S_n=\sgn(\nu_i) S_{i1}(n\Delta)$, using charge conjugation when $\nu_i<0$ to work with the filled zero mode. 
For any sequence $v_n$ define
\begin{equation}
 A_v(z)=\exp\!\left(\sum_{n=1}^M v_n z^n/n\right).
 \label{eqn N-38}
\end{equation}
For the energy cut I sum $[z^m]A_{\widehat p}(z)$ times $[z^{M-m}]A_{1-\widehat p}(z)$ over $k_0\le m\le M$, where $\widehat p_n=|\widehat S_n|^2=p_i(n\Delta)$. 
This is the discrete form of Eq.~\eqref{eqn N-19}.

In Fig.~\ref{fig-4}(b) the change in $\Pr(\mathsf F)$ from $E=0$ to $E=\Gamma$ is less than $0.002$. 
It comes entirely from events with no quantum above $E/2$, since for every unitary response the remaining events contribute $\log 2$ by Eq.~\eqref{eqn 4-3}. 
To bound this change, write $u=\omega/E$ and vary the weight of one flavor from a constant $p$ to $p+c\,d(u)$ and that of all others combined by the opposite amount. 
For a pointlike core without Coulomb interactions $p=1/4$, $c_1=3/4$, $c_2=c_3=c_4=-1/4$ and $d(u)=\rho^2u^2/(1+\rho^2u^2)$. 
The probability that the selected flavor carries more than half the energy is
\begin{equation}
 \mathcal P(c)=F(p)+c\,\mathcal L[d]+\tfrac12c^2\mathcal H[d,d]+R_3(c),
 \qquad F(p)=I_{1/2}(1-p,p),
 \label{eqn N-41}
\end{equation}
where $I_x$ is the regularized incomplete beta function. 
Expanding in the change of weight retains the full dependence on $\rho$ in $d$.

Each variation in Eq.~\eqref{eqn N-19} assigns energy $uE$ to one side or, with opposite sign, the other. 
The remaining energy splits by the original beta law. 
Put $T_p(r,s)=I_{1/2}(1-p+s,p+r)$, $K_r(p)=\mathcal L[u^r]$ and $H_{rs}(p)=\mathcal H[u^r,u^s]$.
For $r>0$, inserting $\omega^r$ multiplies the unperturbed transform $z^{p-1}(z+t)^{-p}$ by $\Gamma_{\!E}(r)[(z+t)^{-r}-z^{-r}]$, with $t$ conjugate to the energy of the selected flavor. 
On inversion each term increases one parameter of the beta distribution by $r$. 
Two insertions give four terms. Dividing by the corresponding power of $E$ yields
\begin{align}
 K_r(p)&=\frac{T_p(r,0)-T_p(0,r)}{r},\nonumber\\
 H_{rs}(p)&=\frac{\Gamma_{\!E}(r)\Gamma_{\!E}(s)}{\Gamma_{\!E}(1+r+s)}
 \bigl[T_p(r+s,0)+T_p(0,r+s)-T_p(r,s)-T_p(s,r)\bigr].
 \label{eqn N-43}
\end{align}
A constant variation differentiates the probability with respect to the weight, giving $K_0=F'(p)$, $H_{0s}=\partial_p K_s(p)$ and $H_{00}=F''(p)$. 
Below I suppress the argument $p$ when it equals $1/4$.

For $D_{\rm F}=\Pr(\mathsf F_1)-\Pr(\mathsf F_2)$ the linear and quadratic coefficients are $c_1-c_2=1$ and $(c_1^2-c_2^2)/2=1/4$. 
For the sum over flavors they are zero and $3/8$. Thus $d(u)=\rho^2u^2-\rho^4u^4+O(\rho^6)$ gives
\begin{align}
 D_{\rm F}
 &=K_2\rho^2+\left(\tfrac14H_{22}-K_4\right)\rho^4+O(\rho^6)
 =\frac{64\rho^2}{35\pi\sqrt2}-\frac{4096\rho^4}{3861\pi\sqrt2}+O(\rho^6),
 \nonumber\\
 \Pr(\mathsf F)
 &=4F(1/4)+\frac{512\rho^4}{45045\pi\sqrt2}+O(\rho^6).
 \label{eqn N-44}
\end{align}
The recurrence relation for the incomplete beta function gives $H_{22}=4096/(135135\pi\sqrt2)$. 
The first correction to the sum has coefficient $0.002558$. 

At order $n\ge2$ a single $u_\ell>1/2$ decides the outcome, canceling all other assignments in pairs. 
Hence $u_\ell\le1/2$ suffices. 
Pair the $2^n$ assignments by switching the first quantum into the selected flavor. 
The indicator increases by zero or one. Half the pairs carry each sign, bounding the signed sum in magnitude by $2^{n-2}$. 
Only now relax $\sum_\ell u_\ell\le1$,
\begin{equation}
 |R_3(c)|\le\frac{\ee^{2|c|L}-1-2|c|L-2c^2L^2}{4},\qquad
 L=\int_0^{1/2}\frac{d(u)}u\,\dd u=\tfrac12\log(1+\rho^2/4).
 \label{eqn N-45}
\end{equation}
For $u>1/2$ the linear term gives exactly $\tfrac12\log[(1+\rho^2)/(1+\rho^2/4)]$. 
Below $1/2$ I expand $d(u)$ in a geometric series, replacing $K_{2j}$ by $K_{2j}-(1-4^{-j})/(2j)$ in the linear term. 
The full $H_{rs}$ already has the required support. 
The absolute value of the common ratio is at most $1/4$ for $\rho\le1$. 
At $\rho=1$, $\mathcal L[d]=0.266435$ and $\mathcal H[d,d]=0.005319$ give $D_{\rm F}=0.267764$ and $\Pr(\mathsf F)=0.879795$ with respective absolute error bounds $0.000212$ and $0.000226$. 
The independent calculation at fixed incident energy in Fig.~\ref{fig-4} gives $0.267709$ and $0.879747$, both within bounds. 
The argument uses the energies of the current modes. 
Counting individual fermions and antifermions above threshold requires the complex amplitudes.

\section{Outgoing fermion spectra and pair multiplicity}
\label{app-H}

How many fermions and antifermions carry the energy measured in Section~\ref{sec-4}? 
The phase $g(u)=e^{-i\vartheta(u)}$ rotates the Dirac sea projector $P_-$ to $gP_-g^\dagger$, whose kernel $\widetilde g(\epsilon-\epsilon^\prime)/(2\pi)$ connects states across zero energy over an interval $|\Omega|$ at transfer $\Omega$. 
The mean total count is
\begin{equation}
 N_{\rm f}[g]=\int\frac{d\Omega}{4\pi^2}|\Omega|\,|\widetilde g(\Omega)|^2 =\frac1{4\pi^2}\int du\,du'\frac{|g(u)-g(u')|^2}{(u-u')^2}
 =\frac1{\pi^2}\int du\,du'
 \frac{\sin^2[(\vartheta(u)-\vartheta(u'))/2]}{(u-u')^2}.
 \label{eqn N-2}
\end{equation}
The constant part drops out, and conjugating $g$ exchanges the traces. 
With a common time cutoff a smooth step $2\pi\nu$ gives two opposite-side integrals $\int_w^{T_{\rm obs}}du\,dv/(u+v)^2=\log(T_{\rm obs}/w)+O(1)$, proving Eq.~\eqref{eqn 5-12}~\cite{TongOut}. 
Integral winding cancels this logarithm, whereas the density amplitude $\beta_j(\omega)=i\widetilde J_j(\omega)/\sqrt\omega$ for $\omega>0$ still contributes $\nu^2\dd\omega/\omega$ to the count when $\widetilde J_j(0)=\nu$.

Take $\qb=(1,1)$ with an incident Lorentzian phase $\dot\vartheta=2w/(u^2+w^2)$, so that $\widetilde{\dot\vartheta}=2\pi e^{-w|\omega|}$. 
The retarded response $\mathcal R=(1+\Gamma^{-1}\partial_u)^{-1}$ gives $\vartheta_1=(1-\mathcal R)\vartheta$ and $\vartheta_2=-\mathcal R\vartheta$, which at $\Gamma w\gg1$ expand to
\begin{align}
 \vartheta_1=\Gamma^{-1}\dot\vartheta-\Gamma^{-2}\ddot\vartheta+O(\Gamma^{-3}),\quad
 \vartheta_2=-\vartheta(u-\Gamma^{-1})
 -\frac1{2\Gamma^2}\ddot\vartheta(u-\Gamma^{-1})+O(\Gamma^{-3}).
 \label{eqn N-5}
\end{align}
The first flavor has zero winding, with mean excitation count
\begin{equation}
 \langle N_{\rm exc}\rangle=\frac1{4\pi^2\Gamma^2}\int d\omega\,|\omega|\,
 |\widetilde{\dot\vartheta}(\omega)|^2+O((\Gamma w)^{-4})
 =\frac1{2\Gamma^2w^2}+O((\Gamma w)^{-4}).
 \label{eqn N-6}
\end{equation}
Here $\widetilde{\dot\vartheta}^{\,*}\widetilde{\ddot\vartheta}$ is imaginary and odd, so the imaginary $\Gamma^{-1}$ and real $\Gamma^{-2}$ terms in the Fourier transform of $g_1=e^{-i\vartheta_1}$ cannot interfere. 
In channel 2, remove the delay $\Gamma^{-1}$ and write $g_2=(g_0V)^\dagger$ with $g_0=(u+iw)/(u-iw)$ and $V=\exp[-i\ddot\vartheta/(2\Gamma^2)+O(\Gamma^{-3})]$. 
For $\eta_0=\sqrt{w/\pi}/(u+iw)$ one has $g_0^\dagger P_\pm g_0=P_\pm\pm|\eta_0\rangle\langle\eta_0|$, hence
\begin{equation}
 N_{\rm f}[g_2]=N_{\rm f}[g_0 V]=1+N_{\rm f}[V]-2\norm{P_+V^\dagger\eta_0}^2.
 \label{eqn N-7}
\end{equation}
The vacancy gives one antifermion, while both corrections are quadratic in the distortion and thus $O((\Gamma w)^{-4})$. 
Appendix~\ref{app-K} distinguishes the leading mean pair count $1/[4(\Gamma w)^2]$ in channel 1 from the exclusive probability.

To count pairs at fixed energy, consider the two cases $p=0,2$ in Table~\ref{table-2}, where each phase changes sign across the pulse. 
Before projection the displacements factorize over flavors in the compact sector fixed by the vertex, with zero-mode energy vanishing in infinite volume. 
Smoothing the cutoff above $\epsilon$ changes only normalization since projection empties all higher modes. 
Fourier transforming the derivative of each orbital phase $g_i=e^{-i\vartheta_i}$, at small transfer,
\begin{equation}
 \frac{|\widetilde g_i(\Omega)|^2}{4\pi^2}
 \sim\frac{|g_i(+\infty)-g_i(-\infty)|^2}{4\pi^2\Omega^2}
 =\frac{1}{\pi^2\Omega^2}.
 \label{eqn N-8}
\end{equation}
Integrating over $\Omega>k$ yields $1/(\pi^2 k)$ for either sign~\cite{TongOut}. 
Since both smoothed and Lorentzian pulses have $\dot g_i=O(|u|^{-2})$, the finite absolute half moment gives $\widetilde{\dot g_i}(\Omega)-\widetilde{\dot g_i}(0)=O(|\Omega|^{1/2})$ and hence an integrable $O(k^{-1/2})$ correction. 
Before projection, setting $X=N_i^\pm(\mu)$ and $L=\log(\epsilon/\mu)$ yields
\begin{equation}
 \langle X\rangle_i=L/\pi^2+O(1),\qquad
 \Var_i X=\Tr[C(1-C)]\leq\Tr C=\langle X\rangle_i .
 \label{eqn N-9}
\end{equation}
Here $C=PC_0P$ restricts the rotated negative-energy projector $C_0$ (or its complement for antifermions) to counted orbitals so that $0\le C\le1$, and Wick contraction gives the variance. 
Take infinite volume before $\mu\downarrow0$.

At fixed energy let $H_i$ denote flavor $i$ energy and $W_i(y)$ the density for the other three combined, zero at $y<0$. 
Since $[X,H_i]=0$,
\begin{equation}
 \langle F(X)\rangle_{p,\epsilon}
 =\frac{\langle F(X)\,W_i(\epsilon-H_i)\rangle_i}
        {\langle W_i(\epsilon-H_i)\rangle_i},
 \label{eqn N-10}
\end{equation}
whose denominator is finite and positive at $\epsilon$. 
Each index $\nu_i^2=1/4$ gives threshold densities proportional to $x^{-3/4}$ for $H_i$ and $y^{-1/4}$ for the remainder (Appendix~\ref{app-E}), so $\int_0^\epsilon x^{-3/4}(\epsilon-x)^{-1/2}\dd x<\infty$ makes even the squared weight integrable. 
Cauchy-Schwarz gives
\begin{equation}
 \left\langle\left|X-L/\pi^2\right|\right\rangle_{p,\epsilon}
 \leq\frac{\langle W_i^2\rangle_i^{1/2}}{\langle W_i\rangle_i}
 \left\langle (X-L/\pi^2)^2\right\rangle_i^{1/2}
 =O_\epsilon(\sqrt L),
 \label{eqn N-12}
\end{equation}
with $W_i=W_i(\epsilon-H_i)$. Only the unprojected state required Wick contraction. 
Bounding the absolute deviation of $\min(N_i^+,N_i^-)$ from $L/\pi^2$ by the sum of the two deviations and summing over flavors proves Eq.~\eqref{eqn 5-15} independently of the half-turn signs, also for the exponential packet of Section~\ref{sec-5}. 
On each event follow $L_j=j^3$. 
By Eq.~\eqref{eqn N-12} and Markov's inequality, any fixed deviation of $X/L_j$ from $1/\pi^2$ has probability $O(j^{-3/2})$, so summability, monotonicity, and $L_{j+1}/L_j\to1$ give almost sure convergence for all $L$ and hence almost sure divergence of the pair count.

For a collision at $N\ge3$ use $f_w(E)=\sqrt{2w}\,e^{-wE}$, $E>0$. 
The winding $\nu_i=\delta_{i1}-2/N$ gives squared jump $4\sin^2(\pi\nu_i)$ in Eq.~\eqref{eqn N-8}, so before projection either sign has mean $L\sin^2(2\pi/N)/\pi^2+O(1)$ and variance $O(L)$, and Chebyshev on $L_j=j^2$ gives the almost sure coefficient. 
Projection needs only absolute continuity in one flavor: the rest have index $1-\nu_i^2>0$, so with $\ell_i(\omega)=\ee^{-2w\omega}\sum_{j\ne i}p_j(\omega)$, Laplace differentiation gives the density $W_i$ of their energy measure $P_{\ne i}$ through
\begin{equation}
 yP_{\ne i}(\dd y)=\dd y\int_{[0,y]}\ell_i(y-x)P_{\ne i}(\dd x).
\nonumber
\end{equation}
Divergence of $\int_0\ell_i(\omega)\dd\omega/\omega$ excludes an atom at zero. 
Equation~\eqref{eqn N-10} weights every finite set of cuts, hence the countable sequence, by $W_i(\epsilon-H_i)/(2w\ee^{-2w\epsilon})$, keeping null sets null for fixed $\epsilon>0$ without square integrability. 
Intersecting the probability-one events for all flavors and signs and summing the minima yields $N\sin^2(2\pi/N)/\pi^2$. 
At $N=2$ the jumps vanish and this logarithmic argument ceases to apply.

\subsection{Fermions and antifermions above the energy cut}
\label{app-H.1}

Write $n_{i\sigma}(k\mid E)\dd k$ for the inclusive number of fermions ($\sigma=+1$) or antifermions ($\sigma=-1$) of flavor $i$ and energy $k>0$. 
With $\nu_i=\delta_{i1}-1/2$, put $r=2\sigma\nu_i=\pm1$ and $\nu=r/2$. 
In the infrared limit, the energy density $E \ n_{i\sigma}(xE\mid E)=F_\nu(x)$ for $0<x<1$, where with $l=x^{-1}-1$, gives (cf. Eq.~(B.15) of Ref.~\cite{TongOut})
\begin{align}
 F_{r/2}(x)
 =\frac{1}{\pi^2}\int_0^l
 \left[\frac{(1+y)(1+l-y)}{y(l-y)}\right]^{r/2}\dd y
 =\frac{1}{\pi^2}\left[\frac{\mathbb E(1-x^2)}{x}
 +r\mathbb K(1-x^2)\right].
 \label{eqn N-28}
\end{align}
Substituting $y=l\sin^2v$ and applying the quadratic elliptic transformation gives the second line. 
Integration above $1/2$ yields $0.188$ for the sign of $\nu_i$ (fermion in flavor 1, antifermion elsewhere) and $0.00340$ otherwise, while Eq.~\eqref{eqn 5-2} follows from $\partial_x[\mathbb E(1-x^2)-\mathbb K(1-x^2)]=\mathbb E(1-x^2)/x$. 
As $h\uparrow1$ the flavor-summed beta tail behaves as $16(1-h)^{3/4}/(3\pi\sqrt2)$ and the excitation tail as $4(1-h)/\pi$, whose ratio gives Eq.~\eqref{eqn 5-4}.

For unequal cuts, condition on $x=\mathcal E_i/E$ with infrared density $b(x)=x^{-3/4}(1-x)^{-1/4}/(\pi\sqrt2)$. 
Projecting the packet separately onto $xE$ and $(1-x)E$ cancels the complement with a constant packet factor, and rescaling by $xE$ preserves $\nu_i^2\dd\omega/\omega$ and its constant phase. 
Excitation fractions within this flavor are thus independent of $x$, and summing signs removes the sign of $\nu_i$ by conjugation. 
Let $g_*(r)\dd r$ count excitations of both signs on average in this one flavor at $r=k/\mathcal E_i$. 
With $y=k/E$ and $n(y)=2\mathbb E(1-y^2)/(\pi^2y)$ from Eq.~\eqref{eqn 5-1},
\begin{equation}
 n(y)=\int_y^1 b(x)g_*(y/x)\frac{\dd x}{x}
 =\frac{y^{-3/4}}{\pi\sqrt2}\int_y^1 (r-y)^{-1/4}g_*(r)\dd r .
\nonumber
\end{equation}
For $m\ge1/2$ at most one excitation in this flavor exceeds $m\mathcal E_i$. 
Multiplying by $y^{3/4}(y-m)^{-3/4}$ and integrating from $m$ to 1 gives its probability
\begin{equation}
 Q_*(m)=\int_m^1 g_*(r)\dd r
 =\int_m^1\frac{y^{3/4} n(y)}{(y-m)^{3/4}}\,\dd y ,
\nonumber
\end{equation}
since the inner integral is $\mathrm B(1/4,3/4)=\pi\sqrt2$. 
Set $Q_*(m)=0$ for $m\ge1$. 
For $h,a\ge1/2$ and $h<1$, only the selected flavor can supply an excitation above $aE$, so
\begin{equation}
 \Pr_0(K>aE\mid\max_i\mathcal E_i>hE)
 =\frac{\int_h^1 b(x)Q_*(a/x)\,\dd x}{\int_h^1 b(x)\,\dd x}.
\nonumber
\end{equation}
This reproduces the ratio in Eq.~\eqref{eqn 5-2} for $a=h$, whereas for $a=1/2$ the limit as $h\to1$ is $Q_*(1/2)\simeq0.994$. 
The two experiments test different properties of the same outgoing state.

At the fixed point, conjugating selected outgoing flavors reverses their $\nu_i$ at fixed energy, mapping Eq.~\eqref{eqn 5-14} to the collision. 
Thus Eq.~\eqref{eqn 5-1} checks the soft coefficient for $p=0,2$ despite the different source charges.

To compute the leading finite-inertia correction, note that within a flavor the sum and maximum commute in the occupation basis, and at most one excitation clears $hE$ for $h\ge1/2$, so $\Pr(\mathsf T_i)=\sum_{\sigma=\pm1}\int_{hE}^E n_{i\sigma}(k\mid E)\dd k$. 
Only the auxiliary packet of Eq.~\eqref{eqn N-17} is represented by a rotated Dirac sea, whose phases $g_{i+}=\exp(-i\vartheta_i)$ and $g_{i-}=g_{i+}^*$ obey $\widetilde{\dot\vartheta}_i=S_{i1}\widetilde{\dot\vartheta}$ for $\vartheta(u)=\pi+2\arctan(u/w)$. 
With $G_{i\sigma}(k,w)=\int e^{iku}g_{i\sigma}(u)\dd u/(2\pi)$, the negative-energy projector gives $\int_k^\infty|G_{i\sigma}(q,w)|^2\dd q$. 
Differentiating the lower limit and using the incident density $ze^{-zE}$, $z=2w$ (Appendix~\ref{app-G}), yields
\begin{equation}
 \int_0^\infty\ee^{-zE}D(E,k)\dd E
 =\frac{|G_{i\sigma}(k,z/2)|^2}{z},\qquad D(E,k)=-\partial_k n_{i\sigma}(k\mid E),\quad k>0.
 \label{eqn N-30}
\end{equation}
A time translation changes only the phase of $G_{i\sigma}$, so we may first remove the delay linear in $\omega/\Gamma$,
\begin{equation}
 \sigma\ee^{\ii\omega/(2\nu_i\Gamma)}S_{i1}(\omega)
 =\nu+r c_i(\omega/\Gamma)^2+O((\omega/\Gamma)^3).
 \label{eqn N-31}
\end{equation}
Thus $g=\exp(-\ii\nu\vartheta)$ changes at second order by $\ii r c_i\ddot\vartheta g/\Gamma^2$. 
Define $G(k,w)=\int\dd u\,\ee^{\ii ku}g(u)/(2\pi)$ for $k>0$ and denote the coefficient of $\Gamma^{-2}$ by $\delta$. 
Differentiating the Lorentzian phase, for which $\dot\vartheta=2w/(u^2+w^2)$ and $\partial_w\vartheta=-2u/(u^2+w^2)$, gives
\begin{equation}
 \delta G=\frac{r c_i}{1-\nu^2}
 \left(\frac{k^2}{\nu}-\frac{k}{w}+k\partial_w\right)G .
 \label{eqn N-32}
\end{equation}

Write $A(z,k)=|G(k,z/2)|^2/z$. 
By Eq.~\eqref{eqn N-32} the coefficient of $\Gamma^{-2}$ on the right of Eq.~\eqref{eqn N-30} is $2r c_i k[(k/\nu-1/z)A+\partial_z A]/(1-\nu^2)$. 
The derivative gives a factor $-E$ under the Laplace transform, and division by $z$ integrates the density up to $E$. 
Inverting yields
\begin{equation}
 \delta D(E,k)=\frac{2r c_i k}{1-\nu^2}
 \left[\left(\frac{k}{\nu}-E\right)D_0(E,k)
 -\int_0^E D_0(E',k)\dd E'\right],
 \label{eqn N-34}
\end{equation}
where $D_0$ differentiates $E^{-1}F_\nu(k/E)\Theta(E-k)$ with an overall minus sign and includes $\delta(E-k)/(\pi E)$ for $\nu=1/2$. 
For $0<k<E$, differentiating the lower limit as well gives
\begin{equation}
 \int_0^E D_0(E',k)\dd E'
 =-\partial_k\int_k^E \frac{\dd E'}{E'}F_\nu(k/E')
 =-\partial_k\int_{k/E}^1\frac{\dd y}{y} F_\nu(y)
 =\frac{F_\nu(k/E)}{k}.
 \label{eqn N-35}
\end{equation}
Integrating $\delta D$ over excitation energy from $k$ to infinity keeps the endpoint term, yielding for energy bins in terms of $x=k/E$
\begin{equation}
n_{i\sigma}(xE\mid E) E
 = F_\nu(x)+\frac{2r c_i\rho^2}{1-\nu^2}\,L_\nu(x)+O(\rho^4),\hskip2mm
 L_\nu(x)=x(x/\nu-1)F_\nu(x)+2\int_x^1(y/\nu-1)F_\nu(y)\dd y .
 \label{eqn N-36}
\end{equation}
Summing over signs, integrating over $x>h\ge1/2$, and changing the order of integration gives
\begin{equation}
 \Pr(\mathsf T_i)=\Pr_0(\mathsf T)/4+c_i\rho^2 B_{\rm f}(h)+O(\rho^4),\hskip2mm
 B_{\rm f}(h)=\frac83\sum_{r=\pm1} r
 \int_h^1(3x-2h)(2rx-1)F_{r/2}(x)\dd x .
 \label{eqn N-37}
\end{equation}
At the half-energy cut the two contributions are $0.3462$ for $r=+1$ and $0.0169$ for $r=-1$, summing to the coefficient in Eq.~\eqref{eqn 5-6}. 
The energy moment of both signs together gives $1/4+c_i\rho^2/3+O(\rho^4)$, in agreement with Eq.~\eqref{eqn 4-16}.

To justify the $O(\rho^4)$ remainder in Eq.~\eqref{eqn N-36} after integrating over a bin $x\ge x_0>0$, project Eq.~\eqref{eqn N-17} at spacing $\Delta$ onto fixed oscillator energy, where each current quantum supplies one $S_{i1}(\omega)$. 
Dividing out the infrared amplitude and translation in Eq.~\eqref{eqn N-31} leaves unity, a real quadratic correction, and an imaginary cubic one. 
Since $\sum_\ell\omega_\ell^m\le E^m$ for $m\ge1$, the product remainder is $O(\rho^4)$ uniformly in $\Delta$. 
Rephasing the current oscillators in each charge sector to make their fermion bilinears real eliminates cubic interference in occupation projectors. 
Because the count is bounded by $1/x_0$, the integrated estimate survives the continuum limit without pointwise endpoint control.

\subsection{A check across the inertia crossover}
\label{app-H.2}

For the fermion and antifermion cut, take $k_0$ and $\widehat S_n$ as in Appendix~\ref{app-G} and use Eq.~\eqref{eqn N-38} to form the Fourier coefficients $U_l(v)$ of the packet phase,
\begin{equation}
 U_l(v)=[y^l]A_{\widehat S}(vy)A_{-\widehat S^*}(v/y),\qquad v=\ee^{-w\Delta}.
 \label{eqn N-39}
\end{equation}
Truncate probabilities at $v^{2M}$. 
With $k\le0$ initially filled, a fermion at $k>0$ requires shift $l\ge k$, while a vacancy at $-k$ requires shift $-l$ from an empty level with $l\ge k+1$. 
Level $M$ has weight $(1-v^2)v^{2M}$, so dividing by $1-v^2$ and extracting $[v^{2M}]$ gives
\begin{equation}
 \Pr_M(\mathsf T_i)=[v^{2M}]
 \frac{\displaystyle\sum_{l=k_0}^M
 [(l-k_0+1)|U_l(v)|^2+(l-k_0)|U_{-l}(v)|^2]}{1-v^2}.
 \label{eqn N-40}
\end{equation}
Conjugating coefficients at real $v$ and undoing conjugation for $\nu_i<0$, $U_{\pm l}$ counts $\sigma=\pm\sgn\nu_i$. 
Table~\ref{table-3} and Fig.~\ref{fig-4} use the extrapolation $(X_M-6X_{2M}+8X_{4M})/3$ at fixed $E/\Gamma$ with $M=600$, canceling $M^{-1}$ and $M^{-2}$. 
Halving all levels changes every result by less than $10^{-7}$, and small $E/\Gamma$ recovers both coefficients of Eq.~\eqref{eqn 5-6}.

\begin{table}[htbp]
\centering
\begin{tabular}{@{}ccccc@{}}
\toprule
$E/\Gamma$ & $\Pr(\mathsf F)$ & $\Pr(\mathsf T)$ & $D_{\rm F}$ & $D_{\rm T}$\\
\midrule
$0$ & $0.877800$ & $0.766361$ & $0.000000$ & $0.000000$\\
$0.1$ & $0.877801$ & $0.766361$ & $0.004092$ & $0.003610$\\
$0.2$ & $0.877804$ & $0.766366$ & $0.016091$ & $0.014194$\\
$0.5$ & $0.877949$ & $0.766569$ & $0.090137$ & $0.079501$\\
$1$ & $0.879747$ & $0.769314$ & $0.267709$ & $0.236924$\\
$2$ & $0.894399$ & $0.793590$ & $0.558449$ & $0.505709$\\
\bottomrule
\end{tabular}
\caption{
Probability that a flavor ($\mathsf F$) or one fermion or antifermion ($\mathsf T$) carries more than half the incident energy. 
The last two columns give the probability for flavor~1 minus that for flavor~2. Flavors 2, 3 and 4 are equivalent. 
The first row gives the infrared limit.}
\label{table-3}
\end{table}

\section{Fermion counting and charge sectors}
\label{app-I}

Whereas Eq.~\eqref{eqn 2-6} includes polarization and the endpoint $\Delta p$ even when $\langle\Delta p\rangle=0$, a detector counts integer transfers: an outgoing negative-energy vacancy registers as an antifermion when a detector fermion fills it, while losing a fermion to prepare the beam is a different process (Appendix~\ref{app-T}). 
Between transfers the detector gauge phase cancels the fermion endpoint phases, though a weak orbital probe still depends on its trajectory. 
Writing the outgoing fermion as a twist times the free composite~\cite{GengWangInstantons} leaves the twist at the transfer vertex (Section~\ref{sec-7}). 
Below I assume complete matched orbitals in the accepted band (Appendix~\ref{app-T.2}).

For integer occupation $N_D$ with projectors $P_n$, two measurements~\cite{LevitovLesovik1993,LeeLevitovYakovets1995} give
\begin{equation}
 \mathcal I_{\Delta n}(X)=\sum_nP_{n+\Delta n}UP_nXP_nU^\dagger P_{n+\Delta n},
 \label{eqn J-3}
\end{equation}
whose sum over $\Delta n$ preserves the trace. 
For a simultaneous energy measurement, take commuting $N_D,H_D$ at finite volume with joint projectors $\Pi_{n,E}$ and $W_{\lambda,s}=e^{i\lambda N_D+isH_D}$. 
The first measurement dephases $\rho$ to $\mathcal D_D(\rho)=\sum_{n,E}\Pi_{n,E}\rho\Pi_{n,E}$, and inserting the second projectors gives
\begin{equation}
 \chi_D(\lambda,s)=\sum_{m,n,E',E} e^{i\lambda(m-n)+is(E'-E)}
 \Tr[\Pi_{m,E'}U\Pi_{n,E}\rho\Pi_{n,E}U^\dagger] 
 =\Tr[W_{\lambda,s}UW_{\lambda,s}^\dagger\mathcal D_D(\rho)U^\dagger].
 \label{eqn J-20}
\end{equation}
For number alone use $s=0$ and $\mathcal D_D(\rho)=\sum_n P_n\rho P_n$. Setting $s=0$ after an energy measurement can still remove coherence within one $n$. 
Both prescriptions give $\chi_D(0,0)=1$ and $2\pi$ periodicity in $\lambda$, also in the infinite-volume limit. 
By contrast, integrating the local current over a sharp rectangular time gate $N_T=\int_0^T\dd u\,J_j(u)$ does not define a cutoff-independent integer counter. 
With the exponential point-splitting correlator $\langle J_j(t)J_l(0)\rangle=\delta_{jl}/[4\pi^2(\Lambda^{-1}+it)^2]$ of Appendix~\ref{app-C}, the vacuum variance diverges logarithmically with the ultraviolet cutoff,
\begin{equation}
 \Var_0 N_T=\frac{1}{4\pi^2}\log(1+\Lambda^2 T^2),
 \label{eqn J-20a}
\end{equation}
even though the mean excess transfer is finite. 
Resolving fluctuations of integrated currents therefore requires a finite switching time, distinct from the discrete orbital transfer in Eq.~\eqref{eqn J-20}.

For rotor paths $\alpha_\pm$ let $u_\pm$ be the one-particle propagators and $n$ the initial one-particle occupation operator. 
For a quasifree product preparation with $N_D=d\Gamma(\Pi_D)$, $H_D=d\Gamma(h_D)$, and $[n,\Pi_D]=[n,h_D]=[\Pi_D,h_D]=0$, the initial measurement is immaterial and the bilinear trace identity~\cite{Klich,GutmanFCS2010} gives all cumulants,
\begin{equation}
 \mathcal F_{\lambda,s}[\alpha_+,\alpha_-]
 =\det[1-n+n u_-^\dagger e^{i\lambda\Pi_D+ish_D}u_+e^{-i\lambda\Pi_D-ish_D}].
 \label{eqn J-6}
\end{equation}
Equal histories give $\chi_D$, and for number alone $[n,\Pi_D]=0$ suffices. 
Coupled equilibrium adds the Euclidean leg of Eq.~\eqref{eqn D-1}, with twists at the measurement times. 
Luttinger-liquid counting uses the same determinant~\cite{GutmanFCS2010,Klich}, where the interface charge depends on the junction and even the noise depends on detector position~\cite{LeeLevitov1996}.

By contrast a sector of charges $n+a$ has $\chi_a(\lambda+2\pi)=e^{2\pi ia}\chi_a(\lambda)$, so each semiton characteristic function changes sign under this shift, whereas a common shift of all four counting fields has unit multiplier since the entries of $R\bm e_1$ sum to $-1$. 
A transfer $\boldsymbol\nu\to\boldsymbol\nu-\sigma\bm e_i$ with $\sigma=\pm1$ preserves the fractional class. 
Summing unresolved partitions loses relative sector phases, which require a reference to measure (Appendix~\ref{app-T.2}). 
For $k=2$ in four unit channels the incoming phases $-2\pi$ give unit integer characteristic function while the charged endpoints give visibility $\sim t^{-4}$.

For a partitioned beam the leading long-time term in $\log\chi_{\rm ex}$ near $\lambda=0$ is $[Vt/(2\pi)]\log[1+\mathcal P(e^{i\lambda}-1)]$. 
The exact detector characteristic function remains periodic, and away from zeros of the factor inside the logarithm its modulus decays with rate
\begin{equation}
 -\frac V{4\pi}\log[1-4\mathcal P(1-\mathcal P)\sin^2(\lambda/2)].
 \label{eqn J-7}
\end{equation}

To compare environmental resolution on preparation branches $|a\rangle$ with charge insertions $k_a$, let a resolved reference carry compensating charge. 
Vacuum modes in $B=[\mu,\Lambda]$ undergo
\begin{equation}
 V_B=\sum_a|a\rangle\langle a|\otimes D_B(k_a\beta),\qquad
 \int_B|\beta|^2d\omega=\int_Bd\nu_1.
 \label{eqn J-8}
\end{equation}
Tracing those modes gives their coherent-state Gram matrix,
\begin{equation}
 (\mathcal E_B\rho)_{ab}=C^B_{ab}\rho_{ab},\qquad
 |C^B_{ab}|=\exp\!\left[-\tfrac12(k_a-k_b)^2\int_Bd\nu_1\right].
 \label{eqn J-9}
\end{equation}
This map is completely positive and trace preserving, its factors multiply across disjoint shells, and compact zero modes stay in the resolved branch labels. 
For $K=\sum_a k_a|a\rangle\langle a|$ and $\Lambda=\mu e^\ell$,
\begin{equation}
 \frac{d\rho}{d\ell}=-i[H_\ell,\rho]
 +r(\ell)\left(K\rho K-\tfrac12\{K^2,\rho\}\right),\qquad
 r(\ell)=\frac\kappa{1+(\mu e^\ell/\Gamma)^2},
 \label{eqn J-10}
\end{equation}
where $H_\ell$ retains preparation phases and $r\to\kappa$ at $\Lambda\ll\Gamma$. 
After removing phases, the semigroup parameter $\int_0^\ell r(s)\,ds$ is additive across adjacent bands yet bounded for fixed $\mu>0$, growing linearly in $\ell$ only in the infrared, while waiting time still follows the rotor response. 
In soft QED~\cite{ReySoft}, squared differences of eikonal amplitudes govern coherence and individual squared amplitudes the energy law. 
Similarly, for a neutral cycle $T^kH_\theta T^{-k}=H_{\theta+2\pi k}$ gives Eq.~\eqref{eqn 5-19}, where the two branches differ by $k\beta(1-e^{-i\omega t})$. 
Half its squared norm is $-\log|\mathcal L_k|=\int d\nu_k(1-\cos\omega t)$, fixing $A_k$ and keeping the phase gives the transform of $P_k$ in Eqs.~\eqref{eqn 3-2}, \eqref{eqn 3-3}.

\section{The charge lattice, boundary entropy and scattering phase}
\label{app-J}

For primitive $\qb$, the order of the twist in Section~\ref{sec-5} also fixes the boundary entropy. 
Set $D=Q^2$ and $m=D/\gcd(D,2)$. 
Since B\'ezout's identity $\sum_j u_jq_j=1$ with integral $u_j$ implies that $c\qb\in\mathbb Z^N$ holds only for integral $c$, the reflected vector $R\nb$ is integral for $\nb\in\mathbb Z^N$ precisely when $D\mid 2\qb\cdot\nb$, or $m\mid\qb\cdot\nb$. 
The homomorphism $\nb\mapsto\qb\cdot\nb\bmod m$ is onto, with kernel $\Lambda_R$ of index $m$, and its dual contains $\mathbb Z^N+\mathbb Z\wb$ for $\wb=-2\qb/D$. 
Because $\wb$ has order $m$ modulo integers, the indices agree and give
\begin{equation}
 \Lambda_R^*=\mathbb Z^N+R\mathbb Z^N=\mathbb Z^N+\mathbb Z\wb,\qquad
 \Lambda_R^*/\mathbb Z^N\simeq\mathbb Z_m .
 \label{eqn M-4}
\end{equation}

At low frequency $\alpha=\alpha_0+\wb\cdot\phib^{\inb}$, so the operator $T^k:\ee^{i\nb\cdot\phib^{\inb}}:$ carries incoming vector $\vb=\nb+k\wb$, electric charge $K=k-\qb\cdot\nb/2$, and scaling dimension $h=|\vb|^2/2$, while a flavor generator $\bm t\perp\qb$ measures $\bm t\cdot\nb$. 
Projecting onto the charged and orthogonal directions yields
\begin{equation}
 2h=\frac{4K^2}{Q^2}+|P_\perp\nb|^2,\qquad
 Q^2|P_\perp\nb|^2=\sum_{i<j}(n_iq_j-n_jq_i)^2.
 \label{eqn M-5}
\end{equation}
At integral $K$, choosing $\nb=0$ and $k=K$ attains $h=2K^2/Q^2$. 
Within a given flavor representation one must also impose parity, so a bosonic Hamiltonian term requires
\begin{equation}
 \sum_jn_j=0\pmod2,\qquad k\in\mathbb Z,\qquad K=0,
 \label{eqn M-6}
\end{equation}
together with conservation of its unbroken flavor charges. 
For example, for $\qb=(1,1,2)$ the odd-parity operator $\nb=(0,0,1),\,k=1$ has $h=1/6$, whereas electric neutrality requires $n_1+n_2$ to be even and even fermion parity then forces $n_3$ to be even as well. 
Writing
\begin{equation}
 \nb=(r+d,r-d,2s),\qquad k=r+2s,\qquad r,d,s\in\mathbb Z ,
 \label{eqn M-7}
\end{equation}
Eq.~\eqref{eqn M-5} gives $h=d^2+2(r-s)^2/3$ with positive minimum $2/3$, which without further symmetries is attained by $\nb=(1,1,0),\,k=1$ and is forbidden if charge conservation under $\bm t=(1,1,-1)$ (under which it carries charge two) survives.

For even $N$ with $q_j=1$, the neutral pair $\nb=\bm e_i+\bm e_j$ ($i\ne j$), $k=1$ has $h_{ij}=1-2/N$~\cite{AffleckSagi}. 
At fixed $s=\sum_jn_j=aN+r$ ($0\leq r<N$), the minimum has $r$ entries equal to $a+1$ and the rest equal to $a$, giving $N|P_\perp\nb|^2=r(N-r)$ with neutrality fixing $s=2k$. 
For even $N\geq4$ the first nonzero allowed value is $r=2$, whereas at $N=2$ one has $r=0$ and the minimizing vector $\nb=(k,k)$ has $h=0$, belonging to the identity sector. 
Imposing conservation of every $\bm t\perp\qb$ forces $\nb\parallel\qb$, and electric neutrality then sets $\vb=0$.

Attaching the fermion vertex changes the exponent to $|\nb+k\wb|^2$, whose cross term is the interference between the inserted fermion vertex and the displaced density modes~\cite{Mahan,NozieresDeDominicis,AffleckLudwigEdge}. 
Core matching with common point splitting gives
\begin{equation}
 \Psi_j^\dagger=T^{-q_j}\psi_j^{\outb\dagger}=\psi_j^{\inb\dagger},
 \label{eqn M-9}
\end{equation}
whose adjoint is $\psi_j^{\outb}=\psi_j^{\inb}T^{-q_j}$. 
The composite $\Psi_j^\dagger$ creates an incoming fermion and propagates freely~\cite{LoladzeOkui,LoladzeOkuiTong}. 
Its zero-frequency outgoing vector $R\bm e_j=\bm e_j-2q_j\qb/Q^2$ has unit norm by the cancellation in Eq.~\eqref{eqn F-4}, so interference cancels the cloud norm while preserving the lattice sector. 
Left multiplication of Eq.~\eqref{eqn M-9} by $T^{q_j}$ recovers the bare creation field (Appendix~\ref{app-E}). 
Note that static overlap depends on the phase-shift norm in a specified branch~\cite{Anderson}, so in a coherent branch sum one must keep each source amplitude and reference endpoint, with the source fixing $k$ and the preparation.

For allowed vertices, Gaussian contraction gives $\mathcal O_{\vb}(t)\mathcal O_{\vb'}(0)\sim(it)^{\vb\cdot\vb'}\mathcal O_{\vb+\vb'}(0)$. 
Expanding $\sum_{\vb}y_{\vb}\int\dd\tau\,\mathcal O_{\vb}$ produces the weight $\prod_{a<b}|\tau_a-\tau_b|^{\vb_a\cdot\vb_b}$ with $\sum_a\vb_a=0$ enforced by zero-mode integration, leading flow $dy_{\vb}/d\ell=(1-h_{\vb})y_{\vb}$, and fusion generating $\vb+\vb'$. 
The insertions thus form a one-dimensional Coulomb gas with logarithmic interactions~\cite{AndersonYuval}, where the current and torque fix $\wb$ and Eq.~\eqref{eqn M-6} selects the allowed interactions on the lattice.

The same charge lattice fixes the boundary entropy. 
Folding the radial channels gives the boundary state~\cite{SmithTong}
\begin{equation}
 |B_R\rangle=g_R\sum_{\nb\in\Lambda_R}
 e^{i\vartheta(\nb)}|\nb,R\nb\rangle\!\rangle
 \label{eqn P-7}
\end{equation}
with strip amplitude $g_R^2\sum_{\nb\in\Lambda_R}\widetilde q^{|\nb|^2/2}/\eta_{\rm D}(\widetilde q)^N$, where $\eta_{\rm D}$ is the Dedekind eta function. 
Poisson resummation replaces $\Lambda_R$ by $\Lambda_R^*$ with prefactor $g_R^2/\Vol\Lambda_R$, so unit vacuum multiplicity fixes~\cite{Cardy,SmithTong}
\begin{equation}
 g_R^2=\Vol\Lambda_R=m.
 \label{eqn P-8}
\end{equation}
The dual lattice determines the open-channel vertices. For even $Q^2$ and a unique vacuum, the boundary entropy $\log g_R=\tfrac12\log(Q^2/2)$~\cite{AffleckLudwigEntropy} supplies the constant, and the charged scattering phase fixes the temperature dependence.

Only $S_c=e^{2i\delta_c}$ shifts the density of states, with $\delta_c=\pi/2+\arctan(\omega/\Gamma)$ giving $\Delta\rho=\delta_c^\prime/\pi=\Gamma/[\pi(\Gamma^2+\omega^2)]$, the frequency dependence of Eq.~\eqref{eqn 5-27}. 
After ground-state subtraction~\cite{DashenMaBernstein}, integration by parts and Binet's formula give, for $x=\Gamma/(2\pi T_b)$,
\begin{align}
 F_\delta&=T_b\int_0^\infty\dd\omega\,\Delta\rho\log(1-e^{-\omega/T_b})
 =-T_b[\log\Gamma_{\!E}(x)-(x-\tfrac12)\log x+x-\tfrac12\log(2\pi)],\label{eqn P-3}\\
 & \hskip2cm S_\delta=\Phi(x)=\tfrac12-\tfrac12\log(2\pi x)
 +\log\Gamma_{\!E}(1+x)+x-x\psi(1+x).
 \label{eqn P-4}
\end{align}
At low temperature,
\begin{equation}
 \Phi(x)=\frac1{6x}+O(x^{-3}),\qquad
 \frac{C_\delta}{T_b}\longrightarrow\frac\pi{3\Gamma}
 =\frac\pi6\tau_W(0),\qquad\tau_W=2\delta_c'.
 \label{eqn P-5}
\end{equation}
For comparison, an incoming pulse with integrated channel numbers $\vb$ gives $\int dt\,\langle Q_e\rangle=-\qb\cdot\vb/\Gamma$.

The zero-winding oscillator determinant yields
\begin{equation}
 Z_{\rm osc}=\sqrt{2\pi IT_b}\prod_{n=1}^M\frac n{n+x}
 =\sqrt{2\pi IT_b}\frac{\Gamma_{\!E}(M+1)\Gamma_{\!E}(1+x)}
 {\Gamma_{\!E}(M+1+x)},\qquad M=\frac\Lambda{2\pi T_b}.
 \label{eqn P-6}
\end{equation}
Removing the cutoff-dependent ground energy leaves the entropy $\tfrac12\log(Q^2/2)+\Phi(x)$, whose constant agrees with the lattice answer for even $Q^2$ (other spin sectors require their own normalization). 
Weighting $\Delta\rho$ by $\omega n_T$ likewise gives $U_\delta=2\mathcal H_\Gamma(T)/\Gamma$, so at fixed $I$ the entropy constant drops out of $g_\Gamma=\Gamma C_\delta/2$ (Section~\ref{sec-6.2}), and Eq.~\eqref{eqn P-5} gives $g_\Gamma\sim\pi T/6$ at low temperature while $C_\delta\to1/2$ for $\Gamma\ll T\ll\Lambda$.

\section{Lorentzian pulses}
\label{app-K}

Integral winding cancels the soft logarithm in Eq.~\eqref{eqn 5-12}, and a Lorentzian current~\cite{IvanovLeeLevitov1997} also removes every extra pair~\cite{LevitovLeeLesovik,KeelingKlichLevitov,TongOut}.

\subsection{Discharge without extra pairs}

Start in the coupled massless ground state on the infinite line. 
To compensate the inertia, invert the rotor response in the background angle~\cite{HamadaTheta},
\begin{equation}
 \vartheta_w(t)=\pi+2\arctan(t/w),\qquad
 \theta(t)=\theta_0+k[\vartheta_w(t)+\Gamma^{-1}\dot\vartheta_w(t)].
 \label{eqn O-1}
\end{equation}
In $I\ddot{\overline\alpha}+\eta\dot{\overline\alpha}=-\dot\theta/(2\pi)$ the derivative cancels the lag, so $\Delta\theta=2\pi k$, $\langle J_j^{\outb}\rangle=\nu_j\dot\vartheta_w/(2\pi)$, the endpoint mechanical charges vanish, and
\begin{equation}
 \overline\alpha=-\frac{2k}{Q^2}\vartheta_w, \quad
 \vartheta_j^{\outb}=\nu_j\vartheta_w,\quad
 \boldsymbol\nu=-\frac{2k\qb}{Q^2}=k\wb,\quad
 k=0\pmod m\quad\Longleftrightarrow\quad\boldsymbol\nu\in\mathbb Z^N
 \label{eqn O-2}
\end{equation}
for primitive $\qb$ (Appendix~\ref{app-J}). 
The drive rate $\dot\theta=2kw[1-2t/\{\Gamma(t^2+w^2)\}]/(t^2+w^2)$ reverses sign only for $\Gamma w<1$, while a symmetric observation window collects $\langle N_{j,\rm obs}^{\outb}\rangle=(2\nu_j/\pi)\arctan[T_{\rm obs}/(2w)]\to\nu_j$.

At positive frequency $S$ mixes only annihilators, so the drive displaces the vacuum at fixed covariance in each sector (interference between sectors requires a charge reference). 
At zero temperature the occupied projector becomes $U_jP_-U_j^\dagger$ with $U_j=e^{-i\nu_j\vartheta_w}$ and the conjugate phase on the creation field, whereas thermal occupations differ. 
At $\nu_j=1$ the sole pole of $(t+iw)/(t-iw)$ lies above the real axis, so transfers are upward (Appendix~\ref{app-A}) and no empty orbital crosses below zero. 
Positive powers preserve this support and negative powers reverse it, creating precisely $|\nu_j|$ fermions or antifermions according to sign~\cite{KeelingKlichLevitov} (opposite to $k$ for unit charges). 
A fractional winding instead produces a branch cut and soft pairs~\cite{TongOut}.

\begin{figure}[htbp]
\centering
\includegraphics[width=\textwidth]{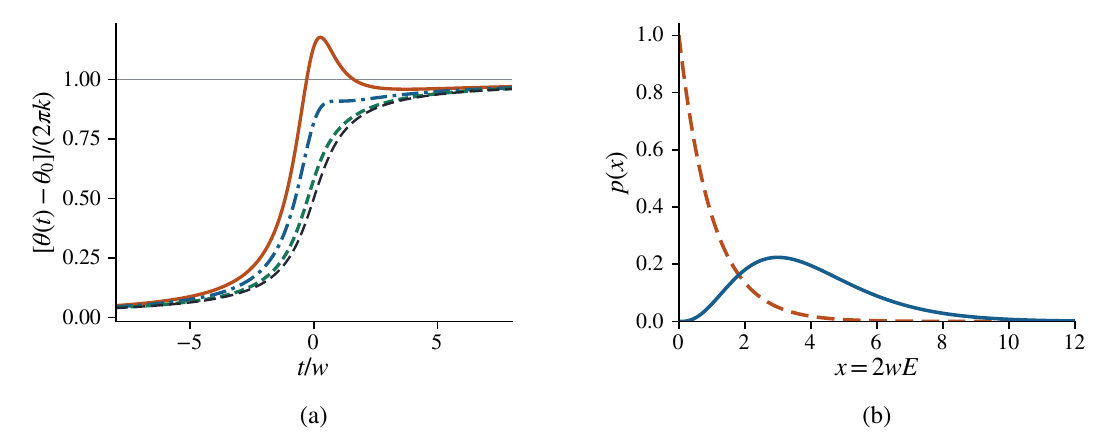}
\caption{
Producing a Lorentzian pulse from the ground state.
(a) The drives for $\Gamma w=0.5,1,4$ (orange, blue, green, from top to bottom at $t=0$) produce the same outgoing phase $\nu_j\vartheta_w$. 
The dashed black curve gives $\vartheta_w/(2\pi)$.
(b) The density of $x=2wE$ for four unit-charge channels. At $k=1$ (dashed orange) each channel winds by half a turn, $\nu_j=-1/2$. 
The smallest positive winding giving integral transfers is $k=2$ (solid blue). 
It creates one antifermion in each channel and has $A_k=4$.}
\label{fig-12}
\end{figure}

In Eq.~\eqref{eqn F-01}, $\widetilde v=2\pi k e^{-w|\omega|}(1-i\omega/\Gamma)$ cancels the response filter, giving for $k\ne0$ and $A_k=|\boldsymbol\nu|^2$
\begin{align}
 \dd\nu_W&=A_k e^{-2w\omega}\dd\omega/\omega,\qquad
 C_W(t)=\exp\!\int_0^\infty(e^{-i\omega t}-1)\dd\nu_W=(1+it/2w)^{-A_k},
 \label{eqn O-9}\\
 & p^{\rm work}_{k,w}(E)=\frac{(2w)^{A_k}}{\Gamma_{\!E}(A_k)}E^{A_k-1}e^{-2wE}\Theta(E),\qquad
 \langle\!\langle W^r\rangle\!\rangle=\frac{A_k(r-1)!}{(2w)^r}.
 \label{eqn O-3}
\end{align}
Unlike a sudden insertion, the compensated drive carries no $\Gamma$ dependence in its energy law, and at fixed charge the mean $A_k/(2w)$ falls with increasing $w$ (Fig.~\ref{fig-12}). 
This requires $w\Lambda\gg1$ with negligible weight above $\Lambda$. For growing integer winding, keeping the mean energy $\nu_j^2/(2w)$ of $|\nu_j|$ excitations below the cutoff further requires $|\nu_j|\ll w\Lambda$.

Even with finitely many emitted fermions, the density quanta remain infinite in number. 
The cumulative work and the probability of no density quantum above $\mu$ share the same infrared power with different prefactors,
\begin{align}
 & \Pr(W<E_{\rm res})=\frac{\gamma(A_k,2wE_{\rm res})}{\Gamma_{\!E}(A_k)}
 \sim\frac{(2wE_{\rm res})^{A_k}}{\Gamma_{\!E}(1+A_k)},
 \label{eqn O-10}\\
 Z_{\rm dens}(\mu)& =e^{-A_kE_1(2w\mu)}\sim e^{\gamma_EA_k}(2w\mu)^{A_k},
 \qquad E_1(x)=\int_x^\infty e^{-u}\dd u/u,
 \label{eqn O-11}
\end{align}
where $\gamma$ denotes the lower incomplete gamma function. 
For integral windings, set $\nu_j^\pm=\max(\pm\nu_j,0)$. 
Counting all orbitals gives $\chi_{e,h}=\exp[i\sum_j(\nu_j^+\lambda_{e,j}+\nu_j^-\lambda_{h,j})]$, and for energy-independent transmission $D_j$ the finite-rank determinant of Appendix~\ref{app-I} reduces to
\begin{equation}
 \chi_{\rm part}=\prod_{j:\nu_j\ne0}
 [1-D_j+D_je^{i\sgn(\nu_j)\lambda_j}]^{|\nu_j|},\qquad
 \langle\!\langle N_j^2\rangle\!\rangle=D_j(1-D_j)|\nu_j|.
 \label{eqn O-13}
\end{equation}

For unit charges, even $N$, and $k=N/2$, each channel emits one antifermion in $f_w(\epsilon)=\sqrt{2w}e^{-w\epsilon}\Theta(\epsilon)$. 
A detector initially in its Dirac vacuum at zero chemical potential fills the vacancy from $-\epsilon$, losing one fermion and gaining energy $\epsilon$. Counting with $\exp(i\sum_j\lambda_jN_j-isE_D)$ so that the energy variable in Eq.~\eqref{eqn J-20} equals $-s$ yields
\begin{equation}
 \chi(\{\lambda_j\},s)=\prod_{j=1}^N\left[1-D_j+
 \frac{D_je^{-i\lambda_j}}{1+is/(2w)}\right],
 \label{eqn O-14}
\end{equation}
excluding the equilibrium detector background. 
Common $D$ gives a binomial count (with $D=1$ reproducing Eq.~\eqref{eqn O-3} at $A_k=N$), whose cumulants are $\langle N_D\rangle = -2w\langle E_D\rangle = -ND$,
\begin{equation}
 \Var N_D=ND(1-D),\ \  \Var E_D=ND(2-D)/(4w^2),\ \
 \Cov(N_D,E_D)=-ND(1-D)/(2w).
\nonumber
\end{equation}
For $|\nu_j|>1$, orthonormal occupied orbitals $f_{j,a}$ retain their Pauli correlations through
\begin{equation}
 \chi_j(\lambda_j,s)=\det_{a,b}\left[(1-D_j)\delta_{ab}
 +D_je^{i\sgn(\nu_j)\lambda_j}\int_0^\infty d\epsilon\,
 f_{j,a}^*(\epsilon)e^{-is\epsilon}f_{j,b}(\epsilon)\right],
 \label{eqn O-16}
\end{equation}
and at $s=0$ orthonormality recovers the binomial count.

\subsection{A single incoming fermion}

Now hold $\theta$ fixed and send a Lorentzian fermion (leviton) into channel 1 of $\qb=(1,1)$ with $\Gamma w\gg1$, whose energy density $|f_w(E)|^2$ has mean and standard deviation $1/(2w)$. 
Although direct and induced currents cancel at zero frequency in channel 1, the lag leaves a pulse of zero winding and finite energy that produces pairs above the infrared minimum~\cite{TongOut}.

For $U=e^{-i\vartheta_1}$, the occupied columns in a finite Dirac regulator take the form $\left(\begin{smallmatrix}B\\D_-\end{smallmatrix}\right)$, with $B=P_+UP_-$ and $D_-=P_-UP_-$ invertible for broad packets. 
Right multiplication by $D_-^{-1}$ divides the Slater determinant by its vacuum coefficient $\det D_-$, leaving the relative pair amplitude $A=BD_-^{-1}$, which for the ordered pair $c^\dagger_\epsilon c_{-\epsilon'}|\Omega\rangle$ ($\epsilon,\epsilon'>0$) obeys by Eq.~\eqref{eqn N-5}
\begin{equation}
 A(\epsilon,\epsilon')=-\frac{i}{2\pi}\widetilde\vartheta_1(\epsilon+\epsilon')+O(\Gamma^{-2})
 =-\frac{i}{2\Gamma w}f_w(\epsilon)f_w(\epsilon')+O(\Gamma^{-2}).
 \label{eqn O-17}
\end{equation}
The two-pair amplitude is the corresponding $2\times2$ minor of $A$ up to ordering sign, whose $O(\Gamma^{-2})$ term vanishes pointwise by Pauli exclusion since the leading kernel has rank one. Exchanging $c^\dagger_\epsilon$ and $c_{-\epsilon^\prime}$ reverses the sign of $A$. 
Setting $s=\epsilon+\epsilon^\prime$ and $h(x)=e^{-w|x|}$, expanding $U$ gives $(h*h)(s)=(s+1/w)e^{-ws}$, and the inverse block adds $\Gamma^{-2}\int_{-\infty}^0 h(\epsilon-x)h(x+\epsilon^\prime)\,\dd x$ to $B$. 
At fixed energies and width,
\begin{equation}
 B_{\epsilon,-\epsilon'}=e^{-ws}\left[-\frac{i}{\Gamma}+\frac{s-1/w}{2\Gamma^2}\right]+O(\Gamma^{-3}),\ \
 A(\epsilon,\epsilon')=e^{-ws}\left[-\frac{i}{\Gamma}+\frac{\epsilon+3\epsilon'}{2\Gamma^2}\right]+O(\Gamma^{-3}).
 \label{eqn O-19}
\end{equation}
Unitarity yields $D_-^\dagger D_-=1-B^\dagger B$, hence vacuum probability $P_0=|\det D_-|^2=\det(1-B^\dagger B)$, which survives the continuum limit for Hilbert--Schmidt $B$. 
The squared singular values of $B$ give the excitation probabilities of independent pair modes, and in the exclusive density $P_0|A(\epsilon,\epsilon^\prime)|^2$ the imaginary leading and real subleading amplitudes cannot interfere. 
Normalizing $f_w$ therefore yields $\langle N_{e,1}\rangle=\langle N_{h,1}\rangle=\Tr(B^\dagger B)$ and
\begin{equation}
 p_{\rm pair}=P_0\Tr(A^\dagger A)=\Tr(B^\dagger B)+O((\Gamma w)^{-4}) =\frac1{4(\Gamma w)^2}+O((\Gamma w)^{-4}).
 \label{eqn O-20}
\end{equation}

As an independent check on the outgoing energies, Eq.~\eqref{eqn 2-5} gives $|S_{11}|^2=1-|S_{21}|^2=\omega^2/(\Gamma^2+\omega^2)$, so averaging over $|f_w(E)|^2$ produces the exact mean partition
\begin{align}
 \Delta E_1&=\int_0^\infty d\omega\,e^{-2w\omega}
 \frac{\omega^2}{\Gamma^2+\omega^2}
 =\frac1{4\Gamma^2w^3}+O(\Gamma^{-4}w^{-5}),
 \label{eqn O-21}\\
 \Delta E_2&=\int_0^\infty d\omega\,e^{-2w\omega}
 \frac{\Gamma^2}{\Gamma^2+\omega^2},
 \qquad \Delta E_1+\Delta E_2=\frac1{2w}.
 \label{eqn O-22}
\end{align}
Equivalently, $\Delta E_1=\int du\,(\partial_u\vartheta_1)^2/(4\pi)$ reproduces the same asymptote upon using $\vartheta_1=\Gamma^{-1}\dot\vartheta_w+O(\Gamma^{-2})$ and $\int du\,(\ddot\vartheta_w)^2=\pi/w^3$, while weighting $P_0|A|^2$ by $\epsilon+\epsilon^\prime$ gives $\Delta E_1=p_{\rm pair}/w+O(\Gamma^{-4}w^{-5})$ since the cubic interference integrates to zero. 
The probability of more than one pair in channel 1 is bounded by $O((\Gamma w)^{-4})$. 
Counting $N_{\rm exc}=N_{e,1}+N_{h,1}$ in channel 1 alone (excluding the obligatory antifermion in channel 2) therefore yields $\Cov(N_{e,1},N_{h,1})=p_{\rm pair}+O((\Gamma w)^{-4})$, $\langle N_{\rm exc}\rangle=2p_{\rm pair}+O((\Gamma w)^{-4})$, and $\Var N_{\rm exc}=4p_{\rm pair}+O((\Gamma w)^{-4})$. 
In channel 2 the antifermion required by the winding is delayed by $\Gamma^{-1}$ to leading order, and extra pairs there first appear at order $(\Gamma w)^{-4}$.

A downstream analyzer counting net fermion number in one output of channel 1 gives
\begin{equation}
 \chi_{\rm pair,part}(\lambda)=1+2p_{\rm pair}D(1-D)(\cos\lambda-1)
 +O((\Gamma w)^{-4}),
 \label{eqn O-23}
\end{equation}
with number variance $2p_{\rm pair}D(1-D)+O((\Gamma w)^{-4})$ (the electric charge variance in rotor units carries an additional factor $(q_1/2)^2$) and ideal no-extra-pair probability $1-p_{\rm pair}+O((\Gamma w)^{-4})$. 
Appendix~\ref{app-T} realizes the donor and counter at finite radius with an inclusive photon trace, where full acceptance recovers $p_{\rm pair}$ in the matched weak-coupling limit. 
Integrating the two orbital densities over $[\varepsilon,B]$ multiplies the leading coincidence by $D_eD_h(e^{-2w\varepsilon}-e^{-2wB})^2$ for efficiencies $D_e,D_h$. 
Requiring a photon vacuum would change the observable.

\section{Correlations between successive pulses}
\label{app-L}

The phase difference in Section~\ref{sec-6} follows from a single neutral product on the contour of Appendix~\ref{app-C}, where compactness quantizes the insertions and forces their sum to vanish. 
For both protocols, start in the coupled ground state $\rho_{\rm prep}=\rho_0=|\Omega\rangle\langle\Omega|$ with independent references $(|0\rangle+|1\rangle)/\sqrt2$, pulse duration $\tau_p=\tau$, and wait $t_w=T$. 
The two branches evolve under $H(\theta)$ and $H[\theta+2\pi s(t)]$, with integer steps returning to zero. Ordering $a_j=-\Delta s_j$ chronologically, Eq.~\eqref{eqn 5-19} gives
\begin{equation}
 \mathcal L[s]=\Tr(\rho_{\rm prep} U_0^\dagger U_s)
 =\langle T^{a_M}(t_M)\cdots T^{a_0}(t_0)\rangle_{\rm prep},
 \qquad\sum_ja_j=0.
 \label{eqn G-2}
\end{equation}
For the thermal scan alone, prepare $\rho_{\rm prep}=\rho_{\beta_b}=Z^{-1}e^{-\beta_b H}$ at finite volume before taking the continuum limit. 
In this branch convention $\langle\sigma_x\rangle+i\langle\sigma_y\rangle=\mathcal L[s]$.

Because the retarded response fixes only the commutator, in the Gibbs state one replaces the subtracted vacuum Wightman function $K_0=K$ of Eq.~\eqref{eqn 3-2} by
\begin{equation}
 K_{\beta_b}(t)=\kappa\int_0^\infty
 \frac{d\omega\,[(1+n_{\beta_b})(e^{-i\omega t}-1)+n_{\beta_b}(e^{i\omega t}-1)]}
 {\omega[1+(\omega/\Gamma)^2]},\qquad n_{\beta_b}=(e^{\beta_b\omega}-1)^{-1}.
 \label{eqn G-3}
\end{equation}
For any neutral integer sequence in increasing time order, Gaussian contraction with $K_{\rm prep}=K_0$ or $K_{\beta_b}$ gives
\begin{equation}
 \log\mathcal L[s]=-\sum_{i>j}a_ia_jK_{\rm prep}(t_i-t_j), \ \ 
 \Re\log\mathcal L[s]=-\frac\kappa2\int_0^\infty
 \frac{d\omega\,\coth(\beta_b\omega/2)}{\omega[1+(\omega/\Gamma)^2]}
 \left|\sum_ja_je^{i\omega t_j}\right|^2\leq0.
 \label{eqn G-5}
\end{equation}
Neutrality removes the infinite-volume zero-mode variance,\footnote{Finite-volume phases appear in Appendix~\ref{app-B}.} while Eqs.~\eqref{eqn E-4}--\eqref{eqn E-8} give $K_0=-\kappa F$, $K_0(0)=0$, and $K_0(-t)=K_0(t)^*$, so only the real part changes with temperature. 
Specializing to the charges $(-k,k,-\ell,\ell)$ at $(0,\tau, \tau+T, T+2\tau)$ yields $C_k(\tau)C_\ell(\tau)$ within each interval, and the cross contractions give Eq.~\eqref{eqn 5-20}, with an exponential phase at all temperatures and an inverse-square symmetric tail in vacuum.

For two fresh references, I retain $W_j,C^{(j)}$ of Section~\ref{sec-6} and define
\begin{equation}
 F=\log\frac{\av{W_2W_1}}{C^{(2)}C^{(1)}}=a+ib.
 \label{eqn G-6}
\end{equation}
In either Gaussian state $W_j=e^{i\chi_j}e^{B_j}$ with
\begin{equation}
 B_1=ik[\alpha(\tau)-\alpha(0)],\quad
 B_2=i\ell[\alpha(T+2\tau)-\alpha(T+\tau)],\quad
 [B_2,B_1]=2ib=i\Phi(T),
 \label{eqn G-7}
\end{equation}
and the Weyl algebra gives
\begin{equation}
 \av{W_2W_1}=C^{(2)}C^{(1)}e^{a+ib},\quad
 \av{W_1^\dagger W_2}=(C^{(1)})^*C^{(2)}e^{-a+ib},\quad
 \av{W_1^\dagger W_2W_1}=C^{(2)}e^{2ib}.
 \label{eqn G-8}
\end{equation}
Applying the first operation multiplies the second coherence by $e^{2ib}$, whereas discarding the first outcome averages the two branches to give $e^{ib}\cos b$. 
Both factors depend only on the commutator $b$, while temperature changes $a$ and $C^{(j)}$.

Retaining the first measured outcome $r=\pm1$ instead introduces the Kraus operator
\begin{equation}
 K_r=\frac{1+re^{-i\vartheta}W_1}{2},\qquad
 \rho_r=\frac{K_r\rho_{\rm prep} K_r^\dagger}{p_r},\qquad
 p_r=\frac{1+r\Re z}{2},\quad z=e^{-i\vartheta}C^{(1)},
 \label{eqn G-9}
\end{equation}
normalized by $\sum_rK_r^\dagger K_r=1$. 
Inserting Eq.~\eqref{eqn G-8} into $\mathcal L_{2|r}=\Tr(\rho_{\rm prep} K_r^\dagger W_2K_r)/p_r$ yields
\begin{equation}
 \frac{\mathcal L_{2|r}}{C^{(2)}}
 =e^{ib}\frac{\cos b+r[\Re z\cosh a+i\Im z\sinh a]}{1+r\Re z},
 \quad
 \sum_rp_r\mathcal L_{2|r}=C^{(2)}e^{ib}\cos b,
 \label{eqn G-11}
\end{equation}
so summing over $r$ removes the symmetric correlation. 
For a quadrature measurement choose $\vartheta=\arg C^{(1)}-\pi/2$, giving $z=i|C^{(1)}|$ and $p_r=1/2$. Continuing the phase from $T=\infty$ wherever visibility stays nonzero then yields
\begin{equation}
 \Delta\varphi=2\operatorname{Arg}_{\rm cont}\!\left(\cos b+i|C^{(1)}|\sinh a\right),
\quad
 \left|\frac{\mathcal L_{2|r}}{C^{(2)}}\right|^2
 =\cos^2b+|C^{(1)}|^2\sinh^2a.
 \label{eqn G-13}
\end{equation}
In vacuum, $a=\kappa k\ell\tau^2/T^2+O(T^{-3})$ while $b$ decays exponentially, so the phase contrast starts at $T^{-2}$ and the visibility correction from $\sinh^2a$ at $T^{-4}$, with $\sum_rp_rr\mathcal L_{2|r}=iC^{(2)}e^{ib}|C^{(1)}|\sinh a$. 
Here the first reference is measured before the second is prepared, and only the conditional analysis retains its outcome. The rotor and fermions stay in their joint postmeasurement state, so isolating quantum storage in the rotor would require an intervention distinguishing it from current correlations~\cite{PollockOperational,MilzDivisibility} (complete positivity is proved in Appendix~\ref{app-C}).

I now prepare a coupled Gibbs state at $T_b\ll\Gamma$, keeping the rotor parameters and the two intervals fixed. 
For $T\gg\Gamma^{-1}$ the low-frequency contribution gives
\begin{equation}
 \Re\log\frac{\mathcal L_{k,\ell}}{C_kC_\ell}
 \simeq\kappa k\ell\log
 \frac{\sinh^2[\pi T_b(T+\tau)]}
 {\sinh(\pi T_bT)\sinh[\pi T_b(T+2\tau)]},
 \label{eqn G-14}
\end{equation}
and for $0<2\pi T_b<\Gamma$ and $T\gg T_b^{-1},\Gamma^{-1}$ the first thermal pole yields
\begin{equation}
 \Re\log\frac{\mathcal L_{k,\ell}}{C_kC_\ell}
 \sim\frac{\kappa k\ell(1-e^{-2\pi T_b\tau})^2e^{-2\pi T_bT}}
 {1-(2\pi T_b/\Gamma)^2}.
 \label{eqn G-15}
\end{equation}
For the full pole sum, set $F(x)=e^{-xT}(1-e^{-x\tau})^2$ and $\nu_n=2\pi nT_b$ to obtain
\begin{equation}
 \Re\log\frac{\mathcal L_{k,\ell}}{C_kC_\ell}
 =\kappa k\ell\left[-\frac\pi2\cot\left(\frac\Gamma{2T_b}\right)F(\Gamma)
 +\sum_{n=1}^\infty\frac{F(\nu_n)}{n[1-(\nu_n/\Gamma)^2]}\right],
 \label{eqn G-16}
\end{equation}
where coincident poles combine continuously in Eq.~\eqref{eqn G-3}. 
Both iterated limits of the real logarithm vanish, yet multiplying first by $T^2$ gives $\kappa k\ell\tau^2$ if $T_b\to0$ first and zero if $T\to\infty$ first: every positive temperature cuts off the tail exponentially without changing the response. 
When $\Gamma<2\pi T_b$, $F(\Gamma)$ dominates unless $\Gamma=\pi T_b$, where its coefficient vanishes, while at $\Gamma=2\pi T_b$ the double pole gives $Te^{-\Gamma T}$.

\section{Reading the lifetime of the dyon}
\label{app-M}

\begin{figure}[htbp]
\centering
\includegraphics[width=\textwidth]{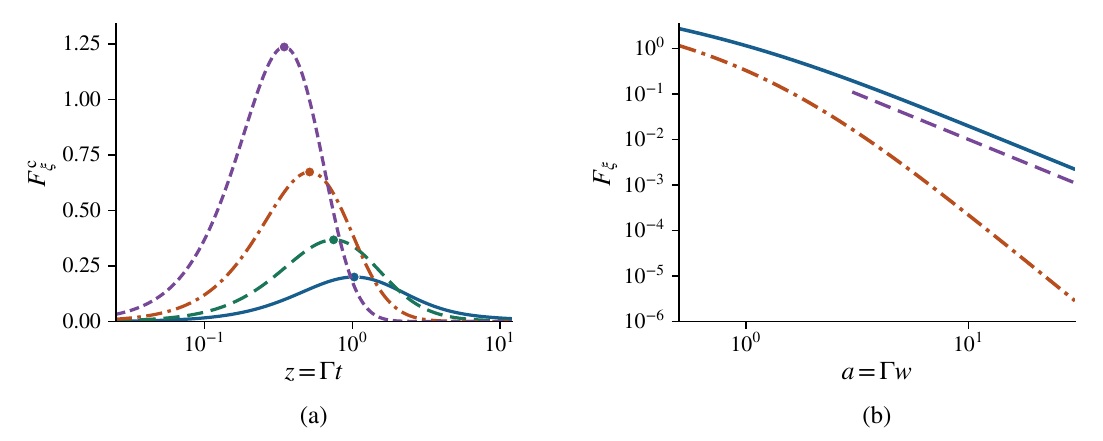}
\caption{
Information about $\xi=\log(\Gamma/\Gamma_{\rm ref})$ per trial in the ground state at unit detection efficiency.
(a) The neutral reference measures a cycle of zero net winding with fixed $\qb,k$. 
The peaks mark the best durations for $A=1/2,1,2,4$ (blue, green, orange, violet, in order of increasing peak height).
(b) For $A=N=2$ the source keeps its calibrated waveform. 
The solid blue curve gives the full radiation information $4AJ(a)$ and the dash-dotted orange curve the information in its energy distribution. 
The dashed violet asymptote $A/(2a^2)$ assumes a calibrated clock and a known launch time.}
\label{fig-13}
\end{figure}

The integrated mean current in Section~\ref{sec-2} loses all dependence on $I$ after relaxation. 
Figure~\ref{fig-13} compares the sensitivity to $I$ of a neutral cycle and an outgoing packet.

\subsection{Isolated and repeated cycles}

For a rectangular cycle of duration $t$ starting in the coupled ground state, vary $\xi=\log(\Gamma/\Gamma_{\rm ref})=-\log(I/I_{\rm ref})$ at fixed $\qb,k$, waveform, timing, and reference phase. 
With $z=\Gamma t$, $A=A_k$, and $C_k=Ve^{i\varphi}$,
\begin{equation}
 \rho_{\rm c}=\tfrac12[1+V\cos\varphi\,\sigma_x+V\sin\varphi\,\sigma_y],
 \qquad V=e^{Ar(z)},\quad\varphi=As(z),
 \label{eqn I-8}
\end{equation}
where the kernel gives
\begin{align}
 r&=-\gamma_E-\log z+\tfrac12[e^{-z}\Ei(z)+e^z\Ei(-z)],
 &r'&=\tfrac12[e^z\Ei(-z)-e^{-z}\Ei(z)],\nonumber\\
 s&=-\tfrac\pi2(1-e^{-z}),&s'&=-\tfrac\pi2e^{-z}.
 \label{eqn I-9}
\end{align}
With Bloch vector $V\mathbf e_r$, the relation $2\partial_\xi\rho_{\rm c}=\{L_\xi,\rho_{\rm c}\}$ yields the symmetric logarithmic derivative and quantum Fisher information~\cite{BraunsteinCaves,BarndorffGill},
\begin{equation}
 L_\xi=\frac{\partial_\xi V}{1-V^2}(\mathbf e_r\cdot\boldsymbol\sigma-V)
 +V\partial_\xi\varphi\,\mathbf e_\varphi\cdot\boldsymbol\sigma,
\quad
 F_\xi^{\rm c}=\Tr(\rho_{\rm c} L_\xi^2)=\frac{(\partial_\xi V)^2}{1-V^2}+V^2(\partial_\xi\varphi)^2.
 \label{eqn I-11}
\end{equation}
For $\delta=\varphi-\vartheta$, a projection along $\sigma_\vartheta$ gives $p_\pm=(1\pm V\cos\delta)/2$ and hence
\begin{equation}
 F_\xi(\vartheta)=
 \frac{[(\partial_\xi V)\cos\delta-V(\partial_\xi\varphi)\sin\delta]^2}{1-V^2\cos^2\delta},
 \qquad(\cos\delta,\sin\delta)_{\rm opt}\parallel
 \left(\frac{\partial_\xi V}{1-V^2},-V\partial_\xi\varphi\right),
 \label{eqn I-13}
\end{equation}
where the optimal angle attains $F_\xi^{\rm c}$ after preliminary $\sigma_x,\sigma_y$ measurements~\cite{BraunsteinCaves,BarndorffGill}, while $\delta=0$ and $\pi/2$ isolate visibility and phase, respectively. 
For $M$ independent trials with preparation and readout time $t_d$, local unbiasedness and $M(t+t_d)\le\mathcal T$ imply
\begin{equation}
 \Var(\widehat{\log(I/I_{\rm ref})})\ge(MF_\xi^{\rm c})^{-1},\qquad
 F_{\rm total}\leq\mathcal T\Gamma\max_{z>0}\frac{F_\xi^{\rm c}(z)}{z+\Gamma t_d}.
 \label{eqn I-15}
\end{equation}

The driven branch radiates $2A\int_0^\infty(1-\cos\omega t)\dd\omega/[1+(\omega/\Gamma)^2]=\pi A\Gamma(1-e^{-z})$, twice the mean in the balanced superposition. 
With $L=3/2-\gamma_E-\log z$, the endpoint limits
\begin{align}
 F^{\rm c}_\xi&=z^2\left[A\frac{(L-1/2)^2}{L}
 +\frac{\pi^2A^2}{4}\right]+o(z^2),&&z\to0,\nonumber\\
 F^{\rm c}_\xi&\sim A^2e^{-2A\gamma_E}z^{-2A},&&z\to\infty
 \label{eqn I-17}
\end{align}
place the maximum at finite $z$ (Table~\ref{table-4}). At $t_d=0$ the optimum per unit time is the tangency point of the line from the origin, $z=0.269$ for $A=2$, compared with $0.514$ per trial. 
For switches longer than $\Lambda^{-1}$ one substitutes the actual rate transform from Eq.~\eqref{eqn F-01}. 
Re-preparing at known $T_b$ replaces $C_k$ by $e^{k^2K_{\beta_b}}$, and differentiating at fixed $t,\beta_b$ gives
\begin{equation}
 \partial_\xi\log C_k=2A\int_0^\infty\frac{d\omega}{\omega}
 \frac{(\omega/\Gamma)^2}{[1+(\omega/\Gamma)^2]^2}
 \left[(\cos\omega t-1)\coth\frac{\beta_b\omega}{2}-i\sin\omega t\right],
 \label{eqn I-18}
\end{equation}
whose real part changes the visibility while the imaginary part retains the vacuum response.

\begin{table}[htbp]
\centering
\begin{tabular}{ccccc}
\toprule
$A$&$z_*$&$\max F^{\rm c}_\xi$&$z_{\rm rate}$&$\max F^{\rm c}_\xi/z$\\
\midrule
$1/2$&$1.029$&$0.200$&$0.428$&$0.289$\\
$1$&$0.746$&$0.368$&$0.350$&$0.693$\\
$2$&$0.514$&$0.673$&$0.269$&$1.750$\\
$4$&$0.346$&$1.236$&$0.197$&$4.597$\\
\bottomrule
\end{tabular}
\caption{
The dyon has little time to discharge for $z\ll1$. 
Anderson orthogonality suppresses the visibility for $z\gg1$. 
For independent ground-state preparations of the neutral reference, $z_*$ maximizes the quantum Fisher information
per trial. $z_{\rm rate}$ maximizes information per interrogation time at
$t_d=0$. 
Each row fixes $k,\qb$.}
\label{table-4}
\end{table}

One can repeat the measurement on the same monopole without resetting it by preparing the ground state once on the infinite line and starting cycle $j$ at $(j-1)\Delta$ for $j=1,\ldots,M$ ($\Delta\ge t$, with sharp switching at $\Delta=t$), using fresh balanced references, $k\ne0$, fixed angle $\vartheta$, and the translated operators $W_j$ of Appendix~\ref{app-L}. 
For separation $m\Delta$ define
\begin{equation}
 a_m+ib_m=k^2[K(m\Delta+t)+K(m\Delta-t)-2K(m\Delta)],\hskip3mm
 b_m=\frac{\pi A}{2}e^{-\Gamma(m\Delta-t)}(1-e^{-\Gamma t})^2 .
 \label{eqn I-19}
\end{equation}
For $r_j=\pm1$ the Kraus operator is $(1+r_j e^{-i\vartheta}W_j)/2$. 
Labeling driven ket and bra branches in the squared ordered product by $u_j,v_j\in\{0,1\}$ and setting $d_j=u_j-v_j$, $s_j=u_j+v_j$, and $\delta=\varphi-\vartheta$, Eq.~\eqref{eqn G-7} and Gaussian contraction give
\begin{equation}
 \Pr(\bm r)=4^{-M}\!\!\sum_{\bm u,\bm v}
 \left(\prod_{j=1}^M r_j^{s_j} V^{d_j^2}e^{i\delta d_j}\right)
 \exp\!\left[\sum_{j>i}d_j(a_{j-i}d_i+ib_{j-i}s_i)\right],
 \label{eqn I-20}
\end{equation}
where commuting earlier bra and ket factors together adds phases ($s_i$) and subtracts displacements ($d_i$), and summing all outcomes imposes $d_j=0$ throughout to give unity.

Summing over a single result sets $u_i=v_i$, whose two possibilities contribute $G(x)=(1+e^{2ix})/2=e^{ix}\cos x$ with $x=\sum_{j>i}d_j b_{j-i}$, whereas weighting the sum by $r_i$ selects $d_i=\pm1$ instead. 
Thus
\begin{equation}
 \langle r_j\rangle=\Re\!\left[V e^{i\delta}\prod_{n=1}^{j-1}G(b_n)\right].
 \label{eqn I-21}
\end{equation}
An earlier drive rotates the coherence by $2b_m$ with probability $1/2$ as in Eq.~\eqref{eqn 5-22}, giving a stationary phase shift $\sum b_n=b_1/(1-e^{-\Gamma\Delta})$ up to cosine signs. 
At $\Delta=t$ with $x=e^{-\Gamma t}$, one finds $b_m=-\varphi(1-x)x^{m-1}$ and hence $\langle\sigma_x+i\sigma_y\rangle_j=Ve^{i\varphi x^{j-1}}\prod_{n<j}\cos b_n$, so complementary histories cancel the isolated phase in stationarity, leaving $\langle\sigma_y\rangle=0$ for every $I$ while the real part and correlations retain sensitivity.

Write $R_* = V\prod_{n\ge1}\cos b_n$ (a signed product), $\delta_*=\delta+\sum_{n\ge1} b_n$, and $\mu=R_*\cos\delta_*$. 
For $m\ge1$ the stationary two-point function is
\begin{equation}
 \lim_{j\to\infty}\langle r_jr_{j+m}\rangle
 =\frac{V^2}{4}\sum_{p,q=\pm1}
 e^{i(p+q)\delta+pq a_m+iq b_m}
 \prod_{n=1}^{m-1}G(q b_n) \times\prod_{n=1}^{\infty}
 G(p b_n+q b_{n+m}),
 \label{eqn I-22}
\end{equation}
with the last product truncated at $j-1$ for finite $j$. In quadrature ($\delta=\pi/2$) the first two readings have covariance $-V^2\cos b_1\sinh a_1$ by Eq.~\eqref{eqn 5-23} with $T=\Delta-t$, $\tau=t$, and $\ell=k$. 
Since $G(x+y)-G(x)G(y)=-e^{i(x+y)}\sin x\sin y$, splitting the last product costs at most $\sum_{n\ge1}|b_n b_{m+n}|$ and replacing $e^{iqb_m}$ by $G(qb_m)$ costs at most $b_m^2/2$, so for fixed $z=\Gamma t>0$ the stationary covariance $c_m$ obeys
\begin{equation}
 c_m= R_*^2\left[(\cosh a_m-1)\cos^2\delta_*-\sinh a_m\sin^2\delta_*\right]
 +O_{A,z}(e^{-\Gamma m\Delta}).
 \label{eqn I-23}
\end{equation}
For $y=e^{-\Gamma m\Delta}$ one has $b_{m+n}=y b_n$, and whenever all $\cos b_n\ne0$ the ratio of the exact to split product in Eq.~\eqref{eqn I-22} is
\begin{equation}
 \prod_{n\ge1}\big[1-pq\tan b_n\tan(y b_n)\big]
 =1-pq\,y\sum_{n\ge1}b_n\tan b_n+O(y^2),
\nonumber
\end{equation}
adding $y R_*^2\cosh a_m\sum_n b_n\tan b_n$ to the leading term at $\delta_*=\pi/2$ (the direct bound above also covers zeros of the cosines). 
Because the symmetric second difference of the long-time logarithm gives $a_m=A(t/(m\Delta))^2+O_{A,z}((t/(m\Delta))^4)$, the leading covariance is negative for $R_*\sin\delta_*\ne0$. 
The exponential bound assumes $\Delta\ge t$, and truncating products and subtracting finite-$j$ means yields the same decay bounds.

Now put $S_M=\sum_jr_j$. 
Since the transient in $\langle r_j\rangle$ decays exponentially (as does its derivative up to a polynomial factor), summability gives
\begin{equation}
 \lim_{M\to\infty}\frac{\Var S_M}{M}
 =\mathcal D=1-\mu^2+2\sum_{m\ge1}c_m,\qquad
 \lim_{M\to\infty}\frac{\partial_\xi\langle S_M\rangle}{M}
 =\partial_\xi\mu .
 \label{eqn I-24}
\end{equation}
At a calibration point $\xi_0$, consider the locally unbiased estimate $\xi_0+(S_M-\langle S_M\rangle_0)/(\partial_\xi\langle S_M\rangle)_0$ at fixed $t,\Delta,\vartheta$. 
For nonzero slope and $\mathcal D>0$ its inverse variance per cycle tends to $\mathcal J=(\partial_\xi\mu)^2/\mathcal D$, and Cauchy-Schwarz with the score gives $(\partial_\xi\langle S_M\rangle)^2\le\Var(S_M)F_\xi(\bm r)$, hence $\mathcal J\le\liminf_{M\to\infty}F_\xi(\bm r)/M$. 
At large $\Delta$ the correction to the mean is exponentially small, and summing the inverse squares yields
\begin{equation}
 \mathcal J=F_\xi(\vartheta)
 \left[1+\frac{\pi^2 A V^2\sin^2\delta}{3(1-V^2\cos^2\delta)}
 \left(\frac t\Delta\right)^2
 +O_{A,z}\!\left((t/\Delta)^4\right)\right],
 \label{eqn I-25}
\end{equation}
where $F_\xi(\vartheta)=F_\xi^{\rm c}$ at the angle of Eq.~\eqref{eqn I-13}. 
Anticorrelations can increase precision per reading, though the rate is $\mathcal J/\Delta$. At $\Delta=t$ one uses the exact products.

To expose the decay after a single omission in each period, set $\Delta=t$ and suppress every $P$th pulse by taking $u_i=v_i=0$ in that interval ($P\ge3$), removing the factors $G$ at separations $m+\ell P$ ($\ell\ge0$) at position $1\le m<P$ after an omission. 
In stationarity,
\begin{equation}
 C_m^{(P)}=V e^{i\Phi_m}
 \prod_{\substack{n\ge1\\ n\not\equiv m\ {\rm mod}\ P}}\cos b_n,\qquad
 \Phi_m=-\sum_{\ell\ge0}b_{m+\ell P}
 =-\frac{\pi A}{2}\frac{(1-x)^2x^{m-1}}{1-x^P}.
 \label{eqn I-26}
\end{equation}
For $0<A\le1$ (including four unit charges at $k=1$), positive cosines and $\sum_n b_n^2<\infty$ ensure nonzero visibility and $0<-\Phi_m<\pi/2$, whereas larger $A$ requires checking signs and zeros. 
Two readings suffice for a calibrated phase origin. With an unknown offset, use three readings ($P\ge4$), where the third calibrated phase testing single-exponential decay:
\begin{equation}
 \frac{\Phi_2}{\Phi_1}=x,\qquad
 \Delta_m=\arg(C_{m+1}^{(P)}C_m^{(P)*})\in(0,\pi/2),\qquad
 \frac{\Delta_2}{\Delta_1}=x,
 \label{eqn I-4}
\end{equation}
Alternating quadratures at fixed $m$ across periods (tracing each reference is angle-independent) preserves the covariance bound $O((1+|j-j^\prime|)^{-2})$, so exponential initial bias and summability yield mean-square convergence with variance $O(N_{\rm per}^{-1})$ over $N_{\rm per}$ periods. 
So $-t^{-1}\log(\Phi_2/\Phi_1)$ consistently estimates $\Gamma$ for $0<x<1$ without resets or post-selection. 
Assigning any fixed finite estimate to undefined phases or invalid ratios affects a set of vanishing probability, though small phases impair precision.

\subsection{Timing, energy and pairs in the emitted packet}
\label{sec-M.2}

I fix $\vartheta_w(t)=\pi+2\arctan(t/w)$ ($w\Lambda\gg1$) and drive at a nominal rate $\Gamma_0$,
\begin{equation}
 \theta(t)=\theta_0+k[\vartheta_w(t)+\Gamma_0^{-1}\dot\vartheta_w(t)],
 \label{eqn I-27}
\end{equation}
since retuning the source would remove the signal (Appendix~\ref{app-K}). 
Holding $\Gamma_0$ fixed and putting $a=\Gamma w$, $\varepsilon=\Gamma/\Gamma_0-1$, and $H_{\Gamma,\Gamma_0}=(1-i\omega/\Gamma_0)/(1-i\omega/\Gamma)$, one obtains
\begin{equation}
 \widetilde\vartheta_{\Gamma,\Gamma_0}
 =H_{\Gamma,\Gamma_0}\widetilde\vartheta_w,
 \quad
  \vartheta_{\Gamma,\Gamma_0}(t)-\vartheta_w(t)
 =\varepsilon\int_{-\infty}^t ds\,e^{-\Gamma(t-s)}\dot\vartheta_w(s), 
 \quad
  \nu_j=-2kq_j/Q^2 . 
 \label{eqn I-28}
\end{equation}
The winding stays fixed, and the relative displacement is square integrable once the common infrared regulator is removed. 
Its current modes are
\begin{equation}
 \beta_j(\omega)=\frac{i\nu_j e^{-w\omega}}{\sqrt\omega}
 H_{\Gamma,\Gamma_0}(\omega),\qquad\omega>0,\qquad\sum_j\nu_j^2=A,
 \label{eqn I-29}
\end{equation}
so for $J(a)=\int_0^\infty xe^{-2ax}\dd x/(1+x^2)$ ($\Re a>0$) the coherent-state fidelity is
\begin{equation}
 |\langle\Psi_{\rm min}|\Psi_{\Gamma,\Gamma_0}\rangle|^2
 =\exp\!\left[-\sum_j\int_0^\infty d\omega\,
 |\beta_j-\beta_j^{\rm min}|^2\right]
 =e^{-A\varepsilon^2J(a)}.
 \label{eqn I-30}
\end{equation}
Integer $\nu_j$ give the same fermionic overlap, with infidelity starting at $A\varepsilon^2/(4a^2)$ for $a\gg1$. 
From Eq.~\eqref{eqn F-01}, the work intensity and characteristic function read
\begin{align}
 \dd\nu_W&=Ae^{-2w\omega}\frac{\dd\omega}{\omega}
 \left[1+(2\varepsilon+\varepsilon^2)\frac{\omega^2}{\Gamma^2+\omega^2}\right],
 \label{eqn I-31}\\
 \log\langle e^{iuW}\rangle&=-A\log(1-iu/2w)
 +A(2\varepsilon+\varepsilon^2)
 \left[J\left(a-\frac{i\Gamma u}{2}\right)-J(a)\right].
 \label{eqn I-32}
\end{align}

At calibration $\Gamma=\Gamma_0$ the work density is $p_A(E)=(2w)^AE^{A-1}e^{-2wE}\Theta(E)/\Gamma_{\rm E}(A)$, and coherent access to all outgoing temporal modes yields
\begin{equation}
 \partial_\xi H=-\frac{i\omega}{\Gamma-i\omega},\qquad
 F^{\rm out}_\xi=4\sum_j\int_0^\infty d\omega\,
 |\partial_\xi\beta_j|^2=4AJ(a).
 \label{eqn I-34}
\end{equation}
Measuring energy alone gives $F^E_\xi=\int_0^\infty p_A(E)\mathcal S_A(E)^2\dd E$, where differentiation inserts a quantum of energy $\omega$ into $p_A$ and subtracts the normalization,
\begin{equation}
 \mathcal S_A(E)=\left.\partial_\xi\log p(E;\Gamma,\Gamma_0)\right|_{\Gamma=\Gamma_0}
 =2A\left[\int_0^E d\omega\,
 \frac{\omega(1-\omega/E)^{A-1}}{\Gamma^2+\omega^2}-J(a)\right].
 \label{eqn I-35}
\end{equation}
Using $\langle y^n\rangle=(A)_n$ for $y=2wE$ then gives, at $a\gg1$,
\begin{equation}
 \mathcal S_A=\frac1{2a^2}\left[\frac{y^2}{A+1}-A\right]+O(a^{-4}),
 \qquad F^E_\xi=\frac{A(2A+3)}{2(A+1)a^4}+O(a^{-6}).
 \label{eqn I-37}
\end{equation}

The leading signal lies in emission time: expanding the phase gives
\begin{equation}
 \vartheta_{\Gamma,\Gamma_0}
 =\vartheta_w+\frac\varepsilon\Gamma\dot\vartheta_w
 -\frac\varepsilon{\Gamma^2}\ddot\vartheta_w
 +O\!\left(\frac\varepsilon{(\Gamma w)^3}\right).
 \label{eqn I-38}
\end{equation}
For even $N$ and unit channel charges, the winding $k=-N/2$ emits one fermion per channel in the orbital $f(E)=\sqrt{2w}e^{-wE}\Theta(E)$, with time density $p(t)=w/[\pi(t^2+w^2)]$. 
The advance $\varepsilon/\Gamma$ therefore yields for a calibrated clock
\begin{equation}
 F^{\rm time}_\xi=\frac N{\Gamma^2}\int_{-\infty}^\infty
 dt\,\frac{p'(t)^2}{p(t)}+O(a^{-4})
 =\frac A{2a^2}+O(a^{-4}).
 \label{eqn I-40}
\end{equation}
An unknown launch time multiplies $\beta_j$ by $e^{i\omega t_0}$, giving the information matrix and Schur complement
\begin{equation}
 F_{\xi\xi}=4AJ(a),\ \ F_{\xi t_0}=-4A\Gamma J(a),\ \ F_{t_0t_0}=A/w^2,
\ \  F_{\xi|t_0}\leq4AJ(a)[1-4a^2J(a)]=\frac{3A}{2a^4}+O(a^{-6}).
 \label{eqn I-42}
\end{equation}
For locally unbiased inference, a free time origin absorbs the leading $A/a^2$ signal. 
Joint saturation requires compatible measurements.

For a channel with $\nu_j=+1$, set $U_0=(t+iw)/(t-iw)$ and $U=U_0e^{-i(\vartheta_{\Gamma,\Gamma_0}-\vartheta_w)}$, so the antifermion count (with subscript $h$ denoting a vacancy at negative energy) is $N_h=\Tr(P_-UP_+U^\dagger)$. 
Since calibration gives $P_-U_0P_+=0$, for $s=E_e+E_h>0$ Fourier transformation and one integration by parts yield
\begin{align}
 B(E_h,E_e)&=-i\varepsilon e^{-ws}\left[\frac1{\Gamma+is}
 -2w\int_0^\infty d\sigma\frac{e^{-2w\sigma}}{\Gamma+i(s+\sigma)}\right]+O(\varepsilon^2)\nonumber\\
 &=\varepsilon e^{-ws}\int_0^\infty d\sigma\,
 \frac{e^{-2w\sigma}}{[\Gamma+i(s+\sigma)]^2}+O(\varepsilon^2).
 \label{eqn I-43}
\end{align}
The translation cancels, leaving $p_{\rm pair}=\int_0^\infty s|B|^2\dd s+O(\varepsilon^3)$. 
At $a\gg1$ the leading block has rank one with an imaginary first correction,
\begin{equation}
 B(E_h,E_e)=\frac\varepsilon{2w\Gamma^2}e^{-ws}
 +O(\varepsilon\Gamma^{-3}w^{-2})+O(\varepsilon^2), \ \ 
 p_{\rm pair} =\frac{\varepsilon^2}{16a^4}
 +O(\varepsilon^2a^{-6})+O(\varepsilon^3a^{-4}),
 \label{eqn I-47}
\end{equation}
and for $N$ independent channels,
\begin{equation}
 \chi(\lambda_e,\lambda_h)=e^{iN\lambda_e}
 [1+Np_{\rm pair}(e^{i(\lambda_e+\lambda_h)}-1)+\cdots],
 \label{eqn I-48}
\end{equation}
where reversing the winding replaces the prescribed-fermion factor by $e^{iN\lambda_h}$ and leaves the additional pair factor unchanged.

Comparing the timing scales, the charged wave has Wigner delay $2\partial_\omega\arctan(\omega/\Gamma)|_0=2/\Gamma$, while the calibrated pulse shifts by $-\varepsilon/\Gamma$ in Eq.~\eqref{eqn I-38} and the missing cycle measures the pole through Eq.~\eqref{eqn I-4}. 
At late times, the Coulomb branch cut in Eq.~\eqref{eqn 7-2} generically spoils the geometric sum in Eq.~\eqref{eqn I-26}.

\section{Dyon discharge at finite temperature}
\label{app-N}

A kick translates the compact momentum $P$ of Appendix~\ref{app-B}, whereas driving $\theta$ conserves it. 
In infinite volume at zero chemical potential, fermions and antifermions share the occupation $f_T(k)=1-f_T(-k)=(e^{k/T}+1)^{-1}$. 
In the cavity, fixing the neutral labels and taking $P\in\mathbb Z+\sigma$ gives
\begin{equation}
 I_L=I+\eta L,\qquad E_P(\theta)=\frac{(P-\theta/2\pi)^2}{2I_L},\qquad
 Z_L(\theta)=\underbrace{\sum_Pe^{-\beta_bE_P(\theta)}}_{Z_{0,L}(\theta)}
 \prod_{\ell\geq1}(1-e^{-\beta_b\omega_\ell})^{-1}.
 \label{eqn Q-7}
\end{equation}
The Gibbs state assigns weights $p_\theta(P)=e^{-\beta_bE_P}/Z_{0,L}$ times the independent oscillator weights $(1-e^{-\beta_b\omega_\ell})e^{-m\beta_b\omega_\ell}$ ($m\ge0$), and restricting to a single $P$ removes the compact variance. 
Poisson resummation yields
\begin{equation}
 Z_{0,L}(\theta)=\sqrt{2\pi I_LT_b}
 \left[1+2\sum_{j\geq1}e^{-2\pi^2I_LT_bj^2}
 \cos j(\theta-2\pi\sigma)\right].
 \label{eqn Q-9}
\end{equation}
For $I_LT_b\gg1$ the partition function loses its angle dependence exponentially, although the levels retain it and $p_{\theta+2\pi}(P)=p_\theta(P-1)$. 
The compact distribution then approaches a Gaussian centered at $\theta/(2\pi)$ of variance $I_LT_b$, contributing only $I^2T_b/I_L$ to the core variance.

Because the momentum factors commute, the characteristic function of the core charge is
\begin{equation}
 \langle e^{izQ_e}\rangle_{\beta_b,\theta}
 =e^{-z^2\Sigma_L^2/2}\sum_Pp_\theta(P)
 e^{izI(P-\theta/2\pi)/I_L},\qquad
 \Sigma_L^2=I^2\sum_{\ell\geq1}
 \frac{\omega_\ell}{2M_\ell}\coth\frac{\beta_b\omega_\ell}{2}.
 \label{eqn Q-10}
\end{equation}
By Eq.~\eqref{eqn T-17}, $(\dd\ell/\dd\omega)/(2M)=\Gamma/[\pi I(\Gamma^2+\omega^2)]$ in either preparation, so in the continuum
\begin{equation}
 \Sigma_\infty^2(T_b)=\frac\eta\pi\int_0^\Lambda d\omega\,
 \frac{\omega}{\Gamma^2+\omega^2}\coth\frac\omega{2T_b}.
 \label{eqn Q-11}
\end{equation}
To extract the thermal excess, subtract the vacuum at fixed $L$ away from sector crossings, then take $L\to\infty$ at fixed positive $T_b$ before removing $\Lambda$. 
Binet's identity,
\begin{equation}
 \psi(x)=\log x-\frac1{2x}
 -2\int_0^\infty\frac{y\,dy}{(y^2+x^2)(e^{2\pi y}-1)},
 \label{eqn Q-12}
\end{equation}
gives $\Var_{T_b}(Q_e)-\Var_0(Q_e)=(\eta/\pi)[\log x-1/(2x)-\psi(x)]$ at $x=\Gamma/(2\pi T_b)$, which reduces to $\pi\eta T_b^2/(3\Gamma^2)$ for $T_b\ll\Gamma$ and $IT_b$ for $\Gamma\ll T_b\ll\Lambda$. 
The same integral determines heat transport with independent reservoirs (Section~\ref{sec-6.2} and Appendix~\ref{app-O.2}), where equal temperatures yield a scalar incoming occupation matrix invariant under scattering.

For a specified tensor-product completion in the fermion frame Eq.~\eqref{eqn A-3}, include the compact, spin, and fixed-neutral-sector projectors in $\mathcal P_{\rm phys}$. 
The mean force Hamiltonian~\cite{CampisiMeanForce} is
\begin{equation}
 e^{-\beta_b H_\alpha^*}=
 \frac{\Tr_F[\mathcal P_{\rm phys}e^{-\beta_bH_L}\mathcal P_{\rm phys}]}{Z_F},
 \qquad Z_\alpha^*=\frac{Z_L}{Z_F},\qquad
 \rho_\alpha=\frac{e^{-\beta_bH_\alpha^*}}{Z_\alpha^*},
 \label{eqn Q-14}
\end{equation}
using the same frame, spin sectors, and regulators for $Z_F$. 
The excess free energy is $-T_b\log(Z_L/Z_F)$ and the reduced entropy is $-\Tr\rho_\alpha\log\rho_\alpha$, while the core charge remains the joint operator~\eqref{eqn A-3} (Appendix~\ref{app-J} derives the boundary entropy from the boundary state).

After isolating the cavity, the kick $T^k$ translates $P$ and every $\pi_\ell$ by $k$, giving with $R_L$ of Eq.~\eqref{eqn T-21}
\begin{equation}
 \langle e^{izQ_e(t)}\rangle_k=e^{izkR_L(t)}\langle e^{izQ_e}\rangle_{\beta_b,\theta},
 \qquad \delta\langle Q_e(t)\rangle=ke^{-\Gamma t}\quad (0<t<2L),
 \label{eqn Q-15}
\end{equation}
while leaving all higher cumulants unchanged, even for a sector mixture. 
Taking $L\to\infty$ before long times yields $\delta X(r,t)=(k/\eta)[1-e^{-\Gamma(t-r)}]\Theta(t-r)$, which leaves a common angle shift on any fixed interval so that smeared currents and neutral vertex products relax locally. 
In a charge-symmetric Gibbs state, the global relative entropy $D(T^k\rho_{\beta_b}T^{-k}\Vert\rho_{\beta_b})=\beta_b k^2/(2I)$ stays fixed under coupled evolution. 
The pulse carries the disturbance away.

By contrast, driving $\theta$ conserves the compact momentum $P$, and within each sector I measure the total energy of the coupled system before and after the isolated drive~\cite{TalknerWork}. 
Writing $v=\dot\theta$ and $\widetilde v(\omega)=\int\dd t\,e^{i\omega t}v(t)$, each oscillator evolves under
\begin{equation}
 h_\ell(t)=\frac{(p_\ell-\theta/2\pi)^2}{2M_\ell}
 +\frac{M_\ell\omega_\ell^2a_\ell^2}{2},\qquad
 U_{I,\ell}=e^{i\varphi_\ell}D(\zeta_\ell),\quad
 \zeta_\ell=-\frac{i\widetilde v(\omega_\ell)}
 {2\pi\sqrt{2M_\ell\omega_\ell}}.
 \label{eqn Q-24}
\end{equation}
Transforming by $U_\theta^\dagger$ with $U_\theta=e^{i\theta a_\ell/(2\pi)}$ adds $-iU_\theta^\dagger\dot U_\theta=va_\ell/(2\pi)$, fixing the force and $\lambda_\ell=|\zeta_\ell|^2$. 
Setting $W_0(P)=E_P(\theta_f)-E_P(\theta_i)$ and $n_\ell=(e^{\beta_b\omega_\ell}-1)^{-1}$, the Weyl algebra and $\Tr[\rho_{\beta_b}D(z)]=e^{-|z|^2\coth(\beta_b\omega/2)/2}$ give
\begin{equation}
\begin{aligned}
 & G_F(u)=\Tr[e^{iuH_f}U_Fe^{-iuH_i}\rho_{\beta_b,\theta_i}U_F^\dagger]
 =\sum_Pp_{\theta_i}(P)e^{iuW_0(P)}\prod_\ell G_\ell(u),\\
&\qquad \log G_\ell(u)=\lambda_\ell[(1+n_\ell)(e^{iu\omega_\ell}-1)+n_\ell(e^{-iu\omega_\ell}-1)] .
\end{aligned}
 \label{eqn Q-26}
\end{equation}
Emission and absorption weights have ratio $e^{\beta_b\omega_\ell}$ and difference $\lambda_\ell$, and although a thermal oscillator can return energy, the linear term in its initial coordinates averages to zero. 
Thus
\begin{equation}
 \langle W\rangle=\langle W_0\rangle_{p_{\theta_i}}+
 \sum_\ell\lambda_\ell\omega_\ell,\quad
 \Var(W)=\Var_{p_{\theta_i}}(W_0)+
 \sum_\ell\lambda_\ell\omega_\ell^2\coth\frac{\beta_b\omega_\ell}{2}.
 \label{eqn Q-27}
\end{equation}
The oscillator mean work is independent of temperature, whereas the compact term depends on the initial sector distribution (for an instantaneous $2\pi k$ shift at $\theta_i=0$ and $\sigma=0$, completeness gives $\langle W\rangle=k^2/(2I)$).

At $u=i\beta_b$ each oscillator factor equals unity, leaving $e^{-\beta_b W_0(P)}$ at fixed $P$, or $Z_{0,L}(\theta_f)/Z_{0,L}(\theta_i)=e^{-\beta_b\Delta F_L}$ in equilibrium~\cite{Jarzynski1997,CampisiMeanForce}. 
Reversing the process antiunitarily via $(P,p_\ell,\theta,\sigma)\mapsto(-P,-p_\ell,-\theta,-\sigma)$ and starting in the reversed final Gibbs state with $\theta_R(t)=-\theta_F(\tau-t)$, the identities $\lambda_{\ell,R}=\lambda_{\ell,F}$ and $W_{0,R}(-P)=-W_{0,F}(P)$ yield
\begin{equation}
 G_F(u)=e^{-\beta_b\Delta F_L}G_R(-u+i\beta_b),\qquad
 P_F(W)=e^{\beta_b(W-\Delta F_L)}P_R(-W).
 \label{eqn Q-28}
\end{equation}
Just before the final measurement, entropy conservation under $U_F$ gives~\cite{ParrondoEntropy}
\begin{equation}
 D(\rho_f\Vert\rho_{\beta_b,\theta_f})
 =\beta_b(\langle W\rangle-\Delta F_L)
 =D(p_{\theta_i}\Vert p_{\theta_f})+
 \beta_b\sum_\ell\lambda_\ell\omega_\ell,
 \label{eqn Q-29}
\end{equation}
since $\log(p_{\theta_i}/p_{\theta_f})=\beta_b(W_0-\Delta F_L)$. 
For $\theta_i=\sigma=0$ and $\theta_f=2\pi k$, relabeling $P$ gives $\Delta F_L=0$ and $D(p_0\Vert p_{2\pi k})=\beta_b\langle W_0\rangle=\beta_bk^2/(2I_L)$, a cost that survives arbitrarily slow smooth winding at fixed $L$ as $\lambda_\ell\to0$.

In the continuum limit $L\to\infty$ at fixed angles and $T_b>0$, both $W_0$ (in probability) and $\Delta F_L$ vanish, and Eq.~\eqref{eqn T-17} converts the mode sum to the intensity~\eqref{eqn F-01} of Appendix~\ref{app-F},
\begin{equation}
 \log G_F(u)=\int_0^\infty d\nu_v(\omega)
 \big[(1+n_{\beta_b})(e^{iu\omega}-1)+n_{\beta_b}(e^{-iu\omega}-1)\big].
 \label{eqn Q-6}
\end{equation}
For a net winding, $\dd\nu_v\sim A_v\dd\omega/\omega$, so the two thermal intensities separately diverge as $A_v T_b\dd\omega/\omega^2$, yet their combined bracket at a common regulator is $(iu-T_bu^2)\omega+O(\omega^2)$. 
Thermal corrections are therefore even in $u$, preserving every finite odd oscillator cumulant, while higher moments require sufficient ultraviolet decay.

For the compensated Lorentzian source, $\widetilde v=2\pi k e^{-w|\omega|}(1-i\omega/\Gamma)$ cancels the response denominator. 
Taking $w\Lambda\gg1$ and $T_b\ll\Lambda$, setting $A=A_k$, and expanding $n_{\beta_b}=\sum_{j\geq1}e^{-j\beta_b\omega}$,
\begin{equation}
 \log G_{w,\beta_b}(u)=-A\log\left(1-\frac{iu}{2w}\right)
 -A\sum_{j\geq1}\log\left[1+\frac{u^2}{(2w+j\beta_b)^2}\right].
 \label{eqn Q-32}
\end{equation}
Using the product identity $\prod_{j\geq1}[1+y^2/(j+a)^2]^{-1}
 =\Gamma_{\!E}(1+a+iy)\Gamma_{\!E}(1+a-iy)/\Gamma_{\!E}(1+a)^2$
with $a=2wT_b$ and $y=uT_b$, and choosing the branch continuous from $G(0)=1$, yields
\begin{equation}
 G_{w,\beta_b}(u)=\left(1-\frac{iu}{2w}\right)^{-A}
 \left[\frac{\Gamma_{\!E}(1+2wT_b+iuT_b)
 \Gamma_{\!E}(1+2wT_b-iuT_b)}{\Gamma_{\!E}(1+2wT_b)^2}\right]^A,
 \label{eqn Q-33}
\end{equation}
whose cumulants for $r\ge1$ are
\begin{equation}
 \langle\!\langle W^r\rangle\!\rangle=
 \begin{cases}
 A(r-1)!(2w)^{-r},&r\text{ odd},\\
 A(r-1)![(2w)^{-r}+2T_b^r\zeta(r,1+2wT_b)],&r\text{ even}.
 \end{cases}
 \label{eqn Q-34}
\end{equation}
Thus $\langle W\rangle=A/(2w)$ and $\Var W=A/(4w^2)+2AT_b^2\psi_1(1+2wT_b)$, which at $wT_b\gg1$ expands to $2T_b\langle W\rangle+A/(24w^3T_b)+O((w^5T_b^3)^{-1})$. 
For integer winding on the infinite line, $G(i\beta_b)=1$, $G(u)=G(-u+i\beta_b)$, and $P(W)=e^{\beta_b W}P(-W)$, a work symmetry distinct from that of independent reservoirs in Appendix~\ref{app-O.2}. 
Even when the mean work is finite, thermal fluctuations can erase the finite-sphere line (Section~\ref{sec-7}).

Preparing the initial Gibbs state requires equilibration across the compact sectors, since a neutral bath thermalizes the oscillators while leaving the weights of $P$ unchanged. 
Add a weaker charge-exchange contact $H_c=\sum_{s\in\mathcal S_+}g_s(T^sB_s+T^{-s}B_s^\dagger)$ with $[Q_R,B_s]=-sB_s$ and $B_{-s}=B_s^\dagger$ at zero chemical potential, absorbing phases into $B_s$. 
At fixed $L$ and cutoff, take the charge rates below both the compact Bohr spacings and the oscillator relaxation rate $\gamma_{\rm osc}\ll\omega_1$, with bath memory shorter than the relaxation times~\cite{Davies1974}. 
Because $\omega_1=O(1/L)$, no uniform preparation rate follows, and the baths are disconnected before removing the regulators.

In $T^s=e^{isa_0}e^{is\sum_\ell a_\ell}$, the displacement supplies the normalized, even-in-$s$ positive distribution $\mathcal P_s^{\rm osc}$ on oscillator energy differences, with characteristic function $\prod_\ell G_\ell(u)$ in Eq.~\eqref{eqn Q-26} at $\lambda_\ell=s^2/(2M_\ell\omega_\ell)$. 
The reservoir gains energy $E$ with spectrum $\mathcal S_s(E)=\int dt\,e^{iEt}\langle B_s^\dagger(t)B_s(0)\rangle_R$. 
Both spectra obey $F_{-s}(-E)=e^{-\beta_b E}F_s(E)$ by KMS, so changing $\epsilon\to-\epsilon$ in the reverse golden-rule rate gives, for $\Delta E_{P,s}=E_{P+s}-E_P$,
\begin{equation}
 w_s(P)=g_s^2\int d\epsilon\,
 \mathcal P^{\rm osc}_s(\epsilon)
 \mathcal S_s(-\Delta E_{P,s}-\epsilon),\qquad
 w_{-s}(P+s)=e^{\beta_b\Delta E_{P,s}}w_s(P).
 \label{eqn Q-21}
\end{equation}
For sector probabilities $r_P$ and allowed signed steps, set $J_{P,s}=r_Pw_s(P)-r_{P+s}w_{-s}(P+s)$ so that $\dot r_P=-\sum_sJ_{P,s}$. 
When each allowed step has positive rate everywhere, the connected components are the cosets $\mathcal C$ of $d\mathbb Z$ with $d=\gcd\{|s|\}$, and with Gibbs weights $\pi_{\mathcal C}$ normalized there, detailed balance and $(x-y)\log(x/y)\ge0$ give
\begin{equation}
 -\frac{d}{dt}D(r\Vert\pi_{\mathcal C})
 =\frac12\sum_{P,s}J_{P,s}
 \log\frac{r_Pw_s(P)}{r_{P+s}w_{-s}(P+s)}\geq0.
 \label{eqn Q-23}
\end{equation}
If $w_s\le M$, the equilibrium flow $P \leftrightarrow P'$ is bounded by $M\sqrt{\pi_{\mathcal C}(P)\pi_{\mathcal C}(P')}$ and is summable by Gaussian decay even for infinitely many steps, so weighting $\pi_{\mathcal C}$ by exit rates gives a normalizable stationary law for the embedded chain. 
Recurrence then forces infinite total holding time on repeated visits, excluding explosion, and irreducibility yields convergence on each coset (globally for $d=1$). 
A connected truncation costs the omitted Gibbs weight in total variation, while disconnected components retain their prepared weights and equilibrate separately.

\section{Charge fluctuations and heat transport}
\label{app-O}

\subsection{Nonthermal incoming fermions}

At fixed $\theta$ on the infinite line, the stationary solution in Section~\ref{sec-2} is $Q_e=-G*X$ with $X=\qb\cdot\Jb^{\inb}$ and $G(t)=\Theta(t)e^{-\Gamma t}$, so for fixed operator order or fully symmetrized products
\begin{equation}
 \begin{split}
 \av{Q_e(t_1)\cdots Q_e(t_r)}_c
 &=(-1)^r\int\prod_a[\dd s_a\,G(t_a-s_a)]
 \av{X(s_1)\cdots X(s_r)}_c,\\
 \overline Q_e&=-\frac{\overline X}{\Gamma},\qquad
 S_{Q_e}=\frac{S_X}{\Gamma^2+\omega^2},
 \end{split}
 \label{eqn R-5}
\end{equation}
where $t_a$ must be ordered on the contour before convolution (reordering by $s_a$ changes the correlator), and each frequency argument supplies a factor $-(\Gamma-i\omega_a)^{-1}$. 
Thermal density modes are Gaussian, with symmetrized force spectrum
\begin{equation}
 S_\xi(\omega)=\sum_j\frac{q_j^2}{4\pi}\omega\coth\frac{\omega}{2T_j},
 \qquad T_{\rm eff}=\frac{\sum_jq_j^2T_j}{Q^2}.
 \label{eqn R-1}
\end{equation}
For four unit charges at $T$, shifting $T_{1,2}$ to $T\pm\Delta T$ ($0<\Delta T<T$) leaves $S_\xi(0)=2\eta T_{\rm eff}$ unchanged despite heat flow, and interchanging them preserves the entire spectrum while reversing the currents. 
Equation~\eqref{eqn 5-26} therefore requires individual temperatures.

For nonthermal beams, even quasifree fermions can produce higher current cumulants~\cite{Gutman} because $J$ is bilinear. 
With prescribed histories, the regulated trace~\cite{Klich,Gutman} gives Eq.~\eqref{eqn J-6} at $\lambda=s=0$, which equals unity for equal histories with common compact endpoints. 
Consider one channel with $n=n_0+\mathcal P B$, where $n_0(\epsilon)=\Theta(-\epsilon)$ is the Dirac vacuum and $B$ projects onto $(0,V)$ with $V\ll\Lambda$. 
At $\mathcal P=1$ the Fermi sea extends to $V$, so removing a fermion at $0<\epsilon<V$ creates a hole of energy $V-\epsilon$ under $H-V\mathcal N$ (with signed number $\mathcal N$) and lowers $H$ by $\epsilon$ without creating an antifermion. 
For $0<\mathcal P<1$ no single chemical potential describes both steps, and a band vacancy alone implies no pair production. 
The extensive binomial term near zero counting angle and its modulus away from zeros follow from Eq.~\eqref{eqn J-7} and the preceding expression~\cite{GutmanToeplitz2011}, while the characteristic function of integer detector counts remains exactly periodic (Appendix~\ref{app-I}). 
Ramsey interference also involves the equilibrium determinant, pulse profile, and charged endpoints (Appendix~\ref{app-L}).

Each crossing changes the fermion charge from $-q/2$ to $+q/2$, leaving $-qx$ on the core after time $\tau$ with $x=e^{-\Gamma\tau}$, so $Q_e(t)=\int ds\, f_t(s)J(s)$ with $f_t(s)=-qG(t-s)$. 
Before normal ordering,
\begin{equation}
 \chi_Q(\lambda)=\det[1-n+ne^{i\lambda f_t}],
 \label{eqn R-8}
\end{equation}
and the normal-ordering phase $\exp[-i\lambda\Tr(n_0f_t)]$ cancels at a common regulator in $\chi_{Q,\rm ex}=\chi_Q[n]/\chi_Q[n_0]$. 
Set $h=e^{i\lambda f_t}-1$ and expand both trace logarithms for $\|h\|_\infty<1$, where pure $n_0$ terms cancel and mixed traces cross the band boundary at least twice. 
With $\widehat h(\omega)=\int ds\,e^{i\omega s}h(s)$, the squared Hilbert--Schmidt norm per crossing is
\begin{equation}
 \|(1-B)hB\|_2^2=\int\frac{d\omega}{(2\pi)^2}
 \min(|\omega|,V)\,|\widehat h(\omega)|^2=o(V/\Gamma),
 \label{eqn R-9}
\end{equation}
because the displaced band loses length $\min(|\omega|,V)$, which divided by $V$ is bounded by one and vanishes at fixed $\omega/\Gamma$, giving dominated convergence by square integrability in either direction. 
Bounding two crossings in Hilbert--Schmidt norm and all remaining factors in operator norm replaces $\Tr[(Bh)^m]$ by $\Tr(Bh^mB)$ to leading order at fixed $m$, yielding
\begin{equation}
 \Tr[(nh)^m-(n_0h)^m]
 =\frac{V\mathcal P^m}{2\pi}\int ds\,h(s)^m+o(V/\Gamma).
 \label{eqn R-10}
\end{equation}
Telescoping with $n-n_0=\mathcal P B$ bounds the trace by $m\mathcal P V\|h\|_1\|h\|_\infty^{m-1}/(2\pi)$ by splitting adjacent factors into half powers of $|h|$, applying Hilbert--Schmidt bounds on either side of $B$ and operator bounds elsewhere (with the diagonal of $B$ for $m=1$). 
On a small closed complex disk about zero, the rescaled $h$ has $L^1$ norm and total variation $O(|\lambda|)$, giving a uniform Fourier majorant proportional to $(1+|\omega|/\Gamma)^{-1}$ that justifies differentiation at zero. 
Summing near $\lambda=0$ with $x=e^{-\Gamma(t-s)}$ gives
\begin{equation}
 \log\chi_{Q,\rm ex}(\lambda)=\frac{V}{2\pi\Gamma}
 \int_0^1\frac{dx}{x}\log[1+\mathcal P(e^{-i\lambda qx}-1)]
 +o(V/\Gamma),\qquad \Gamma\ll V\ll\Lambda .
 \label{eqn R-4}
\end{equation}

Expanding in $\lambda$ yields the excess cumulants in terms of the Bernoulli cumulants $B_r$,
\begin{equation}
 \av{\!\av{Q_e^r}\!}_{\rm ex}
 =\frac{(-q)^rV}{2\pi r\Gamma}B_r(\mathcal P)+o(V/\Gamma),
 \label{eqn R-11}
\end{equation}
whose first three leading terms are
\begin{equation}
 \overline Q_e=-\frac{qV\mathcal P}{2\pi\Gamma},\qquad
 \av{Q_e^2}_{c,\rm ex}=\frac{q^2V\mathcal P(1-\mathcal P)}{4\pi\Gamma},\qquad
 \av{Q_e^3}_{c,\rm ex}=-\frac{q^3V\mathcal P(1-\mathcal P)(1-2\mathcal P)}{6\pi\Gamma}.
 \label{eqn R-12}
\end{equation}
After vacuum subtraction, the excess spectrum at arbitrary $V/\Gamma$ gives
\begin{equation}
 \begin{split}
 S_{J,\rm ex}(\omega)&=\frac{\mathcal P(1-\mathcal P)}{2\pi}
 (V-|\omega|)\Theta(V-|\omega|),\\
 \av{Q_e^2}_{c,\rm ex}&=\frac{q^2\mathcal P(1-\mathcal P)}{2\pi^2}
 \left[\frac V\Gamma\arctan\frac V\Gamma
 -\frac12\log\left(1+\frac{V^2}{\Gamma^2}\right)\right],
 \end{split}
 \label{eqn R-13}
\end{equation}
recovering the variance above at large $V/\Gamma$, while independent channels add through $q^rVB_r\mapsto\sum_jq_j^rV_jB_r(\mathcal P_j)$. 
At fixed $\Gamma$ the leading third cumulant reverses sign about half filling, where it vanishes while $B_4(1/2)=-1/8$ in Eq.~\eqref{eqn R-11}. 
Bosonization survives while the two-point function ceases to suffice, whereas Coulomb propagation conversely changes the response while preserving Gaussianity for a displaced vacuum (Section~\ref{sec-7}).

\subsection{Heat carried by the charged wave}
\label{app-O.2}

The charged wave recombines with the free neutral waves to exchange energy between flavors, and its transmission fixes both the calorimeter slope (Section~\ref{sec-4}) and the heat current (Section~\ref{sec-6.2}). 
On a circle of circumference $\mathcal L$, the Sugawara identity reads
\begin{equation}
 H_j=\pi\int_0^{\mathcal L}\dd x\,:J_j^2:
 =\frac{\pi N_j^2}{\mathcal L}
 +\sum_{n>0}\frac{2\pi n}{\mathcal L}a_{jn}^\dagger a_{jn}.
 \label{eqn S-9}
\end{equation}
After subtracting the spin-structure vacuum at zero chemical potential, the Gibbs trace factorizes and the compact energy is sub-extensive. 
Taking infinite independent reservoirs before long observation times (even at equal temperatures), prepare independent thermal density modes at $T_j$ with $\langle a_j^\dagger(\omega)a_l(\omega^\prime)\rangle=\delta_{jl}\delta(\omega-\omega^\prime)n_j(\omega)$ and $\langle a_ja_l\rangle=0$, so that $b_i=\sum_jS_{ij}a_j$ gives
\begin{equation}
 P_i^{\outb}=\int_0^\infty\frac{\dd\omega}{2\pi}\,
 \omega\sum_j|S_{ij}(\omega)|^2n_j(\omega),\qquad
 P_i^{\inb}=\frac{\pi T_i^2}{12}.
 \label{eqn S-1}
\end{equation}
Unitarity yields Eq.~\eqref{eqn 5-27}. Pairing opposite currents for reservoirs in local equilibrium gives
\begin{equation}
 \dot S_{\rm res}=\sum_{i<j}\frac{4q_i^2q_j^2}{Q^4}
 [\mathcal H_\Gamma(T_j)-\mathcal H_\Gamma(T_i)]
 (T_i^{-1}-T_j^{-1})\geq0,
 \label{eqn S-2}
\end{equation}
where each term is nonnegative because $\mathcal H_\Gamma$ increases with $T$.

For two channels, the transmission is $\mathcal T(\omega)=4q_h^2q_c^2/[Q^4(1+\omega^2/\Gamma^2)]$, and the same Lorentzian entering Eq.~\eqref{eqn 5-26} weights the charge spectrum in coupled equilibrium. 
With $x=\Gamma/(2\pi T)$, Binet's identity~\eqref{eqn Q-12} yields Eq.~\eqref{eqn 5-28} and
\begin{equation}
 g_\Gamma(T)=\frac{\Gamma^2}{4\pi T}
 \left[x\psi_1(x)-1-\frac1{2x}\right]>0,
 \label{eqn S-5}
\end{equation}
which is positive because the integral contains $\omega\partial_Tn_B>0$. 
Expanding in the two limits gives
\begin{align}
 \mathcal H_\Gamma(T)&=\frac{\pi T^2}{12}
 -\frac{\pi^3T^4}{30\Gamma^2}+O(T^6/\Gamma^4),
 &T&\ll\Gamma,\label{eq:heat_low_H}\\
 g_\Gamma(T)&=\frac{\pi T}{6}
 \left[1-\frac{4\pi^2T^2}{5\Gamma^2}+O(T^4/\Gamma^4)\right],
 \label{eqn S-6}\\
 \mathcal H_\Gamma(T)&=\frac{\Gamma T}{4}
 +\frac{\Gamma^2}{4\pi}\left[\log\frac\Gamma{2\pi T}+\gamma_E\right]
 -\frac{\Gamma^3}{48T}+O(\Gamma^4/T^2),
 &\Gamma&\ll T\ll\Lambda,\label{eq:heat_high_H}\\
 g_\Gamma(T)&=\frac\Gamma4-\frac{\Gamma^2}{4\pi T}
 +\frac{\Gamma^3}{48T^2}+O(\Gamma^4/T^3).
 \label{eqn S-7}
\end{align}
The first conductance correction is cubic in $T$, and channels with $q_i=0$ decouple. 
For all $T_j>0$, Eq.~\eqref{eqn R-1} gives $S_\xi=2\eta T_{\rm eff}+(\omega^2/24\pi)\sum_jq_j^2/T_j+O(\omega^4)$, so only the constant term depends solely on $T_{\rm eff}$.

Taking $Q>0$ to mean energy gained by the cold channel, consider two energy measurements of the cold channel~\cite{EspositoHarbolaMukamel} with one-particle projector $P_c$ and $r=\diag(e^{-\beta_h\omega},e^{-\beta_c\omega})$. 
Since each one-particle eigenvalue $z$ contributes $\sum_{n\geq0}z^n=(1-z)^{-1}$, analytic continuation yields the mode trace~\cite{Klich,SaitoDharHeat,AgarwallaHeat}
\begin{equation}
 \chi_\omega(\lambda)=\frac{\det(1-r)}
 {\det[1-rS^\dagger e^{i\lambda\omega P_c}Se^{-i\lambda\omega P_c}]},
 \label{eqn S-10}
\end{equation}
and evaluating the determinant gives
\begin{equation}
 \chi_\omega^{-1}=1-\mathcal T(\omega)
 [a(e^{i\lambda\omega}-1)+b(e^{-i\lambda\omega}-1)],
 \quad a=n_h(1+n_c),\quad b=n_c(1+n_h),
 \label{eqn S-11}
\end{equation}
where Bose enhancement counts the density modes. 
Each interval $\dd\omega$ contributes $t_m\dd\omega/(2\pi)$ factors, and switching and compact endpoints are subextensive, so $f_E(\lambda)=\lim_{t_m\to\infty}t_m^{-1}\log\chi_E(\lambda)$ equals $\int_0^\infty\dd\omega\,\log\chi_\omega(\lambda)/(2\pi)$ with first two cumulants per unit time
\begin{equation}
 j_E=\int_0^\infty\frac{\dd\omega}{2\pi}\,
 \omega\mathcal T(n_h-n_c),\qquad
 \mathcal S_E=\int_0^\infty\frac{\dd\omega}{2\pi}\,
 \omega^2\{\mathcal T(a+b)+\mathcal T^2(a-b)^2\}.
 \label{eqn S-13}
\end{equation}
At $T_h=T_c=T$, $a=b=n_B(1+n_B)=T^2\partial_T n_B/\omega$ gives $\mathcal S_E=\lim_{t_m\to\infty}\Var Q/t_m=2T^2G_{hc}(T)$, while unequal temperatures add the quadratic transmission term (the equilibrium core variance has no transfer counting field). 
Moreover, since $a/b=e^{\Delta\beta\omega}$ with $\Delta\beta=\beta_c-\beta_h$, exchanging the exponentials gives $f_E(\lambda)=f_E(-\lambda+i\Delta\beta)$ and
\begin{equation}
 \log\frac{\mathcal P_{t_m}(Q)}{\mathcal P_{t_m}(-Q)}
 =\Delta\beta Q+o(t_m),\qquad Q=O(t_m),
 \label{eqn S-16}
\end{equation}
a fluctuation symmetry fixed by reciprocity for stationary scattering of independent beams, with entropy production $\Delta\beta j_E$.

For two equal nonzero charge magnitudes and both temperatures well below $\Gamma$, unit infrared transmission separates the determinant into two chiral factors~\cite{BernardDoyon},
\begin{equation}
 f_E(\lambda)=\frac\pi{12}
 \left[\frac1{\beta_h-i\lambda}+\frac1{\beta_c+i\lambda}
 -\frac1{\beta_h}-\frac1{\beta_c}\right],\qquad c=1,
 \label{eqn S-17}
\end{equation}
giving $j_E=\pi(T_h^2-T_c^2)/12$ and $\mathcal S_E=\pi(T_h^3+T_c^3)/6$. 
At zero chemical potential, fermions and antifermions together reproduce the statistics of one current mode, each sign carrying $\int_0^\infty\dd k\,k/[2\pi(e^{k/T}+1)]=\pi T^2/24$. 
For $\Gamma\ll T\ll\Lambda$ the conductance per $4q_i^2q_j^2/Q^4$ approaches $\Gamma/4$ (Appendix~\ref{app-J}), so the current grows linearly with temperature difference without requiring equilibration. 
Coulomb propagation separates the low-temperature powers of one hot channel's current ($T^2$) and equilibrium excess charge variance ($T^{2\nu+1}$) in Section~\ref{sec-7}.

\section{Coulomb propagation in spherical symmetry}
\label{app-P}

For Eq.~\eqref{eqn 7-1}, keep a fixed uniform angle and a local inertia $I_0$ inside $r_0>0$. 
In radial gauge $a_r=0$, with $X(r_0)=\alpha_\infty=\alpha$ and $Y(r)=Q_c+\int_{r_0}^r\Pi_X(s)\dd s$, the abelian Hamiltonian is
\begin{equation}
 H_{\rm ext}=\frac{Q_c^2}{2I_0}+
 \int_{r_0}^\infty dr\left[
 \frac{\Pi_X^2}{2\eta}+\frac\eta2(\partial_rX)^2
 +\frac{g^2}{8\pi r^2}Y^2\right],\qquad
 \eta=\frac{Q^2}{4\pi},
 \label{eqn V-1}
\end{equation}
where joint shifts of $X$ and $\alpha$ remain a symmetry, while transverse photons and non-abelian dynamics are omitted~\cite{SchellekensCoulomb,vanBeest}. 
Hamilton's equations give
\begin{equation}
 \dot Y=\eta X', \qquad
 \dot\alpha=\frac{Q_c}{I_0}+
 \frac{g^2}{4\pi}\int_{r_0}^\infty\frac{dr}{r^2}Y(r),\qquad
 \dot X(r)=\frac{Y'(r)}\eta+\frac{g^2}{4\pi}\int_r^\infty\frac{Y(s)}{s^2}\dd s.
 \label{eqn V-2}
\end{equation}
The potential drop from $r_0$ to infinity cancels in $\dot X(r_0)-\dot\alpha$, leaving the local charge $Q_c=I_0D_t\alpha_b=Y(r_0)$, and differentiating radially gives $\eta\dot X'=Y''-\lambda Y/r^2$, so that
\begin{equation}
 Y'(r_0)=\Gamma_0Y(r_0),\qquad
 \Gamma_0=\frac{\eta}{I_0},\qquad
 (\partial_t^2-\partial_r^2+\lambda/r^2)Y=0,
 \quad \lambda=\frac{\eta g^2}{4\pi}.
 \label{eqn V-4}
\end{equation}
Fixing the nonzero-frequency phase at infinity and integrating the symplectic form by parts yields the canonical pair $(Y,\Pi_Y=X^\prime)$ with $\dot Y=\eta\Pi_Y$ and
\begin{equation}
 H_Y=\frac\eta2\int_{r_0}^\infty dr\,\Pi_Y^2
 +\frac1{2\eta}\int_{r_0}^\infty dr
 \left[(Y')^2+\frac{\lambda}{r^2}Y^2\right]
 +\frac{\Gamma_0}{2\eta}Y(r_0)^2,
 \label{eqn V-5}
\end{equation}
whose boundary variation recovers Eq.~\eqref{eqn V-4}.

For $\nu=\sqrt{1/4+\lambda}$, the outgoing and incoming solutions $f_\pm=\sqrt r\,H_\nu^{(1,2)}(\omega r)$ give the reflection amplitude in the asymptotic plane-wave convention,
\begin{equation}
 \mathcal S_Y(\omega)=-e^{-i\pi(\nu+1/2)}
 \frac{f_-'(r_0)-\Gamma_0f_-(r_0)}
 {f_+'(r_0)-\Gamma_0f_+(r_0)},\qquad
 |\mathcal S_Y(\omega)|=1,\qquad
 \mathcal S_Y(0^+)=e^{-i\pi(\nu+1/2)},
 \label{eqn V-6}
\end{equation}
with reality giving $\mathcal S_Y(-\omega)=\mathcal S_Y(\omega)^*$ and a low-frequency flux phase shift $-\delta=-\pi(\nu-1/2)$ for $\omega>0$. 
Opposite velocities and charges make both number currents enter $\dot Y$ with the same sign. 
At infinity the potential vanishes with $Y^\prime_{\inb,\outb}=\pm\dot Y_{\inb,\outb}$, so $\phi_{\outb,c}=(X-Y/\eta)/2$ and $\phi_{\inb,c}=(-X-Y/\eta)/2$ give $\dot\phi_{a,c}=-\dot Y_a/\eta$ on each ray. 
For flavor-1 incidence and three neutral waves free through the origin, $S_{i1}=\delta_{i1}+(\mathcal S_Y-1)/4$, where only the relative phase enters matter energies. 
At $\omega\to0^+$, $p_2=p_3=p_4$ and
\begin{equation}
 p_2=\frac{|1+\ee^{-\ii\delta}|^2}{16},\qquad
 p_1=1-3p_2,\qquad
 \Delta p=p_1-p_2=\sin^2(\delta/2).
 \label{eqn V-8}
\end{equation}
Since $\sum_i p_i=1$, Eq.~\eqref{eqn N-19} tends to $\prod_i(z+t_i)^{-p_i}$, giving Dirichlet fractions with marginal half-energy probability $F(p)=(\sin\pi p/\pi)\int_{1/2}^1x^{p-1}(1-x)^{-p}\dd x$. 
At equal weights $F(p_1)+3F(p_2)$ is stationary, and differentiating under the integral gives $C=\pi^2 F^\prime(1/4)/4\simeq2.56$ and
\begin{equation}
 \lim_{E/\Gamma\to0}D_{\rm F}
 =F(p_1)-F(p_2)
 =\frac{\pi^2}{4}F'(1/4)\lambda^2+O(\lambda^3)
 =C\lambda^2+O(\lambda^3).
 \label{eqn V-10}
\end{equation}
Fermion counting additionally requires the vertex of Appendix~\ref{app-T}.

For Euclidean frequency $s>0$ the decaying solution is $f_E(r)=\sqrt r\,K_\nu(sr)$ with $\nu^2=1/4+\lambda$, so eliminating the bulk at fixed $Q_c=Y(r_0)$ gives
\begin{equation}
 S_E[Q_c]=\frac1{2\eta}\int\frac{ds}{2\pi}
 \left[\Gamma_0-\left.\partial_r\log f_E(r)\right|_{r_0}\right]
 |Q_c(s)|^2.
 \label{eqn V-11}
\end{equation}
Continuing $s\to-i(\omega+i0)$ gives Eq.~\eqref{eqn 7-2} with $f_R=f_+$ (proportional to $e^{i\omega r}$ at $\lambda=0$), whose static limit is
\begin{equation}
 [\chi^R_{Q_cQ_c}(0)]^{-1}
 =\frac1{I_0}+\frac{\nu-1/2}{\eta r_0}
 =\frac1{I_0}+\frac{g^2}{4\pi r_0}+O(g^4).
 \label{eqn V-12}
\end{equation}
Because the isolated BPS inertia already includes the exterior stiffness, we set $I_0^{-1}=I^{-1}-g^2/(4\pi r_0)$ up to the classical tail (Section~\ref{sec-7}), while Appendix~\ref{app-R} includes the omitted inner fermion response. 
For the absorptive part, the Wronskian of $J_\nu$ and $Y_\nu$ implies
\begin{equation}
 \operatorname{Im}\frac{f_R'(r_0)}{f_R(r_0)}
 =\frac{2}{\pi r_0\left[J_\nu^2(\omega r_0)+Y_\nu^2(\omega r_0)\right]},
 \label{eqn V-13}
\end{equation}
so for positive $I_0$ and $\nu>1/2$ the zero-frequency denominator of Eq.~\eqref{eqn 7-2} stays nonzero and
\begin{equation}
 \operatorname{Im}\chi^R_{Q_cQ_c}(\omega)
 \sim\frac{2\pi\eta}{r_0\Gamma_{\!E}(\nu)^2
 [\Gamma_0+(\nu-1/2)/r_0]^2}
 \left(\frac{\omega r_0}{2}\right)^{2\nu},
 \qquad \omega\downarrow0.
 \label{eqn V-14}
\end{equation}
The ground-state connected tail therefore decays as $t^{-2\nu-1}$, and a branch cut spoils exponential relaxation for generic $\nu$ (whereas half-integer $\nu$ gives a meromorphic Hankel ratio). 
Source correlators require the matched voltage of Appendix~\ref{app-R}.

To compare reflection against a Dirichlet boundary $Y(r_0)=0$ ($I_0=0$) at fixed $r_0$ and $\lambda$, write $u=1/I_0$, $D=f_R^\prime(r_0)/f_R(r_0)$, and $\Delta\phi$ for half the relative phase continued from zero frequency. 
By Eq.~\eqref{eqn V-6},
\begin{equation}
 \Delta\phi=-\arg(\eta u-D),\qquad
 -\partial_u\Delta\phi=\operatorname{Im}\frac{\eta}{\eta u-D}
 =\operatorname{Im}\chi^R_{Q_cQ_c},
\nonumber
\end{equation}
since the phase of $f_R(r_0)$ cancels in the ratio. 
Letting $\Delta F$ denote the difference of oscillator free energies with the zero-temperature difference subtracted, integrating the density of states $\partial_\omega\Delta\phi/\pi$ by parts gives
\begin{equation}
 \Delta F=-\frac1\pi\int_0^\infty\dd\omega\, n_T(\omega)\Delta\phi(\omega),\qquad
 \partial_u\Delta F=\tfrac12\left[\Var_T(Q_c)-\Var_0(Q_c)\right],
\end{equation}
which at zero mean charge is the Hellmann-Feynman theorem for Eq.~\eqref{eqn V-5}. 
Since $\Delta F=T f(u/T,Tr_0)$ at fixed $\eta$ and $\lambda$, one has $\Delta U=\Delta F-T\partial_T\Delta F=u\partial_u\Delta F-r_0\partial_{r_0}\Delta F$, where the last derivative varies the boundary at fixed $u$. 
At $\lambda=0$, $\Delta\phi=\arctan(\omega/\Gamma_0)$ drops all radius dependence, whereas at $\lambda>0$ with $q_0=\Gamma_0r_0$, Eqs.~\eqref{eqn V-12} and~\eqref{eqn V-13} yield
\begin{equation}
 \Delta\phi\sim\frac{2\pi(\omega r_0/2)^{2\nu}}
 {\Gamma_{\!E}(\nu)^2(q_0+\nu-1/2)},\qquad
 \lim_{T\downarrow0}\frac{u\partial_u\Delta F}{\Delta U}
 =\frac{q_0}{2\nu(q_0+\nu-1/2)} .
\nonumber
\end{equation}
At fixed radius $\Delta F\propto-T^{2\nu+1}/(q_0+\nu-1/2)$. Remaining excess resides in exterior gradient and electric energies. 
Frequency-dependent inner matching is beyond this constant-$I_0$ calculation.

For nonzero frequencies, $X(\infty)=0$ gives $\alpha=-\int_{r_0}^\infty\Pi_Y\dd r=-\eta^{-1}\int_{r_0}^\infty\dot Y\dd r$. 
As $\omega r_0\to0$ with $\Gamma_0>0$, the irregular Robin term contributes at fixed radius but drops out at fixed $x=\omega r>0$, where $u_\omega\to\sqrt xJ_\nu(x)$ and Abel regularization yields
\begin{equation}
 \int_0^\infty dx\,\sqrt x\,J_\nu(x)
 =\sqrt2\frac{\Gamma_{\!E}(\nu/2+3/4)}
 {\Gamma_{\!E}(\nu/2+1/4)},
 \qquad \int_{r_0}^\infty dr\,u_\omega(r)
 \sim\frac{\sqrt2}{\omega}
 \frac{\Gamma_{\!E}(\nu/2+3/4)}
 {\Gamma_{\!E}(\nu/2+1/4)}.
 \label{eqn V-15}
\end{equation}
The squared displacement $k^2\omega|\int u_\omega\dd r|^2/(2\eta)$ gives Eq.~\eqref{eqn 7-3}, with the uniform logarithm arising from $r\sim1/\omega$. 
For $g=e$ and two unit channels, $\nu=\sqrt{1/4+e^2/(8\pi^2)}=\nu_{\rm GW}+1/2$~\cite{GengWangInstantons}, and Appendix~\ref{app-R} distinguishes the applied angle from the core phase by projecting the Chern-Simons shift for general profiles~\cite{GengWangInstantons}.

To isolate the mismatch between scattering and uniform driving, set $u_\omega\sim\sqrt{2/\pi}\sin(\omega r+\zeta_\omega)$ at infinity with $\zeta_\omega=\phi(\omega)-\delta/2$, so that $4p_2=\cos^2\zeta_\omega$. 
Integrating $(u_\omega'v-u_\omega v')'=\lambda u_\omega v/r^2$ with $v=\cos(\omega r)$ gives
\begin{align*}
 B_{\rm sc}(\omega)&\equiv\sqrt{2/\pi}\,\omega\cos\zeta_\omega\\
 &=[\Gamma_0\cos(\omega r_0)+\omega\sin(\omega r_0)]u_\omega(r_0)
 +\lambda\int_{r_0}^\infty\frac{u_\omega(r)\cos(\omega r)}{r^2}\,dr,
\end{align*}
with $B_{\rm sc}^2/(2\eta\omega^3)=4p_2/\omega$ for four unit charges, whereas a simultaneous uniform shift gives $B_1=\Gamma_0 u_\omega(r_0)+\lambda\int_{r_0}^\infty u_\omega(r)\dd r/r^2$. 
Even as $\omega\to0$, the free scattering wave varies across one wavelength, so with $x=\omega r$
\begin{align*}
 \lim_{\omega\downarrow0}\frac{B_1-B_{\rm sc}}{\sqrt{2/\pi}\,\omega}
 &=\lambda\int_0^\infty\frac{\sin x(1-\cos x)}{x^2}\,dx+O(\lambda^2)
 =\lambda\log2+O(\lambda^2).
\end{align*}
Here the boundary difference is $o(\omega)$, and because the exterior integral already carries $\lambda$, inserting the free regular wave and integrating by parts leaves $(\cos x-\cos 2x)/x$. 
Squaring then gives the relative shift $2\lambda\log2$ of the free exponent $k^2/(\pi\eta)$ in Eq.~\eqref{eqn 7-3}.

\section{The Coulomb interference minimum}
\label{app-Q}

\subsection{The half-energy cut}

The phase cancellation at $E_0$ leaves a positive minimum above $E_0$ because each calorimeter sums many frequencies. 
Take four unit channels with neutral waves free through the origin, and put $x=\omega/\Gamma>0$, $s_0=\Gamma r_0$, and $z=\omega r_0$. 
Exterior subtraction (Section~\ref{sec-7}) gives $q_0=\Gamma_0 r_0=s_0-\lambda$, and for $Z_\nu=J_\nu,Y_\nu$ we define
\begin{equation}
 L_Z(z)=zZ_\nu'(z)+(\tfrac12-q_0)Z_\nu(z),\qquad
 \tan\phi(\omega)=L_J(z)/L_Y(z),\qquad \phi(0^+)=0 .
 \label{eqn W-1}
\end{equation}
Writing the Hankel functions in Eq.~\eqref{eqn V-6} as $J_\nu\pm\ii Y_\nu$ yields
\begin{equation}
 \mathcal S_Y=-\ee^{2\ii\phi-\ii\delta},\qquad
 p_2(\omega)=\tfrac14\cos^2(\phi-\delta/2),\qquad
 \Delta p(\omega)=\tfrac14|1+\mathcal S_Y|^2=\sin^2(\phi-\delta/2),
 \label{eqn W-2}
\end{equation}
so $\Delta p\ge0$, and energy weighting $p_i(\omega)\dd\omega/\omega$ yields Eq.~\eqref{eqn 7-6}. 
At $\lambda=0$ the half-integer Bessel functions give $\phi=\arctan x-\omega r_0$, and restoring the missing round trip inside $r_0$ adds $2\omega r_0$ to the reflection phase, recovering $\phi=\arctan x$.

Conditional on the quantum energies, the flavor assignments are independent by Eq.~\eqref{eqn 4-8}. 
To compare marginals, draw one independent uniform $U$ per quantum and count it in sum $i$ whenever $U<p_i(\omega)$, so sum 1 dominates pointwise even though physical assignments are exclusive. 
Above $E/2$ at most one quantum occurs, deciding the cut with probability density equal to its mean count $1/\omega$ by unitarity, while all other partitions contribute nonnegatively,
\begin{equation}
 D_{\rm F}(E)\ \ge\ \int_{E/2}^{E}\Delta p(\omega)\frac{\dd\omega}{\omega}.
 \label{eqn W-3}
\end{equation}
By continuity, a nonzero $\Delta p$ anywhere in $(E/2,E)$ makes the bound strictly positive.

Moving one quantum $uE$ from the complement to the selected flavor varies Eq.~\eqref{eqn N-19} at $p=1/4$, where its share $X$ of the remainder has beta density $X^{p-1}(1-X)^{-p}\sin(\pi p)/\pi$. 
Thus
\begin{equation}
 D_{\rm F}^{(1)}=\int_0^1 W(u)\Delta p(uE)\,\dd u,\qquad
 W(u)=\frac1u\Pr\!\left((1-u)X\le\tfrac12<(1-u)X+u\right).
 \label{eqn W-4}
\end{equation}
Above $1/2$ one has $W=1/u$ as in Eq.~\eqref{eqn W-3}, while at small $u$ the crossing interval about $1/2$ has length $u/(1-u)$ so $W$ stays finite, and the common kernel makes the first variation of $\Pr(\mathsf F)$ vanish since $\sum_i\delta p_i(\omega)=0$. 
To bound higher insertions, separate the zero-frequency weight by writing $p_i(\omega)=p_0+h(\omega)$ with $p_0=p_i(0)$, so that for $t$ conjugate to the energy in the selected flavor and $z$ conjugate to $E$, the first line of Eq.~\eqref{eqn N-19} becomes
\begin{equation}
 z^{p_0-1}(z+t)^{-p_0}
 \exp\!\left[\int_0^\infty h(\omega)
   \bigl(\ee^{-(z+t)\omega}-\ee^{-z\omega}\bigr)\frac{\dd\omega}{\omega}\right].
   \label{eqn W-5}
\end{equation}
Inverting with the prefactor exact, each insertion shifts the remaining beta argument two ways with inserted energies totaling at most $E$, bounding order $n$ by $(2L)^n/n!$ with $L=\int_0^E|h(\omega)|\dd\omega/\omega$. 
Integrability of the beta density derivative near $p_0=1/4$ then bounds the error from linearizing $F(p_0)$ and freezing the single insertion there by $O((|p_0-1/4|+L)^2)$. 
For the moments $K_t=\int_0^1u^tW(u)\dd u$, integrating the beta density first gives, in terms of the regularized incomplete beta function $I_x$ (with $F(p)=I_{1/2}(1-p,p)$ as in Eq.~\eqref{eqn N-41}),
\begin{equation}
 K_t=\frac{I_{1/2}(3/4,1/4+t)-I_{1/2}(3/4+t,1/4)}{t},\qquad t>0,
 \label{eqn W-6}
\end{equation}
which yields $K_0=F'(1/4)$, $K_1=4\sqrt2/(3\pi)$, $K_2=64/(35\pi\sqrt2)$, and hence $K_1/K_2=35/24$.

At fixed small $s_0>\lambda$ and weak positive coupling, retaining $m=2\nu$ in the leading Bessel powers of $L_J$ and $L_Y$ gives
\begin{equation}
 \phi(\omega)\sim B(s_0)x^m,\qquad
 B(s_0)=\frac{\pi(\nu+1/2-q_0)(s_0/2)^m}
 {(\nu-1/2+q_0)\Gamma_{\!E}(\nu)\Gamma_{\!E}(1+\nu)},
 \label{eqn W-7}
\end{equation}
with $B=1-s_0$ at $\lambda=0$. 
At fixed weak positive coupling, $\Delta p(\omega)-\Delta p(0)\sim-\sin\delta\,B x^m$ and both limiting beta kernels are positive, so $D_{\rm F}$ initially falls by order $\rho^{2\nu}$ with $\rho=E/\Gamma$. 
Near the minimum set $y=B(s_0)\rho^m=O(\delta)$. 
Using $Y_\nu=(\cos\pi\nu\,J_\nu-J_{-\nu})/\sin\pi\nu$ and $\cot\pi\nu=-\tan\delta$ gives $\phi(uE)=y u^m[1+O_{s_0}(\rho^2+\delta y+y^2)]$ uniformly for $0<u\le1$. 
Since both $|p_0-1/4|$ and $L$ are $O_{s_0}(\delta^2)$, Eqs.~\eqref{eqn W-2} and~\eqref{eqn W-4} yield
\begin{equation}
 D_{\rm F}=\frac{K_0}{4}\delta^2-K_m\delta y+K_{2m}y^2
     +O_{s_0}(\delta^4+\delta^2\rho^2).
 \label{eqn W-8}
\end{equation}
The Coulomb phase and the phase due to inertia interfere destructively, and minimizing the leading expression gives
\begin{equation}
 \rho_{\min}\simeq\left[\frac{\delta K_m}{2B(s_0)K_{2m}}\right]^{1/m},
 \qquad
 D_{\rm F,min}\simeq\frac{\delta^2}{4}
        \left(K_0-\frac{K_m^2}{K_{2m}}\right),
 \label{eqn W-9}
\end{equation}
where strict Cauchy-Schwarz holds because $u^m$ varies over the support of $W$. 
The single-wave zero occurs at $B\rho^m\simeq\delta/2$, below the minimum since $K_m>K_{2m}$, and at this order $B$ shifts only the position.

\begin{figure}[htbp]
\centering
\includegraphics[width=\textwidth]{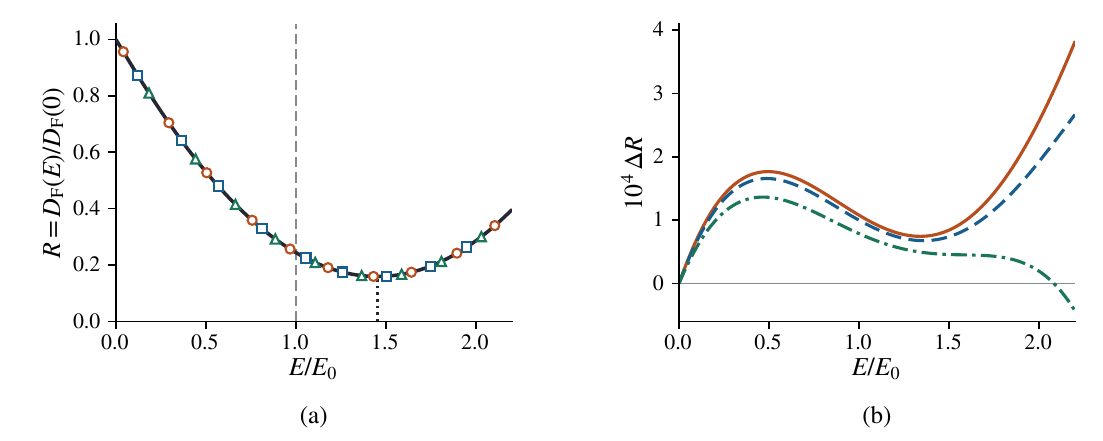}
\caption{Dependence of the interference minimum on the matching radius. Both panels use four unit charges and $g^2/(4\pi)=1/25$.
(a) At $E_0$ (dashed vertical line) the four mean energies have equal slopes. The three curves in Fig.~\ref{fig-9}(b) at finite coupling nearly coincide after rescaling. Equation~\eqref{eqn W-10} (solid black) predicts a minimum near $1.45\,E_0$ (dotted line).
(b) The difference $\Delta R$ between the continuum result for $R=D_{\rm F}(E)/D_{\rm F}(0)$ and this prediction is magnified by $10^4$. Orange circles and a solid curve, blue squares and a dashed curve, and green triangles and a dash-dotted curve denote $\Gamma r_0=0.05,0.10,0.20$, respectively.}
\label{fig-14}
\end{figure}

Scaling by the first coincidence of the slopes, $\rho_0=E_0/\Gamma$, and averaging with $W(u)\dd u/K_0$ at $E/E_0=O(1)$ gives
\begin{equation}
 \frac{D_{\rm F}(E)}{D_{\rm F}(0)}
 \simeq\left\langle\left[1-(E/E_0)^m u^m\right]^2\right\rangle_W , \quad
 \frac{E_{\min}}{E_0}\simeq\left(\frac{K_m}{K_{2m}}\right)^{1/m},
 \quad
 \frac{D_{\rm F,min}}{D_{\rm F}(0)}
 \simeq\frac{\Var_W(u^m)}{\langle u^{2m}\rangle_W}.
 \label{eqn W-10}
\end{equation}
At the coupling of Fig.~\ref{fig-9} these ratios are $1.453$ and $0.159$, with the former tending to $35/24$, and Fig.~\ref{fig-14} uses the full $E_0$ and $D_{\rm F}(0)$ at each radius to test the shape fixed by $K_m$ and $K_{2m}$. 
In the window $\lambda\ll s_0\ll1$ and $\lambda|\log(s_0\rho)|\ll1$, one has $m\simeq1$, $y\simeq\rho$, and $\rho_{\min}\simeq35\delta/48$, so at $\lambda\ll\rho\ll1$ the interference term is $-35\delta/(24\rho)$ times the pointlike inertia term. 
Here $K_2$ recovers Eq.~\eqref{eqn 5-6}, and Eq.~\eqref{eqn V-10} fixes the zero-energy normalization.

\subsection{Dependence on the matching radius}

For $a_\pm=1/2\pm\nu-q_0$, write $L_{J_{-\nu}}$ for $L_J$ of order $-\nu$. 
At fixed $s_0$ with $B=B(s_0)$, retaining two Bessel powers gives
\begin{align}
 R_\nu&=-\sin(\pi\nu)\frac{L_J}{L_{J_{-\nu}}}
    = B x^m[1+C(s_0)x^2+O_{s_0}(x^4)],\qquad
 \tan\phi=\frac{R_\nu}{1-R_\nu\tan\delta},\nonumber\\
 C(s_0)&=\frac{s_0^2}{4}\left[
  \frac{a_-+2}{(1-\nu)a_-}-\frac{a_++2}{(1+\nu)a_+}\right],
 \label{eqn W-11}
\end{align}
where at the first energy where the slopes coincide $R_\nu=\cos\delta\,\tan(\delta/2)$ holds exactly, giving $\rho_0=b_0[1-C(s_0)b_0^2/m+O_{s_0}(b_0^4)]$ for $b_0=[\cos\delta\,\tan(\delta/2)/B]^{1/m}$. 
For a quantum of given energy, put $v=yu^m$, $d_2=(v-\delta/2)^2$, and $\epsilon=\delta+\rho$, so that at $y\sim\delta$ the phase and the difference of the flavor weights expand to
\begin{align}
 \phi(uE)&=v+h_3+O_{s_0}(\epsilon^5),&
 h_3&=C(s_0)\rho^2u^2v+\delta v^2-v^3/3,\nonumber\\
 \Delta p(uE)&=d_2+d_4+O_{s_0}(\epsilon^6),&
 d_4&=2(v-\delta/2)h_3-d_2^2/3 .
 \label{eqn W-12}
\end{align}
Denoting the first two variations of the half-energy probability at $p=1/4$ by $\mathcal L$ and $\mathcal H$ with $H_{rs}=\mathcal H[u^r,u^s]$, the quadratic contrast carries $[(3/4)^2-(-1/4)^2]/2=1/4$ from the two weight shifts, and with $\rho=(y/B)^{1/m}$ we write
\begin{equation}
 D_2(y)=\mathcal L[d_2],\qquad
 D_4(y)=\mathcal L[d_4]+\tfrac14\mathcal H[d_2,d_2],\qquad
 D_{\rm F}=D_2+D_4+O_{s_0}(\epsilon^6).
 \label{eqn W-13}
\end{equation}
Here Eq.~\eqref{eqn N-41} gives $\mathcal L$ with kernel $W$ and $\mathcal H$ with the nine moments $H_{rs}$ for $r,s\in\{0,m,2m\}$ (Appendix~\ref{app-G}, after Eq.~\eqref{eqn N-43}). 
The flavor sum departs from $4F(1/4)$ by $3\mathcal H[d_2,d_2]/8$ (about $7.12\times10^{-9}$ at the minimum), and keeping the constant weight exact makes each insertion beyond the second contribute a further $O_{s_0}(\epsilon^2)$.

Put $y_*=\delta K_m/(2K_{2m})$ and $\rho_*=(y_*/B)^{1/m}$. 
Since $D_2^\prime(y_*)=0$, shifting the position affects the value only beyond fourth order, and differentiating at fixed $s_0$ with $\epsilon_*=\delta+\rho_*$ gives
\begin{equation}
 \rho_{\min}=\rho_*
 \left[1-\frac{D_4'(y_*)}{2m y_*K_{2m}}+O_{s_0}(\epsilon_*^4)\right],
 \quad D_{\rm F,min}=D_2(y_*)+D_4(y_*)+O_{s_0}(\epsilon_*^6) ,
  \label{eqn W-14}
\end{equation}
where the differentiated expansion is regular in $y/y_*$ near unity. 
At $y_*$ the only fourth-order term depending on $s_0$ comes from the curvature of the ratio of Bessel functions,
\begin{equation}
 2C(s_0)\rho_*^2 y_*\left[y_*K_{2m+2}-\tfrac{\delta}{2}K_{m+2}\right],
 \label{eqn W-15}
\end{equation}
whose bracket is proportional with positive coefficient to the covariance of $u^m$ and $u^2$ under the weight $u^mW(u)$. 
Because both increase, the negative curvature in Eq.~\eqref{eqn W-11} lowers the minimum, while the common fourth-order shift is $3.2860\times10^{-8}$.

Figure~\ref{fig-9} uses the full phase~\eqref{eqn V-6} and oscillator projection~\eqref{eqn N-38} at $M=600,1200,2400$, extrapolated through $1/M^2$ without assigning fractional fermion zero modes, where halving the levels changes $D_{\rm F}$ by less than $10^{-11}$ throughout the grid. 
At $g^2/(4\pi)=1/25$ one has $\lambda=1/(25\pi)$ and $D_{\rm F}(0)=4.04088\times10^{-4}$ (compare Fig.~\ref{fig-14}(b)). 
From $s_0=0.05$ to $0.20$ the minimum shifts by $-1.3267\times10^{-8}$ in Eq.~\eqref{eqn W-15} versus $-1.3260\times10^{-8}$ by inversion, and across all radii Eq.~\eqref{eqn W-14} errs by at most $1.5\times10^{-8}$ in position and $3\times10^{-11}$ in value. 
At $s_0=0.10$ halving $\lambda$ reduces the value error from $2.47\times10^{-11}$ to $3.92\times10^{-13}$ as expected at sixth order, and even at $\rho=0.2$ the fourth-order error stays within $0.04\%$.

For neutral waves free through the origin, Eq.~\eqref{eqn W-7} at fixed $\lambda$ gives
\begin{equation}
 \frac{\dd\log\rho_*}{\dd s_0}
 =-\frac1m\frac{\dd\log B}{\dd s_0}
 =\frac{q_0^2}{s_0(s_0-q_0^2)}>0 .
 \label{eqn W-16}
\end{equation}
For the energy at which the phases cancel, one can calculate this derivative without expanding at low frequency by writing $h(z)=\sqrt{\pi z/2}\,H_\nu^{(1)}(z)$ and $J=zh'-q_0h$, then using $h''=(\lambda/z^2-1)h$ and $\operatorname{Im}(h^*h')=1$ to differentiate $\phi=\pi/2-\arg J$ modulo $\pi$,
\begin{equation}
 \left.\partial_{s_0}\phi\right|_x=-\frac{x(q_0^2+z^2)}{|J|^2},
 \qquad
 \left.x\partial_x\phi\right|_{s_0}=\frac{z(s_0-q_0^2-z^2)}{|J|^2}.
 \label{eqn W-17}
\end{equation}
The exact derivative $\dd\log\rho_0/\dd s_0$ follows from that for $\rho_*$ by replacing $q_0^2$ with $q_0^2+(s_0\rho_0)^2$, and both remain positive over the range of Fig.~\ref{fig-9}.

Reflecting neutral waves at $r_0$ instead gives $\mathcal S_\perp=e^{-2i\omega r_0}$, so $\phi+s_0x$ cancels the free round-trip deficit exactly at $\lambda=0$. 
At fixed $0<s_0<1$, expanding $Bx^m$ to first order in $\tau=m-1$ gives
\begin{equation}
 \phi+s_0x=x\left\{1+\tau\left[s_0+(1-s_0)
       \bigl(\gamma_E+\log(2s_0x)\bigr)\right]\right\}
       +O_{s_0}\!\left(x^3+x\tau^2[1+\log^2 x]\right).
 \label{eqn W-18}
\end{equation}
With $A(\rho)=s_0+(1-s_0)[\gamma_E+\log(2s_0\rho)]$, the coefficient of $\tau$ in the integral of the squared phase difference is
\begin{equation}
 (2\rho^2 K_2-\delta\rho K_1)A(\rho)
 +(1-s_0)(2\rho^2 K'_2-\delta\rho K'_1),
 \label{eqn W-19}
\end{equation}
where primes denote derivatives with respect to the moment index, which exist because $\log u$ is integrable against the moment weights. 
At $r=35\delta/48$ the coefficient of $A(r)$ vanishes, and minimizing to first order with $\ell(t)=\log K_t$ gives
\begin{equation}
 \frac{\rho_{\min}^{\rm shifted}}{r}
 =1-\tau\left[s_0+(1-s_0)
  \{\gamma_E+\log(2s_0r)-c_\ell\}\right]+O_{s_0}(\tau^2\log^2\tau),
 \label{eqn W-20}
\end{equation}
where $c_\ell=\ell'(1)-2\ell'(2)=0.22368\ldots$, so the bracket increases with derivative $1/s_0-\gamma_E-\log(2s_0r)+c_\ell>0$ and reverses the shift. 
The table below compares propagation through the origin with reflection at the sphere at $g^2/(4\pi)=1/25$, where $\Delta_c$ is the curvature correction~\eqref{eqn W-15} and neither prescription includes the inner dynamics of Appendix~\ref{app-R},
\begin{equation}
\begin{array}{c|ccc|cc}
 &\multicolumn{3}{c|}{\text{through the origin}}&\multicolumn{2}{c}{\text{reflection at }r_0}\\
 s_0&\rho_{\min}&10^5 D_{\rm F,min}&10^8\Delta_c&
 \rho_{\min}^{\rm shifted}\ \eqref{eqn W-20}&\text{projection}\\ \hline
 0.05&0.03450&6.4470&-0.3126&0.03255&0.03259\\
 0.10&0.03576&6.4467&-0.6716&0.03186&0.03189\\
 0.20&0.03934&6.4457&-1.6393&0.03104&0.03105
\end{array}
\end{equation}
Despite the spread in $\rho_{\min}$, the unshifted ratios $E_{\min}/E_0$ span only $1.4526$ to $1.4529$.

For an independent continuum inversion, expand the real Bessel combinations in powers of $x^2$ and $x^{2\nu}$ as $p(x)=p_0+\sum_{\ell>0}p_\ell x^\ell$, and in units of $\Gamma$ put
\begin{equation}
 A_p(v)=\sum_{\ell\ge0}\frac{a_\ell v^{p_0+\ell-1}}{\Gamma_{\!E}(p_0+\ell)},
 \qquad a_0=1,\qquad
 \ell a_\ell=\sum_{0<k\le\ell}\Gamma_{\!E}(1+k)p_k a_{\ell-k},
 \label{eqn W-21}
\end{equation}
using exponents generated by $2$ and $2\nu$ with missing coefficients set to zero. 
Logarithmic differentiation of one Laplace factor gives $v A_p(v)=\int_0^v p(w)A_p(v-w)\dd w$, from which beta integration yields the recursion above, and integrating $A_p(v)A_{1-p}(\rho-v)$ termwise on $[\rho/2,\rho]$ via incomplete beta functions gives the probability. 
Degrees $16$, $24$, and $32$ agree on positions and depths to quoted precision, and degree $32$ matches the oscillator projection with the same boundary condition to $2.4\times10^{-12}$ across all $288$ nonzero-coupling points.

\subsection{The static flux response}

For a fixed monopole, move the matching sphere through a source-free shell obeying Eq.~\eqref{eqn V-4}, where the regular interior solution has real logarithmic derivative $\mathcal Z_\omega$ in an elastic channel,
\begin{equation}
 \partial_r\mathcal Z_\omega=\frac{\lambda}{r^2}-\omega^2-\mathcal Z_\omega^2,
 \qquad
 \partial_r(f_\pm'-\mathcal Z_\omega f_\pm)
 =-\mathcal Z_\omega(f_\pm'-\mathcal Z_\omega f_\pm).
 \label{eqn W-23}
\end{equation}
The common multiplier cancels in Eq.~\eqref{eqn V-6} (even at nodes by Wronskians), preserving the full quadratic energy law for fixed neutral amplitudes. 
Resetting $\mathcal Z_\omega=\Gamma-\lambda/r$ drops $-\omega^2-\mathcal Z_\omega^2$, which increases $\dd q_0/\dd s_0$ by $(z^2+q_0^2)/s_0$ at fixed $q_0$ and reproduces Eq.~\eqref{eqn W-17} via $\partial_{q_0}\phi=-z/|J|^2$. 
For example, at $g^2/(4\pi)=1/25$, propagating the condition in Fig.~\ref{fig-9} from $\Gamma r_*=0.05$ to $0.10$ or $0.20$ gives $E_0/\Gamma\simeq0.02375$ at both radii, whereas resetting to $\Gamma-\lambda/r$ alters the inner response to give $0.02462$ and $0.02708$, respectively.

Assume an abelian exterior to infinity, an inner response regular in $\omega^2$, and no zero-energy resonance. 
For $m=2\nu$, $c_+=1/2+\nu$, and $b_-=1/2-\nu$, regularity inside selects $F_0(r)=r^{c_+}+d r^{b_-}$ up to normalization. 
One can measure $d$ by adding $-hY(R)$ on an abelian sphere and taking infinite volume before zero frequency at fixed charge in $\chi_R=\partial\langle Y(R)\rangle/\partial h$, where for $\hbar=c=1$, $h$ has energy units and $\chi_R$ length units. 
Within the abelian region, the induced static flux is proportional to $F_0$ for $r<R$ and to $r^{b_-}$ for $r>R$. 
Continuity at $R$ and the jump $Y'(R^+)-Y'(R^-)=-\eta h$ from Eq.~\eqref{eqn V-5} give $\chi_R=\eta/[F_0'(R)/F_0(R)-b_-/R]$, so solving for $d$ and applying the small-argument Bessel expansion as in Eq.~\eqref{eqn W-7} yields
\begin{equation}
 d=R^m\left(\frac{m\chi_R}{\eta R}-1\right),
 \qquad
 B=\lim_{x\downarrow0}\frac{\phi(\Gamma x)}{x^m}=\frac{\pi(\Gamma/2)^m d}
 {\Gamma_{\!E}(\nu)\Gamma_{\!E}(1+\nu)} .
 \label{eqn W-24}
\end{equation}
For the local boundary condition, taking $R$ down to $r_0$ reproduces Eq.~\eqref{eqn V-12}, while for a pointlike rotor at $\lambda=0$ one has $\chi_R=\eta(R+1/\Gamma)$ and hence $B=1$.

At weak coupling with $d>0$ and neutral waves free through the origin, Eq.~\eqref{eqn W-9} gives, within the range of the leading phase,
\begin{equation}
 E_{\min}\simeq 2\left[
 \frac{\delta\,\Gamma_{\!E}(\nu)\Gamma_{\!E}(1+\nu)K_m}
 {2\pi d\,K_{2m}}\right]^{1/m},
 \label{eqn W-25}
\end{equation}
where the arbitrary $\Gamma$ cancels. 
Every abelian radius must yield the same length $d^{1/m}$ by Eq.~\eqref{eqn W-24}, including inner fermion polarization for a smooth monopole. 
A common delay cancels, whereas a relative neutral delay requires separate measurement and higher orders require frequency-dependent matching.

\subsection{Changing the calorimeter threshold}
\label{app-Q.4}

At fixed $1/2\le h<1$, replace $1/2$ in Eq.~\eqref{eqn W-4} by $h$ to define $W_h$ and its moments $K_t(h)$. 
Crossing requires $u>1-L_h(X)$ with $L_h=\min\{(1-h)/(1-X),h/X\}$, giving $K_1=\langle L_h\rangle$ and $K_2=\langle L_h-L_h^2/2\rangle$, so setting $y=X/(1-X)$ in the beta integral for $p=1/4$ and $q=1-p$,
\begin{equation}
 K_1(h)=\frac{h^p(1-h)^q}{pq\,\mathrm B(p,q)},\qquad
 \frac{K_2(h)}{K_1(h)}
 =\frac12\left[1+\frac{hq}{1+p}+\frac{(1-h)p}{1+q}\right]
 =\frac{20+8h}{35},
 \label{eqn W-27}
\end{equation}
where $\mathrm B$ is Euler's beta function. 
The expansion leading to Eq.~\eqref{eqn W-8} holds unchanged for this cut. At fixed small $\Gamma r_0$ and $r=E/E_0$ in a compact interval, $2\nu\to1$ gives the uniform limit
\begin{equation}
 \frac{4D_h(rE_0)}{\delta^2}
 =K_0(h)-2rK_1(h)+r^2K_2(h)+o(1),
 \qquad D_h=\Pr(\mathcal E_1>hE)-\Pr(\mathcal E_2>hE).
 \label{eqn W-28}
\end{equation}
On compact positive $r$ intervals around the minimum, the cut depends only on fractions, and one or two $r\partial_r$ derivatives preserve the $O(\delta^2u^{2\nu})$ bound on the nonconstant weight (integrable against $\dd u/u$), so the series and its derivatives converge uniformly with positive limiting curvature. 
Below $E_0$, Eq.~\eqref{eqn W-2} lowers $p_1(uE)$ and raises $p_2(uE)$ as $E$ increases for $0<u<1$, selecting the first low-energy minimum at fixed $h$ without uniformity as $h\to1$.

\section{Electric matching and topological sources in four dimensions}
\label{app-R}

To identify the source in Section~\ref{sec-7}, I match the radial charge to a smooth unit $SU(2)$ monopole.

\subsection{Angular reduction with the electric constraint retained}

Take an even number $N$ of massless left-handed fundamental doublets ($q_j=1$), since a general vector $\qb$ requires anomaly-free matter and its own harmonics. 
Throughout Appendices~\ref{app-R}--\ref{app-X}, I set $D=d+ieA$, $F=dA+ieA\wedge A$, and $\tr(T^aT^b)=\delta^{ab}/2$, so $e=g$, the connection in Eq.~\eqref{eqn A-10} is $-eA$, and the magnetic flux is $4\pi/e$. 
The four-dimensional Lagrangian is
\begin{equation}
 {\cal L}_4= -\frac14F^a_{\mu\nu}F^{a\mu\nu}
 -\frac12(D_\mu\Phi)^a(D^\mu\Phi)^a-V(\Phi)
 +\sum_{j =1}^N i\Psi_j^\dagger(D_t-\bm\sigma\cdot\bm D)\Psi_j
 +\frac{e^2 \theta_{\rm top}}{8\pi^2} \tr(F\wedge F),
 \label{eqn X-1}
\end{equation}
where even $N$ avoids the global anomaly~\cite{WittenAnomaly,HamadaFock} and $\theta_{\rm top}=\theta$ is distinct from the core phase $\vartheta_c$. 
At leading semiclassical order, fixing the monopole center and BPS profiles gives
\begin{equation}
 K(r)=\frac{m_Wr}{\sinh(m_Wr)},\quad
 f(r)=\coth(m_Wr)-\frac1{m_Wr},\quad m_W=ev,
 \quad (r^2f')'=2K^2f.
 \label{eqn X-2}
\end{equation}
In a unitary-gauge patch, write $A^3=\bar A^3+a$ with $a=a_tdt+a_rdr$ and $W^\pm=e^{\pm i\vartheta_c}\bar W^\pm$, so that $B=d\vartheta_c+ea$ is invariant under $a\mapsto a+d\delta$ and $\vartheta_c\mapsto\vartheta_c-e\delta$. 
Angular integration yields~\cite{GengWangInstantons}
\begin{equation}
 L_{g}^{(2)}=\int_0^\infty dr\left[
 2\pi r^2F_{tr}^2+\frac{4\pi K^2}{e^2}(B_t^2-B_r^2)\right],
 \label{eqn X-4}
\end{equation}
where $a_t$ imposes Gauss's law, while the massless BPS Higgs fluctuation couples to electric motion beyond Eq.~\eqref{eqn X-4}.

For the fermions, take the $j=0$ sections in hedgehog gauge,
\begin{equation}
 \chi_0=\frac{|\uparrow\downarrow\rangle-|\downarrow\uparrow\rangle}{\sqrt{8\pi}},
 \qquad \chi_1=\sigma_r\chi_0,\qquad
 \Omega_{\inb}=\frac{\chi_0+\chi_1}{\sqrt2},\qquad
 \Omega_{\outb}=\frac{\chi_1-\chi_0}{\sqrt2},
 \label{eqn X-5}
\end{equation}
both mixing $l=0,1$ with $\int d\Omega\,\Omega_s^\dagger\Omega_{s'}=\delta_{ss'}$ and carrying radial velocities and charges $(-1,-e/2)$ and $(1,e/2)$, respectively. 
Expanding
\begin{equation}
 \Psi_j(t,r,\Omega)=\frac1r
 [\psi_{\inb,j}(t,r)\Omega_{\inb}(\Omega)
  +\psi_{\outb,j}(t,r)\Omega_{\outb}(\Omega)]
 \label{eqn X-6}
\end{equation}
preserves the radial norm, and projecting onto this monopole bundle~\cite{HamadaFock} yields
\begin{equation}
 L_{F,0}=\sum_j\int dr\,
 \begin{pmatrix}\psi_{\inb,j}^\dagger&\psi_{\outb,j}^\dagger\end{pmatrix}
 \begin{pmatrix}
 i\partial_t-i\partial_r+\frac e2(a_t-a_r)&-\frac{iK}r e^{-i\vartheta_c}\\
 \frac{iK}r e^{i\vartheta_c}&i\partial_t+i\partial_r-\frac e2(a_t+a_r)
 \end{pmatrix}
 \begin{pmatrix}\psi_{\inb,j}\\\psi_{\outb,j}\end{pmatrix}.
 \label{eqn X-7}
\end{equation}
In the $K/r$ operator~\cite{GengWangInstantons}, only $\tanh(m_Wr/2)(1,-1)^{\mathsf T}$ is regular at zero energy, whereas the independent spinor proportional to $\coth(m_Wr/2)(1,1)^{\mathsf T}$ is singular, so reflection exchanges charge $e$.

Under an $SU(2)$ transformation $U$, the local Higgs frame satisfying $V^\dagger\widehat\Phi^a\tau^aV=\tau^3$ transforms as $V\mapsto UVh^{-1}$ with $h\in U(1)$, and transforming the angular sections alongside the fields makes the lowest-partial-wave projector covariant on the spherical gauge orbit, $\mathsf P_0[A^U,\Phi^U]=U\mathsf P_0[A,\Phi]U^\dagger$. 
At the Higgs zero $r=0$, where $\widehat\Phi^a$ is singular, regularity of the smooth four-dimensional spinor $\Psi_j$ defines the covariant core reflection map.

\subsection{The four-dimensional operator for a topological-angle shift}

For the gauge-invariant operation in Eq.~\eqref{eqn X-1}, fix the magnetic sector and asymptotic frame and set $\mathcal A=eA$ in
\begin{equation}
 N_{\rm CS}[\mathcal A]
 =\frac1{8\pi^2}\int_\Sigma
 \tr\left(\mathcal A\wedge d\mathcal A+
 \frac{2i}{3}\mathcal A\wedge\mathcal A\wedge\mathcal A\right),
 \qquad \mathbb T=e^{2\pi iN_{\rm CS}},
 \label{eqn X-8}
\end{equation}
where $D=d+i\mathcal A$ fixes the cubic sign and a constant reference is subtracted in the monopole sector. 
Holding the tangential magnetic connection fixed and setting the electric potential to zero at infinity removes the surface terms, leaving $\theta_{\rm top}\dot N_{\rm CS}$. 
Proper gauge transformations approach unity at infinity and shift $N_{\rm CS}$ by integers, preserving $\mathbb T$, while asymptotic electric rotations generate a physical symmetry.

The canonical electric displacement contains $e^2\theta_{\rm top}B_i^a/(8\pi^2)$. 
Since
\begin{equation}
 \frac{\delta N_{\rm CS}}{\delta A_i^a(\bm x)}
 =\frac{e^2}{8\pi^2}B_i^a(\bm x),\qquad
 \mathbb T^k\Pi_i^a\mathbb T^{-k}
 =\Pi_i^a-\frac{ke^2}{4\pi}B_i^a,
 \label{eqn X-9}
\end{equation}
the Bianchi identity preserves the Gauss constraint, and the canonical Hamiltonians obey
\begin{equation}
 H_{\theta+2\pi k}=\mathbb T^kH_\theta\mathbb T^{-k}
 \label{eqn X-10}
\end{equation}
in the regulated gauge theory with the stated boundaries~\cite{HuCanonical}. 
Outside a unit monopole the electric shift along the magnetic field has magnitude $ke/(4\pi r^2)$. 
On the BPS collective mode,
\begin{equation}
 \vartheta_c=-\alpha(t)f(r),\qquad
 a_r=\frac{\alpha(t)}e f'(r),\qquad a_t=0,
 \qquad E_i^a=\frac{\dot\alpha}{m_W}B_i^a,
 \label{eqn X-11}
\end{equation}
one finds $B_r=0$, $\dot N_{\rm CS}=\dot\alpha/(2\pi)$, $I=4\pi/(e^2m_W)$, and $\mathbb T\to e^{i\alpha}$, so the insertion carries global charge. 
For an electrically unexcited monopole, the mean work is
\begin{equation}
 \Delta E_{\rm BPS}
 =\frac{k^2e^4}{32\pi^2}\int d^3x\,B_i^aB_i^a
 =\frac{k^2e^2m_W}{8\pi}=\frac{k^2}{2I},
 \label{eqn X-13}
\end{equation}
because the BPS relation aligns the shift with the Gauss zero mode ($\int B^2=4\pi m_W/e^2$), whereas other profiles may excite additional modes requiring separate matching.

\subsection{Gauss reduction and electric matching}

Choose $m_W^{-1}\ll r_0\ll \Gamma^{-1}$, where the BPS relation of Section~\ref{sec-2} gives $\eta g^2/(4\pi)=\Gamma/m_W\ll\Gamma r_0$. 
Regularity yields to leading order
\begin{equation}
 \psi_{\outb,j}(r_0)=-e^{-i\alpha_b}\psi_{\inb,j}(r_0),\qquad
 \alpha_b\longmapsto\alpha_b+e\delta(r_0),\qquad
 \Omega_b=\dot\alpha_b-ea_t(r_0),
 \label{eqn X-14}
\end{equation}
with the constant minus sign absorbed into the channel convention and $\alpha_b=-\vartheta_c(0)+e\int_0^{r_0}a_rdr$ on the collective sector. 
The topological density reduces to
\begin{equation}
 \int_{S^2}\tr(F\wedge F)
 =\frac{4\pi}{e^2}d[(1-K^2)(d\vartheta_c+ea)],
 \label{eqn X-15}
\end{equation}
giving the inner Chern--Simons coordinate $\alpha_{{\rm CS},b}=-\vartheta_c(0)+e\int_0^{r_0}(a_r-K^2B_r/e)\dd r$ for negligible $K(r_0)$, where the $K^2$ term vanishes for collective motion but admits other core modes. 
At fixed $\Omega_b$, the inner Gauss solution $f(r)/f(r_0)$ yields
\begin{equation}
 I_{\rm el}(r_0)=\frac{4\pi r_0^2f'(r_0)}{e^2f(r_0)},\qquad
 \frac1{I_{\rm el}(r_0)}=\frac1I-\frac{e^2}{4\pi r_0}
 +\hbox{exponentially small core-tail corrections}.
 \label{eqn X-17}
\end{equation}

The approximation $I_0=I_{\rm el}$ subtracts the exterior electric energy already contained in $I$ but misses inner fermion dynamics. 
Even at $e=0$, eliminating the free charged boson on $(0,r_0)$ with $X(0)=\alpha_c$, $L_c=I\dot\alpha_c^2/2+b\dot\alpha_c$, and $X(r_0)=\alpha_b$ gives for $e^{-i\omega t}$
\begin{align}
 \mathcal D_0(\omega)&=\cos(\omega r_0)
 -\frac{\omega}{\Gamma}\sin(\omega r_0),\qquad
 \mathcal K_0(\omega)=-\eta\omega
 \frac{\sin(\omega r_0)+(\omega/\Gamma)\cos(\omega r_0)}
 {\mathcal D_0(\omega)},\nonumber\\
 \eta X'(r_0,\omega)&=\mathcal K_0(\omega)\alpha_b(\omega)
 -\frac{i\omega b(\omega)}{\mathcal D_0(\omega)},\qquad
 \mathcal K_0(\omega)=-(I+\eta r_0)\omega^2+O(\omega^4).
 \label{eqn X-18}
\end{align}
The fractional inertia correction $\Gamma r_0$ accompanies a source factor needed for work, so the point limit requires shrinking $r_0$. 
Here I use constant inertia, deferring smooth-core static polarization to Appendix~\ref{app-V}.

Bosonizing outside $r_0$ with the electric Ward identity leaves $N-1$ neutral fields and $X=N^{-1}\sum_jx_j$ obeying $X(r_0)=\alpha_b$ and $X\mapsto X+e\delta$. 
For $\theta_{\rm top}=2\pi b(t)w(r)$ with $w=1$ inside ($\eta=N/(4\pi)$), retaining both sources of Eq.~\eqref{eqn X-15} through Gauss reduction gives
\begin{equation}
 L={}\frac{I_0}{2}\Omega_b^2+b\Omega_b+L_\perp 
+\int_{r_0}^\infty dr\left[
 \frac\eta2\{(\dot X-ea_t)^2-(X'-ea_r)^2\}
 +2\pi r^2F_{tr}^2+ebw(r)F_{tr}\right],
 \label{eqn X-19}
\end{equation}
though Eq.~\eqref{eqn X-19} omits nonlinear core mixing and inner kernels such as Eq.~\eqref{eqn X-18}. 
The canonical momenta obey
\begin{equation}
 p_b=I_0\Omega_b+b,\quad
 \Pi_X=\eta(\dot X-ea_t),\quad
 \pi_a=4\pi r^2F_{tr}+ebw,
 \quad \pi_a'=e\Pi_X,\quad \pi_a(r_0)=ep_b.
 \label{eq:gi_boundary_gauss}
\end{equation}
Defining $P(r)=p_b+\int_{r_0}^r\Pi_Xds$, the physical enclosed electric charge in units of $e$ is
\begin{equation}
 Y_b(r)=\frac{4\pi r^2F_{tr}}e=P(r)-bw(r),\qquad
 Q_c=Y_b(r_0)=p_b-b=I_0\Omega_b,
 \label{eqn X-20}
\end{equation}
so the source separates $p_b$ from mechanical flux. 
Since $Y_b^\prime=\Pi_X-bw^\prime$, a step $w=\Theta(R-r)$ induces a shell charge $+b$ at continuous $P$, whereas for uniform driving the compact generator $P(\infty)$ includes matter polarization while the asymptotic flux equals $P(\infty)-b$.

The proper gauge invariants $\widetilde X(r)=X(r)+e\int_r^\infty a_s\dd s$ and $\alpha_\infty=\widetilde X(r_0)$ reduce the symplectic form via Gauss's law to $p_b\,d\alpha_\infty+\int\Pi_X\,d\widetilde X$. 
In radial gauge $a_r=0$,
\begin{equation}
 H_b=\frac{(p_b-b)^2}{2I_0}+H_\perp+
 \int_{r_0}^\infty dr\left[
 \frac{\Pi_X^2}{2\eta}+\frac\eta2(\widetilde X')^2
 +\frac{e^2}{8\pi r^2}\{P(r)-bw(r)\}^2\right],
 \label{eqn X-22}
\end{equation}
which at $w=1$ reproduces Eq.~\eqref{eqn V-1} with matching~\eqref{eqn X-17}, while the work rate $-\dot b\,\dot\alpha_\infty$ includes the exterior potential in Eq.~\eqref{eqn V-2} in addition to $Q_c/I_0$ (Section~\ref{sec-7}).

As in Eq.~\eqref{eqn W-24}, move the sphere inside the region where $w=1$. 
Since $P=Y_b+b$ and $\ddot P=Y_b''-\lambda Y_b/r^2$, differentiating $Y_b'=\mathcal Z_\omega Y_b+\mathcal C_\omega b$ gives $\partial_r\mathcal C_\omega=-\omega^2-\mathcal Z_\omega\mathcal C_\omega$. 
On a free interval with $\mathcal Z_\omega(0)=\Gamma$ and $\mathcal C_\omega(0)=0$, putting $F=\cos(\omega r)+(\Gamma/\omega)\sin(\omega r)$ gives $\mathcal Z_\omega=F^\prime/F$, $\mathcal C_\omega=(F^\prime-\Gamma)/F$, and $F^\prime(r_0)=\Gamma\mathcal D_0$. 
Together with $Y_b^\prime=-i\omega\eta X$ and $\eta X^\prime=-i\omega(Y_b+b)$, this recovers $\mathcal K_0=-\eta\omega^2/\mathcal Z_\omega$ and $1/\mathcal D_0$ in Eq.~\eqref{eqn X-18}. 
Scattering fixes only the homogeneous equation, whereas a pure $b^2$ term leaves the equation and overlap modulus unchanged while shifting branch energies, work, and relative phase.

\section{Finite-sphere threshold peak, flavor sharing and thermal melting}
\label{app-S}

\subsection{Neutral reference coherence and a finite source radius}

Let a neutral two-state control select two source histories in the original action, whose full physical evolutions $U_0$ and $U_1$ give
\begin{equation}
 \mathcal L=\Tr_{\rm phys}(U_1\rho U_0^\dagger),\qquad
 M_r=\frac12(U_0+r e^{-i\varphi}U_1),\qquad r=\pm1,
 \qquad\sum_rM_r^\dagger M_r=1.
 \label{eqn X-25}
\end{equation}
Both branches preserve Gauss's law, and successive references compose the same operations, conditioning as needed without a charged reference. 
For a uniform integer shift, Eq.~\eqref{eqn X-10} gives $\mathcal L_k(t)=\langle\mathbb T^k(t)\mathbb T^{-k}(0)\rangle_{\rm phys}$. 
To recover $C_k$ at fixed $I$, volume, and frequency scale $\Omega_*$, take $e\to0$ with $r_0=e/\Omega_*$ and switch duration $\epsilon=e^{1/3}/\Omega_*$, so that $m_Wr_0\to\infty$, $r_0/(\Gamma\epsilon^2)\to0$, and transverse emission vanishes (Appendix~\ref{app-U}).

The spatial profile of a source gives a calculable modification at finite $e$. 
Working at $b=0$ with real modes $u_\omega(r)$ of Eq.~\eqref{eqn V-4} normalized by $\int dr\,u_\omega u_{\omega'}=\delta(\omega-\omega')$, write
\begin{equation}
 Y(r,t)=\int_0^\infty d\omega\sqrt{\frac\eta{2\omega}}
 u_\omega(r)[a_\omega e^{-i\omega t}+a_\omega^\dagger e^{i\omega t}],
 \label{eqn X-27}
\end{equation}
so that Eq.~\eqref{eqn X-22} takes the form
\begin{equation}
 H_b=H_0-bV_w+\frac{b^2}2c_w,\quad
 V_w=\frac{Y(r_0)}{I_0}+\frac{e^2}{4\pi}
 \int_{r_0}^\infty\frac{wY}{r^2}dr,
 \quad
 c_w=\frac1{I_0}+\frac{e^2}{4\pi}
 \int_{r_0}^\infty\frac{w^2}{r^2}dr.
 \label{eqn X-28}
\end{equation}
For $b=k$ held over time $t$, completing the oscillator squares gives in vacuum ($\lambda=\eta e^2/(4\pi)$)
\begin{align}
 & \quad B_w(\omega)=\Gamma_0u_\omega(r_0)+\lambda
 \int_{r_0}^\infty\frac{w(r)u_\omega(r)}{r^2}dr,\qquad
 dN_w(\omega)=\frac{k^2B_w(\omega)^2}{2\eta\omega^3}d\omega,
\nonumber\\
&  \Delta E_w=\frac{k^2c_w}2-\int_0^\infty\omega\,dN_w, \qquad \log\mathcal L_{k,w}(t)=-i\Delta E_wt+
 \int_0^\infty dN_w(\omega)(e^{-i\omega t}-1),
 \label{eqn X-29}
\end{align}
where the phase contains the ground-energy difference and smooth driving filters the displacements. 
Thermal averaging similarly yields
\begin{equation}
 \log\mathcal L_{k,w}^{(T_b)}(t)=-i\Delta E_wt+
 \int_0^\infty dN_w(\omega)\left[
 (\cos\omega t-1)\coth\frac{\omega}{2T_b}-i\sin\omega t\right],
 \label{eqn X-30}
\end{equation}
with the finite-volume compact factor kept separately.

For a uniform source ($w=1$), integrating the mode equation with exponential convergence at infinity gives $B_1=\omega^2\int_{r_0}^\infty u_\omega\dd r$ and the sum rule
\begin{equation}
 \int_0^\infty d\omega\,\omega^2
 \left|\int_{r_0}^\infty u_\omega dr\right|^2
 =\Gamma_0+\frac\lambda{r_0},
 \label{eqn X-31}
\end{equation}
so $\Delta E_1=0$ on the half-line and $\langle W\rangle=k^2[I_0^{-1}+e^2/(4\pi r_0)]/2$, giving $k^2/(2I)$ for $I_0=I_{\rm el}$ up to the classical tail. 
This mean requires the full sum rule, since even at $e=0$ the band $0<\omega<\Lambda$ accounts for only $(2/\pi)\arctan(\Lambda/\Gamma_0)$ of the first moment. 
The radial spectrum is recovered at each fixed positive frequency in the pointlike weak-coupling limit, while finite $r_0$ requires both kernels in Eq.~\eqref{eqn X-18}, and Eq.~\eqref{eqn 7-3} gives logarithmically divergent intensity and zero overlap in infinite volume. 
At $e=0$,
\begin{equation}
 u_\omega(r)=\sqrt{\frac2\pi}
 \frac{\omega\cos[\omega(r-r_0)]+\Gamma_0\sin[\omega(r-r_0)]}
 {\sqrt{\omega^2+\Gamma_0^2}},\qquad
 dN_w=\frac{k^2}{\pi\eta}
 \frac{\Gamma_0^2d\omega}{\omega(\omega^2+\Gamma_0^2)},
 \label{eqn X-32}
\end{equation}
recovering $C_k$ for any profile equal to unity in the core, with compact charging energy at a finite infrared regulator.

For a confined step $w=\Theta(R-r)$ at finite $e$, the mode coupling becomes
\begin{equation}
 B_R(\omega)=u_\omega'(R)+\omega^2\int_{r_0}^R u_\omega dr,
 \label{eqn X-33}
\end{equation}
where the electric potential supplies the shell derivative absent from a truncated phase momentum. 
Setting
\begin{equation}
 \begin{gathered}
 a=\nu+\tfrac12,\qquad b_-=\tfrac12-\nu,\qquad
 d=r_0^{2\nu}\frac{a-\Gamma_0r_0}{\Gamma_0r_0-b_-},\\
 F_0(r)=r^a+d r^{b_-},\qquad
 c_\nu=\frac1{2^\nu\Gamma_{\!E}(\nu+1)},
 \end{gathered}
 \label{eqn X-34}
\end{equation}
the normalized modes behave as $u_\omega(r)\sim c_\nu\omega^{\nu+1/2}F_0(r)$ at fixed $r$, giving
\begin{equation}
 dN_R(\omega)\sim
 \frac{k^2c_\nu^2[F_0'(R)]^2}{2\eta}
 \omega^{2\nu-2}d\omega.
 \label{eqn X-35}
\end{equation}

For a general bounded, piecewise smooth profile of compact support equal to one at the core, $F_0'(R)$ in Eq.~\eqref{eqn X-35} is replaced by
\begin{equation}
 L[w]=\Gamma_0 F_0(r_0)+\lambda\int_{r_0}^\infty
 \frac{w(r) F_0(r)}{r^2}dr=-\int_{r_0}^\infty F_0'(r)\,dw(r).
 \nonumber
 \end{equation}
Since $F_0''=\lambda F_0/r^2$ with $F_0'(r_0)=\Gamma_0 F_0(r_0)$, one has $L[w]>0$ for $w\ge0$, including any smoothed step. 
At positive coupling one can cancel $L[w]$ using $w=(1+z)\Theta(R_1-r)-z\Theta(R_2-r)$ with $r_0<R_1<R_2$ and $z=F_0'(R_1)/[F_0'(R_2)-F_0'(R_1)]$ (the annular shift need not be integral in periods). 
Because Eq.~\eqref{eqn V-4} makes $u_\omega/u_\omega(r_0)$ analytic in $\omega^2$ on this interval, $L[w]=0$ yields $dN_w/d\omega=O(\omega^{2\nu+2})$, retaining a discrete line even in Eq.~\eqref{eqn X-30} at positive temperature.

For a single step, $\nu>1/2$ suffices for zero-temperature integrability, giving
\begin{equation}
 \begin{gathered}
 P_R(E)=Z_R\delta(E-\Delta E_R)
 +Z_R\frac{k^2c_\nu^2[F_0'(R)]^2}{2\eta}
 \Theta(\epsilon)\epsilon^{2\nu-2}+\cdots,\\
 \epsilon=E-\Delta E_R,\qquad
 Z_R=\exp\left[-\int_0^\infty dN_R\right]>0,
 \end{gathered}
 \label{eqn X-36}
\end{equation}
where $Z_R$ is the squared vacuum overlap (product of zero-emission probabilities) and returning the source at finite time changes the law. 
Minimizing the static energy for a single step,
\begin{equation}
 P_{\min}(r)=
 \begin{cases}
 k+\dfrac{b_-k}{2\nu R^a}F_0(r),&r_0<r<R,\\[4pt]
 P_{\min}(R)(r/R)^{b_-},&r>R,
 \end{cases}
 \label{eqn X-37}
\end{equation}
with physical flux $Y_k=P_{\min}-kw$, and substitution into the positive quadratic Hamiltonian,
\begin{equation}
 \Delta E_R=-\frac{k^2b_-}{4\eta\nu R}
 [a+b_-dR^{-2\nu}],\qquad
 \langle W\rangle_R=\frac{k^2}{2\eta}
 [\Gamma_0+\lambda(1/r_0-1/R)].
 \label{eqn X-38}
\end{equation}
The step preserves $P$ and makes $Y_k$ jump, whereas the probe of Eq.~\eqref{eqn W-24} makes only $Y^\prime$ jump. 
Eliminating $d$ in Eq.~\eqref{eqn X-38} gives $\Delta E_R=-k^2 b_-(1+b_-\chi_R/(\eta R))/(2\eta R)$, so since $b_-<0$ and $\chi_R>0$, screening lowers the threshold at order $e^4$ for fixed radii and $\Gamma$.

Holding $\Gamma>0$, $r_0$, and $R$ fixed as $\lambda\downarrow0$ keeps $\Gamma_0=\Gamma-\lambda/r_0>0$ and $d$ of Eq.~\eqref{eqn X-34} finite. 
Below fixed $\Omega\ll\min(1/R,\Gamma)$, Eq.~\eqref{eqn X-35} contributes $\Omega^{2\nu-1}/(2\nu-1)$ times a coefficient tending to $k^2/(\pi\eta)$, while higher Bessel powers remain integrable and the intensity above $\Omega$ is bounded by $\langle W\rangle_R/\Omega$. 
Since $2\nu-1\sim2\lambda$,
\begin{equation}
 \Delta E_R=\frac{k^2e^2}{8\pi R}+O(e^4),\qquad
 \lim_{\lambda\downarrow0}\lambda[-\log Z_R]
 =\frac{k^2}{2\pi\eta}.
 \label{eqn X-40}
\end{equation}
At fixed $\Gamma,r_0,R$ the line is exponentially weak in $1/e^2$, whereas taking $R\to\infty$ first restores the uniform power-law edge (Fig.~\ref{fig-8}), and the two sources agree in the pointlike weak-coupling limit at fixed times and energies.

Repeating the cycles of Section~\ref{sec-6} inside one sphere, set $u=T+\tau$ and $f_R^{(1)}=(dN_R/d\omega)_{k=1}$. 
The deterministic phases cancel in the normalized ratio, and contracting the linear displacements via Eq.~\eqref{eqn G-6} gives
\begin{equation*}
 a+ib=-4k\ell\int_0^\infty d\omega\,f_R^{(1)}(\omega)
 \sin^2(\omega\tau/2)
 \left[\coth\frac{\omega}{2T_b}\cos(\omega u)-i\sin(\omega u)\right].
\end{equation*}
For $1/2<\nu<1$ with $A_R^{(1)}=\lim_{\omega\downarrow0}\omega^{2-2\nu}f_R^{(1)}(\omega)$, the vacuum integrand begins at $-k\ell\tau^2 A_R^{(1)}\omega^{2\nu}e^{-i\omega u}$, so with a smooth ultraviolet regulator the Fourier endpoint at fixed duration and large $u$ gives
\begin{equation*}
 a+ib\sim k\ell\tau^2 A_R^{(1)}
 \frac{\Gamma_{\!E}(2\nu+1)e^{-i\pi(\nu-1/2)}}{u^{2\nu+1}},
\end{equation*}
making response and covariance decay with the same power. 
At fixed $T_b>0$ the commutator preserves $b$, whereas $2T_b/\omega$ yields $a\sim-2k\ell\tau^2 A_R^{(1)}T_b\Gamma_{\!E}(2\nu)\cos(\pi\nu)/u^{2\nu}$, and averaging over the first outcome still removes $a$ by Eq.~\eqref{eqn G-8}.

\subsection{Sharing of the radiated energy}
\label{sec-S.2}

Keep $\Gamma,r_0,R$ fixed as in Eq.~\eqref{eqn X-40}. 
As the switch displaces only the charged wave, in the outgoing flavor basis this coherent state is a product with independent Poisson intensities $\dd N_R/N$. 
For $m$ of the $N$ flavors, integrating over the rest, and writing $U_B$ for their subtotal,
\begin{equation}
 \rho=\delta_\nu=2\nu-1,\quad c_\rho=\frac mN A_R,\quad
 C=\frac mN A_k,\quad A_k=\frac{k^2}{\pi\eta},\quad
 Z_B=\Pr(U_B=0)=Z_R^{m/N},
\nonumber
\end{equation}
where $A_R$ is the coefficient in Eq.~\eqref{eqn X-35}. 
For a fixed $\Omega$ below the inverse radii and $\Gamma$, splitting the integral as in Eq.~\eqref{eqn X-40} gives $c_\rho\Omega^\rho=C+O(\rho)$ and $-\log Z_B=c_\rho\Omega^\rho/\rho+O(1)$.

Replace the intensity below $\Omega$ by $c_\rho\omega^{\rho-1}\dd\omega$ with an arbitrary integrable tail and corresponding vacuum probability $Z_B$. 
For $0<U<\Omega$, only the pure power contributes to the simplex integral over $n$ emitted frequencies,
\begin{equation}
 Y(U)=\Pr(0<U_B\le U)=Z_B\sum_{n\ge1}w_n,\quad
 UY'(U)=Z_B\sum_{n\ge1}n\rho w_n,
\nonumber 
\end{equation}
\begin{equation}
 w_n=\frac{z^n}{n!\,\Gamma_{\!E}(1+n\rho)},\quad
 z=c_\rho\Gamma_{\!E}(\rho)U^\rho,
\nonumber 
\end{equation}
so $\ell=UY^\prime/Y=\langle n\rho\rangle_{\rm win}\ge\rho$, approaching $\rho$ as $U\downarrow0$ at fixed $\rho$, while conditioning on the boundary $U_B=U$ multiplies the weights by $n\rho$. 
At given $n$, the fractions $y_j=\omega_j/U_B$ follow a Dirichlet law with all parameters $\rho$ and independent uniform flavor labels, so two distinct quanta share a label with probability $1/m$ while $\langle\sum_j y_j^2\rangle=(1+\rho)/(1+n\rho)$. 
For $\mathcal P=\sum_{i\in B}(\mathcal E_i/U_B)^2$, convexity then gives the finite-$\rho$ pure-power relations
\begin{equation}
 \langle\mathcal P\rangle_n=\frac1m+
 \frac{m-1}{m}\frac{1+\rho}{1+n\rho},\qquad
 \langle\mathcal P\rangle_{\rm win}\ge
 \frac1m+\frac{m-1}{m}\frac{1+\rho}{1+\ell}
 >\frac{1+\ell/m}{1+\ell}\quad(m>1).
\nonumber
\end{equation}

Now let $\rho\downarrow0$ and $U/\Omega\downarrow0$ with $\rho\log(\Omega/U)\to\sigma<\infty$. 
For a Poisson variable $M$ of mean $z$, the rescaled count $\rho M$ has mean $\rho z\to b=C e^{-\sigma}$ and variance $\rho^2z\to0$. 
Multiplying its probabilities by $1/\Gamma_{\!E}(1+\rho M)$ or $1/\Gamma_{\!E}(\rho M)$ while omitting $M=0$ preserves concentration because both weights are bounded, continuous, and positive at $b$. 
Consequently,
\begin{equation}
 Y(U)\sim\frac{Z_B e^z}{\Gamma_{\!E}(1+b)},\qquad
 \ell(U)\to b,\qquad
 \log Y(U)=-\frac C\rho\left[1-(U/\Omega)^\rho\right]+O(1),
\nonumber
\end{equation}
where the bracket tends to $1-e^{-\sigma}$ at fixed $\sigma=\rho\log(\Omega/U)$ while the finite normalization retains dependence on the entire spectrum. 
If $n_i$ quanta carry label $i$, multinomial fluctuations give $\rho n_i\to b/m$ in probability, adding the Dirichlet fractions with a common label adds their parameters, and inside the window the unused fraction $1-U_B/U$ carries parameter one from the simplex integral. 
Thus
\begin{equation}
 \begin{aligned}
 (\mathcal E_i/U_B)_{i\in B}\mid U_B=U
 &\Longrightarrow \operatorname{Dirichlet}(b/m,\ldots,b/m),\\
 \big((\mathcal E_i/U)_{i\in B},1-U_B/U\big)\mid 0<U_B\le U
 &\Longrightarrow \operatorname{Dirichlet}(b/m,\ldots,b/m,1),
 \end{aligned}
\nonumber
\end{equation}
so within the window $U_B/U$ tends to a beta variable with parameters $(b,1)$ independent of the flavor division, and both conditional means of $\mathcal P$ tend to $(1+b/m)/(1+b)$ (giving total parameter $a_*=A_k e^{-\sigma}$ for $m=N$, and $3e^{-\sigma}/4$ for $m=3$, $N=4$, $k=1$).

It remains to control the error as the number of quanta grows. 
Write the actual intensity as $c_\rho\omega^{\rho-1}[1+r_\rho(\omega)]\dd\omega$. 
Because the solution divided by $u_\omega(r_0)$ is analytic in $\omega^2$ on the finite interval of Eq.~\eqref{eqn X-33}, the fractional power arises from the continuum normalization $(L_{J_\nu}^2+L_{Y_\nu}^2)^{-1}$, where $x=\omega r_0$ and $L_Z=(1/2-\Gamma_0r_0)Z(x)+xZ'(x)$. 
Using $Y_\nu=(\cos(\pi\nu)J_\nu-J_{-\nu})/\sin(\pi\nu)$ yields
\begin{equation}
 r_\rho(\omega)=2\sin(\pi\rho/2)
 \frac{a-\Gamma_0r_0}{\Gamma_0r_0-b_-}
 \frac{\Gamma_{\!E}(1-\nu)}{\Gamma_{\!E}(1+\nu)}
 (\omega r_0/2)^{1+\rho}+O((\omega/\Omega)^2),
\nonumber
\end{equation}
whose denominator stays away from zero near $\nu=1/2$, giving $|r_\rho|\le K\omega/\Omega$ uniformly at small frequency. 
On the simplex and its boundary,
\begin{equation}
 \left|\sum_j\log[1+r_\rho(\omega_j)]\right|
 \le 2K\sum_j\omega_j/\Omega\le 2KU/\Omega,
\nonumber
\end{equation}
controlling the relative errors in both $Y/Z_B$ and $UY'/Z_B$ without differentiating the remainder, so the limiting laws follow for the spherical Coulomb spectrum with the physical $Z_B$.

Extrapolating this fixed-coupling spherical crossover to four-dimensional QED encounters charge running at the same parametric scale. 
With $N$ massless fundamental Weyl doublets, the one-loop QED beta coefficient of Appendix~\ref{app-W} is $b_{\rm em}=N/(24\pi^2)$, whereas $\rho=\delta_\nu\simeq 2\lambda=Ne^2/(8\pi^2)$, so $b_{\rm em}e^2\log(\Omega/U)\simeq\sigma/3$ for every even $N$. 
Accumulated running is therefore already $O(1)$ throughout the $\sigma=O(1)$ crossover window. 
As a heuristic illustration, substituting the one-loop running coupling into the local infrared attenuation exponent replaces $\ee^{-\sigma}$ by $(1+\sigma/3)^{-3}$, modifying the sharing parameter and finite-temperature threshold law while remaining integrable in the infrared, so establishing the full four-dimensional crossover lies beyond the fixed-coupling spherical Gaussian model.

\subsection{Thermal broadening of the line}

For one sudden switch at fixed $R$, $k\ne0$, and $\Gamma_0 $, start in equilibrium at $b=0$ and take infinite volume before long time. 
Truncating the field at a grounded reflecting wall $L>R$ with $P(L)=p_L$ gives $Y=p_L F_0(r)/F_0(L)$. 
Integrating Eq.~\eqref{eqn V-5} by parts yields energy $p_L^2F_0^\prime(L)/[2\eta F_0(L)]\sim ap_L^2/(2\eta L)$, so $\Var p_L\sim\eta LT_b/a$ at fixed $T_b>0$. 
Since $V_w=p_L F_0^\prime(R)/[\eta F_0(L)]$ by Eq.~\eqref{eqn X-28}, the compact contribution to the work standard deviation vanishes as $L^{-\nu}$, while retaining exterior energy $\lambda p_L^2/(2\eta L)$ replaces $a$ by $a+\lambda$ in the variance alone.

Let $P_{R,T_b}(W)$ be the work distribution and set $n_b=(e^{\omega/T_b}-1)^{-1}$. 
With Fourier convention $\widehat P(t)=\int e^{-itW}P(W)\dd W$, Eq.~\eqref{eqn X-30} yields the exact half-line convolution
\begin{equation}
 P_{R,T_b}=P_R*\mathcal B_T,\qquad
 \log\widehat{\mathcal B}_T(t)
 =-2\int_0^\infty n_b(1-\cos\omega t)\,\dd N_R,
 \label{eqn X-41}
\end{equation}
where $P_R$ is the zero-temperature law, and with an infrared cutoff $\mathcal B_T$ sums independent opposite Poisson transfers of equal intensity $n_b\dd N_R$ while $1-\cos\omega t$ permits cutoff removal at fixed $t$. 
Exchanging emission and absorption with full intensities $(1+n_b)\dd N_R$ and $n_b\dd N_R$ gives
\begin{equation}
 P_{R,T_b}(\Delta E_R+\epsilon)
 =e^{\epsilon/T_b}P_{R,T_b}(\Delta E_R-\epsilon),
 \label{eqn X-42}
\end{equation}
which survives cutoff removal against continuous test functions of compact support. 
With $s=2-2\nu$ and $f_R=\dd N_R/\dd\omega$, Eqs.~\eqref{eqn W-24} and~\eqref{eqn X-35} give
\begin{equation}
 f_R(\omega)\sim A_R\omega^{-s},\qquad
 A_R=\frac{k^2 c_\nu^2}{2\eta}
 \left[2\nu R^{\nu-1/2}\left(1+\frac{b_-\chi_R}{\eta R}\right)\right]^2,
 \label{eqn X-43}
\end{equation}
where the bracket is $F_0^\prime(R)>0$ because $F_0$ and $F_0^\prime$ start positive and $F_0^{\prime\prime}=\lambda F_0/r^2$. 
The static susceptibility thus fixes both the leading width and the threshold, and eliminating $\chi_R$ gives
\begin{equation}
 \frac{A_R}{(\Delta E_R)^2}
 =\frac{8\eta\nu^2c_\nu^2}{k^2b_-^2}\,R^{2\nu+1},
 \label{eqn X-44}
\end{equation}
in which the boundary coefficient cancels, although $Z_R$ still requires the full spectrum.

For $0<s<1$, write $2n_b f_R=2A_RT_b\omega^{-1-s}+h_T(\omega)$ and put $r(\omega)=\omega^s f_R(\omega)/A_R$ at fixed coupling and radii. 
Bessel expansion gives $r=1+O(\omega^{2\nu})$ near zero, while Eq.~\eqref{eqn X-29} bounds $r$ at high frequency. 
Setting $x=\omega/T_b$, the integrand $x^{-s}|r(T_bx)/(e^x-1)-1/x|$ of $\|h_T\|_1/(2A_RT_b^{1-s})$ is bounded by constants times $x^{-s}$ below unity and $x^{-1-s}$ above, giving $\|h_T\|_1=O(A_RT_b^{1-s})$. 
Using $\int_0^\infty(1-\cos x)x^{-1-s}\dd x=\pi/[2\Gamma_{\!E}(1+s)\sin(\pi s/2)]$ yields
\begin{equation}
 \log\widehat{\mathcal B}_T(t)
 =-(\Omega_T|t|)^s-\int_0^\infty h_T(\omega)(1-\cos\omega t)\dd\omega,\qquad
 \Omega_T^s=\frac{\pi A_RT_b}{\Gamma_{\!E}(1+s)\sin(\pi s/2)},
 \label{eqn X-47}
\end{equation}
so at every $T_b>0$ the characteristic function is integrable. 
The work distribution has a smooth density and contains no line.

To resolve the peak, set $t=q/\Omega_T$ and lower $T_b$ at fixed $0<s<1$. 
For $q\ne0$, integrability of $f_R$ gives $e^{it\Delta E_R}\widehat P_R(t)\to Z_R$, while the thermal factor tends to $e^{-|q|^s}$ and is bounded by $e^{2\|h_T\|_1-|q|^s}$, so Fourier inversion and dominated convergence yield
\begin{equation}
 \lim_{T_b\downarrow0}\Omega_T P_{R,T_b}(\Delta E_R+\Omega_T x)
 =Z_R\,\ell_s(x),\qquad
 \ell_s(x)=\frac1\pi\int_0^\infty e^{-q^s}\cos(qx)\dd q .
 \label{eqn X-48}
\end{equation}
Because $\Omega_T/T_b\to0$, this symmetric stable density describes the peak consistently with detailed balance, yet its variance diverges, whereas differentiating twice at zero and rescaling $\omega=T_bx$,
\begin{equation}
 \Var(\mathcal B_T)=2\int_0^\infty \omega^2 n_b\,\dd N_R
 \sim 2A_R\Gamma_{\!E}(2\nu+1)\zeta(2\nu+1)\,T_b^{2\nu+1}.
 \label{eqn X-49}
\end{equation}
Equation~\eqref{eqn X-48} therefore cannot fix finite-energy tails. 
For $\Omega_T\ll\epsilon_T\to0$ the scaled characteristic function concentrates $\mathcal B_T$ within $\epsilon_T$ of zero and the continuous part contributes vanishing mass at threshold, leaving $Z_R$, whereas shrinking the window first gives zero. 
Cooling is nonuniform near $\nu=1/2$, and at $e=0$ the vacuum lacks a line while Eq.~\eqref{eqn X-32} gives visibility decay rate $\pi A_kT_b$.

Independent $\Gamma_0>0$ permits two regimes beyond smooth-core weak coupling. 
At $\nu=1$, subtracting $2A_RT_be^{-\omega/\Omega}/\omega$ for any $\Omega>0$ from $2n_b f_R$ leaves an integrable remainder (since relative corrections in $f_R$ are $O(\omega^2|\log(\omega R)|)$) and adds $-A_RT_b\log(1+\Omega^2t^2)$ to $\log\widehat{\mathcal B}_T$, yielding $|t|^{-2A_RT_b}$ decay without a line. 
For $\nu>1$, finite intensity gives zero-transfer probability
\begin{equation}
 \begin{gathered}
 Z_R(T_b)=\exp\!\left[-\int_0^\infty(1+2n_b)\dd N_R\right],\\
 -\log\frac{Z_R(T_b)}{Z_R}
 \sim 2A_R\Gamma_{\!E}(2\nu-1)\zeta(2\nu-1)T_b^{2\nu-1}
 \quad (T_b\to0),
 \end{gathered}
 \label{eqn X-50}
\end{equation}
and because every nonempty set of transfers has a continuous distribution of energies, one discrete line remains at $\Delta E_R$ with continuum on both sides.

\subsection{Cooling while turning off the Coulomb interaction}

The peak in Eq.~\eqref{eqn X-48} is much narrower than $T_b$ only when $A_R T_b^{2\nu-1}$ is small, which can be a severe restriction. 
Putting ${\delta_\nu}=2\nu-1$ and fixing a frequency $\Omega$ below the inverse radii and $\Gamma$, take the joint limit
\begin{equation}
 {\delta_\nu}\downarrow0,\qquad T_b\downarrow0,\qquad
 {\delta_\nu}\log(\Omega/T_b)\longrightarrow\sigma,\qquad 0\le\sigma<\infty,
 \label{eqn X-51}
\end{equation}
with the local boundary condition and remaining parameters as in Eq.~\eqref{eqn X-40}. 
Then $A_R\Omega^{\delta_\nu}\to A_k$ and $A_R T_b^{\delta_\nu}\to a_*=A_k e^{-\sigma}$, so the arbitrary fixed frequency $\Omega$ drops out.

To weight both transfer directions equally using detailed balance, set $x=(W-\Delta E_R)/T_b$ and define the normalized measure
\begin{equation}
 d\Pi_T(x)=\frac{e^{-x/2}}{J_T}\,P_{R,T_b}(\Delta E_R+T_bx)\,T_b\dd x,
 \qquad J_T=\left\langle e^{-x/2}\right\rangle,
 \label{eqn X-52}
\end{equation}
which reweights the measured distribution without requiring a new initial state. 
Both transfer intensities then become $\dd N_R/[2\sinh(\omega/(2T_b))]$, and Eq.~\eqref{eqn X-30} gives
\begin{equation}
 \begin{aligned}
 -\log J_T&=\int_0^\infty \tanh\!\left(\frac{\omega}{4T_b}\right)\dd N_R,
 &-{\delta_\nu}\log J_T&\longrightarrow A_k(1-e^{-\sigma}),\\
 -\log\widehat\Pi_T(q)&=\int_0^\infty
 \frac{1-\cos(q\omega/T_b)}{\sinh(\omega/(2T_b))}\dd N_R,
 &\widehat\Pi_T(q)&\longrightarrow [\cosh(\pi q)]^{-a_*}.
 \end{aligned}
 \label{eqn X-53}
\end{equation}
In the first limit, the band $T_b<\omega<\Omega$ contributes $A_R(\Omega^{\delta_\nu}-T_b^{\delta_\nu})/\delta_\nu$, while smoothing the step by the hyperbolic tangent, higher powers, and the tail give bounded errors by Eq.~\eqref{eqn X-40}. 
In the second, at fixed $q$ the integrand against $\dd u/u$ ($u=\omega/T_b$) vanishes linearly at zero and decays exponentially uniformly for small $\delta_\nu$, and expanding $1/\sinh(u/2)$ with the $\cosh$ product gives $\int_0^\infty(1-\cos qu)\dd u/[u\sinh(u/2)]=\log\cosh(\pi q)$.

Evaluating the Fourier inversion as a beta integral in the variable $e^{2\pi q}$ now gives, for any fixed finite interval $[x_1,x_2]$ in the original experiment,
\begin{equation}
 \frac{\Pr(x_1\le x\le x_2)}{J_T}
 \longrightarrow
 \frac{2^{a_*-2}}{\pi^2\Gamma_{\!E}(a_*)}
 \int_{x_1}^{x_2} e^{x/2}
 \left|\Gamma_{\!E}\!\left(\frac{a_*}{2}+\frac{ix}{2\pi}\right)\right|^2\dd x,
 \label{eqn X-54}
\end{equation}
where weak convergence suffices by bounded reweighting and zero endpoint mass. 
The logarithmic thermal edge at $\sigma=0$ has coefficient $A_k$, reduced to $a_*$ at finite $\sigma$, and as $a_*\to0$, Eq.~\eqref{eqn X-53} gives $\widehat\Pi(q/a_*)\to e^{-\pi|q|}$, consistent with $s\uparrow1$ and $\Omega_T/T_b\sim\pi a_*$ in the narrow central profile. 
At fixed coupling, recovering $Z_R$ from a shrinking window requires cooling first.


\section{Charged detectors and the finite-Coulomb correlator}
\label{app-T}

In the theory of Appendix~\ref{app-R}, the spectrometer transfers charge, so its field enters the observable before summing over radiation~\cite{ReyHorizon}.

\subsection{A charged donor and a local fermion spectrometer}

On $r=R_D$, let $D_{j,E}(t,\Omega)$ transform like $\Psi_j$. 
Using the covariant Higgs projector $P_+=(1+\widehat\Phi^a\tau^a)/2$ and the left-handed outward velocity projector $\Pi_{\outb}=(1-\sigma_r)/2$, take
\begin{equation}
 H_D^{\rm tr}=R_D^2\sum_j\int dE\,d\Omega
 \left[\lambda_{j,E}(t,\Omega)D_{j,E}^\dagger
 \Pi_{\outb}P_+\Psi_j(t,R_D,\Omega)+\mathrm{h.c.}\right],
 \label{eqn Y-1}
\end{equation}
where coincidence of all fields ensures local $SU(2)$ invariance and heavy vectorlike doublets admit anomaly-free donors and detectors. 
Under the angular selection $\mathsf P_0$, Eq.~\eqref{eqn X-6} yields the canonically normalized coupling $\int dE(\lambda_Ed_E^\dagger\psi_{\outb}+\mathrm{h.c.})$. 
Stationary orbitals of opposite charge and identical density neutralize the filled spherical reference, so capturing a positive-energy fermion adds $e/2$, whereas supplying a fermion to fill a negative-energy vacancy registers an antifermion and subtracts $e/2$.

For the selected outgoing charge, the detector action and phase factor are
\begin{equation}
 S_D=\int dt\,dE\,d_E^\dagger
 [i\partial_t-\tfrac e2a_t(R_D,t)-E]d_E,
 \qquad
 W_D(t,t')=\mathcal P\exp\left[-\frac{ie}{2}
 \int_{t'}^t a_t(R_D,s)ds\right],
 \label{eqn Y-2}
\end{equation}
so an addition or removal level of energy $E$ relative to the electrochemical reference propagates with $e^{-iE(t-t^\prime)}W_D(t,t^\prime)$. 
To second order, an initially empty level measures
\begin{equation}
 \Delta\langle N_{D,E}\rangle
 =\int dt\,dt'\,\lambda_E(t)\lambda_E^*(t')e^{iE(t-t')}
 \left\langle\psi_{\outb}^\dagger(t')W_D(t',t)
 \psi_{\outb}(t)\right\rangle+O(|\lambda|^4),
 \label{eqn Y-3}
\end{equation}
where equal charges cancel the endpoint phases between the fields and $W_D(t^\prime,t)$, with both averaged in contour order along the detector path.

The donor $S$ carries the opposite Higgs projection, charge $-e/2$, and transfer coupling $\Psi_{\inb}^\dagger S+\mathrm{h.c.}$, and a neutral promotion prepares
\begin{equation}
 s_f^\dagger=\int_0^\infty dE\,f_w(E)s_E^\dagger,
 \qquad f_w(E)=\sqrt{2w}\,e^{-wE},
 \label{eqn Y-4}
\end{equation}
while an uncoupled donor orbital retains the vacancy. 
Stationary transfer of this Lorentzian preserves energy and Gauss's law, and equally filled continua remain invariant under passive transfer for $e,r_0\to0$ at fixed $I$ with $m_Wr_0\to\infty$ and $\Gamma r_0,\lambda/(\Gamma r_0)\to0$.

Turning the detector contacts off at the endpoint measurements and setting $K_D=\sum_E[\lambda_e\Theta(E)-\lambda_h\Theta(-E)+\zeta E]N_{D,E}$, the exact counting functional is
\begin{equation}
 \chi_D(\lambda_e,\lambda_h,\zeta)
 =\Tr_{\rm phys}\left[e^{iK_D}Ue^{-iK_D}
 \rho_{\rm diag}U^\dagger\right],
 \label{eqn Y-5}
\end{equation}
where filling $E=k>0$ or emptying $E=-k$ contributes $\lambda_e+\zeta k$ or $\lambda_h+\zeta k$, respectively (taking $\lambda_e=-\lambda_h=\lambda$ gives net number), the initial measurement produces $\rho_{\rm diag}$, and unobserved photons and matter are traced out. 
All operations preserve Gauss's law with no quasifree assumption, while the branch vertices carry the counting phases and integrating out the detector yields its contour propagator with connection~\eqref{eqn Y-2}. 
In the joint weak-coupling and pointlike limit at fixed detector radius, duration, and bandwidth, the electric potential drops out to leave free kernels with monopole harmonics. 
For the coherent Lorentzian, the occupation $n_j=g_jP_-g_j^\dagger$ gives $P_+n_jP_+=P_+g_jP_-g_j^\dagger P_+$, with energy-sign projectors $P_\pm$ approximated by finite gates, and the trace formula of Appendix~\ref{app-I}~\cite{Klich} assumes this Slater state.

For two unit channels at $\Gamma w\gg1$, Eq.~\eqref{eqn O-17} gives the amplitude $-if_w(E)f_w(E')/(2\Gamma w)+\cdots$ for $c_E^\dagger c_{-E'}|\Omega\rangle$ relative to vacuum in the zero-winding channel. 
Independent effects $0\le M_e,M_h\le1$ on positive-energy occupations and negative-energy vacancies yield
\begin{equation}
 p_{D,eh}^{(0)}
 =\frac{\langle f_w|M_e|f_w\rangle
 \langle f_w|M_h|f_w\rangle}{4(\Gamma w)^2}
 +O((\Gamma w)^{-3}).
 \label{eqn Y-8}
\end{equation}
Because both expectations lie in $[0,1]$, achieving the intrinsic coefficient at fixed acceptance requires and follows from $M_ef_w=M_hf_w=f_w$, for which rank one suffices, while real effects cancel cubic interference between imaginary first and real second amplitudes. 
For independent bands $[\varepsilon,B]$ with efficiencies $D_e$ and $D_h$,
\begin{equation}
 p_{D,eh}^{(0)}=
 \frac{D_eD_h}{4(\Gamma w)^2}
 (e^{-2w\varepsilon}-e^{-2wB})^2
 +O((\Gamma w)^{-4}),
 \label{eqn Y-9}
\end{equation}
whose full-acceptance limit recovers Eq.~\eqref{eqn O-20}, while a common transmission $D$ gives net-number statistics $1+2p_{\rm pair}D(1-D)(\cos\lambda-1)+\cdots$ and finite windows alter the leading term, requiring calibration of Eq.~\eqref{eqn Y-3}.

Finally, writing $\psi_{\outb}=\mathcal T^q\Psi_{\rm comp}$~\cite{GengWangInstantons} leaves $d^\dagger\mathcal T^q\Psi_{\rm comp}+\mathrm{h.c.}$ in the interaction. 
For unit charge in the rotor limit, $\mathcal T=T^{-1}$ acts on the annihilation field up to the phase in Eq.~\eqref{eqn X-14}, and the free composite propagator omits this core factor in Eq.~\eqref{eqn Y-3}.

\subsection{Two measurements in the four-flavor sector}
\label{app-T.2}

For Section~\ref{sec-4}, condition on donor transfer to flavor 1, using the measured $E$ in $hE$ or shrinking the incident bin about $E$, while independent counting fields in Eq.~\eqref{eqn Y-5} resolve each flavor and level so that filling $k$ and emptying $-k$ both deposit $k>0$. 
Ideal collection swaps finitely many matched orbitals in $\varepsilon<k<B$ through the projected neutral bilinears of Eq.~\eqref{eqn Y-1}, taking the weak-coupling limit at fixed apparatus before extending the observation time and resolving the band. 
For $1/2\le h<1$, $\varepsilon<hE$, and $B>E$, at most one deposit exceeds $hE$, so its count in flavor $i$ equals the indicator of $\mathsf T_i$, and summing energies before sending $\varepsilon\to0$ recovers $\mathcal E_i$ in mean even when the multiplicity diverges. 
Section~\ref{sec-5.1} requires this complete collection, because Eq.~\eqref{eqn Y-3} alone weights occupations and at finite coupling radiation can carry away energy.

For phase sensitivity, retain the unprojected packet~\eqref{eqn Y-4} and gate one empty level twice, before and after the pulse at $u_-$ and $u_+$. 
Applying a relative phase $\varphi$ on the second gate gives, to leading order,
\begin{equation}
 p(\varphi)=p_-+p_++2\Re(\ee^{\ii\varphi}X_i),
 \qquad
 4X_i=p(0)-p(\pi)+\ii\big[p(3\pi/2)-p(\pi/2)\big],
 \label{eqn Y-10}
\end{equation}
where $p_\pm$ refer to individual gates, restricting $t$ and $t^\prime$ to the later and earlier gates in Eq.~\eqref{eqn Y-3} gives $X_i$ including the connection, and one calibrates against its vacuum value $X_i^{(0)}$. 
In the same limit, the outgoing occupied-state projector has kernel $g_i(u)P_-(u,u')g_i^*(u')$ with $g_i=\exp(-\ii\vartheta_i)$ and $\widetilde{\dot\vartheta}_i=S_{i1}\widetilde{\dot\vartheta}_w$, so for phases nearly constant within each gate and $X_i^{(0)}\ne0$,
\begin{equation}
 \frac{X_i}{X_i^{(0)}}\simeq g_i(u_+)g_i^*(u_-)
 \ \longrightarrow\ \ee^{-2\pi\ii\nu_i}=-1 .
 \label{eqn Y-11}
\end{equation}
Gates spanning both the pulse and relaxation yield the reversed-time phase of Eq.~(2.53) of Ref.~\cite{TongOut} ($+1$ for full turns and $-1$ for half turns), whereas moving only $u_+$ to zero with gate widths $\ll w$ and $\Gamma w\gg1$ gives $e^{-i\pi\nu_i}$ ($-i$ in flavor 1 and $+i$ otherwise). 
For fixed narrow widths and nonzero overlap at zero energy, raw interference decays inversely with separation, and this intra-sector coherence preserves $2\pi$ counting periodicity.

\subsection{The finite-Coulomb detector correlator}

At $e>0$, retain the spherical quadratic modes for $r\ge r_0$. 
A covariant filter or orbital gap selects $j=0$ in a rotationally invariant heavy detector near $R_D$, where $D_E=\Omega_{\outb}d_E/R_D$ with $\Omega_{\outb}^\dagger\Omega_{\outb}=1/(4\pi)$ gives shell density $e d_E^\dagger d_E/(8\pi R_D^2)$. 
The local vertex~\eqref{eqn Y-1} remains unchanged, whereas a point detector also probes higher electromagnetic multipoles. 
At a fixed zero source, the charged parts of the bosonized outgoing and incoming phases are
\begin{equation}
 \phi_{\outb,c}=\frac12(X-Y/\eta),\qquad
 \phi_{\inb,c}=\frac12(-X-Y/\eta),\qquad
 Y'=\eta(\dot X-ea_t),\qquad
 \dot Y=\eta(X'-ea_r),
 \label{eqn Y-12}
\end{equation}
while the neutral components retain the orthogonal flavor fields. 
Combining the charged phase with detector propagation gives
\begin{equation}
 \phi_{D,c}(t)=\phi_{\outb,c}(R_D,t)
 -\frac e2\int^t a_t(R_D,s)ds,\qquad
 \dot\phi_{D,c}=\frac{Y'(R_D)-\dot Y(R_D)}{2\eta},
 \label{eqn Y-13}
\end{equation}
where the common gauge phase cancels between endpoints and the derivative identity expresses the coupling through gauge-invariant flux modes.

Time ordering the connection shifts the addition energy. 
For $\phi_{\outb,c}=f_\omega a+f_\omega^*a^\dagger$, the compensating charge yields $H_D=\omega a^\dagger a+h_\omega(a+a^\dagger)+E_{\rm self}$, and completing the square gives
\begin{equation}
 \left\langle e^{iHt}e^{i\phi_{\outb,c}}
 e^{-iH_Dt}e^{-i\phi_{\outb,c}}\right\rangle
 =e^{-i(E_{\rm self}-h_\omega^2/\omega)t}
 \exp\left[|f_\omega-ih_\omega/\omega|^2(e^{-i\omega t}-1)\right],
 \label{eqn Y-14}
\end{equation}
while the opposite particle-transfer orientation reverses both the charge and the endpoint operators. 
In radial gauge with $a_t(\infty)=0$,
\begin{equation}
 f_\omega=\frac{-u_\omega(R_D)+i\omega\int_{R_D}^\infty u_\omega dr}
 {\sqrt{8\eta\omega}},\qquad
 h_\omega=\frac{\lambda\int_{R_D}^\infty u_\omega/r^2\,dr}
 {\sqrt{8\eta\omega}}.
 \label{eqn Y-15}
\end{equation}
Using the mode equation $\omega^2\int_{R_D}^\infty u_\omega dr=u_\omega'(R_D)+\lambda\int_{R_D}^\infty u_\omega/r^2dr$, including the electric potential of the detector gives the charged-mode spectral weight
\begin{equation}
 W_{D,c}(\omega)=\frac{u_\omega(R_D)^2+u_\omega'(R_D)^2/\omega^2}
 {8\eta\omega},
 \label{eqn Y-16}
\end{equation}
whereas using the scattering phase alone misses the reference potential. 
At transfer the annihilation vertex removes flux $\tfrac12\Theta(r-R_D)$ and the detector restores it, so the self-energies cancel the mutual term instantaneously while static polarization subsequently shifts the threshold. 
Adding the neutral weight $(1-1/N)/\omega$ on the infinite half-line gives
\begin{equation}
 G_D(t)=\frac{e^{-i\Delta_Dt}}{2\pi(a_{\rm UV}+it)}
 \exp\left[\int_0^\infty d\omega\,e^{-a_{\rm UV}\omega}
 \left(W_{D,c}(\omega)-\frac1{N\omega}\right)
 (e^{-i\omega t}-1)\right],
 \label{eqn Y-17}
\end{equation}
where at fixed radius the parenthesis is ultraviolet integrable and a common cutoff keeps the full weight $e^{-a_{\rm UV}\omega}[(1-1/N)/\omega+W_{D,c}]\ge0$ (regulating only the prefactor need not). 
Local shifts are absorbed into the level calibration, and Klein factors transfer the specified flavor with system and detector charges $-1/2$ and $+1/2$, their compact phase vanishing at fixed time only after taking infinite volume.

For a thin spherical detector shell, $E_{\rm self}=e^2/(32\pi R_D)$ and the static polarization energy is
\begin{equation}
 \Delta_D=E_{\rm self}-\int_0^\infty\frac{h_\omega^2}{\omega}d\omega
 =-\frac{b_-}{16\eta\nu R_D}
 [a+b_-dR_D^{-2\nu}],
 \label{eqn Y-18}
\end{equation}
which by Eq.~\eqref{eqn X-34} is one quarter of Eq.~\eqref{eqn X-38} at $R=R_D$ and $k=1$, so varying $I$ at a fixed programmed level shifts this electrochemical addition energy.

For $R_D=R$ and $k=1$, dividing Eq.~\eqref{eqn Y-16} by the source intensity in Eq.~\eqref{eqn 7-4} gives, wherever the denominator is nonzero,
\begin{equation}
 \frac{W_{D,c}(\omega)}{dN_R/d\omega}
 =\frac{u_\omega'(R)^2+\omega^2u_\omega(R)^2}
 {4\left[u_\omega'(R)+\omega^2\int_{r_0}^R u_\omega(r)\,dr\right]^2},
\nonumber
\end{equation}
in which mode normalization cancels. 
Since $F_0^\prime(R)>0$ for $\Gamma_0>0$ by Eq.~\eqref{eqn X-34}, this ratio is $1/4+O(\omega^2)$ at fixed $R$ with geometry- and core-dependent corrections. 
At $e=0$, $u_\omega^2+(u_\omega'/\omega)^2=2/\pi$ yields $W_{D,c}=1/(N\omega)$ in Eq.~\eqref{eqn Y-16}, so Eq.~\eqref{eqn Y-17} is free and the ratio equals $(1+\omega^2/\Gamma_0^2)/4$. 
At $e>0$ and fixed $R_D$,
\begin{equation}
 W_{D,c}(\omega)\sim
 \frac{c_\nu^2[F_0'(R_D)]^2}{8\eta}
 \omega^{2\nu-2},
 \label{eqn Y-19}
\end{equation}
which is infrared integrable. 
The remaining neutral flavor modes then give $G_D(t)\propto e^{-i\Delta_Dt}t^{-(1-1/N)}$ at late times, and hence $\rho_D(\mathcal E)=\int dt\,e^{i\mathcal E t}G_D(t)\propto\Theta(\mathcal E-\Delta_D)(\mathcal E-\Delta_D)^{-1/N}$ near threshold for $N\ge2$, where the intermediate energy cost $\mathcal E$ differs from the signed level $E$ in Eq.~\eqref{eqn Y-2}. 
Taking $e\to0$ or $R_D\to\infty$ first restores the free charged term, whereas at weak coupling the crossover requires $(\nu-1/2)\log(t/R_D)\sim1$ and the charged overlap is exponentially small. 
Extrapolating this spherical Gaussian result to the full theory requires control of higher multipoles.

Under a linear drive, displacing the Gaussian state multiplies the weak spectrometer correlator~\eqref{eqn Y-17} by $e^{i[\overline\phi_D(t^\prime)-\overline\phi_D(t)]}$. 
For general one-fermion input or strong collection one must instead return to Eq.~\eqref{eqn Y-5}, since finite coupling need not preserve Slater states.

\section{Weak-coupling observables and unobserved radiation}
\label{app-U}

\subsection{Observables in the weak-coupling limit}

Outside the Higgs zero, the local flux conventions of Appendix~\ref{app-R} give
\begin{equation}
 \mathcal F^{\rm em}_{\mu\nu}
 =\widehat\Phi^aF^a_{\mu\nu}
 +\frac1e\epsilon^{abc}\widehat\Phi^a
 (D_\mu\widehat\Phi)^b(D_\nu\widehat\Phi)^c,
 \qquad
 Y(R)=\frac1e\int_{S_R^2}d\Omega\,R^2\mathcal F^{\rm em}_{0r},
 \label{eqn Y-20}
\end{equation}
whose spherical projection recovers Eq.~\eqref{eqn X-20}. 
Covariantly projected bilinears with the bosonization regulator yield integrated currents and connected noise, while the stress tensor with covariant derivatives gives matter energy flux and thermal variance (total calorimetry also includes electromagnetic and Higgs modes). 
Neutral oscillators measure the density veto of Section~\ref{sec-3} through frequency-selective rotating-wave transfer from smeared currents, and a spectrometer measures Eq.~\eqref{eqn Y-5}, whereas interference between sectors fixed by charges and asymptotic conditions requires compensation by a donor or global drive. 
The chosen controls and detectors fix the accessible Fisher information, and attaining the packet bound of Appendix~\ref{app-M} requires complete collection together with coherent neutral rotations $d_E^\dagger d_{E^\prime}$.

At fixed regulators and compact sectors, the physical Gibbs trace measures core variance through flux, with Eq.~\eqref{eqn X-27} giving symmetrized oscillator covariance on the infinite half-line,
\begin{equation}
 \frac12\langle\{\delta Y(R,t),\delta Y(R',0)\}\rangle_{T_b}
 =\int_0^\Lambda d\omega\,\frac{\eta\,u_\omega(R)u_\omega(R')}{2\omega}
 \coth\frac{\omega}{2T_b}\cos\omega t,
 \label{eqn Y-21}
\end{equation}
where $\Lambda$ regulates core matching, finite volume discretizes the integral, and sector averaging adds compact charge covariance. 
Boundary free energy compares physical partition functions at identical boundary conditions, whereas rotor entropy also requires a subsystem algebra and electric reference. 
Appendix~\ref{app-N} chooses one mean-force factorization with no unique four-dimensional counterpart. Eq.~\eqref{eqn X-1} alone does not generate radial quartic pinning dynamics.

For fixed $I$, apparatus radii, observation time, and detector band, shrink the matching sphere according to
\begin{equation}
 \begin{gathered}
 e\longrightarrow0,\qquad m_W=\frac{4\pi}{e^2I}\longrightarrow\infty,
 \qquad r_0\longrightarrow0,\\
 m_Wr_0\longrightarrow\infty,\qquad
 \Gamma r_0\longrightarrow0,\qquad
 \frac{\lambda}{\Gamma r_0}\longrightarrow0,
 \end{gathered}
 \label{eqn Y-22}
\end{equation}
so that both the classical exterior subtraction and inner interval correction vanish at fixed frequency, as seen from
\begin{equation}
 \partial_r\log[\sqrt r H_\nu^{(1)}(\omega r)]
 =i\omega-\frac\lambda r
 -2i\lambda\omega e^{-2i\omega r}E_1(-2i\omega r)+O(\lambda^2).
 \label{eqn Y-23}
\end{equation}
After static matching, corrections of order $\lambda|\log(\omega r_0)|$ vanish nonuniformly near zero frequency, the detector interaction with charge $eQ$ is $O(e^2Q/(8\pi R_D))$, and transverse radiation beyond the spherical Hamiltonian enters probabilities at $O(e^2)$, with finite flight times regulating soft and collinear enhancements.

A uniform shift also contributes $\exp[ike^2\int\bm A\cdot(\nabla\times\bm A)d^3x/(8\pi)]$ from free photons in Eq.~\eqref{eqn X-8}. 
Each real helicity oscillator gives $C_{\gamma,\omega}=[1+c^2(1-e^{-2i\omega t})]^{-1/2}$ with $c=ke^2/(8\pi)$, so in a regulated volume $V$ both helicities yield $\log C_\gamma=-V\int d^3p\,(2\pi)^{-3}\log[1+c^2(1-e^{-2i|p|t})]$. 
A smooth switch of duration $\epsilon$ therefore produces a visibility exponent $O(e^4V/\epsilon^3)$ and mean photon work $O(e^4V/\epsilon^4)$, separate from the spherical response at quadratic abelian order. 
Fixed $\epsilon$ retains the smooth drive, whereas a sharp source requires $\Gamma\epsilon\to0$. 
Confining the switch to a finite spatial profile $w(\bm x)$ removes the infinite volume factor, replacing $V$ by $\int\dd^3x\,w(\bm x)^2$ for modes with wavelength much shorter than the source radius. 
In the sudden limit a finite sphere therefore still incurs an ultraviolet-divergent transverse-photon overlap exponent $-\log Z_\gamma\sim e^4\Lambda_{\rm UV}^3\int\dd^3x\,w(\bm x)^2$ up to a regulator-dependent coefficient, so realizing the ground-state line of Appendix~\ref{app-S} requires a physical switching time $\epsilon$ or ultraviolet completion.

For rapidly decaying frequency profiles, uniform matching across the bandwidth requires $r_0/(\Gamma\epsilon^2)\to0$ by $\mathcal D_0$ in Eq.~\eqref{eqn X-18}. 
At fixed volume and frequency $\Omega_*$ independent of $I$, take
\begin{equation}
 r_0=\frac e{\Omega_*},\qquad
 \epsilon=\frac{e^{1/3}}{\Omega_*},\qquad
 \frac{r_0}{\Gamma\epsilon^2}
 =\frac{\Omega_*}{\Gamma}e^{1/3}\longrightarrow0,
 \label{eqn Y-25}
\end{equation}
so that $m_Wr_0,m_W\epsilon\to\infty$ and $r_0/\epsilon,\Gamma\epsilon\to0$, while photon visibility loss and work vanish as $e^3V\Omega_*^3$ and $e^{8/3}V\Omega_*^4$, respectively (I remove the infrared regulator last). 
More generally, Eq.~\eqref{eqn Y-25} extends to $r_0=e^p/\Omega_*$ and $\epsilon=e^q/\Omega_*$ for any $0<2q<p<2$ at fixed $\Gamma,\Omega_*,V$.

Equations~\eqref{eqn X-29}--\eqref{eqn X-54} and~\eqref{eqn Y-17} assume spherical Gaussian dynamics, with further quantum matching at finite $r_0$. 
The traces~\eqref{eqn X-25} and~\eqref{eqn Y-5} allow recoil, omitted here, and resolving $e^4$ requires control of angular radiation and smooth-core propagation.

\subsection{An incident partial wave and unobserved radiation}
\label{app-U.2}

Already a single photon distinguishes orbital from all-angle collection in Fig.~\ref{fig-9}. 
A contribution independent of core loops follows at $\theta=0$ from an incoming lowest doublet harmonic, pointlike rotor dynamics, and static higher waves at fixed magnetic pairing as $e\to0$. 
To identify a fermion returning in a higher partial wave, project the asymptotic Weyl fields with $(1\pm\widehat\Phi^a\tau^a)/2$ (Appendix~\ref{app-R}) and sum each component's fermion and antifermion energies over directions to obtain $\mathcal E_i^\pm$. 
The antifermion of the $+$ field counts toward $\mathcal E_i^+$ despite carrying charge $-e/2$, so the covariant vertex~\eqref{eqn Y-1} distinguishes the field where charge sign alone fails.

Let $\mathsf B$ denote the event $\mathcal E_1^->E/2$. 
As the minus component has only an incoming $j=0$ field, the outgoing pulse at zeroth order lies entirely in the plus component and $\Pr(\mathsf B)=0$. 
For $j\ge1$ the angular Dirac eigenvalue has $\sqrt{(j+1/2)^2-1/4}=\sqrt{j(j+1)}$, regularity excludes the singular solution and in the abelian point-monopole limit the higher waves scatter elastically without unsuppressed rotor coupling~\cite{Kazama}. 
An incoming minus wave of flavor 1 then gives $\Pr(\mathsf B)=1$, though a low-energy smooth-core resonance changes the hard scattering operator.

Prepare a directionally coherent beam at the outer endpoint, independent of the transverse vacuum in $\omega_-<\omega<\omega_+\ll E$, with finite angular resolution and propagation time $\gg\omega_-^{-1}$. 
No unique infinite-time charged state is assumed, and projection before squaring yields a finite massless coefficient for finitely many electric multipoles. 
Writing $\bm n$ for the incident velocity and $\bm l$ for the photon direction~\cite{LandauLifshitz2, Jackson15}, with photon phase space $\omega\,\dd\omega\,\dd\Omega_{\bm l}/[2(2\pi)^3]$, the incoming soft factor is, up to an overall sign,
\begin{equation}
 \frac{e}{2\omega}\bm f(\bm l,\bm n),\qquad
 \bm f=\frac{\bm n-\bm l(\bm l\cdot\bm n)}{1-\bm l\cdot\bm n}
       =-\nabla_{\bm l}\log(1-\bm l\cdot\bm n),
       \label{eqn Y-26}
\end{equation}
where the angular gradient is tangential, the incoming ray integral yields $1/[\omega(1-\bm l\cdot\bm n)]$, and magnetic soft poles~\cite{StromingerMagnetic86} cancel between identical stationary initial and final monopoles without recoil. 
For orthonormal $Y_{jm}$, the electric vector harmonics are $\nabla Y_{jm}/\sqrt{j(j+1)}$ ($j\ge1$), and integrating by parts gives
\begin{equation}
 f_{jm}(\bm n)=\int\dd\Omega_{\bm l}\,
 \frac{\nabla Y_{jm}^*\cdot\bm f}{\sqrt{j(j+1)}}
 =\frac{4\pi Y_{jm}^*(\bm n)}{\sqrt{j(j+1)}},
 \label{eqn Y-27}
\end{equation}
since distributionally $\nabla^2\log(1-\bm l\cdot\bm n)=4\pi\delta^2(\bm l-\bm n)-1$. 
Removing angular smoothing at fixed $j$ yields the same coefficient, while magnetic harmonics project to zero.

The normalized incoming rotation singlet $|0_{\rm ang}\rangle$ has density $1/(4\pi)$, so $Y_{jm}^*(\bm n)|0_{\rm ang}\rangle$ is pure $j$ under combined rotations (antipodal velocity and position conventions change at most a parity sign) and
\begin{equation}
 \langle0_{\rm ang}|f_{jm}|0_{\rm ang}\rangle=0,\qquad
 \sum_m\|f_{jm}|0_{\rm ang}\rangle\|^2
 =\frac{4\pi(2j+1)}{j(j+1)} .
 \label{eqn Y-28}
\end{equation}
There is a distinction here between the angular momentum carried by a photon and the angular momentum operator in the subleading soft theorem~\cite{ReyAngular}. 
Letting $P_0$ project onto the incoming $j=0$ state, the preceding equation shows that although $P_0f_{jm}P_0=0$, one still has $(1-P_0)f_{jm}P_0\ne0$. 
Because the incoming spherical wave is a coherent superposition of momentum directions, the leading soft current distinguishes those directions and already transfers the fermion to a higher partial wave, passing angular momentum to the photon so the fermion misses the core. 
Consequently, the return probability contains the soft logarithm $\int d\omega/\omega$, and the vanishing no-photon amplitude removes the outgoing pole and virtual interference, giving for finitely many complete multiplets $\mathcal J\ne\varnothing$
\begin{equation}
 \left.\Pr(\mathsf B;\gamma_{\mathcal J})\right|_{\rm leading\ log}
 =L_{\mathcal J},\qquad
 L_{\mathcal J}=\frac{e^2}{16\pi^2}
 \log\frac{\omega_+}{\omega_-}
 \sum_{j\in\mathcal J}\frac{2j+1}{j(j+1)},
 \label{eqn Y-29}
\end{equation}
where $\gamma_{\mathcal J}$ denotes one accepted band photon leaving a hard fermion with $E-\omega>E/2$, and no uniform soft theorem in semiton multiplicity is needed. 
The dipole contributes $3e^2\log(\omega_+/\omega_-)/(32\pi^2)$, while summing through $J$ gives the angular factor $H_J+H_{J+1}-1$ (with $H_J$ the $J$th harmonic number), whose divergence signals the collinear obstruction to $J\to\infty$, and single emission requires $L_{\mathcal J}\ll1$.

If the calorimeter collects both components, a returning fermion can still pass the cut. 
Define $D_{\rm all}$ by applying the half-energy cut to $\mathcal E_i^++\mathcal E_i^-$ at the same incident $E$ excluding the photon energy, and write $D_{\rm keep}$ for this difference conditional on the complement of $\mathsf B$. 
Positivity of energy gives the exact identity
\begin{equation}
 D_{\rm all}=\Pr(\mathsf B)+[1-\Pr(\mathsf B)]D_{\rm keep},
 \label{eqn Y-30}
\end{equation}
because every event in $\mathsf B$ passes the cut in flavor 1 and fails it in flavor 2, though this identity alone places no bound on the sign of $D_{\rm keep}$.

To include virtual corrections, resolve hard external states above the soft band and take $O$ diagonal in outgoing momenta and species and insensitive to the band energy. 
For two incoming directions leading to the same outgoing configuration, the outgoing currents cancel in the difference of the two soft currents~\cite{CarneyIncoming86,ReySoft,ReyEdge}, leaving an overlap governed by incoming radiation. 
Expanding the soft-photon generator in electric vector spherical harmonics~\cite{ReySoft,ReyAngular} yields the first correction to $M=S_{\rm hard}^\dagger O S_{\rm hard}$,
\begin{equation}
 \delta M=\frac{e^2\log(\omega_+/\omega_-)}{8(2\pi)^3}
 \sum_{j\in\mathcal J,m}
 \left[f_{jm} M f_{jm}-\tfrac12\{f_{jm}^2,M\}\right],
 \label{eqn Y-31}
\end{equation}
where the angular kernel acquires minus half the squared displacement difference, the anticommutator gives $\delta1=0$, common elastic phases cancel, and the static source induces no directional singlet phase. 
This real logarithm depends on preparation, since initial direction-radiation correlations change the overlap.

Because the two cut indicators and tag commute with rotations and have $j>0$ entries $1,0,1$, $D_{\rm all}$ and $\Pr(\mathsf B)$ acquire $(1-D_{\rm F})L_{\mathcal J}$ and $L_{\mathcal J}$, canceling in $D_{\rm keep}$. 
Indeed, soft mixing with $j=0$ weight $p>0$ gives $D_{\rm all}=pD_{\rm F}+1-p$ and $\Pr(\mathsf B)=1-p$ under all-angle acceptance. 
Projecting each particle onto $j=0$ fails to commute with angular soft factors, precluding Eq.~\eqref{eqn Y-31}, and simultaneous removal of hard and soft cutoffs remains unjustified. 
Writing $L_j$ for the multiplet contributions to $L_{\mathcal J}$, the addition theorem gives the overlap $\exp[-\sum_j L_j(1-P_j(\bm n\cdot\bm n^\prime))]$ in terms of Legendre polynomials $P_j$, and projecting onto the lowest harmonic yields
\begin{equation}
 p=\frac12\int_{-1}^1 \exp\!\left[-\sum_{j\in\mathcal J}
 L_j(1-P_j(x))\right]\dd x,
 \label{eqn Y-32}
\end{equation}
which gives $p=(1-e^{-2L_1})/(2L_1)$ for the dipole and $p=1-L_{\mathcal J}+O(L_{\mathcal J}^2)$ in general, summing independent leading soft emissions at negligible band energy and remaining invariant under further subdivision of the traced band.

Collecting only the outgoing component removes this returning contribution for any photon energy. 
Consider the difference, normalized by all incident trials,
\begin{equation}
 D_+(h,E)=\Pr(\mathcal E_1^+>hE)-\Pr(\mathcal E_2^+>hE),\qquad
 1/2\le h<1,
 \label{eqn Y-33}
\end{equation}
where spherical propagation gives $D_h(E)$ with $D_{1/2}=D_{\rm F}$. 
Include one abelian transverse photon and its unitarity subtraction with complete finite multiplets, flavor-independent $k/E\in[a,b]\subset(0,1)$, time-integrated energy-diagonal response, and equal efficiencies for both signs, assuming a CP-symmetric static monopole and negligible higher-wave conversion at the core. 
Because two $j=0$ spinors carry no transverse multipole, one fermion leg must be an initially unoccupied higher wave, and positive photon energy $k$ requires annihilating a radial excitation of energy $\epsilon>k$, excluding vacuum pair creation. 
Working with free chiral fields on either side of the point boundary and full rotor scattering between them, incoming emission exhausts the sole incident fermion (giving minus weight), outgoing emission acts on the scattered state (giving orthogonal plus weight), and higher propagators preserve weight so no virtual connection bridges the two sides. 
Stationarity makes the virtual bilinear energy diagonal on either side, where occupations discard its phase while unitarity fixes the real loss, isolating the band without fixing other finite matching terms.

Let $\dd B$ denote incoming conversion and $\dd R_\sigma(k\mid\epsilon)$ outgoing conversion into higher waves of unchanged flavor and weight for sign $\sigma$, summed over polarizations and angular states. 
Each final wave and photon fix annihilated orbital energy, whose squared box matrix element gives the occupation. With outgoing measure $\dd n_{i\sigma}(\epsilon)$ and $w_1=1,w_2=-1$, emission and loss yield
\begin{equation}
 \delta_\perp D_+
 = - D_h \int\dd B - \sum_{i=1,2} w_i\sum_{\sigma=\pm}
 \int\dd R_\sigma(k\mid\epsilon)
 \left\langle \dd n_{i\sigma}(\epsilon)
 \mathbf1_{\{hE<\mathcal E_i\le hE+k\}}\right\rangle_E,
 \label{eqn Y-34}
\end{equation}
with hard expectations evaluated before emission for $k<\epsilon\le E$. 
Plus collection retains $\epsilon-k$ and loses only $k$, whereas orbital collection loses $\epsilon$, counting both components above $hE$ adds $\int\mathbf1_{\{E-k>hE\}}\dd B$. Vetoing $\mathsf B$ still leaves subthreshold minus fermions in the mean flavor-1 energy.

For regular point-monopole modes, the required bound on the transition kernel is uniform even at the soft end of the final fermion spectrum. 
To see this, set $p=\epsilon-k>0$, suppress constant angular factors, and strip $1/r$ from each fermion, so the radial integral for one photon multipole takes the form~\cite{Jackson9,SchwingerCE}
\begin{equation}
 \int_0^\infty\dd r\,e^{i\epsilon r} F_j^\dagger(pr)\,
 \bm\sigma\cdot\bm V_j^*(kr)\,\Omega_{\outb},
 \label{eqn Y-35}
\end{equation}
with angular contraction implicit. 
Unit-flux $F_j$ is bounded with indicial power $\sqrt{j(j+1)}$ at zero, while for phase space $k\dd k$ the regular Maxwell wave $\bm V_j$ built from the spherical Bessel function $j_j(x)$ or its curl divided by $k$ is bounded at zero and tangential $e^{\pm ix}/x+O(x^{-2})$ at infinity. 
Below $1/k$ the integral is $O(1/k)$, as it is for $1/k<r<1/p$ when $p<k$ by the positive indicial power. 
Beyond $\max(1/p,1/k)$, the sole stationary $1/r$ term has $\epsilon=p+k$ with parallel waves, whose tangential current vanishes by radial helicity. 
All other phases have wave number at least $2\min(p,k)$ in magnitude, giving $O(1/k)$ by parts, and relative corrections $O(1/(pr)+1/(kr))$ integrate absolutely to the same bound. 
Reversing directions gives the incoming estimate, so fixed multiplets contribute at most a constant times $e^2\dd k/k$, allowing the box to be removed for $\epsilon\ge aE$ at fixed $a$ and $b$ without controlling the infinite multipole sum.

At the fixed point, the amplitudes $1/2$ and $-1/2$ imply that exchanging flavors 1 and 2 and conjugating both preserves the packet up to phase, and energy projection commutes with this operation, so their joint count and energy marginals coincide after conjugation. 
Because CP preserves the monopole and reverses sign and direction, $\dd R_+=\dd R_-$ for this acceptance, canceling the second line of Eq.~\eqref{eqn Y-34}. 
At zero Coulomb coupling, the first correction~\eqref{eqn N-31} translates each flavor and commutes with every measured operator. 
Since the count above $aE$ is bounded by $1/a$ and $\sum_\ell(\omega_\ell/\Gamma)^2\le\rho^2=(E/\Gamma)^2$ bounds the relative product correction after translation uniformly in multiplicity, Appendix~\ref{app-H.1} bounds the band correction by $O(e^2\rho^2)$, excluding any radiative term linear in $e^2\rho$. 
Mixed Coulomb, two-photon, core, and detector terms at $e^4$ remain possible, and the bound need not hold as $a\downarrow0$ or for unlimited angular resolution.

Locating the minimum requires control of the energy dependence of the radiative correction. 
At $\rho=O(\lambda)$ with $\lambda=\eta e^2/(4\pi)$, the spherical signal is $O(\lambda^2)$, whereas the dipole contribution in Eq.~\eqref{eqn Y-29} can be $O(\lambda)$ when both components are counted. 
A constant shifts only the depth, while energy dependence can erase the minimum. 
To first soft order, the all-angle mean difference is $p\langle\mathcal E_1-\mathcal E_2\rangle_E+(1-p)E$, whose slope never vanishes for constant $p<1$. 
With a lower cutoff set by flight time and an upper cutoff proportional to $E$, even $\dd L_{\mathcal J}/\dd\log E=O(e^2)$, so inferring $E_0$ requires calibration.

For the moments in Eq.~\eqref{eqn W-27}, choose a compact interval of $r=E/E_0$ containing $r_h=K_1(h)/K_2(h)$ in its interior, and write $D_{\rm obs}(h,rE_0)=D_h(rE_0)+b_h+R_h(r)$ with constant $b_h$. 
If $\sup|R_h|\le\varepsilon\delta^2/4$, comparing at the observed minimum and $r_h$ via the uniform quadratic limit of Appendix~\ref{app-Q.4} gives $|r_{\rm obs}-r_h|^2\le[2\varepsilon+o(1)]/K_2(h)$ (bounding derivatives gives linear error), whereas Eq.~\eqref{eqn Y-22} at fixed frequency does not bound scan variation. 
For $c>1$, the difference operator $\mathcal D_cf(E)=f(cE)-f(E)$ annihilates constants, and its $n$th iterate removes any polynomial of degree below $n$ in $\log(E/\mu)$ while multiplying $E$ and $E^2$ by $(c-1)^n$ and $(c^2-1)^n$, respectively. 
The positive zero thus approaches $2r_h E_0/(1+c)^n$ in relative accuracy provided the continuous difference changes sign on a compact positive $r$ interval about the root, all shifted energies remain in range, and the residual differences are uniformly $o(\delta^2)$. 
The background must be established independently, because a linear term in $E$ survives and mimics interference, so its coefficient requires dynamical matching.


\section{The electric response of a smooth BPS core}
\label{app-V}

Here I derive the smooth-core phases controlling Appendix~\ref{app-Q.4}, while Appendices~\ref{app-W} and~\ref{app-X} match the radiative energy scan and include the returning fermion of Appendix~\ref{app-U.2}. 
For Eq.~\eqref{eqn W-24}, I use the BPS profile~\eqref{eqn X-2}, the classical electric energy, and the $N$ lowest fermion determinants, which removes the matching radius while leaving finite four-dimensional loop corrections undetermined. 
Writing $x=m_Wr$, $\epsilon=\nu-1/2$ with $\epsilon(1+\epsilon)=\lambda$, and $\Gamma=\eta/I=\lambda m_W$ for classical $I$, the scaling $E/\Gamma=O(\lambda)$ corresponds to $E/m_W=O(\lambda^2)$.

To extract the neutral phase in the static magnetic background, write the two amplitudes of a fermion of signed energy $p$ as $\psi_{\inb}=u+v$ and $\psi_{\outb}=v-u$, suppressing $e^{-ipt}$. 
With $w=K/r$ and $a=m_W/2$, Eq.~\eqref{eqn X-7} gives
\begin{equation}
 u'=wu-ipv,\quad v'=-wv-ipu,\qquad
 u''+\left[p^2+2a^2\operatorname{sech}^2(ar)\right]u=0,
 \label{eqn Z-2}
\end{equation}
for which a solution regular in the original spinor is
\begin{equation}
 u=a\tanh(ar)\cos(pr)+p\sin(pr),\qquad
 v=-i\left[a\coth(ar)\sin(pr)-p\cos(pr)\right].
 \label{eqn Z-3}
\end{equation}
Near the origin $u=O(r)$ and $v=O(r^2)$, while at infinity $e^{\mp ipr}$ carry coefficients $a+ip$ and $-a+ip$, giving $\mathcal R_F(p)=-(a-ip)/(a+ip)$ (whose overall sign cancels in currents). 
Uniformly for $-\omega<p<0$, one finds $\mathcal R_F(p+\omega)\mathcal R_F(p)^*=\exp[-4i\omega/m_W+O((\omega/m_W)^3)]$, so the neutral wave advances by $4/m_W$ relative to reflection at the origin and energy sharing affects only the phase, beginning at cubic order.

Now apply a static electric field across the region where the two components mix. 
In the rest frame, take $a_r=\vartheta_c=0$ and initially choose $\Omega=-ea_t$ of compact support, so that $B_r=0$ and $\Omega=\Omega_b$ at the boundary~\eqref{eqn X-14}. 
Rephasing both channels by $\psi_s=e^{i\beta(r)}\psi_s^{(0)}$ with $\beta^\prime=\Omega/2$ and $\beta(0)=0$ removes the potential in Eq.~\eqref{eqn X-7} while preserving regularity and mixing. 
Splitting the adjoint and field at $r\pm\ell/2$ multiplies their contraction by $e^{-i\ell\beta^\prime}$ to first order with a unit radial gauge link, while mixing preserves the Dirac singularities $\mp i/(2\pi\ell)$ at fixed $r>0$. 
Subtracting the zero-field contribution gives
\begin{equation}
 \delta n_{\inb}=-\frac{\Omega}{4\pi},\qquad
 \delta n_{\outb}=\frac{\Omega}{4\pi},\qquad
 \frac12\sum_{i=1}^N(\delta n_{\outb,i}-\delta n_{\inb,i})=\eta\Omega,
 \label{Z-6}
\end{equation}
so the number shifts cancel and the electric charges add. 
This fixed-profile vacuum polarization assumes the rotor electric Ward prescription and zero asymptotic chemical potential, while other modes may supply finite local counterterms in matching.

Varying Eq.~\eqref{eqn X-4} with this induced density gives the homogeneous equation inside a test shell. 
Writing $\Omega$ as a constant times $U(x)$ yields
\begin{equation}
 (x^2 U')'=\left(2\frac{x^2}{\sinh^2x}+\lambda\right)U,
 \qquad U(x)\underset{x\to0}{\propto}
 x^{(\sqrt{9+4\lambda}-1)/2},
 \label{eqn Z-7}
\end{equation}
where primes now denote $x$ derivatives and the small-$x$ exponent selects finite electric action in the truncated theory, reducing at $\lambda=0$ to the regular BPS solution $f=\coth x-1/x$. 
At positive coupling both $U$ and $U'$ stay positive for positive initial normalization, and at large $x$ one has $U=A x^\epsilon+C x^{-1-\epsilon}$ up to exponentially small terms. 
Since $Y=4\pi r^2\partial_r\Omega/e^2$, comparison with $F_0$ of Eq.~\eqref{eqn X-34} gives
\begin{equation}
 q=-C/A,\qquad d=\frac{1+\epsilon}{\epsilon}\frac{q}{m_W^{1+2\epsilon}},
 \qquad \chi_R=\frac{\eta R}{1+2\epsilon}
 \left(1+\frac{d}{R^{1+2\epsilon}}\right),
 \label{eqn Z-8}
\end{equation}
neglecting the same exponential tail for $m_WR\gg1$ (where the inner solution fixes a logarithmic derivative and a source at $R$ gives exterior decay). 
Regular origin data and exponentially convergent outer matching make $A$ and $C$ smooth near $\lambda=0$, so $q\to1$ and, at fixed $\Gamma$ and $R$, $\chi_R\to\eta(R+1/\Gamma)$.

Expanding $U=f+\lambda u_1+\cdots$ gives $x^2(fu_1^\prime-f^\prime u_1)=\int_0^x f(t)^2\dd t$, while $A=1+\lambda A_1+\cdots$ and $C=-1+\lambda C_1+\cdots$ give $u_1=A_1+\log x+(C_1+\log x)/x$ up to the exponential tail. 
Thus
\begin{equation}
 c=-A_1-C_1
 =\lim_{X\to\infty}\left[\int_0^X(\coth x-1/x)^2\dd x-X+2\log X\right]
 =2\log\pi-2\gamma_E-1,
 \label{eqn Z-10}
\end{equation}
and $q=1+\lambda c+O(\lambda^2)$. 
The last equality follows from $\coth^2x=1+\operatorname{csch}^2x$, $\coth x=1+2/(e^{2x}-1)$, and the small-$b$ expansion
\begin{equation}
 \int_b^\infty\frac{\dd t}{t(e^t-1)}
 =\frac1b+\tfrac12\log b+\tfrac12(\gamma_E-\log(2\pi))+O(b),
 \label{eqn Z-11}
\end{equation}
obtained by subtracting the two singular terms in the integral representation of $\Gamma_{\!E}(s)\zeta(s)$ near $s=0$. 
Substituting into Eq.~\eqref{eqn W-24} yields
\begin{equation}
 B=\frac{\pi(\lambda/2)^{1+2\epsilon}}{\Gamma_{\!E}(\nu)\Gamma_{\!E}(1+\nu)}
 \frac{1+\epsilon}{\epsilon}\,q
 =1+\lambda[2\log(2\pi\lambda)-1]+O(\lambda^2\log^2\lambda),
 \label{eqn Z-12}
\end{equation}
where the finite term is specific to the stated determinant and classical BPS inertia.

The smooth static monopole admits no zero-energy threshold state in any partial wave with $j\ge1$, as follows directly from the Weyl equation. 
In the hedgehog gauge of Eq.~\eqref{eqn X-5}, write $T^a=\tau^a/2$, $T_r=\widehat{\bm r}\cdot\bm T$, $\bm L=-i\bm r\times\nabla$, and $\bm J=\bm L+\bm T+\bm\sigma/2$. 
Multiplying the zero-energy equation by $\sigma_r$ gives, for $h=r\Psi$,
\begin{equation}
 \frac{\dd h}{\dd\log r}=(M_\infty-K D)h,\quad
 D=\bm\sigma\cdot\bm T-\sigma_rT_r,\quad
 M_\infty=1+\bm\sigma\cdot\bm L+D,
 \label{eqn Z-13}
\end{equation}
with $e A_i^a=-\varepsilon_{ija}\widehat r_j(1-K)/r$, the sign that gives the regular $\tanh(m_Wr/2)$ solution of the singlet equation. 
Because $1+\bm\sigma\cdot(\bm L+\bm T)$ squares to $\bm J^2+1/4$, commutes with $T_r$, and has anticommutator $2T_r$ with $\sigma_r$, one has $M_\infty^2=\bm J^2$ and $[M_\infty,T_r]=0$, while evaluating $D=(\sigma_1\tau_1+\sigma_2\tau_2)/2$ at the north pole gives $\|D\|=1$ at every angle. 
In the sector $j\ge1$, put $\kappa_j=\sqrt{j(j+1)}$ and $U_j=M_\infty/\kappa_j$, which is a Hermitian involution under the angular inner product. 
Since $0\le K\le1$,
\begin{equation}
 \frac{\dd}{\dd\log r}(h,U_jh)
 =2\kappa_j\|h\|^2-K(h,\{D,U_j\}h)
 \ \ge\ 2(\kappa_j-1)\|h\|^2.
 \label{eqn Z-14}
\end{equation}
Regularity forces this quadratic form to start at zero, whereas a pure $r^{-\kappa_j}$ tail would return it to zero, excluding higher-wave threshold states.

Coupling spin and orbit before isospin gives positive exponents $j$ and $j+1$ of $1+\bm\sigma\cdot\bm L$ at the origin, so the two regular solutions map invertibly to the growing coefficients at infinity. 
Across $m_W^{-1}\ll r\ll|p|^{-1}$, variation of constants against the exponential tail gives a finite zero-energy limit for the connection matrix in powers $(m_Wr)^{\pm\kappa_j}$. 
Because the abelian equations depend only on $|p|r$ with nonintegrally separated exponents, passing to $(|p|r)^{\pm\kappa_j}$ suppresses the decreasing coefficient relative to the growing one by $O((|p|/m_W)^{2\kappa_j})$, bounding static core corrections (including weight conversion at fixed $j$) without controlling virtual loop sums.

At nonzero real energy, the extra radial term has norm $|p|r$ and reduces the bound in Eq.~\eqref{eqn Z-14} to $2(\kappa_j-K-|p|r)\|h\|^2$, which stays positive up to $\Gamma r_b=\sqrt\lambda$ for $|p|\le E=O(\lambda\Gamma)$. 
The negative $U_j$ projection is therefore no larger than the positive one. 
Because regular and singular Bessel waves occupy opposite leading eigenspaces at $|p|r_b\ll1$, the relative singular amplitude is bounded by $(|p|r_b/2)^{2\kappa_j}/\Gamma_{\!E}(\kappa_j+1/2)^2$ up to polynomial factors in $j$ from the small-argument coefficients of $J_{\kappa_j-1/2}$ and $Y_{\kappa_j+1/2}$ with common square-root prefactor. 
The residual $K$ tail is exponentially small, while virtual corrections require local matching.

To estimate how sensitively the position of the minimum depends on the core, take $\omega=uE$ and $E/\Gamma=O(\lambda)$, where Eq.~\eqref{eqn W-2} gives charged half-phase $B(\omega/\Gamma)^{1+2\epsilon}$ to leading order. 
The neutral advance adds $2\omega/m_W$ to the relative half-phase, and regular inner corrections bring higher powers. 
Shifting the reflection radius by a core length costs $O(E/m_W)=O(\lambda^2)$ in phase and hence $O(\lambda^3)$ in the elastic minimum depth. 
Since $|u^{1+2\epsilon}-u|\le2\epsilon u|\log u|$ for $0<u\le1$, replacing $B$ and the exponent by unity introduces an error integrable against $\dd u/u$ and changes the cut difference by $o(\lambda^2)$, giving
\begin{equation}
 \frac{E_0}{\Gamma}\sim\frac{\pi\lambda}{2},\qquad
 \frac{E_{\min}(h)}{\Gamma}\sim
 \frac{\pi\lambda}{2}\frac{35}{20+8h}.
 \label{eqn Z-15}
\end{equation}
This limit assumes a fixed monopole with no additional soft localized level. 
Moving the matching sphere through the abelian region leaves $d$ unchanged, whereas imposing the classical electric boundary condition afresh at each sphere omits the integrated fermion density.

\section{Matching the energy dependence of the two cuts}
\label{app-W}

To resolve the two minima, set
\begin{equation}
 a_c=\frac{\pi\lambda}{2}=\frac{e^2}{8\pi},\quad
 E_c=a_c\Gamma,\quad z=E/E_c,\quad X=ER,\quad N=4,
 \label{eqn Z-16}
\end{equation}
choosing $R$ independently of $r_0$ and renormalizing $e$ at fixed $\mu$, where scheme changes shift $E_c$ by relative $o(1)$ and no slope zero is needed. 
Let $D_A(h,E)$ subtract flavor 2's probability of exceeding $hE$ from that of flavor 1 per incident trial, including both signs equally and omitting photons. 
Select $A=0$ for outgoing $j=0$ (projected covariantly by Eqs.~\eqref{eqn X-6} and~\eqref{eqn Y-1} before squaring), $A=+$ for the full plus field, or $A=\mathrm{all}$ for both components. 
Define the difference
\begin{equation}
 \mathcal V_A(h;z,z_a,X)=
 \frac{D_A(h,z E_c)-D_A(h,z_a E_c)}{a_c^2},
 \label{eqn Z-17}
\end{equation}
where subtracting at $z_a>0$ preserves minima and $R=X/E$ varies across the scan at fixed $X$, unlike Eq.~\eqref{eqn 7-6}, so every varying term of order $a_c^2$ or larger requires matching.

Equation~\eqref{eqn Y-22} sends $E_c$ below any fixed positive threshold, and infinite flight first exposes both the soft logarithm and the unbounded angular sum in Eq.~\eqref{eqn Y-29}. 
Even exactly collinear emission of a photon carrying a fraction $y$ of the fermion energy $\epsilon$ changes the fermion calorimeter reading by $y\epsilon$, so the massless limit requires control of collinear radiation~\cite{HannesdottirSchwartz87}. 
An orbital projection additionally tests coherence between different incoming directions, and summing over final photons cannot restore coherence lost to radiation that distinguishes these directions~\cite{CarneyIncoming86,ReySoft,ReyEdge,ReyAngular}. 
I therefore continue Eq.~\eqref{eqn X-1} into a specified apparatus and take Eq.~\eqref{eqn Z-17} at fixed $X$ before sending $X\to\infty$, so the apparatus recedes uniformly in wavelengths on compact positive $z$ intervals while still potentially affecting the combined signal.

To specify where the fermion can radiate, introduce a smooth, spherically symmetric Maxwell coefficient. 
In the abelian region, use the connection with the charge absorbed and write its curvature as $\overline{\mathcal F}+f$, keeping fixed magnetic flux in $\overline{\mathcal F}$ and setting $f=\dd\mathcal A$ for the fluctuating connection $\mathcal A$, and add to the Lagrangian
\begin{equation}
 -\frac{Z(r)-1}{4e^2}f_{\mu\nu}f^{\mu\nu},\qquad
 Z(r)=1/w(r/R),\quad 0<w\le1,
 \label{eqn Z-18}
\end{equation}
with $Z/e^2$ fixed at $\mu$ below the heavy threshold and static backgrounds held fixed without charged surface actions. 
Take $w(s)=1$ for $s\le1$ and $w(s)=c\,s^{-q}$ for $s\ge2$, with $q>8$ and $c>0$. 
In the source and detector regions the normalized photon coupling $e/\sqrt Z$ tends to zero while the magnetic angular operator stays intact, fixed flux kills the cross term on each sphere, and the divergent static background energy weighted by $Z$ is subtracted. 
This regulator modifies long-distance photon propagation relative to fixed-radius vacuum detection.

This apparatus continuation is extra input. 
Prepare one normalized lowest harmonic without transverse photons, let ideal transfer in the free asymptotic region measure any of the three energies with equal efficiencies for both signs, and sum over photons and unselected matter. 
The resulting probability is diagonal in total energy and admits wave packets as well as smoothed fractional cuts about $0<h<1$, with $X=ER$ and dimensionless acceptance held fixed while state normalization cancels constant field renormalization. 
For orbital detection, taking the asymptotic limit at finite angular resolution sends the radiative angular connection to zero as $Z^{-1/2}$ and restores the background projector up to gauge conjugation.

The soft and collinear limits probe different ranges of angular momentum. 
For $j\ge1$ the two transverse modes obey the source-free Maxwell equations~\cite{Jackson9,SchwingerCE}
\begin{equation}
 \left[-\partial_r^2+\frac{j(j+1)}{r^2}
             +\frac{a_\pm''}{a_\pm}\right]u_\pm=k^2u_\pm,
 \qquad a_+=\sqrt Z,\quad a_-=\frac1{\sqrt Z},
 \label{eqn Z-19}
\end{equation}
where varying the temporal-gauge magnetic potential $u_+\bm X_{jm}/(r\sqrt Z)$ with unit tangential harmonic yields the first equation, and duality $f\leftrightarrow Z{*}f$ gives the second with potential proportional to $(kZ)^{-1}\nabla\times(\sqrt Z\,u_-\bm X_{jm}/r)$ (omitting $e/\sqrt{2k}$). 
Each radial operator factors as $(\partial_r-a_\pm^\prime/a_\pm)^\dagger(\partial_r-a_\pm^\prime/a_\pm)$ plus the positive centrifugal term, excluding regular decaying zero modes, while the power tail admits outgoing waves for $k>0$.

Beyond $2R$ the Bessel indices obey $\nu_\pm^2=(j+\tfrac12)^2+\tfrac q2(\tfrac q2\mp1)$, and positivity forces a growing zero-energy component that suppresses the other coefficient at $2R$ by $O((kR)^{2\nu_\pm})$. 
At fixed $j$, unit-amplitude waves obey $|u_\pm|+r|u_\pm^\prime|=O((kr)^{1/2+\nu_\pm})$ on $2R<r<1/k$ (continuing inward with regular origin powers) while $u_\pm$ and $u_\pm^\prime/k$ stay bounded beyond $1/k$, so for flux-normalized fermions, up to angular factors,
\begin{equation}
 \int_0^\infty\frac{\dd r}{r\sqrt Z}
 \left(|u_+|+\frac{r|u_-'|+(1+j+q)|u_-|}{kr}\right)
 =O_j((kR)^{q/2}),
 \label{eqn Z-21}
\end{equation}
as follows by splitting at $2R$ and $1/k$ and using $1/2+\nu_+>q/2$ and $\nu_- - 1/2>q/2$. 
Thus the single-photon probability at the soft end is bounded by a constant times $e^2(kR)^q\dd k/k$, against which even the upper bound $E/k$ on the number of possible emitters is integrable. 
For $j\gg1+X$, the variation within $2R$ lies deep inside the centrifugal barrier, where uniform large-order Bessel bounds~\cite{DLMFBessel87} give exponential suppression for $kr<j/2$ and peak growth $O(j^{1/6})$ near $kr=j$, with the higher fermion of index $\sqrt{j(j+1)}\pm1/2$ obeying the same estimate. 
On $kr\ge j/2$ (and on $2R<r<j/(2k)$ by evanescence) the radial integral is $O(j^{1/3}(kR/j)^{q/2})$, norm bound controls the normalized angular factor with one radial leg, and the squares remain summable over $(2j+1)$ substates in either direction, removing the fixed photon band at first order.

After renormalization, higher fermions below $1/R$ vanish near the interaction with powers at least $\sqrt2$, while transverse modes obey the bounds just established. 
The monopole electrostatic kernel is proportional to $\int_{\max(r,r^\prime)}^\infty w(s/R)\dd s/s^2$, with positive centrifugal additions to the inverse in higher harmonics, so after static matching the finite-range expansion starts with a local dimension-two quadratic current interaction. 
Inclusive radial energy counting inserts $e^{it\omega}$ on one branch to leave the soft subtraction $e^{it\omega}-1$, whereas exclusive vacuum overlaps can vanish even at finite $R$.

To isolate the phase accumulated at large radii, hold the electric displacement fixed so Gauss's law replaces $\lambda/r^2$ by $\lambda w(r/R)/r^2$ in the equation for $Y$, while the derivative term in the flux Hamiltonian still comes from the fermions. 
For one frequency $\omega$, put $t=\omega r$ and describe the regular standing wave by a phase $\theta$ with $Y'/Y=\omega\cot(t+\theta)$ continued through its nodes, so that
\begin{equation}
 \frac{\dd\theta}{\dd t}
 =-\lambda\,w\big(t/(\omega R)\big)\frac{\sin^2(t+\theta)}{t^2}.
 \label{eqn Z-22}
\end{equation}
Subtracting the neutral phase gives, in the range of Eq.~\eqref{eqn Z-16},
\begin{equation}
 \theta_{\rm rel}(uE)
 =u E/\Gamma-\lambda F_w(uX)+o_X(\lambda),\ \
 F_w(y)=\int_0^\infty \frac{\sin^2 t}{t^2}w(t/y)\dd t,\ \
 0\le\frac{\pi}{2}-F_w(y)\le\frac{1}{y},
 \label{eqn Z-23}
\end{equation}
where the integral equals $\pi/2$ for $w=1$ and the upper bound retains only $t>y$ in the missing part. 
This is a propagation effect extending to $r\sim1/\omega$, which no short-range modification of the core can supply.

To verify this error term, start at $\Gamma r_b=\sqrt\lambda$, where Eqs.~\eqref{eqn W-24} and~\eqref{eqn Z-8} give $Y/Y^\prime=1/\Gamma+r_b+o(1/\Gamma)$ with relative static errors $O(\sqrt\lambda+\lambda|\log\lambda|)$. 
Regular frequency corrections vanish for $\omega r_b,\omega/\Gamma\to0$, so $\theta(t_b)=\omega/\Gamma+o(\omega/\Gamma)$ at $t_b=\omega r_b$. 
Replacing $\sin^2(t+\theta)$ by $\sin^2t$ on $(t_b,1)$ then costs at most a constant times
\begin{equation}
 \lambda\left[\frac{\omega}{\Gamma}(1+|\log t_b|)
              +\frac{(\omega/\Gamma)^2}{t_b}+\lambda\right].
              \label{eqn Z-24}
\end{equation}
Iterating with $\lambda/(\Gamma r_b)=\sqrt\lambda$ gives $|\theta(t)|\le C(\omega/\Gamma+\lambda t)$, while beyond unity the $1/t^2$ tail costs $O(\lambda^2)$ and below $t_b$ the omitted first-order term costs $\lambda t_b$. 
Splitting at $uX$ and using the decay of $w$ adds soft suppression at fixed $X$ (in particular $F_w(uX)\le uX\int_0^\infty w(s)\dd s$), controlling the insertion endpoint, and the $O(E/m_W)$ neutral phase stays subleading for any $\lambda\ll\Gamma r_b\ll1$.

For the electric calculation alone, $\Delta p=\sin^2\theta_{\rm rel}$, so inserting Eq.~\eqref{eqn Z-23} into the first variation of the threshold probability gives the quadratic form
\begin{equation}
 D_h^{\rm el}(z E_c)=a_c^2\int_0^1 W_h(u)
 \left[zu-\frac{2}{\pi}F_w(uX)\right]^2\dd u+o_X(a_c^2),
 \label{eqn Z-25}
\end{equation}
where the weight changes integrate to $O(a_c^2)$ against $\dd u/u$ at fixed $X$ and the bound after Eq.~\eqref{eqn W-4} suppresses two insertions. 
The energy difference involves $K_2$ of Eq.~\eqref{eqn W-27} with
\begin{equation}
 M_h(X)=\frac{2}{\pi}\int_0^1 uW_h(u) F_w(uX)\dd u,\qquad
 0\le K_1(h)-M_h(X)\le\frac{2K_0(h)}{\pi X},
 \label{eqn Z-26}
\end{equation}
whose linear term arises from interference between inertia and electric phases.

Near the minimum, $\rho^2$, $e^2\rho$, and $e^4$ are of the same order (with $\rho=E/\Gamma$), so a two-photon term $e^4\log(\Gamma/E)$ would move the minimum at leading order. 
Only spherical exchange supplies $e^2\rho$ between lowest harmonics, because higher instantaneous multipoles either create orthogonal states or contract on one leg into a diagonal phase by stationarity and the absence of a Coulomb cut. 
With modified Maxwell waves in Eq.~\eqref{eqn Y-34}, incoming loss multiplies $D_h=O(\rho^2)$, outgoing loss cancels by particle--hole symmetry at equal efficiencies, and flavor translations commute with occupations and cuts, leaving an $O(e^2\rho^2)$ transverse correction for the plus field at fixed $X$ for every such profile. 
Collecting both fields adds the rotor-independent return of Appendix~\ref{app-U.2}.

Two-loop terms at $\rho=0$ involve only $E$, $R$, and the subtraction scale in massless abelian theory on the fixed magnetic bundle, so we check line and bulk renormalization separately. 
For the line, the strip calculation of Appendix~\ref{app-J} gives $\Lambda_R^*=\mathbb Z^4\cup(\mathbb Z+\tfrac12)^4$, where neutrality requires $\sum_i a_i=0$. 
Subtracting $\mathbf1_4/2$ from half-integral weights yields integer sum $-2$ and hence $SU(4)$ center phase $-1$, excluding singlets, while neutral integer weights form the root lattice whose dimension-one vertices and three diagonal derivatives furnish the adjoint, and the singlet phase current is CP odd. 
At dimension two, combining level-one currents in the vacuum module produces the singlet current derivative, its normal-ordered square, and the $SU(4)$ stress tensor (equivalently, electric and flavor neutrality in Eq.~\eqref{eqn M-5} force $K=0$, $\nb\parallel\qb$, and $\vb=0$, leaving singlet descendants). 
The derivative integrates away, and the remaining terms delay charged and neutral waves so that relative $e^2$ corrections, even with logarithms, have zero linear interference in fixed-point energy probabilities. 
Higher fermions have dimension $1/2+\sqrt{j(j+1)}$, neither a single higher field nor a transverse field strength forms a rotational scalar with radial fields, and CP fixes the electric line charge at fixed magnetic charge (assuming a unique boundary vacuum without extra gapless core modes).

The massless neutral BPS Higgs has its static source already included in the background and, without Yukawa couplings, decouples from abelian-region doublets at renormalizable order. 
Varying the inertia inserts a dimension-one scalar times the dimension-two charge stress tensor, suppressing the amplitude by $E^2/(\Gamma v)$ with $v=m_W/e$, while coupling to the charge current is CP odd and scalar-only terms cancel from normalized matter probabilities. 
Heavy modes can renormalize $I$ and the background and induce $m_W$-suppressed operators, and holding Eq.~\eqref{eqn X-2} fixed does not require quantum protection of the classical BPS relation.

Turning to the bulk, for $u(r)=e^2w(r/R)$ the one-loop curvature-squared divergence shifts $1/u$ by a spatially constant logarithm, while the cross term with quantized background flux integrates to zero. 
Local normalization of the Hermitian kinetic term removes wavefunction counterterms with the Ward identity fixing the vertex, profile derivatives give no antisymmetric tensor at dimension two, any gradient times a current is removable by rephasing or forbidden by CP, and pure profile terms cancel in normalized probabilities~\cite{OsbornLocal87}. 
Counting fields in free asymptotic leads require no multiplicative renormalization, though interacting local currents may require matching. 
At fixed subtraction scale $\mu$, define $\mu\,\dd e^2/\dd\mu=b_{\rm em}e^4+\cdots$. 
Each Weyl loop contributes half a Dirac loop, with $\sum Q_i^2=8(1/2)^2=2$ in units of $e$, so locally the transverse polarization gives
\begin{equation}
 b_{\rm em}=\frac{\sum_{\rm Weyl}Q_i^2}{2\pi^2}
             \int_0^1 x(1-x)\dd x=\frac{1}{6\pi^2}.
             \label{eqn Z-27}
\end{equation}
For example, a unit-charge Dirac loop lowers the inverse squared charge by $(2\pi^2)^{-1}\int_0^1 x(1-x)\log(E^2/\mu^2)\dd x$, which fixes both the sign and the factor of two in passing from the logarithm of a squared momentum to the logarithm of an energy. 
At scale $E$ the fluctuation-action coefficient therefore satisfies
\begin{equation}
 \frac{1}{u_E(r)}=\frac{1}{e^2 w(r/R)}-b_{\rm em}\log(E/\mu)+\cdots,\qquad
 u_E=e^2 w+b_{\rm em}e^4 w^2\log(E/\mu)+\cdots,
 \label{eqn Z-28}
\end{equation}
where only the scale-dependent term of the local ultraviolet subtraction is written, since the full polarization at finite momentum is nonlocal.

Denote the order-$e^2$ term in $D_A$ at the infrared boundary by $e^2 B_{A,h}[w;X]$ and define its variation at fixed cut,
\begin{equation}
 B'_{A,h}[w;X]=\left.\partial_\tau B_{A,h}[w+\tau w^2;X]\right|_{\tau=0}.
 \label{eqn Z-29}
\end{equation}
Because in units of $1/E$ the projectors depend only on $h$ and the profile only on $X$, inserting Eq.~\eqref{eqn Z-28} into the $e^2$ term fixes the entire order-$e^4$ subtraction-scale dependence to $b_{\rm em}e^4 B^\prime_{A,h}\log(E/\mu)$. 
The renormalization group excludes a second logarithm of $E/\mu$ while permitting finite logarithms of $X$.

Use normalized external modes where $u_E$ vanishes, avoiding finite-radius charged insertions. 
At fixed $X$ soft transverse and higher-wave couplings vanish, leaving free charge currents below $1/R$ with irrelevant operators weighted by $k^{d-1}$ at dimension $d>1$, while disconnected vacuum diagrams cancel and the energy-counting phase difference is $O(k)$ against $\dd k/k$, requiring no further infrared scale. 
Choose a smooth $f\ge0$ of unit integral supported in $(h,h+\varepsilon)$ with $h+\varepsilon<1$, and weight a reading $x$ by $\int_0^x f(s)\dd s$ to form $\overline D_A=\int f(s)D_A(s,E)\dd s$, where identical responses in Eq.~\eqref{eqn Z-17} cancel constants before sharpening. 
These inclusive perturbative coefficients require no exclusive infinite-volume scattering state.

Combining these ingredients, the exact zero-Coulomb rotor fixes $\rho^2$, spherical exchange fixes $e^2\rho$, and hard $e^2$ corrections to dimension-two operators enter only as phases at first order. 
At $e^4$ without inertia insertions, two photons, virtual-photon pair production, and accompanying virtual diagrams contribute finite constants at fixed $X$, and the scale argument applies to their sum including charge renormalization. 
With a common matching scale for the core, the expansion through the required order is therefore
\begin{equation}
 \begin{split}
 D_A(h,zE_c)={}&e^2 B_{A,h}[w;X]+e^4 C_{A,h}[w;X]
       +b_{\rm em}e^4 B'_{A,h}[w;X]\log(zE_c/\mu)\\
 &+a_c^2\left[K_2(h) z^2-2M_h(X) z\right]+o_X(e^4),
 \end{split}
 \label{eqn Z-30}
\end{equation}
where $C_{A,h}$ absorbs finite constants including the squared zero-delay electric phase and changes of logarithmic reference, leaving the absolute two-loop probability undetermined. 
On compact positive $z$ intervals at fixed $X$, terms $e^2\rho^2$ and $e^4\rho$ times fixed powers of $\log\rho$ are $o(e^4)$, relative $e^2|\log e|$ shifts of $\Gamma$ in $E_c$ likewise disappear, and the possible $E/m_W=O(a_c^2)$ term was excluded by the phase argument above.

Average Eq.~\eqref{eqn Z-30} against $f$ before sharpening its coefficients, since a cut sharp at every coupling requires additional threshold control. 
For the signed flavor difference $\mu_{A,z}$ of energy-fraction laws, set $\nu_{A,z}=(\mu_{A,z}-\mu_{A,z_a})/a_c^2$. 
On a compact scan interval $J$, it suffices that
\begin{equation}
 \lim_{\varepsilon\downarrow0}\limsup_{e\to0}
 \sup_{z\in J}|\nu_{A,z}|([h,h+\varepsilon])=0,
\nonumber
\end{equation}
where the bars denote total variation, bounding the error made by replacing the indicator with the smooth response in the scaled scan. 
Local boundedness of the unperturbed beta density and finiteness of the one-photon probability alone do not establish this bound at order $e^4$.

Both selections of the outgoing field remain free of the fourth-order logarithm. 
For $A=+$ the cancellation holds for every $w$, and for $A=0$ replacing $hE+k$ by $hE+\epsilon$ in Eq.~\eqref{eqn Y-34} (since higher waves remove all $\epsilon$) preserves particle--hole symmetry and commutation with flavor translations, so $B_{A,h}=B^\prime_{A,h}=0$ for either selection. 
By Eq.~\eqref{eqn Z-17},
\begin{equation}
 \lim_{e\to0}\mathcal V_A(h;z,z_a,X)
 =K_2(h)(z^2-z_a^2)-2M_h(X)(z-z_a),\qquad A=0,+,
 \label{eqn Z-31}
\end{equation}
although the two selections may have different $C_{A,h}$. 
For either one, a uniform scaled error $\varepsilon$ on a compact positive interval containing $M_h/K_2$ in its interior confines all minimizers within $\sqrt{2\varepsilon/K_2}$ of that point by quadratic comparison without invoking threshold derivatives, yielding to leading order
\begin{equation}
 \lim_{X\to\infty}\lim_{e\to0}\frac{E_{\min,A}(h)}{E_c}
 =\frac{K_1(h)}{K_2(h)}=\frac{35}{20+8h},
 \qquad A=0,+.
 \label{eqn Z-32}
\end{equation}
The outer correction is bounded by $2K_0/(\pi X K_2)$ independently of core radius, and the limiting position ratio is $13/12$. 
Neither slope equality nor positivity of the minimum follows for the full detector, whereas Appendix~\ref{app-Q} establishes positivity in spherical symmetry.

At fixed resolution, replace $M_h(X)$ and $K_2(h)$ by their averages before taking the ratio. 
Equation~\eqref{eqn Z-26} gives $\overline M(X)\to\overline K_1$ uniformly for thresholds in compact subintervals of $[1/2,1)$, so Eq.~\eqref{eqn W-27} yields
\begin{equation}
 \frac{\overline K_1}{\overline K_2}
 =\frac{35}{20+8h_f},\qquad
 h_f=\frac{\int s f(s)K_1(s)\,\dd s}{\int f(s)K_1(s)\,\dd s}.
\nonumber
\end{equation}
Since $h<h_f<h+\varepsilon$, sharpening last throughout the radiative calculation recovers Eq.~\eqref{eqn Z-32}, and the same factor controls the positive second-difference zero of Section~\ref{sec-7} (Appendix~\ref{app-Q.4} treats sharp cuts directly in spherical symmetry). 
One can also retain a finite resolution by choosing the first threshold distribution $f_1$ just above $1/2$, setting $s'=3/4+(13/12)(s-1/2)$ with $s'<1$, and normalizing $f_2$ so that $f_2(s')K_1(s')\,\dd s'$ is proportional to $f_1(s)K_1(s)\,\dd s$. 
Then $20+8h_{f_2}=(13/12)(20+8h_{f_1})$, so the two positions individually shift while their ratio remains $13/12$ in the ordered limit.

\section{Collecting the returning fermion}
\label{app-X}

Evaluating the return probability requires summing over photon angular momenta. 
With $w$ the outer profile of Eq.~\eqref{eqn Z-18}, put $w_\tau=w+\tau w^2$ and set $W=\sqrt{w_\tau}$ for small $\tau$ (possibly one-sided from below) so that all angular estimates include one $\tau$ derivative. 
In the channel where the fermion returns in the minus component, write $k$ for the photon energy, $\xi=k/E$, $p=E-k$, and $b_j=\sqrt{j(j+1)}$, where the cut $0<\xi<1-h$ ($1/2\le h<1$) implies $p\ge k$. 
Define
\begin{equation}
 a_j=\frac{b_j^2 E}{2kp},\qquad
 \mathcal W(s)=\int_0^\infty [-W'(y)] e^{is/y}\dd y,
 \label{eqn Z-33}
\end{equation}
so that $|\mathcal W(0)|^2=1+\tau$, while changing variables to $1/y$ gives $\mathcal W(s)=O((1+s)^{-2})$ at large $s$ and $\mathcal W(s)=\mathcal W(0)+O(s)$ near the origin. 
The large-$j$ differential return probability at first radiative order is
\begin{equation}
 \frac{\dd P_j}{\dd k}
 =\frac{e^2}{16\pi^2 k}\frac{2j+1}{b_j^2}
 \left[\frac{1+(1-\xi)^2}{2}
 \left|\mathcal W\!\left(\frac{a_j}{R}\right)\right|^2
 +O\!\left(\frac1j\left(1+\frac{a_j}{R}\right)^{-2}\right)\right],
 \label{eqn Z-34}
\end{equation}
whose coefficient agrees with Eq.~\eqref{eqn Y-29} as $\xi\to0$, $kR\to\infty$, and $\tau=0$, though the angular sum requires more care than the limit at fixed multipole.

In the basis of Eq.~\eqref{eqn Y-27}, the electric Maxwell mode has radial part $b_j W F/(kr)^2$ and tangential part $W[\partial_r F-(\partial_r\log W)F]/(k^2r)$, where $W=W(r/R)$ and $F$ is the electric radial wave normalized to unit asymptotic sine amplitude. 
The magnetic mode is purely tangential with amplitude $W F/(kr)$ and its corresponding magnetic radial wave. 
In either radial equation, the extra potential $U''/U$ (with $U=W$ or $1/W$) and its logarithmic radial derivatives are $O(r^{-2})$, including after differentiation in $\tau$. 
The unit-flux inward higher fermion wave begins with $\sqrt{4\pi}Y_{jm}^*\Omega_{\inb}$ up to phase, and the angular Dirac operator generates the opposite spin proportional to $\bm\sigma\cdot\nabla Y_{jm}^*\Omega_{\inb}/b_j$. 
Across the radial eigenvalue gap $2p$, this yields relative ket amplitude $ib_j/(2pr)$ for $pr\gg b_j$ (opposite in the bra), so the tangential electric term adds $k/(2p)$ times the radial electric amplitude and the magnetic amplitude has relative magnitude $k/(2p)$.

Only the phase in which both bra waves compensate the incident $e^{-iEr}$ can vary slowly, leaving a net phase $a_j/r$ (up to a constant) to leading order at large $kr/b_j$. 
The radial electric term contains the integral
\begin{equation}
 \frac{b_j}{2k^2}\int_0^\infty
 W(r/R)e^{ia_j/r}\frac{\dd r}{r^2}
 =\frac{i p}{b_j k E}\,\mathcal W(a_j/R),
 \label{eqn Z-35}
\end{equation}
where regulating the lower endpoint by $a_j\to a_j+i0^+$ gives electric and magnetic magnitudes proportional to $(1-\xi/2,\xi/2)$ after spin projection. 
For the normalized opposite harmonic $\sqrt{4\pi}(\bm\sigma\cdot\nabla Y_{jm}^*)\Omega_{\inb}/b_j$, the identity $\int_{S^2}\dd Y_{jm}^*\wedge\dd Y_{jm}=0$ implies that angular contraction contributes $1/\sqrt{4\pi}$, and combining $4\pi$ from plane waves with the phase space of Eq.~\eqref{eqn Y-29} yields Eq.~\eqref{eqn Z-34}.

One must check the radial turning points before inserting this integral into the angular sum. 
Setting $u=kr/b_j$, on any compact positive interval of $u$ the derivative matrix of the tensor product of the first-order photon and fermion radial systems, including the incident-wave phase, has leading eigenvalues
\begin{equation}
 b_j\left[-i E/k\ \pm i\sqrt{(p/k)^2-u^{-2}}\,
                  \pm i\sqrt{1-u^{-2}}\right],
                  \label{eqn Z-36}
\end{equation}
none of which vanish even at turning points. 
For real radial momenta the mismatch in units of $b_j$ is at least $1/(2u^2)$, so the scaled inverse stays uniformly bounded (including as $p/k\to\infty$ after eliminating the fast $2p/k$ branch), and integrating by parts with this inverse gains a factor $1/b_j$ per step without diagonalization. 
Polynomial turning-point growth therefore permits arbitrary suppression on smooth compact support. 
For small $kR$, the bound $W(r/R)\le C[1+(b_j/u)^2](1+a_j/R)^{-2}$ allows two extra integrations by parts to absorb $b_j^2$, while evanescent photon decay $(Cu)^{c_1b_j}$ ($c_1>0$) absorbs inverse powers of small $u$ and the potential $U^{\prime\prime}/U$ remains subleading.

At large $u$, adopt the exact leading slow phase as the radial variable,
\begin{equation}
 t=b_j\int_u^\infty\left[E/k-\sqrt{(p/k)^2-v^{-2}}
                                     -\sqrt{1-v^{-2}}\right]\dd v
   =\frac{a_j}{r}\left[1+O(u^{-2})\right],
   \label{eqn Z-37}
\end{equation}
since the remaining phases have derivatives bounded away from zero in units of $b_j$. 
For the slow phase, the radial expansion and change of variable leave errors bounded by $O((1+t)/b_j)$ in units of the leading radial integrand, and these bounds persist after a fixed number of logarithmic $t$ derivatives upon expanding the separated radial waves at large $u$. 
Using $|(y\partial_y)^nW|\le C_n(1+y)^{-2}$ for the envelope, integrating by parts $n$ times against $e^{it}$ on each smooth interval $T<t<2T$ ($T>1$) bounds the error, apart from the leading prefactor, by
\begin{equation}
 C_n b_j^{-1}T(1+T)^{1-n}(1+a_j/(RT))^{-2}.
 \label{eqn Z-38}
\end{equation}
Summing over intervals gives $O(b_j^{-1}(1+a_j/R)^{-2})$ in amplitude, and the same smooth-cutoff argument extends the tail of the leading integral. 
Differentiating with respect to $\tau$ changes the leading envelope, while the $\tau$ derivative of the extra Maxwell potential remains subleading in $1/b_j$, establishing the summable differentiated remainder in Eq.~\eqref{eqn Z-34}.

Consequently, the angular sum cuts off smoothly at $j$ of order $\sqrt{kR(1-\xi)}$, giving for $x=kR$
\begin{equation}
 \sum_{j\ge1}\frac{2j+1}{b_j^2}
 \left|\mathcal W\!\left(\frac{b_j^2}{2x(1-\xi)}\right)\right|^2
 =\begin{cases}
 (1+\tau)\log x+O(1), & x\gg1,\\
 O(x^2), & x\ll1 .
 \end{cases}
 \label{eqn Z-39}
\end{equation}
Because $2j+1$ is the derivative of $b_j^2$, subtracting $(1+\tau)\mathbf1_{\{s<1\}}$ from $|\mathcal W(s)|^2$ leaves an integrable difference against $\dd s/s$, and the same argument holds after one $\tau$ derivative. 
For the finitely many low multiplets at $x\gg1$, Eq.~\eqref{eqn Y-27} and the radial integral give a bounded contribution, whereas at $x\ll1$ the soft bound above yields an integrable contribution (also after one $\tau$ derivative, since the tail indices are unchanged and the growing zero-energy coefficient stays nonzero). 
Defining $B_h[w_\tau;X]$ as the coefficient of $e^2$ in this return probability with $X=ER$, integrating over photon energy gives
\begin{equation}
 B_h[w_\tau;X]=\frac{1+\tau}{32\pi^2}\log^2 X+O(\log X),
 \qquad
 \left.\partial_\tau B_h[w_\tau;X]\right|_0
 =\frac{\log^2 X}{32\pi^2}+O(\log X).
 \label{eqn Z-40}
\end{equation}
Integrating the angular logarithm against $\dd k/k$ over $1<kR<(1-h)X$ produces a cut-independent double logarithm, while replacing $[1+(1-\xi)^2]/2$ by unity shifts only the single logarithm. 
Even a soft photon can prevent charging.

Even a single returning partial wave exhibits this logarithmic running. 
If the detector accepts all plus modes together with just one complete minus multiplet $j\ge1$, the extra order-$e^2$ probability comes from that photon multiplet alone, with coefficient
\begin{equation}
 B_h^{(j)}[w_\tau;X]
 =\frac{1+\tau}{16\pi^2}\frac{2j+1}{j(j+1)}\log X+O_j(1)
 \qquad (X=ER\to\infty).
 \label{eqn Z-41}
\end{equation}
Indeed, for $kR\gg1$ and $k/E\ll1$ at fixed $j$, the incoming current is radial to leading order, and with $v=kr$ and $j_j$ the spherical Bessel function, the electric radial integral is proportional to
\begin{equation}
 b_j\int_0^\infty e^{-iv}j_j(v)\frac{\dd v}{v}
 =\frac{i^{-j}}{b_j},
 \label{eqn Z-42}
\end{equation}
as follows from the Legendre representation of $j_j$ upon integrating $P_j(x)\log(1-x)$ by parts via the Legendre equation. 
Both the $r>R$ contribution and the inner photon mode correction are $O_j((kR)^{-1})$, the latter because the potential change integrates to $O(1/R)$. 
For the incoming fermion correction and tangential term, using regular Bessel bounds below $1/E$, integrating $1/(pr)$ up to $1/k$, and integrating the fast outgoing phase by parts yields $O_j((k/E)[1+\log(E/k)])$. 
All errors integrate against $\dd k/k$ for $kR>1$ even after one $\tau$ derivative (the lower interval was bounded above), and the dipole alone contributes $+\lambda^2\log X/4+O(\lambda^2)$ to the $\log E$ derivative, so even one accepted multiplet can erase the dip at large fixed $X$.

When both components are counted, the minus return of Eq.~\eqref{eqn Z-40} passes only flavor 1 for $k<(1-h)E$ and neither otherwise, while radial loss multiplies zero at the fixed point and outgoing losses cancel, giving $B_{\mathrm{all},h}=B_h$ in Eq.~\eqref{eqn Z-30}. 
Its leading effect is constant at fixed $X$, and at the next order
\begin{equation}
 \begin{aligned}
 H_h(X)&=64\pi^2 b_{\rm em} B'_h[w;X]
       =\frac{\log^2 X}{3\pi^2}+O(\log X),\\
 \lim_{e\to0}\mathcal V_{\rm all}(h;z,z_a,X)
 &=K_2(h)(z^2-z_a^2)-2M_h(X)(z-z_a)+H_h(X)\log(z/z_a),
 \end{aligned}
 \label{eqn Z-43}
\end{equation}
where the factor $64\pi^2=e^4/a_c^2$ converts charge running into a positive slope. 
Differentiating with respect to $\log z$ gives
\begin{equation}
 2K_2(h)\left(z-\frac{M_h(X)}{2K_2(h)}\right)^2+
 H_h(X)-\frac{M_h(X)^2}{2K_2(h)} .
 \label{eqn Z-44}
\end{equation}
For $0<H_h<M_h^2/(2K_2)$, the stationary points $z_\pm=(M_h\pm\sqrt{M_h^2-2K_2H_h})/(2K_2)$ form a minimum $(+)$ and maximum $(-)$ that merge at equality. 
At large $X$, both limiting curves increase strictly on compact positive intervals, losing their interior minima and the ratio (apparatus-dependent single logarithms and constants in $B_h^\prime$ preclude a universal transition distance, so one must keep $e^2\log^2 X$ small before increasing $X$).

If the components are resolved, set $P_{-,h}=\Pr(\mathcal E_1^->hE)$. 
Energy positivity gives $D_{\rm all}-P_{-,h}=(1-P_{-,h})D_{{\rm keep},h}$ conditional on the complement as in Eq.~\eqref{eqn Y-30}. 
Because return bypasses the rotor, $P_{-,h}=e^2B_h$ to first order for every profile with the same $e^4$ logarithm as Eq.~\eqref{eqn Z-30}, so subtraction or conditioning recovers Eq.~\eqref{eqn Z-31} without vetoing or assigning photons. 
One can still test the ratio without identifying the returning component by taking the second difference $\mathcal L_cD(E)=D(c^2E)-2D(cE)+D(E)$ at fixed $X$ and $c>1$, which cancels constants and $\log E$ as in Appendix~\ref{app-U.2}. 
By Eq.~\eqref{eqn Z-43},
\begin{equation}
 \lim_{e\to0}\frac{\mathcal L_c D_{\rm all}(h,zE_c)}{a_c^2}
 = (c-1)^2 z\big[(1+c)^2K_2(h) z-2M_h(X)\big],
 \label{eqn Z-48}
\end{equation}
whose positive zero $2M_h(X)/[(1+c)^2K_2(h)]$ yields the limiting ratio $13/12$ for the two sign changes as $X$ grows without requiring raw minima, although an unmatched term linear in $E$ would shift them despite logarithmic subtraction.

Finally, hold the launch radius $R$ fixed as $E$ varies, so that $X=ER$ varies as well. 
In homogeneous vacuum without incident photons, condition on coherent transfer of a lowest-harmonic flavor-1 fermion from a stationary donor between $R$ and $2R$, using $e^{-iEr}W_{\rm in}(r/R)$ (after stripping $1/r$) with $W_{\rm in}$ decreasing smoothly from unity to zero across the launch shell. 
The chiral source is proportional to $R^{-1}W_{\rm in}^\prime(r/R)e^{-iEr}$, coupled through the incoming counterpart of Eq.~\eqref{eqn Y-1} at weak transfer with one filled orbital and a common empty final state (resolving the launch position would change the coherence). 
The infinitely heavy donor leaves a static compensating charge without transverse emission, and using a common spherical shell lets us include its Gauss-law work in $E$ after donor renormalization. 
Residual $e^2/R$ potentials are relatively $O(e^2/X)$ without logarithmic enhancement, so choosing $R\ll\mathcal T\ll R/e^2$ resolves $1/R$ with negligible residual phase, whereas a moving donor requires separate transverse matching.

In Eq.~\eqref{eqn Z-34}, $W_{\rm in}$ now weights the fermion, while free photons have $F=kr j_j(kr)$ with spherical Bessel $j_j$ and no extra potential or envelope derivative in the polarization. 
Smoothness preserves integration by parts (a jump would add a surface term), and at $kR\ll1$ the free waves bound the angular sum by $O((kR)^2)$, leaving the $\tau=0$ double logarithm unchanged. 
The order-$e^2$ minus return coefficient is therefore
\begin{equation}
 B_h^{\rm in}(X)=\frac{\log^2 X}{32\pi^2}+c_h\log X+o(\log X),
 \label{eqn Z-49}
\end{equation}
as seen by subtracting $[1+(1-\xi)^2]\log x/2$ on $1<x<(1-h)X$ from the angular sum. 
The bounded remainder converges as $x\to\infty$ and $\xi\to0$ upon comparing the sum with the integral after unit-step subtraction and using Eq.~\eqref{eqn Y-27} for summable corrections from relative $1/j$ errors. 
Passing to the limit under the integral for $x=X^v$ ($0<v<1$) then makes $c_h$ constant for a fixed launch profile and cut.

Hold the launch radius $R$ fixed within each scan while increasing $RE_c$ as a positive power of $1/\lambda$ between scans, and collect both components and signs over all angles at finite $R_D\gg R$, tracing over radiation. 
A narrow energy packet and $R_D/R$ growing as another positive power suppress transit and resolution errors, while static angular deflections preserve the full sum. 
For fixed $0<z_1<z_2$, the entrance contribution changes by
\begin{equation}
 e^2\left[B_h^{\rm in}(z_2 RE_c)-B_h^{\rm in}(z_1 RE_c)\right]
 =\frac{e^2}{16\pi^2}\log(RE_c)\log(z_2/z_1)
   +o(e^2\log(RE_c)),
   \label{eqn Z-50}
\end{equation}
where the unitarity subtraction multiplies zero at the fixed point, Eq.~\eqref{eqn Y-34} cancels outgoing loss, and no further soft or collinear entrance singularity occurs at order $e^2$ in this transverse vacuum. 
With logarithms at most $O(|\log\lambda|)$, higher orders and the spherical signal are subleading, so dividing the subtracted combined signal by $e^2\log(RE_c)$ gives a strictly increasing limit. 
Uniform convergence rules out interior limiting minima on any fixed compact interval about either dip (while permitting oscillations on shrinking scales) under the stated scaling of $R$ and $R_D$, whereas selecting the plus component removes this positive contribution.

At fixed coupling, the limit $R\to\infty$ is collinearly singular even at fixed, sufficiently small positive photon energy because the angular sum~\eqref{eqn Y-29} grows logarithmically, reflecting a related obstruction in constructing asymptotic states of massless charged particles~\cite{PrabhuMassless87}. 
For an incoming spherical wave, radiation distinguishes different momentum directions, so summing over final photons leaves their overlap in the incoming density matrix~\cite{CarneyIncoming86,ReySoft,ReyHorizon}. 
The probability of reaching the monopole in the lowest partial wave therefore depends on how the charged beam and its radiation were prepared.

\section{Gapped charge sectors and bulk relevance}
\label{app-Y}

The twist of the massless theory (Section~\ref{sec-2}) leaves a string in the example of Section~\ref{sec-8}, whereas a different twist carries the same charges at finite energy. 
Appendix~\ref{app-Z} isolates the associated light kink and shows why its reflection leaves the rotor charge unchanged.

\subsection{Which twists connect vacua?}

Pin a maximal primitive set of commuting bulk interactions~\cite{HaldaneNull,TongSMG} (for related boundary potentials see Ref.~\cite{Yegulalp1995}),
\begin{equation}
 H_{\rm gap}=-\sum_\ell u_\ell
 \cos(a_\ell\cdot\phib^{\inb}+b_\ell\cdot\phib^{\outb}),\qquad
 a_\ell,b_\ell\in\mathbb Z^N,
 \label{eqn U-1}
\end{equation}
and form the rank-$N$ matrix $(A\mid B)$ from the rows $(a_\ell,b_\ell)$. 
Mutual commutativity, electric neutrality, and $U(1)_H$ invariance require
\begin{equation}
 AA^{\mathsf T}=BB^{\mathsf T},\qquad Aq=Bq,\qquad(A+B)t=0.
 \label{eqn U-7}
\end{equation}
An incoming shift $2\pi v$ and outgoing shift $2\pi\nu$ change the arguments by $2\pi(Av+B\nu)$, so for integral $v$ a rigid displacement costs energy per length $\mathcal T(\nu)=\sum_\ell u_\ell[1-\cos(2\pi b_\ell\cdot\nu)]$. 
Relaxation modifies the tension, but zero tension requires vacuum endpoints, so invertible $B$ gives
\begin{equation}
 \mathcal D_G=B^{-1}\mathbb Z^N,\qquad
 \nu=n+fq\in\mathcal D_G\ \Longleftrightarrow\ fc_G\in\mathbb Z,
 \quad c_G=\gcd\{q\cdot b_\ell\}.
 \label{eqn U-9}
\end{equation}
For integral $n$, this greatest common divisor tests only the common rotor twists of Appendix~\ref{app-J}, bilinear masses confine fractional common twists for primitive $q$~\cite{KhozeMassive}, and reducing $B$ to integer diagonal form determines all sectors modulo $\mathbb Z^N$.

Turning four outgoing flavors by half a period cancels the signs in any quartic containing two of them. 
For sixteen unit-charge channels, take four copies of
\begin{equation}
 A=\begin{pmatrix}1&1&0&0\\1&0&1&0\\1&0&0&1\\0&1&1&0\end{pmatrix},\qquad
 B=\begin{pmatrix}0&0&1&1\\0&1&0&1\\0&1&1&0\\1&0&0&1\end{pmatrix},
 \label{eqn U-10}
\end{equation}
which preserve parity and satisfy
\begin{equation}
 AA^{\mathsf T}=BB^{\mathsf T},\qquad
 A+B=\mathbf1_4\mathbf1_4^{\mathsf T},\qquad A+BR_4=0,
 \quad R_4=1-\tfrac12\mathbf1_4\mathbf1_4^{\mathsf T},
 \label{eqn U-11}
\end{equation}
so the arguments in one block read $AX$ with $X=\phib^{\inb}-R_4\phib^{\outb}$. 
Assign flavor charges
\begin{equation}
 t=(1,1,1,-3\mid1,1,1,-3\mid1,1,1,-3\mid5,1,-3,-3),
 \label{eqn U-3}
\end{equation}
whose block sums vanish and whose cubic sums are $(-24,-24,-24,72)$, giving $\sum_i t_i=10-15+5=0$ and $\sum_i t_i^3=10-135+125=0$, while even doublet multiplicity removes the mod-two anomaly and all electrically neutral incoming--outgoing bilinears carry $t_i+t_j\ne0$. 
Reducing $(A\mid B)$ to integer diagonal form yields $(1,1,1,1)$, establishing primitivity, while $B$ reduces to $(1,1,1,2)$ and thus gives $B^{-1}\mathbb Z^4=\mathbb Z^4+\tfrac12\mathbb Z\mathbf1_4$. 
With $s_B$ the indicator of block $B$,
\begin{equation}
 \mathcal D_G=\mathbb Z^{16}+\sum_{B=1}^4\tfrac12\mathbb Zs_B,
 \qquad \mathcal D_G/\mathbb Z^{16}\simeq(\mathbb Z_2)^4,
 \qquad \boldsymbol\nu_i=e_i-\tfrac12s_B\quad(i\in B).
 \label{eqn U-2}
\end{equation}
Because each row of $B$ has two unit entries, $BR_{16}e_i$ equals $-1/4$ modulo one in every entry for $R_{16}e_i=e_i-q/8$, whereas $B\boldsymbol\nu_i$ is integral. 
The difference $\boldsymbol\nu_i-R_{16}e_i=q/8-s_B/2$ is orthogonal to both $q$ and $t$, giving $Q_{\rm out}=q\cdot\boldsymbol\nu_i/2=-1/2$ and $H_{\rm out}=t\cdot\boldsymbol\nu_i=t_i$.

A common half turn also joins minima ($Bq/2=\mathbf1_{16}$), yet $2f\in\mathbb Z$ and $t\cdot n=t_i$ imply $\sum_jn_j=1\bmod4$ because each $t_j=1\bmod4$, forcing $Q_{\rm out}=1/2\bmod2$ and hence an odd localized charge change at fixed polarization. 
More generally, after all outgoing packets cross a surface enclosing the core, conservation of electric charge and flavor charge $H_a$ gives
\begin{equation}
 \Delta Q_{\loc}=\sum_{\inb}Q_a-\sum_{\outb}Q_a,\qquad
 \Delta H_{\loc}=\sum_{\inb}H_a-\sum_{\outb}H_a,
 \label{eqn U-6}
\end{equation}
including bound states and stationary polarization inside the surface and every radiated massive excitation outside, whose spectrum determines the open channels~\cite{Brennan,HookRistow,KhozeMassive}. 
To compare with the restricted family $\nu=n+fq$, let $H\subset q^\perp$ be the preserved flavor subspace and define
\begin{equation}
 \Lambda_H=H^\perp\cap\mathbb Z^N,\qquad
 g_H=\gcd(q\cdot\Lambda_H),\qquad
 g_H'=\frac{g_H}{\gcd(g_H,2)}.
 \label{eqn U-24}
\end{equation}
For localized sectors separated by integer charge at fixed $H$ charge and polarization, flavor conservation permits $\nu=v+x+fq$ with $x\in\Lambda_H$, and electric conservation gives
\begin{equation}
 \Delta n_{\rm loc}=-q\cdot v-\tfrac12q\cdot x-\tfrac12fQ^2.
 \label{eqn U-25}
\end{equation}
Compactness requires $j=fQ^2/2\in\mathbb Z$, the gap forces $j$ to be a multiple of $Q^2/\gcd(Q^2,2c_G)$, and integer $\Delta n_{\rm loc}$ makes $q\cdot x$ even so that $q\cdot x/2\in g_H'\mathbb Z$. 
Therefore,
\begin{equation}
 \Delta n_{\rm loc}\equiv-q\cdot v\pmod{m_H},\qquad
 m_H=\gcd\left(g_H',\frac{Q^2}{\gcd(Q^2,2c_G)}\right).
 \label{eqn U-26}
\end{equation}
Here $q\cdot\Lambda_H\subset4\mathbb Z$, and a neutral combination of $(-3,1)$ has entry sum four, giving $g_H=4$ and $g_H^\prime=m_H=2$ for $c_G=2$, so the block defect evades this common-twist restriction.

The multiplicity at the boundary depends on how the four blocks join. 
The relative matrix of $R_G=\diag(R_4,R_4,R_4,R_4)$ and $R_{16}=1-qq^{\mathsf T}/8$ has three $-1$ directions between blocks (half-integer modes) and thirteen $+1$ directions (twelve internal integer modes and the compact charged mode). 
The boundary multiplicity~\cite{SmithTong} is
\begin{equation}
 G(R,R')=\frac{\sqrt{\Vol\Lambda[R]\,\Vol\Lambda[R']}}
 {\Vol\Lambda[R,R']}\sqrt{\det{}'(1-R^{\mathsf T}R')},
 \label{eqn U-27}
\end{equation}
where $\Lambda[R]=\{n\in\mathbb Z^{16}:Rn\in\mathbb Z^{16}\}$ and $\Lambda[R,R']=\{n\in\mathbb Z^{16}:Rn=R'n\in\mathbb Z^{16}\}$. 
Here $\Vol\Lambda[R_{16}]=8$, $\Vol\Lambda[R_G]=16$, and $\det{}'(1-R_{16}^{\mathsf T}R_G)=8$, while the common lattice has equal even block sums (equality gives covolume sixteen and evenness adds index two), yielding $\Vol\Lambda[R_{16},R_G]=32$ and $G(R_{16},R_G)=\sqrt{8\cdot16}\sqrt8/32=1$. 
This holds at generic boundary phases, whereas special phases can add zero-mode degeneracies through the shifted momentum lattice, with the half-integer bosons contributing boundary-changing weight $3/16$ and the charge sector supplying the remaining zero-mode contribution.

\subsection{Relevance and competing bulk vertices}

The quartics have $|a_\ell|^2=|b_\ell|^2=2$ at the free point. 
To vary their dimensions, introduce on each block ($s\ge0$)
\begin{equation}
 \begin{aligned}
 K_4&=\diag(1_4,-1_4),\qquad
 H_4=\begin{pmatrix}0&R_4\\ R_4&0\end{pmatrix},\\
 V_4(s)&=v e^{-2sH_4}
 =v\begin{pmatrix}
 \cosh(2s)1_4&-\sinh(2s)R_4\\
 -\sinh(2s)R_4&\cosh(2s)1_4
 \end{pmatrix}.
 \end{aligned}
 \label{eqn U-14}
\end{equation}
Because $H_4^2=1_8$ and $K_4H_4+H_4K_4=0$, the $K_4$-preserving boost $\Phi=e^{sH_4}\Phi'$ diagonalizes the positive quadratic form, changing only derivative interactions while preserving electric and flavor shifts. 
For an integer vertex $l=(a,b)^T$ across the four blocks, write $l_\pm=(1\pm H)l/2$ with $H=\bigoplus_{B=1}^4H_4$ in block-ordered coordinates, giving Gaussian scaling dimension
\begin{equation}
 \Delta_l(s)=\tfrac12\left(e^{2s}|l_+|^2+e^{-2s}|l_-|^2\right),
 \qquad H l_\ell=-l_\ell,\qquad
 \Delta_{\rm pin}(s)=2e^{-2s}.
 \label{eqn U-15}
\end{equation}

Because the rows of $B$ have even sums and $|\det B|=2$, they span the even-sum lattice in $\mathbb Z^4$, so $l_+=0$ holds precisely when $l$ lies in the integer span $\Lambda_{\rm pin}$ of the sixteen pinning vectors. 
To bound all other symmetry-neutral local vertices, define in each block
\begin{equation}
 d_B=a^{(B)}+R_4 b^{(B)},\qquad
 |l_+|^2=\tfrac12\sum_B|d_B|^2.
 \label{eqn U-16}
\end{equation}
Each nonzero $d_B$ is integral or half-odd-integral with $|d_B|^2\ge1$, so $0<|l_+|^2<1$ allows only one block to contribute with norm one. 
Electric neutrality $\sum_B\mathbf1_4\cdot d_B=0$ excludes $\pm e_i$ and requires two entries of each sign in the half-odd-integral case, yet every such choice has $t_B\cdot d_B\ne0$ by Eq.~\eqref{eqn U-3}, violating flavor neutrality since $t_B\cdot\mathbf1_4=0$. 
Thus
\begin{equation}
 l\notin\Lambda_{\rm pin},\quad Q(l)=H(l)=0
 \quad\Longrightarrow\quad |l_+|^2\ge1,
 \qquad \Delta_l(s)\ge\tfrac12 e^{2s}>2\quad(s>\log2),
 \label{eqn U-17}
\end{equation}
for local \emph{bulk} integer-lattice vertices at the deformed Gaussian fixed point. 
By contrast, a symmetry-neutral noncommuting quartic formed from $(a,b)=(e_1,e_4)$ in block 1 and $(e_1,e_2)$ in block 2 has $|l_+|^2=1$, $|l_-|^2=3$, and $\Delta_{\rm comp}=(e^{2s}+3e^{-2s})/2<2$ for $0<s<\tfrac12\log3$. 
An infinitesimal deformation therefore fails, whereas $s>\log2$ selects the pinning lattice with leading flow $du_\ell/d\log\mu^{-1}=(2-2e^{-2s})u_\ell+O(u^2)$. 
Higher orders renormalize the Gaussian parameters, and this bulk test leaves boundary operators, relative couplings, and the spectrum undetermined. 
For example, subtracting the second row from the third in block one generates $\cos(X_4-X_3)$ inside $\Lambda_{\rm pin}$ with dimension $2e^{-2s}$, and a fixed positive coupling there would pin the light angle even as $u_3\to0$.

Writing $\Phi=(\phi^{\rm in},\phi^{\rm out})$ and $K=\diag(1_N,-1_N)$, the transformations $\delta_Q\Phi=\epsilon(-q/2,q/2)$ and $\delta_H\Phi=\epsilon(t,t)$ give the charges in terms of $\Delta\phi=\phi(+\infty)-\phi(-\infty)$,
\begin{equation}
 Q=-\frac1{4\pi}q\cdot\Delta(\phi^{\rm in}+\phi^{\rm out}),\qquad
 H=\frac1{2\pi}t\cdot\Delta(\phi^{\rm in}-\phi^{\rm out}).
 \label{eqn U-21}
\end{equation}
Setting $\phi^{\rm in}=0$ and $\phi^{\rm out}=-2\pi\nu F(r)$ with $F$ increasing smoothly from zero to one over a finite interval makes both endpoints vacua for integral $B\nu$, yielding with $H_0=(v/4\pi)\int dr\,(|\partial_r\phi^{\rm in}|^2+|\partial_r\phi^{\rm out}|^2)$ the finite trial energy
\begin{equation}
 E[F]=\pi v|\nu|^2\int dr\,(F')^2+
 \sum_\ell u_\ell\int dr\,[1-\cos(2\pi b_\ell\cdot\nu F)].
 \label{eqn U-22}
\end{equation}
Linear interpolation over width $w$, approached by smooth profiles, gives
\begin{equation}
 E(w)=\frac{\pi v|\nu|^2}{w}+U_\nu w,
 \qquad U_\nu=\sum_{\ell:\,b_\ell\cdot\nu\ne0}u_\ell,
 \qquad E_{\rm trial}^{\min}=2\sqrt{\pi v|\nu|^2U_\nu}.
 \label{eqn U-23}
\end{equation}
Because the boost multiplies the gradient cost at fixed incoming field by $\cosh(2s)$, minimizing $E_s^{\rm trial}(w)=\pi v\cosh(2s)|\nu|^2/w+U_\nu w$ gives $2\sqrt{\pi v\cosh(2s)|\nu|^2U_\nu}$, bounding the classical infimum only. 
For $|\nu_i|^2=1$ the free ultraviolet weight is $1/2$, and the boost changes the scaling dimension while preserving $(-1/2,t_i)$.

\section{One light kink and its reflection at the core}
\label{app-Z}

In Eqs.~\eqref{eqn U-1}, \eqref{eqn U-10}, and \eqref{eqn U-14}, work at zero temperature and $\theta=0$ with aligned core and bulk minima, keeping the common rotor while excluding long-range electric forces and additional core interactions that absorb flavor. 
With $X=\phib^{\inb}-R_4\phib^{\outb}$ and $Y=\phib^{\inb}+R_4\phib^{\outb}$, the free quadratic Hamiltonian density and conjugate momentum are
\begin{equation}
 {\cal H}_0=\frac{v}{8\pi}\left[e^{2s}|\partial_r X|^2+e^{-2s}|\partial_r Y|^2\right],
 \qquad \Pi_X=\frac{\partial_r Y}{4\pi},
 \label{eqn U-29}
\end{equation}
so eliminating $\Pi_X$ gives the Euclidean kinetic term $e^{2s}(\partial X)^2/(8\pi)$ in coordinates $(r,v\tau)$, with the same scalar boost in all four blocks.

At $u_3=0$ in block one only, $X_1+X_2$, $X_1+X_3$, and $X_2+X_3$ are strongly pinned, and the fifteen cosines have a nondegenerate quadratic mass matrix on their span at alignment. 
Choose $\Delta$ independent of $u_3$ below all fifteen heavy gaps and every localized excited level at fixed charges (excluding localized degeneracies), with large fixed $s$ controlling fluctuations for $e^{-2s}\log(\Lambda/\Delta)\ll1$. 
The identifications in turns form $\mathbb Z^4+R_4\mathbb Z^4=\mathbb Z^4+\tfrac12\mathbb Z\mathbf1_4$, so the two heavy minima $(X_1,X_2,X_3)=(0,0,0)$ and $(\pi,\pi,\pi)$ modulo $2\pi$ are equivalent upon shifting all four fields by $\pi$. 
Hence $\chi=X_4-X_3$ has period $2\pi$ and winding $n=\Delta\chi/(2\pi)$, with $\chi=X_4$ in the $(0,0,0)$ representative and exact bulk separation at $u_3=0$ protecting its stiffness. 
Incoming $2\pi e_4$ and outgoing $-2\pi\boldsymbol\nu_4$ both shift $X$ by $2\pi e_4$ while shifting $Y$ oppositely, and only $X$ is pinned. 
Equation~\eqref{eqn U-21} then gives $Q=-n/2$ and $H=-3n$, with unit winding carrying odd parity since all $t_i$ are odd.

Turning on small positive $u_3$ restores $X_1+X_4=\chi+(X_1+X_3)$ and induces a first harmonic whose coefficient in the aligned representative contains $\langle e^{iX_1}\rangle$, which is positive for weak fluctuations and depends on heavy scales and ultraviolet normalization. 
Exchanging the two vacuum representatives flips the signs of both factors, leaving only their product local. 
Setting $\beta_{\rm s}^2=e^{-2s}/2$, $\chi=\beta_{\rm s}\varphi$, and $d=2\beta_{\rm s}^2$ in the effective theory with normalization $\langle e^{i\beta_{\rm s}\varphi(x)}e^{-i\beta_{\rm s}\varphi(0)}\rangle_0=|x|^{-2d}$, the leading action and dimensionless coupling at matching read
\begin{equation}
 {\cal A}_{\rm light}=\int_{r>0}dr\,d(v\tau)
 \left[\frac{(\partial\varphi)^2}{16\pi}-2\mu\cos(\beta_{\rm s}\varphi)\right],
 \qquad y=\mu(v/\Delta)^{2-d}.
 \label{eqn U-31}
\end{equation}
Take $y\to0^+$, linear in $u_3$, at fixed heavy scales and $s>\log2$. 
Because the bulk has exact $X_4$ shift symmetry at $u_3=0$ and each third-row insertion breaks it by one unit, an independent heavy-induced harmonic $j\ge2$ starts at $O(y^j)$ and at scale $\Delta y^{1/(2-d)}$ is at most $O(y^{j-(2-j^2d)/(2-d)})$. 
Its exponent $(j-1)(2+jd)/(2-d)$ stays positive even for relevant harmonics, while the light dynamics already includes its own generated harmonics. 
Stiffness corrections start at $O(y^2)$ with $y^2|\log y|\to0$, though an independent bare cosine involving $X_4$ could spoil this limit.

The sine-Gordon mass relation~\cite{ZamMassSG,LZMassSG} gives the soliton rest energy $M$ in terms of $\zeta=\beta_{\rm s}^2/(1-\beta_{\rm s}^2)$,
\begin{equation}
 \frac{M}{\Delta}=
 \frac{2\Gamma_{\!E}(\zeta/2)}{\sqrt\pi\,\Gamma_{\!E}((1+\zeta)/2)}
 \left[\frac{\pi\Gamma_{\!E}(1-\beta_{\rm s}^2)}
 {\Gamma_{\!E}(\beta_{\rm s}^2)}\,y\right]^{1/(2-d)}
 [1+o(1)] .
 \label{eqn U-33}
\end{equation}
In the scaling theory, the soliton and antisoliton carry $n=\pm1$ with dispersion $E^2=M^2+v^2p^2$, while the neutral bound states have rest energies $m_j=2M\sin(j\pi\zeta/2)$ for $1\le j<1/\zeta$. 
In particular, the neutral emission threshold $m_1$ is smaller than $M$ in this regime.

At $u_3=0$, the incoming creation vertex $e^{i(Y_4+X_4)/2}$ with Klein factor acts solely on light oscillators and allowed compact labels, with its dual part raising winding by one. 
It therefore projects with nonzero coefficient onto the spin-$1/2$ sine-Gordon fermion~\cite{MandelstamSG,LZSoliton} with exponential parameter of magnitude $\beta_{\rm s}/2$ and scaling dimension $d_\psi=\beta_{\rm s}^2/2+1/(8\beta_{\rm s}^2)=\cosh(2s)/2$ (the two terms arising from $X_4/2$ and $Y_4/2$, respectively). 
Using the nonzero soliton form factor of Eq.~(2.12) of Ref.~\cite{LZSoliton} up to normalization, its square in rapidity normalization scales as $M^{2d_\psi}e^{-\vartheta}$ at fixed matching scale, where $vp=M\sinh\vartheta$ is positive outward and $e^{-\vartheta}=(E-vp)/M$ selects the free massless left mover. 
Converting to momentum yields the positive-energy bulk retarded pole
\begin{equation}
 G^R_{\inb,4}(\omega,p)\big|_{\rm pole}
 =Z_4\frac{\omega-vp}{(\omega+i0)^2-v^2p^2-M^2},\qquad
 Z_4=C_\psi(M/\Delta)^{2d_\psi-1}[1+o(1)],
 \label{eqn U-35}
\end{equation}
where $C_\psi>0$ depends on the microscopic field normalization and the conjugate pole follows by charge conjugation. 
Because the weight of the isolated pole vanishes as the gap closes, projecting onto this pole and normalizing the state must precede that limit.

An outgoing product alone cannot create the kink, because integral occupations with $\sum n_i=-1$ would require $t\cdot\nb=-3$, which is inconsistent modulo four (the twist specifies a conserved sector, allowing diagonal current matrix elements without fixing separate chiral occupations). 
For opposite spin, one therefore uses both chiralities with their respective Klein and charge factors,
\begin{equation}
 {\cal O}_L^\dagger\propto :e^{i\phi^{\inb}_4}:,\qquad
 {\cal O}_R^\dagger\propto :e^{i(\phi^{\inb}_4-\chi)}:
 =:e^{i(\phi^{\inb}_3+\phi^{\outb}_4-\phi^{\outb}_3)}:
 =:e^{iX_3+i(Y_4-X_4)/2}:,
 \label{eqn U-36}
\end{equation}
where these identities hold for vertex exponents up to local normalizations. 
The three-field product carries $(Q,H,n)=(-1/2,-3,1)$, its heavy factor $e^{iX_3}$ adds $e^{-2s}$ to the ultraviolet dimension with nonzero expectation for weak aligned fluctuations, and the signs from the two vacuum representatives cancel. 
The projected vertices differ only by the sign of $X_4/2$, both having dimension $d_\psi$ and nonzero soliton form factors. 
Normalized at $\Delta$, the diagonal residues are proportional to $Z_L(E-vp)/(2E)$ and $Z_R^{\rm kink}(E+vp)/(2E)$, with $Z_L=Z_4$ and equal powers of $M/\Delta$, so even $\mathcal O_L$ detects the returning massive kink since $E-vp>0$, and oppositely compensated sources and sinks can prepare and detect it.

At the boundary, all $X_j(0)=\sum_{i=1}^4\phi_i^{\inb}(0)/2+\alpha$ coincide, fixing $\chi(0)=0$. 
The winding measures the exact charge generated by $e_4-e_3$, under which the rotor is neutral and which no other low-energy state can absorb. 
Because the dimension-one boundary displacement $\partial_r\chi$ is odd under inversion at $\theta=0$ in the aligned ground state, continuity from the common minimum excludes $\pi$, while quadratic normal derivatives have dimension two and decouple as $M/\Delta\to0$. 
At $u_3=0$, expand about alignment with positive heavy mass-squared matrix $\mathcal H$ in inverse length units and minimize $ve^{2s}\int\dd r\,[|\partial_r X_{\rm H}|^2+X_{\rm H}^{\mathsf T}\mathcal H X_{\rm H}]/(8\pi)$ subject to $X_{\rm H}(0)=X_4(0)\mathbf1_3=c\mathbf1_3$. 
This yields $X_{\rm H}(r)=c\,e^{-r\sqrt{\mathcal H}}\mathbf1_3$ with energy $ve^{2s}c^2\mathbf1_3^{\mathsf T}\sqrt{\mathcal H}\,\mathbf1_3/(8\pi)$. 
This positive cost at fixed small $c\ne0$ survives $M\to0$, pinning the long waves for the assumed aligned nondegenerate boundary.

For the reflection phase, I use the Dirichlet soliton amplitude~\cite{GZReflection} in the convention of Eqs.~(8) and (9) of Ref.~\cite{MDReflection} with their boundary parameter $\xi=0$. 
Write $b=1/\zeta$, $\vartheta>0$ for the rapidity magnitude, and $z=-ib\vartheta/\pi$, with incident and reflected momenta $-M\sinh\vartheta/v$ and $+M\sinh\vartheta/v$, and set
\begin{equation}
 f_j(z)=\frac{\Gamma_{\!E}(\tfrac12+2jb+z)\Gamma_{\!E}(\tfrac12+(2j-2)b+z)}
 {\Gamma_{\!E}(\tfrac12+(2j-1)b+z)^2}, h_j(z)=\frac{\Gamma_{\!E}(1+(4j-4)b+z)\Gamma_{\!E}(4jb+z)}
 {\Gamma_{\!E}((4j-3)b+z)\Gamma_{\!E}(1+(4j-1)b+z)} .
 \label{eqn U-38}
\end{equation}
Up to a constant choice of outgoing-state phase, the scaling amplitude is
\begin{equation}
 \frac{{\cal R}_{++}(\vartheta)}{{\cal R}_{++}(0)}
 =\prod_{j=1}^{\infty}
 \frac{f_j(z)h_j(-2z)}{f_j(-z)h_j(2z)},\qquad
 {\cal R}_{-+}=0,
 \label{eqn U-39}
\end{equation}
where the subscripts denote final and initial windings. 
At real rapidity the ratios have unit modulus, and equal sums of numerator and denominator gamma offsets make the grouped logarithms $O(j^{-2})$ at fixed rapidity from the large-$j$ asymptotic expansion of the gamma function. 
The first binding angles $-(2j+1)\pi/(2b)$ ($j\ge0$)~\cite{MDReflection} lie outside the physical strip, excluding a lighter boundary carrier of winding.

A direct test of the phase convention follows by continuing the reduced theory to its free-fermion point $b=1$, where $h_j=1$ and $f_j(z)=(2j-\tfrac12+z)/(2j-\tfrac32+z)$, so the gamma-function reflection identity gives
\begin{equation}
 \frac{{\cal R}_{++}(\vartheta)}{{\cal R}_{++}(0)}
 =\frac{\sin(\pi/4+i\vartheta/2)}{\sin(\pi/4-i\vartheta/2)}
 =\frac{1+i\tanh(\vartheta/2)}{1-i\tanh(\vartheta/2)} .
 \label{eqn U-40}
\end{equation}
For the Dirac Hamiltonian $iv\sigma_3\partial_r+M\sigma_1$ in left and right components, continuing the same positive mass to infinity on $r<0$ imposes $\psi_R(0)=-i\psi_L(0)$. 
The incident and reflected spinors are proportional to $(e^{\vartheta/2},e^{-\vartheta/2})$ and $(e^{-\vartheta/2},e^{\vartheta/2})$, giving reflection coefficient $-(ie^\vartheta+1)/(e^\vartheta+i)$ with exactly this ratio to its zero-rapidity value, checking the reduced theory without assuming the hierarchy of pinning gaps at $s=0$.

At fixed $1<E/M<1+2\sin(\pi\zeta/2)$ away from thresholds, energy conservation forbids neutral emission and the difference charge forbids purely neutral final states, so the normalized kink reflects with unit probability and unchanged localized charge without assuming factorization at higher energies. 
The phase~\eqref{eqn U-39} requires the integrable limit, whereas comparable pinning scales, low core levels, or flavor-changing boundary interactions require separate analysis. 
For narrow unit packets centered at $\mp p$ ($p>0$) far from the core, matching field and state phases and stripping off free propagation and packet overlap gives the leading momentum-normalized pole amplitude up to source couplings,
\begin{equation}
 {\cal A}_{R L}^{\rm pole}
 =\sqrt{Z_L Z_R^{\rm kink}}\,
 \frac{E+vp}{2E}\,{\cal R}_{++}(\vartheta).
 \label{eqn U-41}
\end{equation}
Inserting normalized solitons on both sides of the boundary operator produces the spinor product $(E+vp)/(2E)$, and dividing by the two pole overlaps leaves unit modulus. 
As the gap closes at fixed rapidity, keep both probes many correlation lengths away with momentum width $\delta p$ and observation time $\mathcal T$ obeying $v\delta p,\mathcal T^{-1}\ll\min(E-M,M+m_1-E)$. 
The squared packet contribution then scales as $(M/\Delta)^{2[\cosh(2s)-1]}$, so a fixed-duration source loses pole resolution as the gap closes. 
Both packets belong to the massive phase, and injection from a gapless lead requires an interface.


\end{document}